\documentclass[traditionalabstract, longauth]{aa} 

\usepackage{graphicx}
\usepackage{txfonts}
\usepackage{lipsum}
\usepackage{amsmath}
\usepackage{booktabs}
\usepackage{longtable}
\usepackage{threeparttablex}
\usepackage{subcaption}         
\usepackage{lscape}             
\usepackage{placeins}                                           
\graphicspath{{figs/}} 
\usepackage{wasysym}    
\usepackage{hyperref}

\newcommand{\CI}{\ion{C}{i}} 
\newcommand{\kms}{km s$^{-1}$}

\begin{document}

   \title{CO and [\CI] ladders in $z\sim 1.5$ star-forming galaxies: Molecular gas excitation and its connection to star formation activity}

   \titlerunning{Molecular gas excitation in $z\sim 1.5$ star-forming galaxies}

   \author{Qing-Hua Tan\inst{1}
            \and
            Francesco Valentino \inst{2,3}
            \and
            Emanuele Daddi \inst{4}
            \and            
            Daizhong Liu \inst{1}
            \and
            Annagrazia Puglisi \inst{5}
            \and 
            Gerg{\"o} Popping \inst{6}
            \and 
            Manuel Aravena \inst{7, 8}
            \and 
            Min-Young Lee \inst{9, 10}
            \and 
            Kevin Harrington \inst{11,12,13,14}
            \and 
            Fr\'{e}d\'{e}ric Bournaud \inst{4}
            \and 
            Mark Dickinson \inst{15}
            \and 
            Seiji Fujimoto \inst{16,17}
            \and 
            Shuowen Jin \inst{2,3}
            \and 
            Vasily Kokorev \inst{18,19}
            \and 
            Georgios E. Magdis \inst{2,3}
            \and 
            Suzanne Madden \inst{4}
            \and 
            John D. Silverman \inst{20,21,22,23}            
        }

    \authorrunning{Tan et al.}

   \institute{Purple Mountain Observatory, Chinese Academy of Sciences, 10 Yuanhua Road, Nanjing 210023, People's Republic of China \\
            \email{qhtan@pmo.ac.cn}
                \and 
                Cosmic Dawn Center (DAWN), Denmark 
                \and
                DTU Space, Technical University of Denmark, Elektrovej 327, DK-2800 Kgs. Lyngby, Denmark 
                \and 
                Universit\'{e} Paris-Saclay, Universit\'{e} Paris Cit\'{e}, CEA, CNRS, AIM, 91191, Gif-sur-Yvette, France                
                \and 
                School of Physics and Astronomy, University of Southampton, Southampton SO17 1BJ, UK 
                \and 
                European Southern Observatory, Karl-Schwarzschild-Str. 2, 85748 Garching, Germany 
                \and 
                 Instituto de Estudios Astrof\'{\i}cos, Facultad de Ingenier\'{\i}a y Ciencias, Universidad Diego Portales, Av. Ej\'ercito 441, Santiago, Chile 
                 \and 
                 Millenium Nucleus for Galaxies (MINGAL) 
                 \and 
                 Korea Astronomy and Space Science Institute, 776 Daedeok-daero, Yuseong-gu, Daejeon 34055, Republic of Korea 
                 \and 
                 Department of Astronomy and Space Science, University of Science and Technology, 217 Gajeong-ro, Yuseong-gu, Daejeon 34113, Republic of Korea 
                 \and 
                 Joint ALMA Observatory, Alonso de C\'{o}rdova 3107, Vitacura, Casilla 19001, Santiago de Chile, Chile
                 \and 
                 National Astronomical Observatory of Japan, Los Abedules 3085 Oficina 701, Vitacura 763 0414, Santiago, Chile
                 \and 
                 European Southern Observatory, Alonso de C\'{o}rdova 3107, Vitacura, Casilla 19001, Santiago de Chile, Chile
                 \and 
                 Instituto de Estudios Astrof\'{ı}sicos, Facultad de Ingenier\'{ı}a y 455 Ciencias, Universidad Diego Portales, Av. Ej\'{e}rcito Libertador 441, Santiago, Chile
                 \and 
                 NSF’s National Optical-Infrared Astronomy Research Laboratory, 950 North Cherry Avenue, Tucson, AZ 85719, USA
                 \and 
                 David A. Dunlap Department of Astronomy and Astrophysics, University of Toronto, Toronto, ON M5S 3H4, Canada
                 \and 
                 Dunlap Institute for Astronomy and Astrophysics, University of Toronto, Toronto, ON M5S 3H4, Canada
                 \and 
                 Department of Astronomy, The University of Texas at Austin, 2515 Speedway, Stop C1400, Austin, TX 78712, USA
                 \and 
                 Cosmic Frontier Center, The University of Texas at Austin, Austin, TX 78712, USA
                 \and 
                 Kavli Institute for the Physics and Mathematics of the Universe (Kavli IPMU, WPI), UTIAS, Tokyo Institutes for Advanced Study, University of Tokyo, Chiba, 277-8583, Japan
                 \and 
                 Department of Astronomy, School of Science, The University of Tokyo, 7-3-1 Hongo, Bunkyo, Tokyo 113-0033, Japan
                 \and 
                 Center for Data-Driven Discovery, Kavli IPMU (WPI), UTIAS, The University of Tokyo, Kashiwa, Chiba 277-8583, Japan
                 \and 
                 Center for Astrophysical Sciences, Department of Physics \& Astronomy, Johns Hopkins University, Baltimore, MD 21218, USA
            }
 
  \abstract 
   {Understanding molecular gas excitation is essential for constraining the physical conditions of the interstellar medium (ISM) and their connection to star formation. We present ALMA and VLA observations of CO transitions spanning $J_\mathrm{up}=1-7$ and both [\CI] fine-structure lines in 20 galaxies on and above the main-sequence at $z=1.2-1.7$. We construct CO+[\CI] spectral line energy distributions (SLEDs) and apply non-LTE large velocity gradient (LVG) modeling to constrain the molecular gas density, kinetic temperature, and excitation components. The CO SLEDs typically peak at $J_\mathrm{up}=4-6$ and show intermediate excitation between local disks and intense starbursts, with increasing diversity at higher $J$. The main-sequence and starburst galaxies have broadly similar CO(2--1)-normalized SLEDs, whereas compact galaxies and those with high star formation rate surface densities ($\Sigma_\mathrm{SFR}$) show enhanced mid- to high-$J$ CO excitation compared to extended galaxies and those with low $\Sigma_\mathrm{SFR}$, respectively. The two-component LVG modeling identifies a cool, low-excitation component ($T_{\rm k}\sim 30$ K, $n_{\rm H_2}\sim 10^{2.7}\,\mathrm{cm}^{-3}$) and a warm, high-excitation component ($T_{\rm k}\sim 68$ K, $n_{\rm H_2}\sim 10^{3.4}\,\mathrm{cm}^{-3}$) with broadly similar characteristic physical conditions across subsamples, while compact galaxies tend to have higher warm-to-cool emitting-area ratios and warm gas mass fractions. Combining our galaxies with literature samples, we find that the correlation between CO excitation and $\Sigma_\mathrm{SFR}$ strengthens toward higher $J$ and becomes significant at $J_\mathrm{up}\gtrsim5$. The representative gas kinetic temperature increases with $\Sigma_\mathrm{SFR}$ ($r_{\rm s}=0.54$, $p<10^{-3}$), while the representative gas density shows no significant correlation. These results suggest that enhanced mid- to high-$J$ CO excitation at higher $\Sigma_\mathrm{SFR}$ is primarily associated with warmer molecular gas and a larger contribution from the high-excitation component, rather than higher representative gas densities. Our findings indicate that molecular gas excitation in high-redshift galaxies is closely connected to both star formation intensity and ISM compactness. }


   \maketitle
   \nolinenumbers

\section{Introduction}
Stars form from cold molecular gas \citep{Mckee2007, Kennicutt2012}. The physical conditions of the molecular interstellar medium (ISM), such as gas density, temperature, and excitation state, play a central role in regulating how efficiently gas is converted into stars and how galaxies evolve across cosmic time \citep{Carilli2013, Tacconi2020, Schinnerer2024}. The bulk of cosmic star formation occurred at $z\sim 1-3$, the epoch when the cosmic star formation rate (SFR) density reached its peak and present-day massive disk and elliptical galaxies assembled a large fraction of their stellar mass. During this period, most star formation took place in galaxies on the main-sequence (MS) of star-forming galaxies, a tight relation between stellar mass ($M_\star$) and SFR that persists over a wide range of redshifts \citep[e.g.,][]{Daddi2007, Elbaz2007, Elbaz2011, Noeske2007, Pannella2009, Rodighiero2011, Magdis2012, Schreiber2015, Forster-Schreiber2020}. Massive ($M_\star > 10^{10}\, M_\odot$) main-sequence galaxies at $z\sim 1-3$ typically sustain SFRs of several tens to hundreds of $M_\odot\, \mathrm{yr}^{-1}$, comparable to those of local ultraluminous infrared galaxies \citep[ULIRGs;][]{Sanders1996, Solomon1997}. Galaxies located above the main-sequence, characterized by elevated specific SFRs (sSFR = SFR/$M_\star$), can reach even more extreme SFRs, although they contribute only a minority of the global SFR density \citep{Rodighiero2011, Sargent2012, Magnelli2013}. A key open question is therefore how the molecular ISM differs between starbursts and main-sequence galaxies at cosmic noon, and which gas properties are most closely associated with their enhanced star formation activity.

Addressing this question requires robust constraints on the excitation and physical conditions of the molecular ISM. Observations of multiple CO rotational transitions provide a powerful means of probing these properties. The relative luminosities of CO lines at different $J$ levels define the CO spectral line energy distribution (SLED), which can be modeled using non-local thermodynamic equilibrium (non-LTE) radiative transfer calculations to constrain the single-zone representative gas properties, including temperature, density, and excitation state \citep[e.g.,][]{Weiss2007, Aravena2010, Riechers2010}. The excitation requirements vary substantially along the CO rotational ladder, with the upper-level energy increasing from $E_\mathrm{up}/k_\mathrm{B}=5.5$ K for CO(1--0) to $\simeq33$, 116, and 155 K for CO(3--2), CO(6--5), and CO(7--6), respectively. Higher-$J$ transitions therefore require progressively greater excitation to populate their upper rotational levels. However, a given transition cannot be associated with a single characteristic gas density, as its effective critical density depends on the collisional excitation conditions as well as on radiative transfer effects, particularly the line opacity and the escape probability. Consequently, neither a given CO transition nor a fixed range of $J$ uniquely corresponds to a particular gas density or temperature. The transitions that trace the molecular gas component dominant in mass also depend on the distribution of gas density and temperature, as well as on the resulting population of CO levels and optical depths \citep{Harrington2021, Harrington2025}. The CO SLED therefore provides a useful empirical basis for characterizing and comparing molecular gas excitation across galaxy populations. However, such comparisons should be interpreted with caution, as CO SLEDs do not uniquely constrain the underlying excitation mechanisms and can be affected by differences in spatial resolution and beam averaging \citep[e.g.,][]{Indriolo2017}. Nevertheless, constraining CO excitation remains essential for extrapolating higher-$J$ observations to CO(1--0) and thus estimating the total molecular gas masses.

In the local universe, studies of CO SLEDs have shown that their shapes vary widely and that high-$J$ emission typically requires energetic heating mechanisms. These include radiative excitation (i.e., UV photons, X-ray photons), energetic particles (cosmic rays), or mechanical processes (i.e., turbulence, stellar winds, outflows, supernova feedback, and merger-driven shocks). Compared to the relatively low-excitation conditions found in local spiral galaxies, the CO SLEDs of (U)LIRGs remain highly excited toward high-$J$ transitions, which is often well reproduced by the combination of a cold component dominating the low-$J$ emission at $J\lesssim4$, and a warmer, denser component responsible for the mid- to high-$J$ lines \citep[e.g.,][]{vanderWerf2010, Papadopoulos2012, Greve2014, Liu2015, Liu2021, Kamenetzky2017, Rosenberg2015}. 

At high redshift, detailed studies of CO excitation have primarily focused on the most infrared (IR) luminous systems, including submillimeter galaxies \citep[SMGs;][]{Bothwell2013, Taylor2025, Boogaard2026}, QSOs \citep[e.g.,][]{Weiss2007, Aravena2008, Li2024, Harrington2025}, and strongly lensed starbursts \citep[e.g.,][]{Spilker2014, Yang2017, Harrington2021, Cox2023}. These galaxies often show highly excited CO SLEDs, reflecting the extreme physical conditions of their ISM. In contrast, comprehensive studies of CO excitation in more typical massive star-forming galaxies on or near the main-sequence remain limited. Observations of low-$J$ ($J_\mathrm{up}\leq 3$) CO transitions in $z=1-3$ massive galaxies have shown that their CO(3--2)/CO(1--0) ratios are broadly similar to those of local disks \citep{Dannerbauer2009, Genzel2010, Genzel2015, Aravena2014, Tacconi2018}. More recently, spatially resolved NOEMA observations of CO(3--2), CO(4--3), and [\CI] have become available for a handful of main-sequence galaxies \citep{Chen2026}. However, constraints on the mid- and high-$J$ CO SLED remain sparse, despite their importance in identifying warm, dense, and highly excited molecular gas components and reducing the density--temperature degeneracies inherent in SLED modeling. 

The limited sampling of high-$J$ CO lines has made it difficult to determine whether elevated star formation activity in high-redshift galaxies is accompanied by systematically different excitation conditions. \citet{Daddi2015} carried out the first detailed CO SLED analysis of four normal star-forming galaxies selected by their $BzK$ colors \citep{Daddi2004}. They found that CO(5-4) emission in these galaxies is significantly enhanced relative to the Milky Way, indicating the presence of a more excited gas component. Subsequent studies have expanded the samples of high-redshift main-sequence galaxies with multi-line CO measurements \citep{Brisbin2019, Valentino2020a, Boogaard2020, Birkin2021, Puglisi2021, Henriquez-Brocal2022, Lei2023}. Nevertheless, many studies remain limited by incomplete line coverage or stacked measurements, as well as by simple object studies and unclear selection functions, preventing a systematic exploration of gas excitation and its connection to galaxy-scale properties. 

Neutral atomic carbon, [\CI], is another useful tracer of molecular ISM. Its two fine-structure lines, [\CI] $^3P_1 \rightarrow ^3P_0$ and [\CI] $^3P_2 \rightarrow ^3P_1$ (hereafter [\CI](1--0) and [\CI](2--1), respectively), are often observed together with CO transitions at high redshift and trace gas with excitation conditions that partly overlap with those probed by low- and mid-$J$ CO emission \citep[e.g.,][]{Papadopoulos2004, Walter2011, Valentino2018, Valentino2020b, Jiao2021, Montoya-Arroyave2023}. Combining CO and [\CI] measurements provides complementary constraints on the excitation conditions of the molecular gas. The [\CI](2--1)/[\CI](1--0) line ratio provides an excitation constraint complementary to those from the CO ladder, helping to break the degeneracy between gas density and kinetic temperature, while [\CI](1--0) emission provides additional leverage on the lower-excitation gas component. In a multicomponent large velocity gradient (LVG) framework, jointly fitting the CO and [\CI] lines therefore helps constrain both the physical conditions and the relative contributions of the low- and high-excitation gas components.

In this paper, we present observations of seven molecular gas tracers, CO(1--0), CO(2--1), CO(4--3), CO(5--4), CO(7--6), [\CI](1--0), and [\CI](2--1), for a sample of 20 star-forming galaxies on and above the main-sequence at $z = 1.2-1.7$. All CO(1--0), CO(4--3), and [\CI](1--0) data for the sample are presented here for the first time, along with new measurements for a substantial fraction of the CO(2--1), CO(7--6), and [\CI](2--1) lines; the remaining CO and [\CI] data are compiled from \citet{Puglisi2019} and \citet{Valentino2020a}. The new observations substantially improve the CO+[\CI] line coverage, enabling well-sampled SLEDs to be constructed for individual galaxies rather than relying solely on stacked measurements. Our goal is to provide an empirical characterization of molecular gas excitation in $z\sim 1.5$ massive star-forming galaxies and to investigate how excitation varies with global galaxy properties. We compare the average SLEDs of our $z\sim1.5$ star-forming galaxies with those of the $BzK$ galaxies at similar redshift, high-redshift star-forming galaxies and SMGs, local ULIRGs, and the Milky Way. We then use LVG modeling to interpret the observed SLED shapes in terms of characteristic gas density, kinetic temperature, and the fraction of warm, high-excitation molecular gas. Finally, we explore the empirical relationship between molecular gas excitation and star formation surface density ($\Sigma_\mathrm{SFR}$), examining how CO excitation varies with $\Sigma_\mathrm{SFR}$.

This paper is organized as follows. In Sect.~\ref{sect:obs} we describe the new Atacama Large Millimeter/submillimeter Array (ALMA) and Karl G. Jansky Very Large Array (VLA) observations, the data reduction, line measurements, and the literature samples used for comparison. Section~\ref{sect:results} presents the observed CO and [\CI] SLEDs, emission-line profiles, and spatial properties of the ISM. In Sect.~\ref{sect:lvg}, we perform single- and two-component LVG modeling and derive the characteristic physical conditions and warm gas fractions of the molecular gas. In Sect.~\ref{sect:discussion}, we compare the excitation properties of our $z\sim 1.5$ galaxies with local and high-redshift populations and investigate the role of $\Sigma_\mathrm{SFR}$ in regulating high-$J$ CO excitation. Sect.~\ref{sect:summary} summarizes our main conclusions. Throughout this paper, we adopt a $\Lambda$CDM cosmology with $\Omega_\mathrm{m}=0.3$, $\Omega_\Lambda=0.7$, and $H_0=70$ km s$^{-1}$ Mpc$^{-1}$ and assume a \citet{Chabrier2003} initial mass function (IMF). 

\section{Observations and measurements}\label{sect:obs}

   \begin{figure}[t!]
        \centering
   		\includegraphics[width=0.9\hsize]{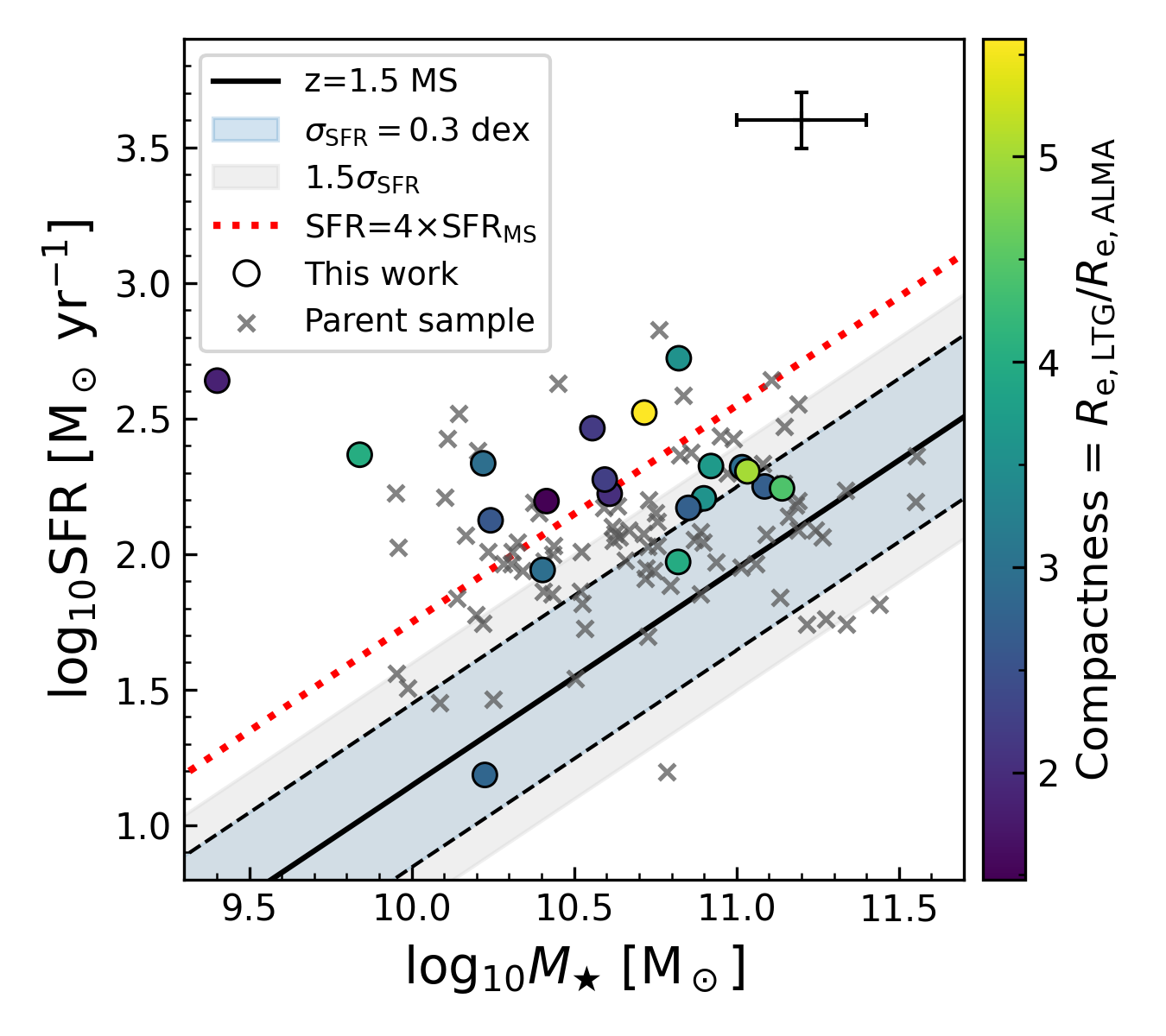}           
        \caption{Star formation rate as a function of stellar mass for the galaxies in this work and for the parent sample. The black line and blue shaded region show the star-forming main-sequence at $z\sim 1.5$ and its $1\sigma$ scatter (0.3dex) from \citet{Sargent2014}. The gray shaded area indicates the 1.5$\sigma$ dispersion range. The red dotted line marks the $4\times$SFR$_{\rm MS}$ starburst threshold. Our sample sources are shown as filled circles color-coded by submillimeter compactness ($R_{\rm e,LTG}/R_{\rm e,ALMA}$), while the parent sample is shown as gray crosses. To preserve the position of each galaxy relative to the main-sequence at its observed redshift, the SFRs are scaled to a common redshift of $z=1.5$ by multiplying the measured SFR by ${\rm SFR}_{\rm MS}^{z=1.5}/{\rm SFR}_{\rm MS}^{z}$. The horizontal and vertical error bars indicate the median uncertainties in $M_\star$ and SFR.} 
        \label{fig:sample}
	\end{figure}
    
\subsection{Sample selection}\label{subsect:sample_selection}

The galaxies studied in this work are drawn from the far-infrared-selected COSMOS sample originally targeted in CO(5--4) by \citet{Puglisi2019} and \citet{Valentino2020a}. The parent sample was selected from the PEP catalog \citep{Lutz2011}, requiring a detection of  $>$3$\sigma$ at 100 or 160 $\mu$m with \textit{Herschel}/PACS, corresponding approximately to $L_\mathrm{IR}\gtrsim10^{12}\,L_\odot$. From this parent population, we selected 20 galaxies spanning a range of distances from the star-forming main-sequence and submillimeter compactness, defined as $R_{\rm e,LTG}/R_{\rm e,ALMA}$ \citep{Puglisi2019, Puglisi2021}. Here, $R_{\rm e,LTG}$ is the expected size from the late-type galaxy (LTG) mass-size relation of \citet{vanderWel2014} at the stellar mass of each galaxy, while $R_{\rm e,ALMA}$ is the ALMA-measured size (see Table~\ref{tab:general}). This selection allows us to examine whether the molecular gas properties and excitation depend on the location relative to the main-sequence and the degree of submillimeter compactness.

Figure~\ref{fig:sample} shows the distribution of our sample in the SFR--$M_\star$ plane, together with the parent population. The galaxies span $M_\star\simeq10^{9.4}-10^{11.1}\,M_\odot$ and cover both the main-sequence and starburst regimes. The SFRs are derived from the AGN-subtracted IR luminosities, $L_{\rm IR}(1-f_{\rm AGN})$, where $L_{\rm IR}$ is the total 8--1000 $\mu$m luminosity and $f_{\rm AGN}$ is the fraction of AGN contribution. We adopt $\mathrm{SFR}=L_{\rm IR}(1-f_{\rm AGN})/10^{10}$, based on the \citet{Kennicutt1998} calibration rescaled by a factor of 1.7 for a \citet{Chabrier2003} IMF \citep[see Table~\ref{tab:general};][]{Valentino2020a}. Except for ID50397, which is AGN-dominated ($f_{\rm AGN}\sim90\%$), the AGN contribution is low for most galaxies in the sample. Among the remaining 19 sources, 13 have $f_{\rm AGN}<10\%$, with a median value of $\sim 2 \%$, while six show more substantial contributions of $\sim10-47\%$. The quoted uncertainties on $f_{\rm AGN}$ are typically only a few percentage points. Nevertheless, we account for the measured AGN fraction on a source-by-source basis when estimating the star-forming IR luminosity and SFR.

Throughout this work, we quantify the offset from the MS as $\Delta{\rm MS}\equiv{\rm SFR}/{\rm SFR}_{\rm MS}$ and classify galaxies with $\Delta{\rm MS}\geqslant4$ as starbursts, the remaining galaxies are referred to as main-sequence galaxies. According to this definition, nine of the 20 galaxies in our sample (45\%) are classified as starbursts, with a median $\Delta{\rm MS}$ of 9.4, while the remaining 11 (55\%) are classified as main-sequence galaxies, with a median $\Delta{\rm MS}$=2.2. We note, however, that the latter should not be regarded as representative of the typical main-sequence population around $\Delta{\rm MS}\sim 1$. Because of the S/N requirements of the CO observations, our sample preferentially includes galaxies with relatively high SFRs, such that the main-sequence subsample predominantly probes the upper MS, approaching the adopted boundary with the starburst regime. The subsamples defined by their location relative to the main-sequence therefore primarily probe the transition from the upper MS to the starburst regime rather than the full dynamic range of the main-sequence population.

\subsection{ALMA CO and [\CI] observations}
Our sample was observed with the ALMA 12m array during Cycle 11 (\#2024.1.00029.S, PI: F. Valentino) between October 2024 and June 2025, using 38--47 antennas in Bands 3, 5, 6, and 7. The observations targeted the CO(2--1), CO(4--3)+[\CI](1--0), and CO(7--6)+[\CI](2--1) transitions and the underlying continuum. These observations were designed to complement the existing data from \citet{Valentino2020a} by covering the missing transitions, thus enabling the construction of more complete CO+[\CI] SLEDs for the full sample (see Appendix~\ref{app-sect:measurements}). 

Each tuning employed four 1.875 GHz spectral windows, providing a total bandwidth of 7.5 GHz. The resulting spectral resolutions are  $\sim$13.0 km\,s$^{-1}$, 12.2 km\,s$^{-1}$, and 7.2 km\,s$^{-1}$ for the CO(2--1), CO(4--3)+[\CI](1-0), and CO(7--6)+[\CI](2-1) setups, respectively. The average on-source integration time was 23 minutes per source for each spectral setup. Imaging with natural weighting yields synthesized beam sizes ranging from $0.3''$ to $3.9''$, depending on the observing band and array configuration (Table~\ref{table:measurements}).

\subsection{VLA CO(1--0) observations}

The CO(1--0) transition was observed for nine galaxies in our sample with the Karl G. Jansky VLA under Programs 21A-133 and 22B-124 (PI: F. Valentino). The observations were carried out between March 2021 and January 2023 using 25--27 antennas in the D, C, and CnB array configurations. Depending on the source redshift, we observed the CO(1--0) line in the Q or X band. The on-source integration time ranged from 1.3 to 8.1 hours per target. The resulting naturally weighted synthesized beam sizes are typically $\sim 0.6''$ (see Table~\ref{table:measurements}). 

\subsection{Data reduction and measurements}\label{subsect:measurements}

We reduce raw ALMA and VLA data using the standard pipeline with CASA \citep{McMullin2007} and convert the calibrated data cubes to {\it uvfits} format for analysis with GILDAS \citep{Guilloteau2000}. Following the iterative procedure in \citet{Daddi2015} \citep[see also][]{Coogan2018, Valentino2018, Jin2019, Valentino2020a}, we extracted CO and [\CI] spectra by fitting the visibilities in the {\it uv} space. For each transition, we adopted a circular Gaussian model with size determined by fitting a Gaussian profile to the signal amplitude as a function of {\it uv} distance using all available ALMA and VLA data. Further details on this methodology are provided in \citet{Puglisi2019, Puglisi2021}. 

All our sample sources have secure detections of other CO transitions, providing prior constraints on their systemic velocities and the velocity ranges of the CO emission. We therefore searched for line emission within an $1000~{\rm km\, s^{-1}}$ interval centered on the expected line frequency. After subtracting a constant continuum determined from channels outside this interval, we applied a window-based search algorithm. For each spectral channel, we progressively increased the candidate window width and calculated the inverse-variance-weighted S/N as $(\sum_i S_i/\sigma_i^2)/(\sum_i1/\sigma_i^2)^{1/2}$, where $S_i$ and $\sigma_i$ are the flux density and its uncertainty in the $i$th channel, respectively. For approximately uniform channel noise, this corresponds to the S/N of the velocity-integrated flux rather than the peak-channel S/N. We adopted the window that maximized this S/N, which was then used to measure the integrated line flux, with its uncertainty accounting for both the channel noise and the uncertainty in the fitted continuum level. Throughout this work, we define the full width at zero intensity (FWZI) as the velocity width of this optimal S/N window for flux integration. We note that this definition differs from the conventional FWZI based on the zero-intensity extent of the line profile. It provides a reproducible measure of the velocity range over which the line flux is integrated, but may exclude low-S/N emission in the line wings.

We achieved a $\sim$90\% detection rate for both CO and [\CI], with 70/81 CO lines and 35/38 [\CI] lines meeting our S/N$\geqslant$3 criterion, which we adopt given the secure spectroscopic redshifts and thus well-constrained expected line frequencies. The distribution of detections has a median S/N of 10.8$\pm$0.9 (16th-84th percentile range: 5.9$-$20.3). For the CO(1--0) measurements, the S/N-optimized procedure resulted in tentative detections with S/N$\sim$3--4 in five galaxies (ID41210, ID51670, ID6913, ID31880, ID2299). For ID41210, ID51670, and ID6913, however, the optimized CO(1--0) velocity ranges are substantially narrower than those of other significantly detected lines, and the corresponding integrated emission is spatially offset. Reintegrating the CO(1--0) spectra over the velocity ranges defined by the higher-S/N lines reduces their significance to S/N$\sim$2--3. We therefore treat the CO(1--0) emission in these three sources as non-detections. For ID31880 and ID2299, the CO(1--0) line widths are consistent with those of the other detected CO or [\CI] transitions, and the emission is spatially coincident. To obtain a more robust flux measurement, we adopt the line width defined by the higher-S/N CO(2--1) or [\CI](1--0) line to measure the CO(1--0) velocity-integrated fluxes (see Table~\ref{table:measurements}).

Using the transition with the highest S/N as the primary tracer, we find that FWZI line width ratios between the various transitions and the primary tracer range from 0.7 to 1.5 with a narrow distribution centered on a median of 0.95$_{-0.10}^{+0.18}$. Unless otherwise stated, the uncertainties quoted in this work correspond to the 16th and 84th percentiles. We present example continuum-subtracted spectra in Figure~\ref{fig:spec-31880}, with the full set of spectra for the remaining sources provided in Appendix~\ref{app-sect:spectra}. We further compared the directly integrated line fluxes with those derived from single- and double-Gaussian fits (see Appendix~\ref{app-sect:measurements}). The Gaussian-based fluxes are $\sim10-20$\% larger, with median fitted-to-direct flux ratios of 1.17$_{-0.09}^{+0.09}$ and 1.10$_{-0.08}^{+0.05}$ for single- and double-Gaussian fits, respectively. Despite this systematic offset, we adopt the S/N-optimized integrated fluxes for subsequent analysis. The established linewidth consistency, combined with the high significance of our detections, ensures that this approach yields reliable and comparable measurements across all transitions. Consequently, this provides a robust framework for comparing line ratios and modeling the resulting SLEDs.

   \begin{figure*}[h!]
        \centering
   		\includegraphics[width=0.19\hsize]{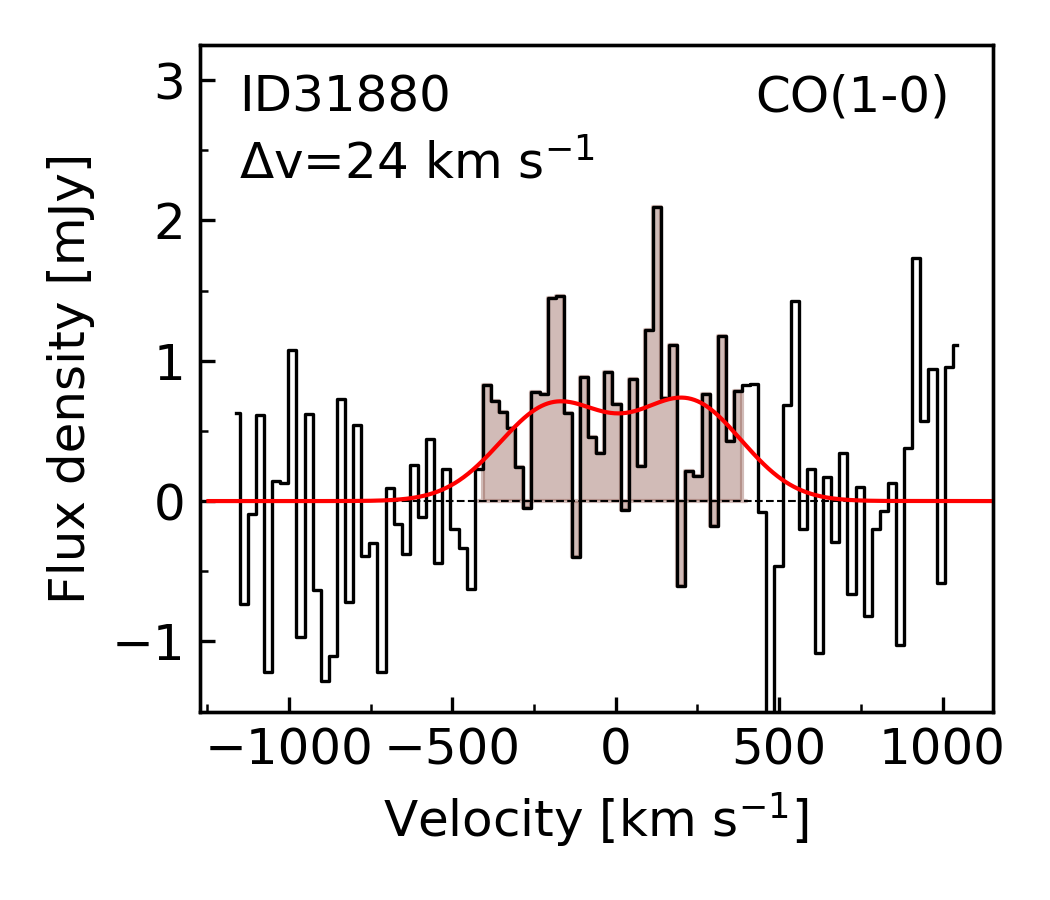}    
        \includegraphics[width=0.19\hsize]{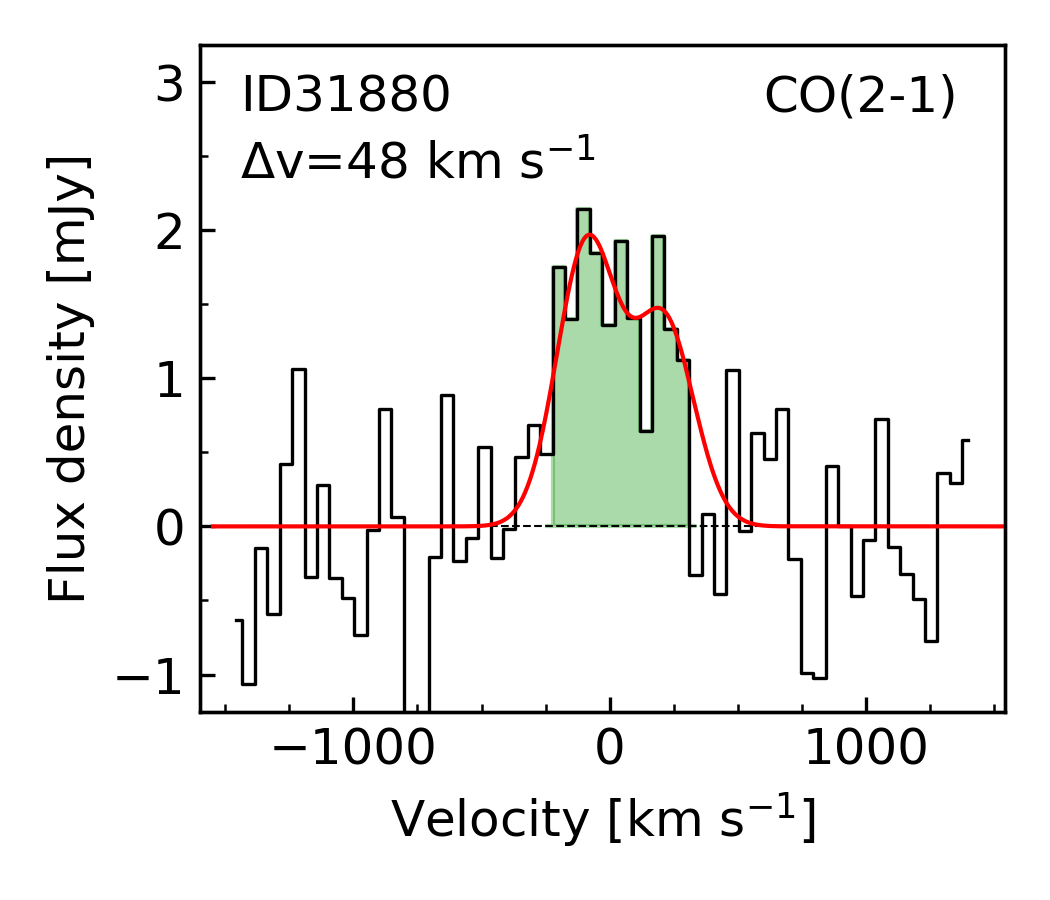}
        \includegraphics[width=0.19\hsize]{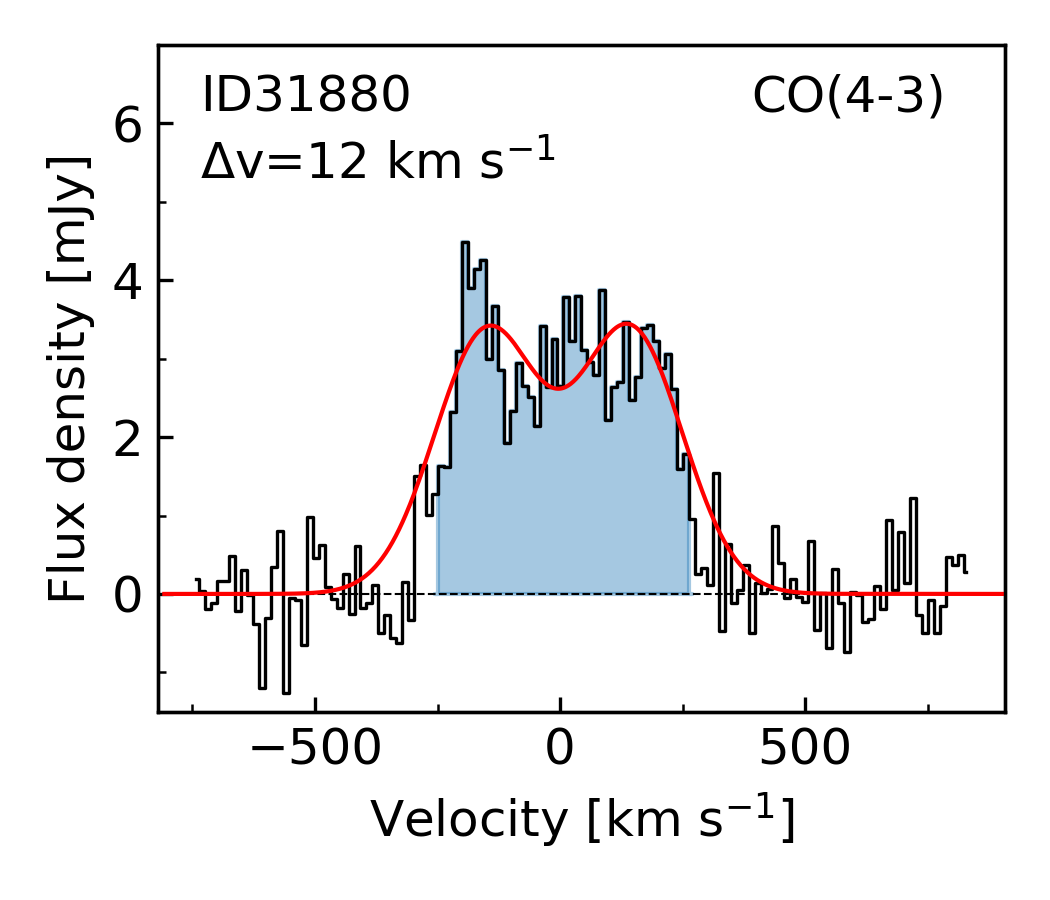}        
        \includegraphics[width=0.19\hsize]{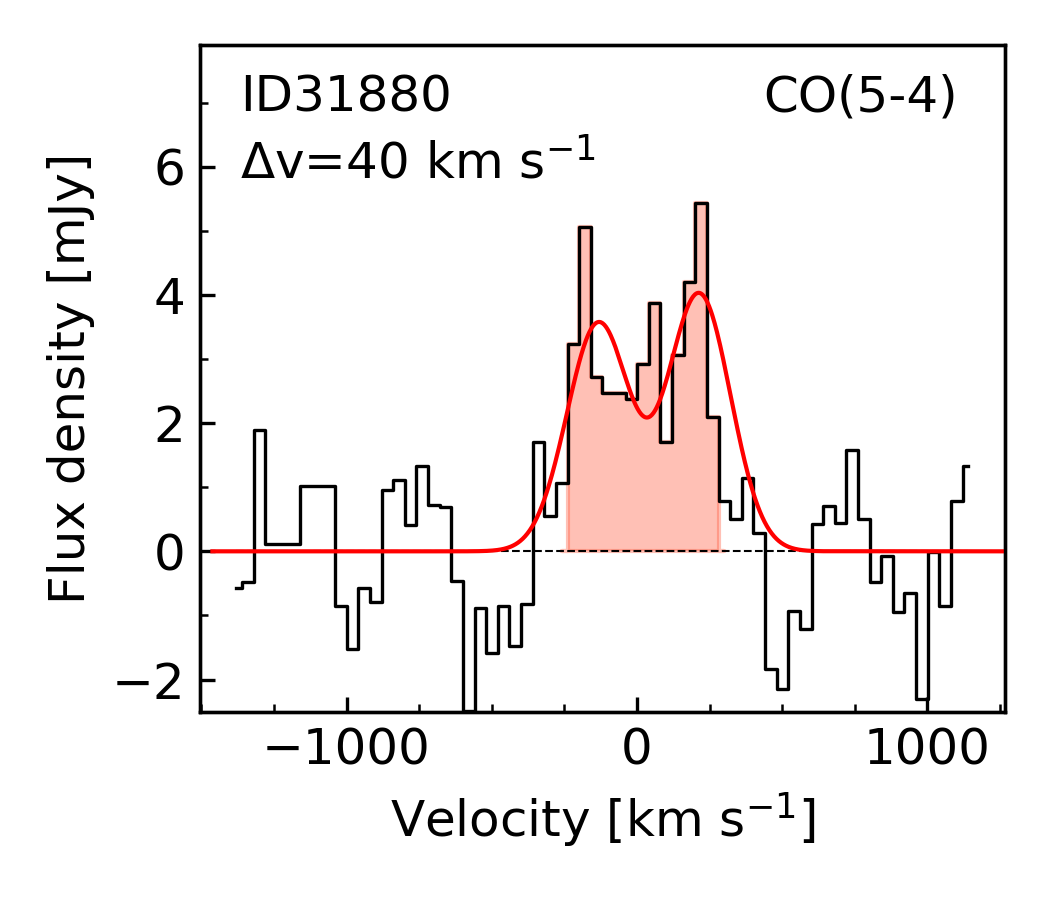}
        \includegraphics[width=0.19\hsize]{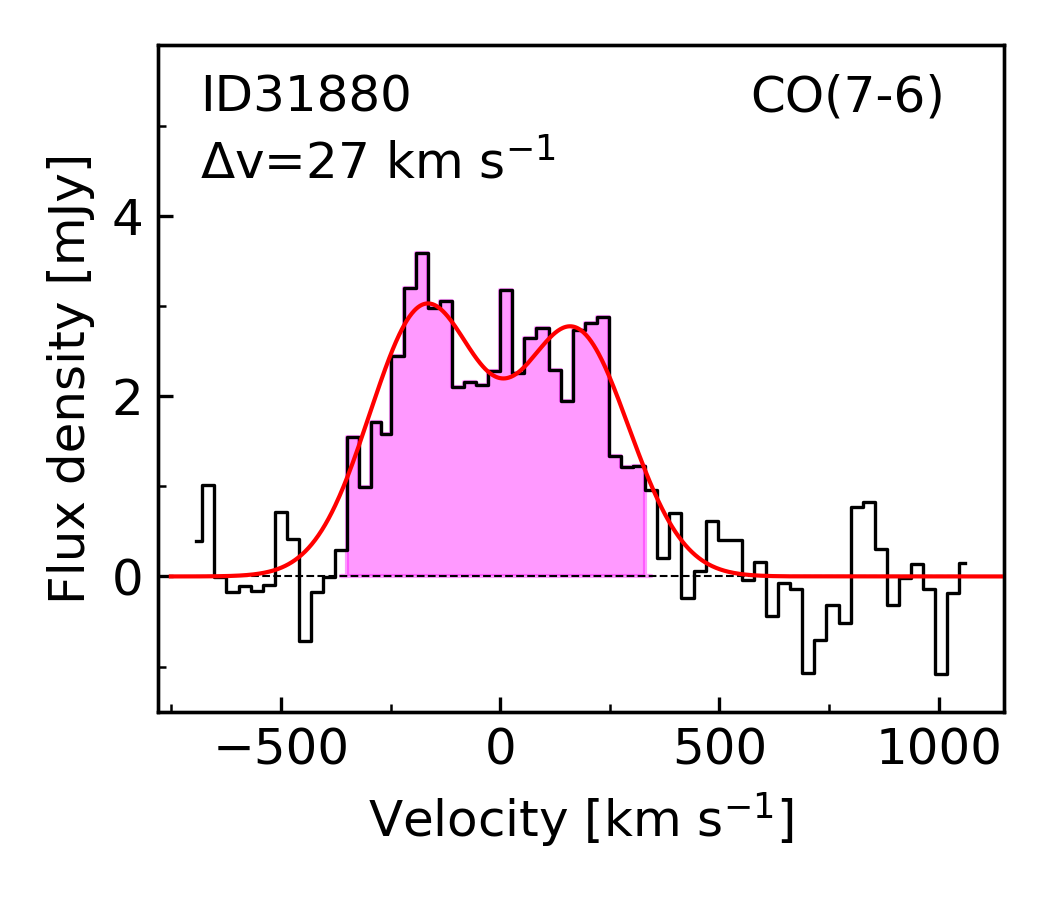}
        \includegraphics[width=0.19\hsize]{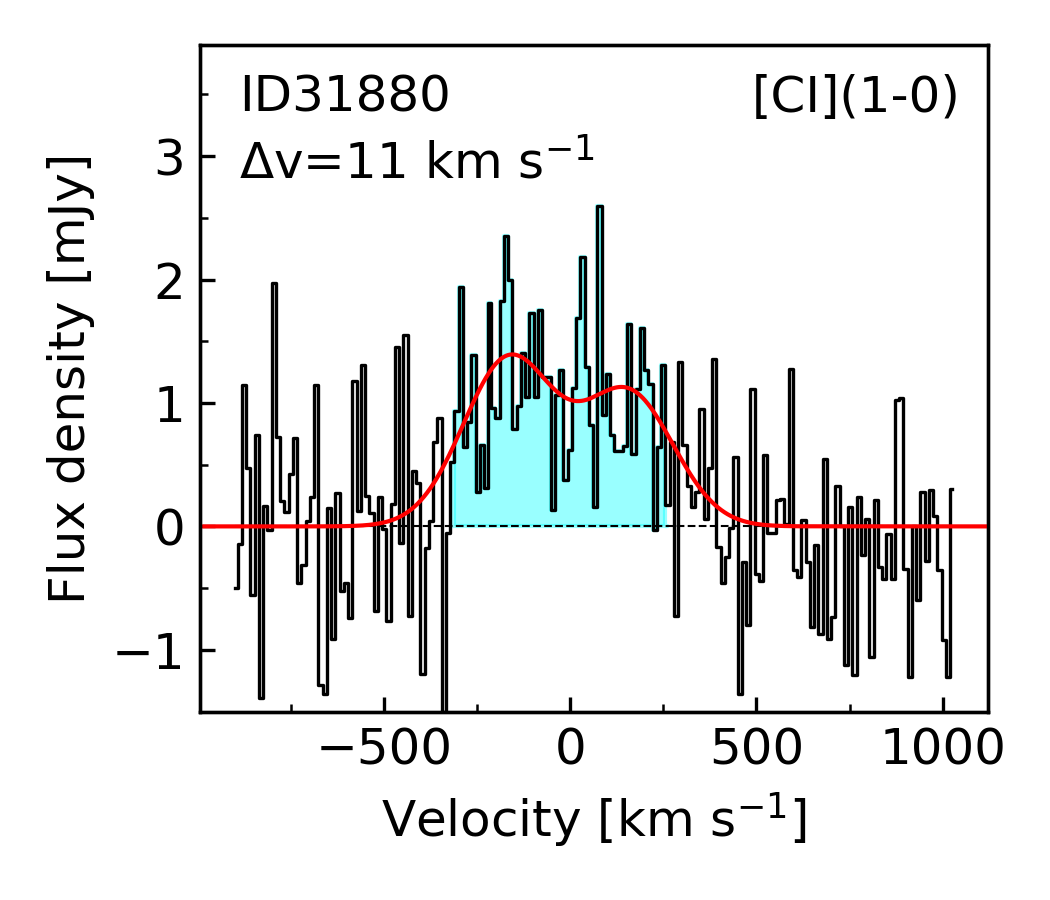} 
        \includegraphics[width=0.19\hsize]{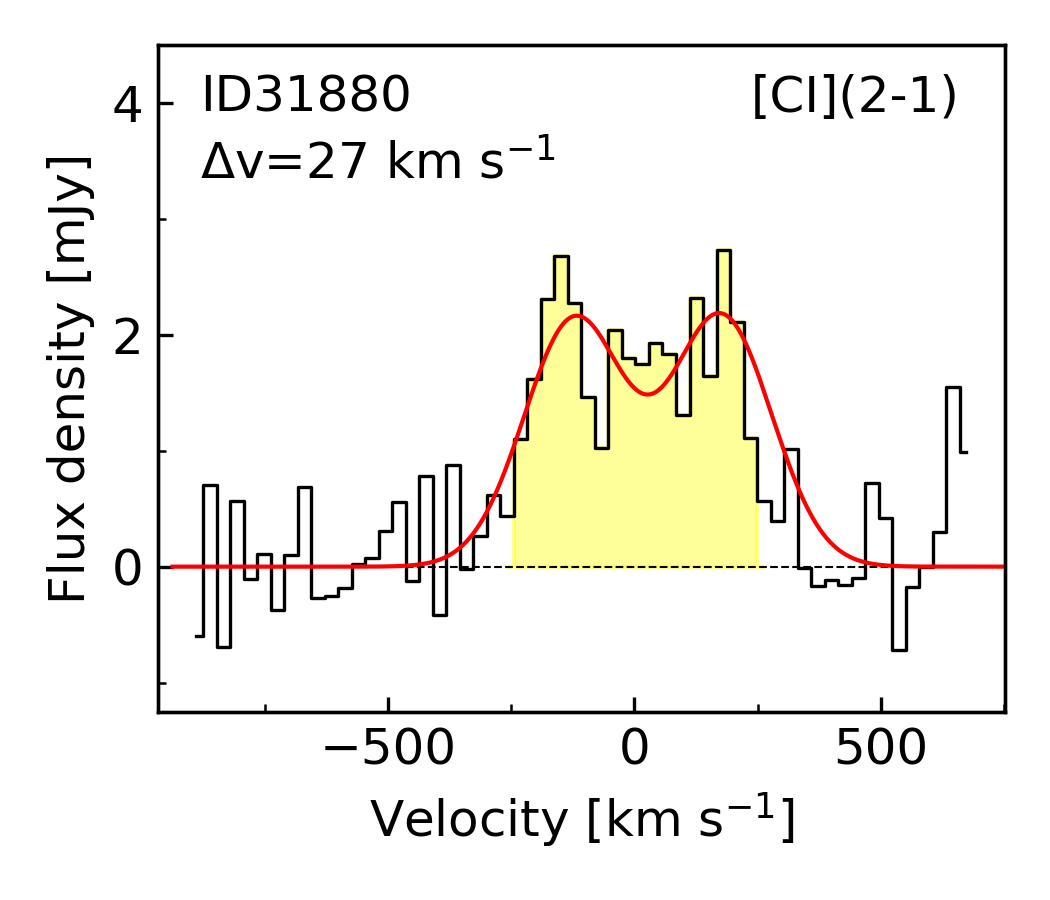} \\       
        \caption{Continuum-subtracted ALMA and VLA CO and [\CI] spectra for ID31880, an example galaxy in our sample. We extracted the data in the $uv$-plane using a fixed emission size constrained by the full dataset of the galaxy. The shaded regions indicate detections and mark the velocity ranges over which the line emission reaches its maximum signal-to-noise ratio. The red curve shows the double-Gaussian fit to the line profile. Velocities are referenced to the intensity-weighted line center. Source ID, spectral binning, and line transition are indicated at the top of each panel. } 
        \label{fig:spec-31880}
	\end{figure*}

Following \citet{Solomon1997}, we converted the integrated CO and [\CI] fluxes into line luminosities $L_\mathrm{line}^\prime$ via:
\begin{equation}
L_\mathrm{line}^\prime [\mathrm{K~km~s}^{-1}~\mathrm{pc}^2] = 3.25\times 10^7\ S\Delta v \ \nu_\mathrm{obs}^{-2}\ (1+z)^{-3}\ D_\mathrm{L}^2,
\end{equation}
where $S\Delta v$ is the velocity-integrated line flux density in Jy~km~s$^{-1}$, $\nu_\mathrm{obs}$ is the observed line frequency in GHz, and $D_\mathrm{L}$ is the luminosity distance in Mpc. For transitions without a significant detection, we calculated a 3$\sigma$ upper limit for the integrated line flux of $I_\mathrm{line} < 3\times S_\mathrm{rms} \sqrt{\Delta v_\mathrm{line} \Delta v_\mathrm{res}}$, where $S_\mathrm{rms}$ is the average rms noise per channel at a spectral resolution of $\Delta v_\mathrm{res}$, and $\Delta v_\mathrm{line}$ is the FWZI line width adopted for the integration. This interval was inferred from significantly detected transitions in the same galaxy. We adopted the mean FWZI when multiple lines were detected, and the measured FWZI of the single detected line otherwise. For each transition, we determined the redshift $z_\mathrm{line}$ by calculating the intensity-weighted centroid (see Appendix~\ref{app-sect:measurements}). Table~\ref{table:measurements} lists the resulting redshifts, line widths, integrated fluxes, and luminosities for the full sample.

\subsection{Literature data}\label{subsec:literature}

To place the CO and [\CI] properties of our $z\sim 1.5$ star-forming galaxies in a broader context, we compiled comparison samples from the literature. For the local Universe, we used a sample of ULIRGs ($L_\mathrm{IR}\geqslant 10^{12}\ L_\odot$) drawn from the {\it Herschel}/SPIRE/FTS archive, supplemented with ancillary observations \citep{Papadopoulos2012, Liu2015, Kamenetzky2016, Lu2017, Montoya-Arroyave2023}. Our analysis specifically includes local ULIRGs with [\CI] detections, combining low-$J$ CO ($J_\mathrm{up}\leqslant$3) measurements from \citet{Papadopoulos2012} and \citet{Montoya-Arroyave2023} with high-$J$ CO ($J_\mathrm{up}\geqslant 4$) and [\CI] data from \citet{Kamenetzky2016}. 

At higher redshifts, we included two primary comparison samples: lensed SMGs from \citet{Yang2017} at $z\sim 2-4$ and Lensed Planck-selected starbursts (LPs) from \citet{Harrington2021} at $z\sim 1-3.5$, both of which provide multi-$J$ CO and [\CI] measurements. We adopted the velocity-integrated line fluxes and redshifts reported in the original studies. For the \citet{Harrington2021} sample, we converted the reported 40-120 $\mu$m far-IR luminosities to total 8-1000 $\mu$m IR luminosities using a factor of 1.6 \citep{Carilli2013}. We also included the $z\sim 1.5$ $BzK$ galaxies from \citet{Daddi2015} and the $z\sim 1-3$ ASPECS star-forming galaxies from \citet{Boogaard2020}. Since fewer CO and/or [\CI] transitions are available for individual galaxies in these samples, we used the sample-averaged line ratios or stacked measurements reported in the original works to characterize their gas excitation. 

All literature measurements were homogenized to our adopted stellar IMF and cosmology. For literature samples with reported 8--1000 $\mu$m infrared luminosities, we derived the SFRs using the same calibration adopted for our sample, $\mathrm{SFR}=L_{\rm IR}/10^{10}$. When only an SFR based on a \citet{Salpeter1955} IMF was available, we divided the reported value by 1.7 to convert it to a \citet{Chabrier2003} IMF, corresponding to a reduction of $\sim 41\%$. Luminosity-dependent quantities were additionally rescaled to our adopted cosmology through the corresponding luminosity distance correction.

\begin{table*}
\caption{General properties of our $z\sim$1.5 sample galaxies}
\label{tab:general}
\centering
\setlength{\tabcolsep}{3pt}
\begin{tabular}{lccccccccccc}
\hline\hline
ID & R.A. & Decl. & $z_{\rm CO}$ & log$M_\star$ & $L_{\rm IR}$ & $f_{\rm AGN}$  & $\Delta$MS & Size\tablefootmark{b} & $R_{\rm e}$\tablefootmark{c} & Compactness\tablefootmark{d} & $\Sigma_{\rm SFR}$\tablefootmark{e} \\
 & (J2000) & (J2000) &  & ($M_\odot$) & (10$^{12}$ $L_\odot$) & ($\%$)  &  & (arcsec) & (kpc) & & (M$_\odot$~yr$^{-1}$~kpc$^{-2}$) \\
\hline
15069 & 09:58:47.07 & +02:07:21.43 & 1.211 & 10.6 & 1.21$\pm$0.10 & 0.4$\pm$0.1 &  3.9 & 0.57$\pm$0.02  & 2.4$\pm$0.1 & 2.0$\pm$0.8 & 3.5$\pm$0.4  \\
51936\tablefootmark{a} & 09:59:24.46 & +02:43:06.92 & 1.403 & 10.2 & 2.03$\pm$0.12 & 40.9$\pm$3.8  & 6.0 & 0.37$\pm$0.01  & 1.5$\pm$0.1 & 2.6$\pm$1.0 & 8.1$\pm$0.7  \\
50397 & 09:59:24.48 & +01:59:54.35 & 1.379 & 10.2 & 1.57$\pm$0.28 & 91.4$\pm$5.7  & 0.8 & 0.33$\pm$0.09 & 1.4$\pm$0.4 & 2.8$\pm$1.4 & 1.1$\pm$0.9  \\
41210\tablefootmark{a} & 09:59:31.48 & +02:27:02.52  & 1.314 & 10.6 & 2.58$\pm$0.10 & 7.7$\pm$3.0  & 7.4 & 0.51$\pm$0.02  & 2.1$\pm$0.1 & 2.2$\pm$0.9 & 8.3$\pm$0.6  \\
51670\tablefootmark{a} &  09:59:31.57 & +02:19:05.02 & 1.616 & 10.7 & 3.74$\pm$0.29 & 0.2$\pm$0.0  & 6.4 & 0.21$\pm$0.04  & 0.9$\pm$0.2 & 5.6$\pm$2.4 & 72.3$\pm$25.6  \\
7395\tablefootmark{a} & 09:59:55.98 & +02:43:15.17 & 1.252 & 10.6 & 1.44$\pm$0.07 & 0.2$\pm$0.0  & 4.5 & 0.51$\pm$0.02  & 2.1$\pm$0.1 & 2.2$\pm$0.9 & 5.0$\pm$0.4  \\
51330\tablefootmark{a} & 09:59:57.97 & +01:43:27.26 & 1.632 & 10.2 & 4.68$\pm$0.40 & 47.4$\pm$3.0  & 10.2 & 0.31$\pm$0.03  & 1.3$\pm$0.1 & 3.0$\pm$1.2 & 22.3$\pm$4.6  \\
1338 &  10:00:13.20 & +01:44:02.90  &  1.234 & 10.4 & 0.65$\pm$0.06 & 0.2$\pm$0.0  & 2.9 & 0.35$\pm$0.05  & 1.5$\pm$0.2 & 3.0$\pm$1.2 & 4.8$\pm$1.3  \\
6913 & 10:00:25.79 & +02:38:45.35  & 1.452 & 11.1 & 1.69$\pm$0.09 & 0.2$\pm$0.0  & 1.7 & 0.53$\pm$0.12  & 2.3$\pm$0.5 & 2.7$\pm$1.2 & 5.3$\pm$2.4  \\
21060\tablefootmark{a} & 10:00:29.94 & +02:40:07.03 & 1.282 & 9.8 & 1.83$\pm$0.10 & 0.1$\pm$0.0  & 21.9 & 0.19$\pm$0.02  & 0.8$\pm$0.1 & 4.0$\pm$1.6 & 44.7$\pm$9.1  \\
20108 & 10:00:36.18 & +02:35:01.72  & 1.400 & 10.8 & 0.86$\pm$0.09 & 1.8$\pm$4.5  & 1.5 & 0.32$\pm$0.01  & 1.3$\pm$0.1 & 4.0$\pm$1.6 & 7.5$\pm$1.1  \\
31880 & 10:00:50.46 & +02:33:55.51  & 1.399 & 11.0 & 1.89$\pm$0.07 & 0.3$\pm$0.1  & 2.3 & 0.47$\pm$0.01  & 2.0$\pm$0.1 & 2.9$\pm$1.2 & 7.5$\pm$0.5  \\
42925\tablefootmark{a} & 10:01:53.27 & +01:50:37.97 & 1.603 & 9.4 & 4.90$\pm$0.29 & 1.5$\pm$1.0  & 91.2 & 0.33$\pm$0.02  & 1.4$\pm$0.1 & 1.9$\pm$0.7 & 39.3$\pm$6.1  \\
5365 &  10:01:58.95 & +02:24:45.07 & 1.369 & 10.9 & 1.70$\pm$0.09 & 24.4$\pm$3.5  & 2.2 & 0.47$\pm$0.01 & 2.0$\pm$0.1 & 2.7$\pm$1.1 & 5.2$\pm$0.3 \\
14219\tablefootmark{a} & 10:02:05.50 & +02:02:47.87 & 1.347 & 10.4 & 1.42$\pm$0.06 & 6.2$\pm$2.2  & 5.2 & 0.70$\pm$0.03  & 2.9$\pm$0.1 & 1.5$\pm$0.6 & 2.5$\pm$0.2  \\
2299\tablefootmark{a} & 10:02:15.36 & +01:54:05.33 & 1.395 & 10.8 & 4.91$\pm$0.06 & 3.9$\pm$1.2  & 8.3 & 0.36$\pm$0.01  & 1.5$\pm$0.0 & 3.6$\pm$1.4 & 33.6$\pm$1.0  \\
51650 & 10:02:19.64 & +02:17:16.04 & 1.344 & 11.1 & 2.04$\pm$0.12 & 27.4$\pm$4.9  & 1.5 & 0.34$\pm$0.01 & 1.4$\pm$0.1 & 4.4$\pm$1.7 & 11.8$\pm$1.1 \\
20538 & 10:02:28.79 & +02:37:31.98 & 1.323 & 10.9 & 1.48$\pm$0.07 & 10.5$\pm$2.0  & 2.2 & 0.37$\pm$0.02  & 1.6$\pm$0.1 & 3.6$\pm$1.4 & 8.8$\pm$1.2  \\
21820 & 10:02:32.69 & +02:44:39.72 & 1.379 & 10.9 & 1.86$\pm$0.07 & 0.3$\pm$3.2  & 2.8 & 0.36$\pm$0.01  & 1.5$\pm$0.1 & 3.7$\pm$1.4 & 12.8$\pm$1.0  \\
13854 & 10:02:32.91 & +02:00:27.61  & 1.270 & 11.0 & 2.26$\pm$0.16 & 30.6$\pm$4.2  & 2.2 & 0.28$\pm$0.01  & 1.2$\pm$0.1 & 5.0$\pm$2.0 & 17.9$\pm$2.3  \\ 
\hline
\end{tabular}
\tablefoot{Stellar mass ($M_\star$), total 8--1000 $\mu$m infrared luminosity ($L_{\rm IR}$), AGN fraction ($f_{\rm AGN}$), and offset from the star-forming main-sequence ($\Delta$MS) are adopted from \citet{Valentino2020a}.}
\tablefoottext{a}{Starbursts, defined as galaxies with $\Delta$MS $\geqslant$ 4.}
\tablefoottext{b}{Best-fit FWHM size ($\theta_{\rm FWHM}$) from Gaussian fitting of the $uv$-amplitude profile.}
\tablefoottext{c}{Effective radius from ALMA observations, defined as $R_{\rm e}$ = $\theta_{\rm FWHM}$/2.}
\tablefoottext{d}{Submillimeter compactness (or ISM compactness), defined as $R_{\rm e, LTG}/R_{\rm e,ALMA}$, where $R_{\rm e,ALMA}$ is ALMA-based effective radius and $R_{\rm e,LTG}$ is derived from the stellar mass using the $z=1.25$ size-mass relation of \citet{vanderWel2014}. Uncertainties on the size ratio include the measurement uncertainty on $R_{\rm e,ALMA}$ and the 0.17 dex intrinsic scatter of the size-mass relation.}
\tablefoottext{e}{Star formation rate surface density, calculated as $\Sigma_{\rm SFR} = \mathrm{SFR} / (2\pi R_{\rm e}^2)$, where SFR is estimated from star-forming IR luminosity using $\mathrm{SFR} = L_{\rm IR}(1-f_{\rm AGN})/ 10^{10}$ (see Sect.~\ref{subsect:sample_selection}).}
\end{table*}

   \begin{figure*}[h!]
        \centering
   		\includegraphics[width=\hsize]{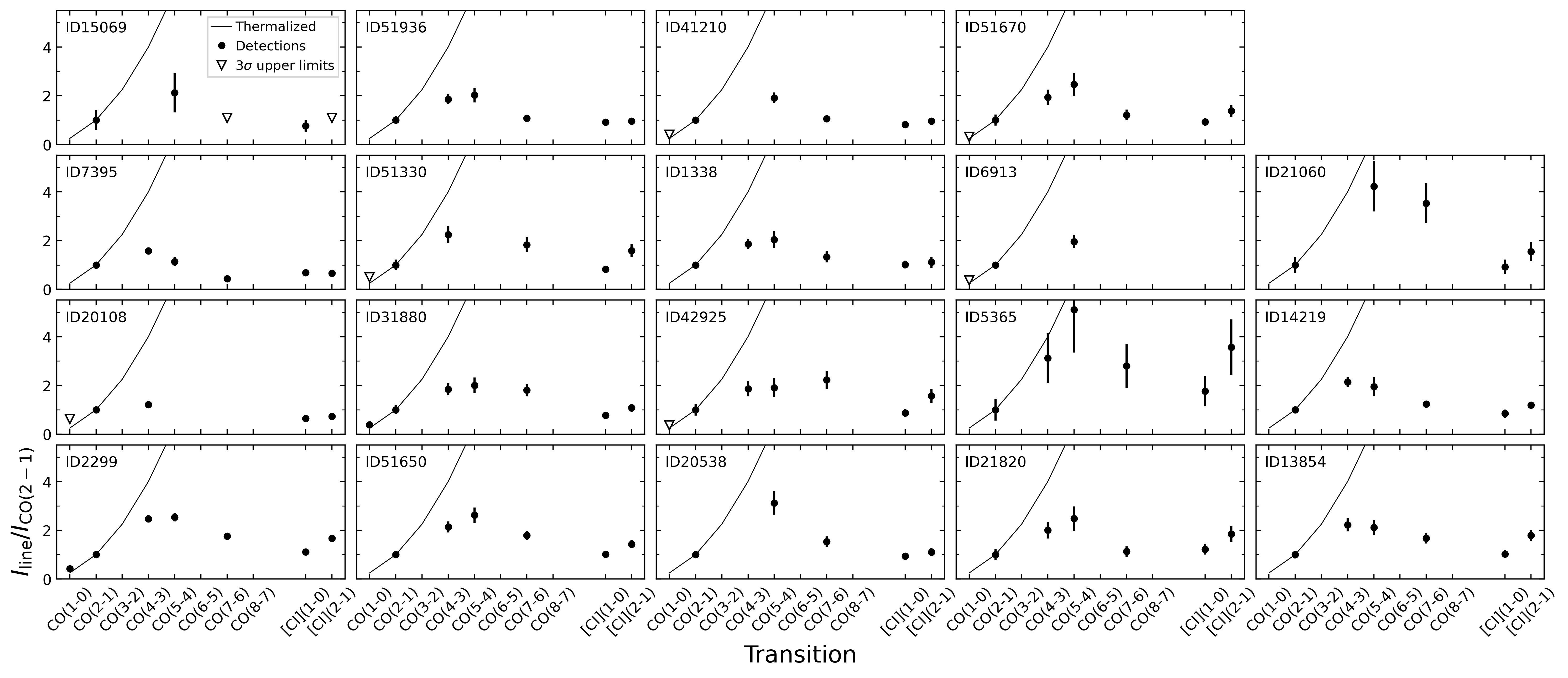}           
        \caption{Observed CO and [\CI] SLEDs for our $z\sim 1.5$ sample galaxies. All SLEDs are normalized to the CO(2--1) transition. Filled circles with $1\sigma$ error bars denote detections with S/N$\geq$3; downward-pointing triangles indicate 3$\sigma$ upper limits. The black curves represent the thermalised, optically thick limit (i.e., brightness temperature $T_\mathrm{b}$ = constant), also normalized to CO(2--1). Source IDs are shown in the top-left corner of each panel.} 
        \label{fig:SLED}
	\end{figure*}

\begin{table}[h!]
\caption{Measured line luminosity ratios for our $z\sim$1.5 galaxies}
\label{tab:luminosity-ratio}
\centering
\begin{tabular}{lccc}
\hline\hline
Line ratio & Median & 16th--84th percentiles & $N_\mathrm{det}$ \\
\hline
$r_{21}$ & 0.78\tablefootmark{a}$\pm$0.14  & --  & 2 \\
$r_{42}$ & 0.48$\pm$0.03  & 0.41--0.56  & 15 \\
$r_{52}$ & 0.34$\pm$0.03  & 0.31--0.52  & 19 \\
$r_{72}$ & 0.12$\pm$0.01  & 0.09--0.16  & 18 \\
$r_{[\ion{C}{i}]10/{\rm CO21}}$ & 0.20$\pm$0.01  & 0.17--0.25 & 19 \\
$r_{[\ion{C}{i}]}$ & 0.52$\pm$0.03  & 0.41--0.65 & 19 \\
\hline
\end{tabular}
\tablefoot{Luminosity ratios are calculated using only galaxies where both transitions are detected. $N_\mathrm{det}$ denotes the number of such sources. Median errors were estimated through bootstrap resampling.}
\tablefoottext{a}{\footnotesize \raggedright Derived from the CO(1--0) spectral stack of the eight galaxies, normalized by their integrated CO(2--1) line fluxes. The quoted uncertainty is the formal uncertainty propagated from the spectral noise in the stacked measurement.}
\end{table}

\section{Results and analysis}\label{sect:results}
In this section, we present the observed CO and [\CI] SLEDs for each galaxy, analyze the gas kinematics from line profiles, and determine the spatial extents of the dust and gas reservoirs to derive $\Sigma_\mathrm{SFR}$ and investigate the ISM compactness. 

\subsection{CO and [\CI] SLEDs}
Figure~\ref{fig:SLED} presents the normalized CO and [\CI] SLEDs for 19 sources in our sample, providing a diagnostic of the molecular gas excitation. Source ID50397 is excluded from this analysis as only CO(5--4) line is significantly detected. Among the remaining sources, ID2299 is the only one for which a comprehensive SLED analysis has been previously reported \citep{Puglisi2021b}. We complement existing dataset with new CO(1--0), CO(4--3), and [\CI](1--0) observations, giving an updated SLED broadly consistent with that reported by \citet{Puglisi2021b}. 

The CO SLEDs generally peak at $J_\mathrm{up}$=4--6, indicating moderate excitation. For comparison, we also show the $J_\mathrm{up}^2$ scaling expected for optically thick, thermalized gas under LTE in the Rayleigh-Jeans limit. The observed CO excitation lies almost below this scaling, suggesting that the mid- to high-$J$ transitions are subthermally excited if single-zone gas excitation is assumed. For [\CI] lines, the integrated flux of [\CI](2--1) is higher than that of [\CI](1--0) for the majority of the sample. CO(2--1) observations are available for nearly all galaxies in our sample, whereas CO(1--0) is detected at S/N>3 in only two sources. To maximize our sample size, we quantify CO excitation variations using line luminosity ratios normalized to CO(2--1). These line ratios provide a measure of the global CO excitation of each galaxy. Throughout this work, we define $r_{J2}$ as the CO luminosity ratio $L_\mathrm{CO}^\prime (J, J-1)/L_\mathrm{CO}^\prime$(2--1), which corresponds to the brightness temperature ratio $T_{\rm b}(J, J-1)/T_{\rm b}$(2--1) in the Rayleigh-Jeans limit. 

We find that the median luminosity ratios relative to CO(2--1) decrease toward higher transitions, from 0.48$\pm$0.03 for $r_{42}$ and 0.34$\pm$0.03 for $r_{52}$ to 0.12$\pm$0.01 for $r_{72}$. The measured $r_{52}$ is consistent with that reported for $z\sim 1.5$ $BzK$ galaxies \citep{Daddi2015}, while being slightly higher than the value measured for ASPECS star-forming galaxies ($r_{52}=0.23\pm0.02$) at $z\sim 1.2$ \citep{Boogaard2020}. In contrast, both $r_{42}$ and $r_{52}$ in our sample are somewhat lower than those reported for SMGs by \citet{Carilli2013}. Analysis of the 16th--84th percentile reveals an increasing divergence in SLED shapes at higher-$J$ levels, with excitation varying by factors of $\sim$1.4--1.8. This increasing diversity toward higher-$J$ suggests larger source-to-source variations in the properties and/or relative contribution of the high-excitation molecular gas. 

For the sources detected in CO(1--0), ID31880 and ID2299, the measured $r_{21}$ are 0.65$\pm$0.19 and 0.59$\pm$0.16, respectively. With only two robust CO(1--0) detections, these $r_{21}$ ratios may not be representative of the full sample. We performed a stacking analysis for the eight galaxies with CO(1--0) coverage and significant CO(2--1) detections, following a method similar to that of \citet{Boogaard2020}. We first shifted the CO(1--0) spectra to a common velocity frame using the CO(2--1) line centroids to align the line centers across the sample. To account for source-to-source variations in CO luminosity, each CO(1--0) spectrum was normalized by the integrated CO(2--1) line flux measured over the source specific velocity range defined by the CO(2--1) emission. The normalized CO(1--0) spectra were then combined using a 1/$\sigma$-weighted mean, where $\sigma$ is the uncertainty of the normalized spectrum, following \citet{Boogaard2020}. We adopted a common line width of 600 km~s$^{-1}$, encompassing the broadest CO(2--1) line window in the sample, and obtained a stacked line ratio of $r_{21}=0.78\pm0.14$. The uncertainty quoted is the formal uncertainty propagated from the spectra noise in the stacked measurement. We also tested total velocity widths between 500 and 800 km~s$^{-1}$, which give $r_{21}=0.71-0.81$, indicating that the inferred excitation is not strongly affected by the adopted stacking width. As an additional robustness check, we performed a leave-one-out jackknife analysis by repeating the stacking measurement after removing each galaxy in turn. The resulting $r_{21}$ values span 0.72--0.89, demonstrating that the derived line ratio is not driven by any single galaxy in the sample. Our measured line ratio is in close agreement with the average $r_{21}=0.76$ reported for $BzK$ galaxies at $z=1.5$ \citep{Daddi2015}, and is slightly lower, although consistent within the uncertainties, than the values reported for SMGs at $z\sim 2$ \citep[$r_{21}=0.84$;][]{Bothwell2013} and dusty star-forming galaxies (DSFGs) at $z\sim 4-5$ \citep[$r_{21}=0.88$;][]{Prajapati2026}.

The $L^\prime_\mathrm{[\ion{C}{i}](1-0)}/L^\prime_\mathrm{CO(2-1)}$ (hereafter $r_{[\ion{C}{i}]10/{\rm CO21}}$) ratios are found to range from 0.17 to 0.25 (16th-84th percentiles) with a median of 0.20$\pm$0.01, comparable to values measured for local starbursts and high-redshift DSFGs \citep[e.g.,][]{Valentino2018, Salak2019, Liu2023, Montoya-Arroyave2023, Prajapati2026}. For the [\CI] line ratio, $L^\prime_\mathrm{[\ion{C}{i}](2-1)}/L^\prime_\mathrm{\ion{C}{i}](1-0)}$ (hereafter $r_{[\ion{C}{i}]}$), we find a median of 0.52$\pm$0.03 with a scatter of a factor of $\sim$1.6, which is consistent with the ratios observed in SMGs and local ULIRGs \citep{Walter2011, Israel2015, Valentino2020b}, but a factor of $\sim$1.5--2 higher than those found in local star-forming galaxies \citep{Jiao2017, Jiao2019}. The luminosity ratios measured for our sources are summarized in Table~\ref{tab:luminosity-ratio}.

   \begin{figure*}[h!]
        \centering
   		\includegraphics[width=0.85\hsize]{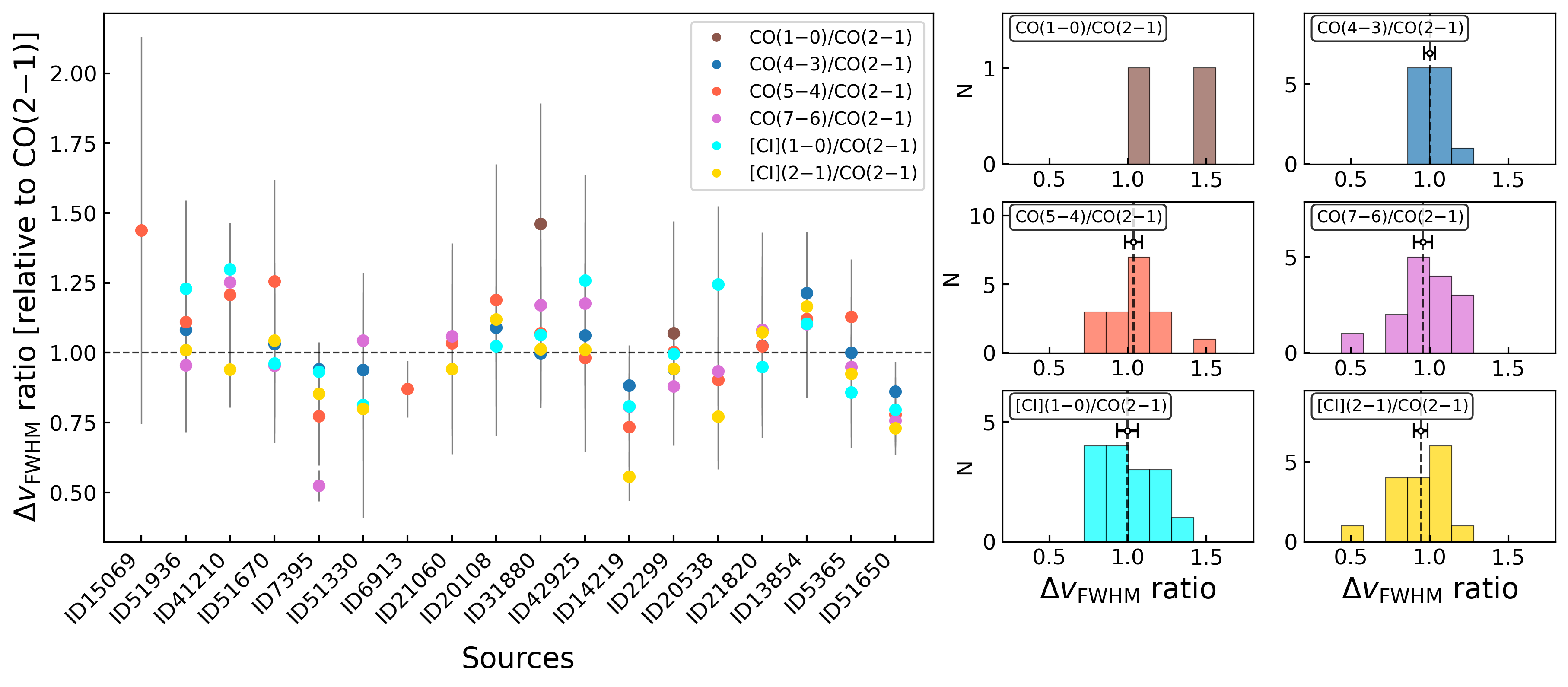}           
        \caption{Comparison of molecular FWHM line widths, all shown as ratios relative to CO(2--1). Left: line width ratios of detected CO and [\CI] lines for each galaxy. Right: histogram of line width ratios across molecular transitions. The vertical dashed lines mark the median, and the horizontal bar indicates its error.} 
        \label{fig:linewidth-ratio}
	\end{figure*}

\subsection{Emission line profiles}

For 17 of the 20 galaxies in our sample, we achieved high-significance detections in at least five CO and [CI] transitions, while the remaining three (ID15069, ID50397, and ID6913) are detected in up to three lines. Using this multi-line coverage, we examined the gas kinematics by comparing the line profiles of different tracers. Most sources show symmetric line profiles, whereas a subset of galaxies show more complex velocity structures, including asymmetric double-peaked profiles (see Fig.~\ref{fig:spec-31880} and Fig.~\ref{app-fig:spectra}). The identification of these features is facilitated by higher spectral resolution, revealing kinematic structures that differ from the predominantly symmetric profiles observed in most of the sample. It should be noted that similar complex kinematics, often interpreted as feedback-driven outflows, can also arise from merger-induced tidal ejection \citep{Puglisi2021b}.

We find that the line profiles for each source in our sample are remarkably consistent across different tracers. To quantify gas kinematics, we measure the full width at half maximum (FWHM) line width of each line from a double-Gaussian fit, assuming the same FWHM for the two Gaussian components when the data reliably constrain the two-component model, and from a single-Gaussian fit otherwise (see Appendix~\ref{app-sect:measurements}). For the whole sample, the FWHM values range from $\sim$70 to 610 km~s$^{-1}$, with a median of 308$_{-64}^{+70}$ km~s$^{-1}$. For each source, we compare the line width ratios relative to CO(2--1), as shown in the left panel of Fig.~\ref{fig:linewidth-ratio}. The distribution of line width normalized to the CO(2--1) FWHM for each transition is presented in the right panel of Fig.~\ref{fig:linewidth-ratio}. We find that the CO and [\CI] lines have similar line widths throughout the sample. For CO transitions across different $J$-levels, the measured line width ratios are tightly clustered around unity, typically varying within a factor of 1.3. Specifically, the median FWHM ratio of CO(7--6) to CO(2--1) is 0.96$\pm$0.06, suggesting that these transitions trace molecular gas components with broadly similar kinematical properties. This is consistent with the findings of \citet{Boogaard2020} and \citet{Harrington2021}, who both find that CO line widths vary little across different transitions for galaxies at $z\sim$1--3. Nevertheless, some studies have reported evidence that CO(1--0) emission in SMGs can be broader ($\sim$10--20\%) than higher-$J$ transitions \citep[e.g.,][]{Ivison2011}.

We also compare the line width of the [\CI] and the CO emission and find that both [\CI](1-0) and [\CI](2-1) show FWHM values nearly identical to those of CO(2--1), with median ratios of 1.00$\pm$0.06 and 0.94$\pm$0.04, respectively. This close kinematic agreement is consistent with [\CI] and CO tracing similar components of the bulk molecular gas distribution, in line with observations of local (U)LIRGs and high-redshift lensed dusty star-forming galaxies \citep[e.g.,][]{Bothwell2017, Michiyama2021}. The kinematic consistency observed across various CO and [\CI] transitions justifies the use of a common velocity integration range for all lines. We further compare the FWZI line widths with the FWHM values derived from both single- and double-Gaussian fits. The two approaches yield consistent line widths, with median FWHM/FWZI ratios of $\simeq 0.95$ in both cases, while the double-Gaussian measurements show a slightly smaller scatter (see Fig.~\ref{app-fig:comparison_linewidth_flux}). This agreement indicates that the Gaussian-based FWHM provides a robust characterization of the overall gas kinematics and supports our adoption of S/N-optimized integrated fluxes for gas excitation analysis.

\subsection{Compact ISM distribution and the diversity of SFR surface densities}

Following the approach of \citet{Puglisi2019, Puglisi2021}, we measure the ISM sizes by fitting a circular Gaussian profile to the $uv$-plane visibilities. Our analysis uses all available spectral lines and continuum data, including multiple CO and [\CI] transitions, to self-consistently constrain the sizes of the emitting regions. Although these tracers may probe different ISM components and thus have intrinsically different spatial distributions, we use the resulting characteristic ISM emission scale as an approximate proxy for the star-forming size. Furthermore, our combined ALMA size is predominantly driven by CO(7--6) or CO(5--4) and their corresponding continuum emission, which have been shown to closely trace star formation \citep[e.g.,][]{Daddi2015, Liu2015, Lu2017}. Given the S/N and the beam size of our observations, a circular Gaussian profile provides a robust fit to the galaxies in our sample, effectively parameterizing the bulk emission sizes \citep{Tan2024a}. We define the effective radius, $R_\mathrm{e}$, of the ISM-emitting region as $R_{\rm e}=\theta_{\rm FWHM}/2$, where $\theta_{\rm FWHM}$ is the FWHM of the best-fitting circular Gaussian model. 

The ISM sizes of our sources are well-constrained, with a median $R_\mathrm{e}$ significance ($R_\mathrm{e}/\Delta R_\mathrm{e}$) of 23. We measure $R_\mathrm{e}$ values ranging from 0.8 to 2.9 kpc, with a median of $R_\mathrm{e}=1.5_{-0.1}^{+0.5}$ kpc (see Table~\ref{tab:general}). We find no statistically significant differences in size between the main-sequence and starburst galaxies in our sample. We further quantify the submillimeter compactness of each galaxy as $R_{\rm e,LTG}/R_{\rm e,ALMA}$ (see Table~\ref{tab:general}), where $R_{\rm e,LTG}$ is the expected stellar effective radius derived from the $z\sim1.25$ late-type galaxy mass--size relation of \citet{vanderWel2014}, and $R_{\rm e,ALMA}$ is our updated ISM effective radius measured by combining the new and existing ALMA data. After accounting for both the ALMA size uncertainties and the intrinsic scatter of the LTG mass--size relation, 16 of the 20 galaxies have ALMA sizes $>2\sigma$ smaller than expected for typical LTGs of the same stellar mass. The sample has a median $R_{\rm e,LTG}/R_{\rm e,ALMA}=3.0_{-0.8}^{+1.1}$. To investigate variations in compactness within our sample, we further divide the galaxies at this median value into compact and extended subsamples, with $R_{\rm e,LTG}/R_{\rm e,ALMA}\geq3.0$ and $<3.0$, respectively, hereafter referred to as ``compacts'' and ``extended''. This compact ISM distribution contrasts with the stellar sizes of galaxies in the parent sample, which largely follow the mass--size relation of typical star-forming disks \citep{Puglisi2021}. Similar compact ISM distributions have also been reported for massive, submillimeter-bright galaxies at $z=2-4$, based on their centrally concentrated dust continuum emission \citep[e.g.,][]{Tadaki2017, Elbaz2018, Gomez-Guijarro2022b, Tan2024b}. 

Using the ISM size $R_\mathrm{e}$ determined above, we calculate the star formation rate surface density as $\Sigma_\mathrm{SFR}$ = SFR/(2$\pi R_\mathrm{e}^2$). The resulting $\Sigma_\mathrm{SFR}$ values range from 1 to 72 $M_\odot$ yr$^{-1}$ kpc$^{-2}$, with a median  of 8$_{-3}^{+25}$ $M_\odot$ yr$^{-1}$ kpc$^{-2}$. The main-sequence and starburst galaxies have median $\Sigma_\mathrm{SFR}$ of $7_{-3}^{+5}$ and $22_{-16}^{+21}$ $M_\odot$ yr$^{-1}$ kpc$^{-2}$, respectively. Although starbursts tend toward higher $\Sigma_\mathrm{SFR}$, the broad percentile ranges of the two populations overlap substantially. In contrast, the compact and extended subsamples show a clearer separation, with a median $\Sigma_\mathrm{SFR}$ of $18_{-8}^{+24}$ and $5_{-2}^{+3}$ $M_\odot$ yr$^{-1}$ kpc$^{-2}$, respectively. The extended galaxies are predominantly found below the sample median, whereas the compacts lie preferentially above it. 

To examine whether this difference could be driven primarily by the total molecular gas content, we estimate $M_{\rm gas}$ from the measured CO(2--1) luminosities, assuming CO-to-H$_2$ conversion factor of $\alpha_{\rm CO}=3.6\, M_\odot\,\mathrm{(K\,km\,s^{-1}\,pc^2)^{-1}}$ \citep{Daddi2010} and $r_{21}=0.78$ for all galaxies, such that $M_\mathrm{gas}=\alpha_\mathrm{CO}L^\prime_\mathrm{CO(2-1)}/r_{21}$. The compact and extended subsamples have median molecular gas masses of $7.1_{-2.7}^{+0.7}\times10^{10}$ and $8.9_{-6.1}^{+1.3}\times10^{10}\,M_\odot$, respectively. Their $M_\mathrm{gas}$ distributions are statistically consistent, with no significant difference according to a two-sample Kolmogorov--Smirnov test ($p=0.21$). Thus, the compact galaxies do not appear to host systematically larger total molecular gas reservoirs.

By contrast, the compact subsample has a larger molecular gas surface density, $\Sigma_\mathrm{gas}=M_\mathrm{gas}/(2\pi R_\mathrm{e}^2)$, with a median of $7.3_{-2.3}^{+2.2}\times10^3\,M_\odot\,\mathrm{pc}^{-2}$, compared with $3.1_{-2.1}^{+3.6}\times10^3\,M_\odot\,\mathrm{pc}^{-2}$ for the extended subsample. We caution, however, that the comparisons involving $\Sigma_\mathrm{SFR}$ and $\Sigma_\mathrm{gas}$ are not fully independent of our compactness measure, because all of these quantities depend on $R_\mathrm{e}$. The observed differences therefore do not by themselves establish ISM concentration as an independent causal driver. Nevertheless, the absence of any significant difference in total $M_\mathrm{gas}$ between the compact and extended subsamples indicates that the higher $\Sigma_\mathrm{SFR}$ of the compact galaxies are not simply a consequence of larger molecular gas reservoirs, but are primarily associated with the more concentrated spatial distribution of the gas. This is consistent with the ISM structure playing an important role in regulating the intensity of star formation, in addition to the total amount of molecular gas and the overall level of star formation activity \citep{Puglisi2021}.

Despite their comparable total SFRs, our galaxies have lower $\Sigma_\mathrm{SFR}$ than local ULIRGs, where the molecular gas is typically concentrated within $R_\mathrm{e}<1$ kpc and $\Sigma_\mathrm{SFR}$ often exceeds 100 $M_\odot$ yr$^{-1}$ kpc$^{-2}$ \citep[e.g.,][]{Pereira-Santaella2021, Bellocchi2022}, suggesting that intense star formation in high-redshift galaxies is more spatially extended than in local ULIRGs.

\section{LVG modeling}\label{sect:lvg}

To quantify molecular gas properties, we perform a joint LVG analysis of the CO and [\CI] lines for 18 of the 20 galaxies in our sample, excluding ID6913 and ID50397 because of their limited line coverage. We adopt the RADEX\footnote{\url{https://home.strw.leidenuniv.nl/~moldata/radex.html}} radiative transfer code  \citep{vanderTak2007} with an expanding sphere escape probability formalism ($\beta = (1-{\rm e}^{-\tau})/\tau$). In the LVG calculation, $\tau$ is not an independent free parameter, but is calculated self-consistently by RADEX from the molecular level populations, which depend on volume density of H$_2$  ($n_\mathrm{H_2}$) and kinetic temperature ($T_{\rm k}$), together with the molecular column density per unit velocity interval, $N_{\rm mol}/\Delta v$. The resulting $\tau$ enters the escape probability and therefore accounts for radiative trapping, with larger $\tau$ corresponding to a smaller photon escape probability. The collisional data for CO and [\CI] are taken from the LAMDA database \citep{Schoier2005, vanderTak2020} with an ortho- to para-H$_2$ ratio of 3.

We employ a Bayesian approach to explore the LVG parameter space, using the \texttt{emcee} \citep{Foreman-Mackey2013} to perform the  Markov chain Monte Carlo (MCMC) calculations for fitting the observed CO and [\CI] SLEDs \citep[see also][]{Yang2017}. The inputs of the model are $n_\mathrm{H_2}$, $T_\mathrm{k}$, and the abundances of CO and [\CI] per velocity gradient ($X_\mathrm{mol}(d v/dr)^{-1}$). We also include an effective emitting solid angle, $\Omega$, as a free parameter to scale the predicted intensities to the observed values while accounting for beam-dilution effects. Its treatment differs between the single- and two-component models and is described in Sections~\ref{subsect:1-comp_lvg} and \ref{subsect:2-comp_lvg}. The velocity gradient, $dv/dr$, describes the change in the line-of-sight velocity through molecular clouds. In our modeling, we fix $dv/dr$ to 1~$\mathrm{km~s^{-1}~pc^{-1}}$, and we note that the molecular abundances and $dv/dr$ are degenerate in the LVG fits. Adopting a steeper gradient, such as the 5~$\mathrm{km~s^{-1}~pc^{-1}}$ value reported in some extreme starbursts \citep[e.g.,][]{Weiss2007, Greve2009, Zhang2014}, would systematically increase our inferred molecular abundances. However, within the adopted common-emitting-area approximation, the derived $n_\mathrm{H_2}$ and $T_\mathrm{k}$ would remain unchanged, as they are primarily constrained by the observed line ratios. Within the LVG formalism, the molecular column density is defined as $N_\mathrm{mol} = 3.08 \times 10^{18} n_\mathrm{H_2} X_\mathrm{mol} \Delta v (dv/dr)^{-1}$, where $\Delta v$\footnote{For a fixed $N_{\mathrm{mol}}/\Delta v$ ratio, varying $\Delta v$ scales the line fluxes proportionally but leaves the optical depths and brightness temperatures unchanged. Consequently, the derived physical parameters, specifically $n_{\mathrm{H}_2}$ and $T_{\mathrm{k}}$, remain invariant, as the effect of the velocity gradient cancels out in the line ratio analysis.} is the turbulence line width of the molecular gas, which we scale from the observed FWHM linewidth as  $\Delta v = \Delta v_{\mathrm{FWHM}} / (2\sqrt{2\ln 2})$. Consequently, the molecular column density per unit velocity interval, $N_{\rm mol}/\Delta v$, is determined by $n_{\rm H_2}$, $X_{\rm mol}$, and the adopted velocity gradient. Following \citet{Weiss2007}, we express $\Omega$ as an equivalent physical radius of the emitting region, $R_\mathrm{LVG} = D_\mathrm{A} \sqrt{\Omega/\pi}$, where $D_\mathrm{A}$ is the angular diameter distance.

We defined the parameter space boundaries as follows: $n_\mathrm{H_2} = 10^{1.5}-10^6$ cm$^{-3}$; the molecular abundances CO/H$_2$ ($X_\mathrm{CO}$) and [\CI]/H$_2$ ($X_\mathrm{[\ion{C}{i}]}$) spanning $3\times10^{-5}$--$3\times10^{-4}$ and $10^{-5}$--$10^{-3}$, respectively; and $T_{\rm k}=\max[T_{\rm CMB}(z),0.5T_{\rm d}]-800$ K, where $T_{\rm CMB}(z)=2.73(1+z)$ K. We adopt $T_{\rm d}=30$ K, corresponding to the mean dust temperature measured for the sample by \citet{Valentino2020b}. The lower bound is adopted as a weak prior and does not require the gas and dust temperatures to be thermally coupled. We allowed the solid angle $\Omega$ to vary within $(10^{-5}-10^5)\Omega_0$, where $\Omega_0$ is the initial estimate of the solid angle corresponding to an equivalent radius $R_\mathrm{LVG}$ of 3 kpc. To explore this parameter space, we used 32 walkers initialized randomly within the allowed prior ranges. We ensured proper convergence of the MCMC chains using a two-stage burn-in procedure, beginning with 2000 burn-in steps and then reinitialized the walkers in the vicinity of the highest probability sample identified during this phase. We subsequently performed a second 2000 step burn-in, followed by 5000 production steps for both the single- and two-component models.

   \begin{figure*}[t]
        \centering
   		\includegraphics[width=0.4\hsize]{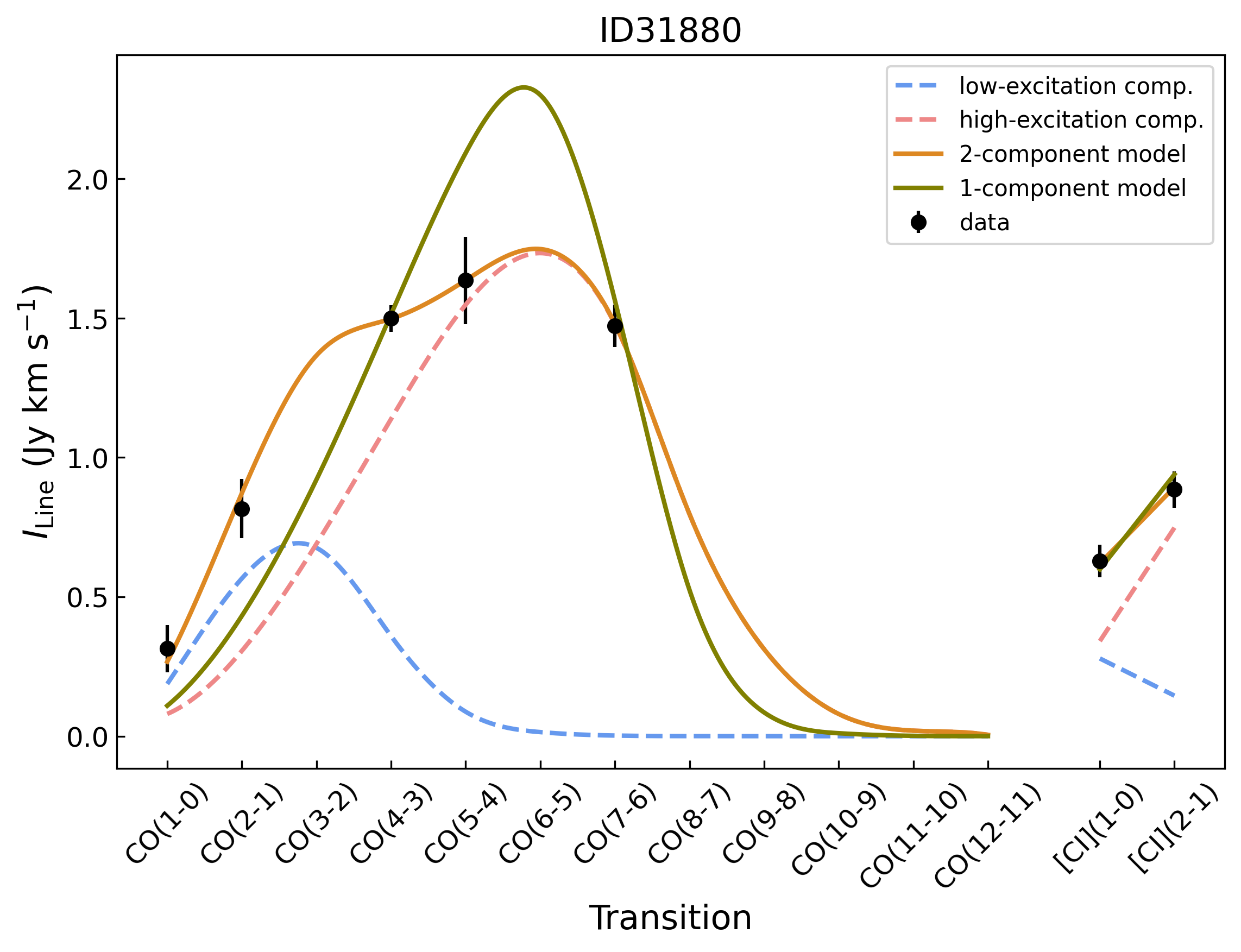} 
            \includegraphics[width=0.4\hsize]{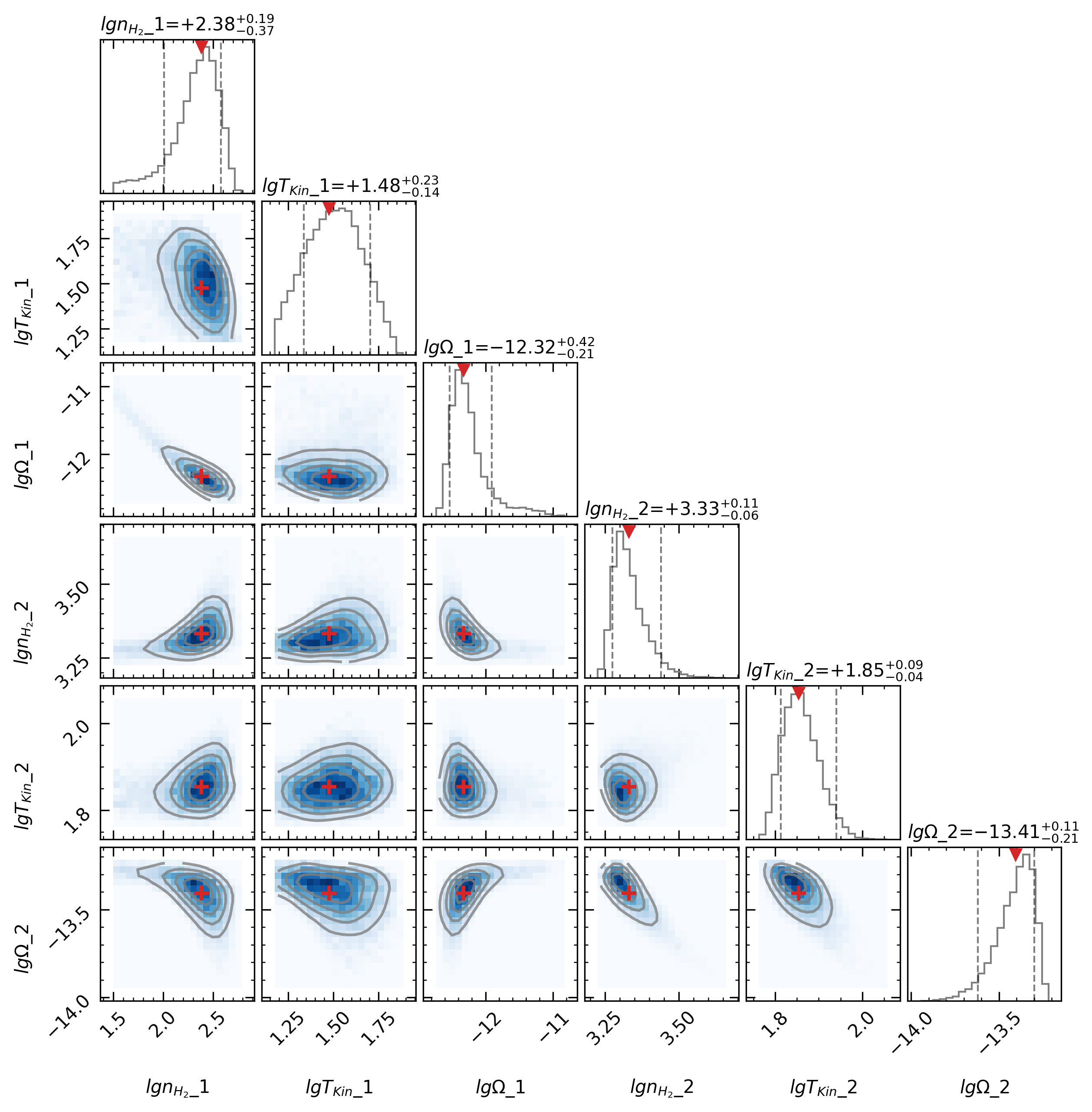} 
        \caption{CO and [\CI] SLEDs and corresponding LVG modeling results for ID31880 as an example. Left: CO and [\CI] SLEDs together with single- and two-component LVG model fits. The solid green curve shows the best-fit single-component LVG model. The orange curve shows the best-fit two-component model, with its cooler and warmer components indicated by dashed blue and red curves, respectively. The error bars represent the 1$\sigma$ measurement uncertainties. Right: Posterior probability distributions for the molecular gas density ($n_\mathrm{H_2}$), kinetic temperature ($T_\mathrm{k}$), and source solid angle ($\Omega$) derived from the two-component modeling. The subscripts 1 and 2 in the parameter labels denote the low- and high-excitation components, respectively. Best-fit values are marked by red crosses and downward-pointing triangles and are listed above each histogram. Uncertainties correspond to the 16th and 84th percentiles of the posterior distribution and are indicated by vertical dashed gray lines. Contours represent the 20\%, 40\%, 60\%, and 80\% levels of the posterior probability distribution.} 
        \label{fig:SLED_LVG_fitting_31880}
	\end{figure*}

\subsection{Single-component modeling}\label{subsect:1-comp_lvg}

We first modeled the molecular gas as a single excitation component, allowing $n_\mathrm{H_2}$, $T_\mathrm{k}$, the molecular abundance $X_\mathrm{CO}$ and $X_\mathrm{[\ion{C}{i}]}$, and $\Omega$ to vary freely. We adopt a common effective solid angle, $\Omega$, for all CO and [\CI] transitions. This is a simplifying modeling assumption and does not imply that the different transitions are physically co-spatial. Our detailed spatially resolved analysis of the same sample, in fact, indicates that lower-$J$ CO emission is typically more extended than the higher-$J$ emission (Q. Tan et al. in prep.). Because comparably significant size measurements are not available for all transitions across the sample, fitting an independent emitting area for each line would introduce additional poorly constrained parameters and stronger degeneracies with the excitation solution. We therefore assume a common effective area in the single-component model and treat the resulting uncertainty as a limitation of the inferred physical conditions. 

The resulting CO and [\CI] SLEDs, based on the best-fit models, are compared with the observed data in Fig.~\ref {fig:SLED_LVG_fitting_31880} and Appendix~\ref{app-sect:lvg}. To ensure robustness against sampling noise, we define the best-fit parameters as the mean of the top 5\% of samples with the highest probability. The corresponding best-fit values and their percentile uncertainties are summarized in Table~\ref{tab:single-comp}. We find median values of $\log(n_{\mathrm{H_2}}/\mathrm{cm}^{-3}) = 3.39^{+0.07}_{-0.30}$ and $T_\mathrm{k} = 47^{+14}_{-13}$ K for the whole sample. The median best-fit parameters of the MS/starburst and compact/extended subsamples are broadly consistent with those of the full sample, with no significant differences given the current sample size.   

Under the assumption of $dv/dr=1\  \mathrm{km~s^{-1}~pc^{-1}}$, the derived $X_\mathrm{CO}$ ranges from $5 \times 10^{-5}$ to $1.8 \times 10^{-4}$ (median $1.0_{-0.3}^{+0.3} \times 10^{-4}$), with no significant difference observed between main-sequence and starburst galaxies. The median $X_\mathrm{CO}$ derived for our sample aligns well with the canonical value of $10^{-4}$, which is typically observed across large-scale molecular clouds in dense regions forming stars with $A_\mathrm{V}\gtrsim 2$ mag \citep{vanDishoeck1992, Bolatto2013, Bisbas2015}. The agreement suggests that our adopted $dv/dr$ of $1~\mathrm{km~s^{-1}~pc^{-1}}$ provides a physically plausible description of the characteristic gas kinematics in our sample. This assumption is also supported by hydrodynamic simulations. \citet{Bournaud2015} find $dv/dr\simeq 0.72~\mathrm{km~s^{-1}~pc^{-1}}$ for molecular gas in nearby spirals at representative conditions of $n_{\rm H}=4000~\mathrm{cm^{-3}}$ and $T=50$ K, while the mean velocity gradient in high-redshift disks is $\sim 2.1$ times higher. This implies a characteristic $dv/dr\sim 1.5~\mathrm{km~s^{-1}~pc^{-1}}$, comparable to our adopted value of  $1~\mathrm{km~s^{-1}~pc^{-1}}$, and supports its use as a reasonable fiducial value for our sample. The [\CI] abundance $X_\mathrm{[\ion{C}{i}]}$ is observed to range from $1.3\times 10^{-5}$ to $5.8\times 10^{-5}$  with a median of $2.5_{-0.7}^{+1.3}\times 10^{-5}$. Although our median $X_\mathrm{[\ion{C}{i}]}$ is $\sim 2$ times lower than the values reported for intense starbursts\footnote{In high-redshift SMGs literatures, $X_\mathrm{[\ion{C}{i}]}$ is typically inferred by assuming a conversion factor of $\alpha_\mathrm{CO}=0.8$ $M_\odot~(\mathrm{K~km~s^{-1}~pc^2})^{-1}$.} \citep[e.g.,][]{Stutzki1997, Weiss2005, Ao2008, Walter2011}, it remains consistent with the abundances measured in the star-forming region of Milky Way and globally averaged luminous infrared galaxies with $L_\mathrm{IR}>10^{11}\ L_\odot$ across cosmic time, where $X_\mathrm{[\ion{C}{i}]} \sim (2-3)\times 10^{-5}$ \citep{Frerking1989, Ikeda2002, Valentino2018, Jiao2019, Boogaard2020, Dunne2022}.

However, as shown in Fig.~\ref {fig:SLED_LVG_fitting_31880} and Fig.~\ref{app-fig:SLED}, the single-component LVG fits are heavily weighted toward the mid- and high-$J$ CO transitions. Consequently, the modeled fluxes of the CO(2--1) and CO(1--0) lines are systematically underestimated compared to the observations. This suggests a cooler, more diffuse gas component not captured by the single-component fit. Relying on this simplified approach would likely overestimate the average $n_\mathrm{H_2}$ and $T_\mathrm{k}$.

\subsection{Two-component modeling}\label{subsect:2-comp_lvg}

Given the limitations of the single-component model, we adopt a two-component LVG model to better characterize the physical conditions of the molecular gas. This approach decomposes the molecular gas into a low-excitation component with cooler temperatures and a high-excitation component that is warmer and denser, typically associated with active star formation. 

To mitigate parameter degeneracies in the two-component fit, we assume that both the cool and warm components share a uniform chemical composition and fix the relative abundances to their median single-component values: $X_\mathrm{CO} = 1.0\times 10^{-4}$ and $X_\mathrm{[\ion{C}{i}]} = 2.5\times 10^{-5}$. With $dv/dr$ fixed at $1~\mathrm{km~s^{-1}~pc^{-1}}$, the free parameters for each component are $n_\mathrm{H_2}$, $T_\mathrm{k}$, and $\Omega$. Following \citet{Yang2017}, we introduce two additional prior constraints: the low-excitation component is required to be cooler than the high-excitation component, $T_{\rm k,cool}<T_{\rm k,warm}$, and more extended in solid angle, $\Omega_\mathrm{cool} > \Omega_\mathrm{warm}$. The two-component model partially relaxes the common-emitting-area approximation by allowing the low- and high-excitation components to have independent solid angles, $\Omega_\mathrm{cool}$ and $\Omega_\mathrm{warm}$. Nevertheless, all transitions associated with a given LVG component still share the same effective emitting area. We adopt the same MCMC approach as in the single-component model but extend it to explore the six-parameter space under these prior constraints. 

Figure~\ref{fig:SLED_LVG_fitting_31880} shows the decomposed CO and [\CI] SLEDs and the posterior probability distributions resulting from the two-component LVG model (see also Fig.~\ref{app-fig:SLED}). In the SLED panels, the dashed blue and dashed red curves represent the low- and high-excitation components, respectively, while the solid orange curve indicates the combined emission. The best-fit values, marked by red crosses in the corner plots, align closely with the peaks of the marginalized distributions. This consistency demonstrates that our solution corresponds to a well-defined global maximum within the parameter space. Compared to the single-component fit, the two-component model yields results that align more closely with the observations. This is particularly evident for low-$J$ CO transitions, which are well reproduced by the two-component fit. A quantitative comparison using Bayesian evidence generally favors the two-component model, although the evidence remains inconclusive for some sources. A detailed comparison of the two LVG models is presented in Appendix~\ref{app-sect:lvg}.

The best-fit parameters derived from the two-component analysis are summarized in Table~\ref{tab:double-comp}. In Fig.~\ref{fig:hist-bestfit} we show the distributions of $n_\mathrm{H_2}$, $T_\mathrm{k}$, and the gas thermal pressure, defined as $P_\mathrm{th} = n_\mathrm{H_2} \times T_\mathrm{k}$, for the low- and high-excitation components, together with those from the single-component modeling. For the low-excitation component, $n_{\mathrm{H_2,cool}}$ ranges from $10^{1.9}$ to $10^{3.6}\,\mathrm{cm}^{-3}$, with a median of $10^{2.7}$ $\mathrm{cm}^{-3}$, and $T_{\mathrm{k,cool}}$ from 17 to 47 K, with a median of 30 K. For the high-excitation component, the corresponding ranges are $10^{2.7}-10^{4.8}\,\mathrm{cm}^{-3}$ (median $10^{3.4}\,\mathrm{cm}^{-3}$) and 35--298 K (median 68 K). 

\begin{figure}[ht!]
        \centering
            \includegraphics[width=0.8\hsize]{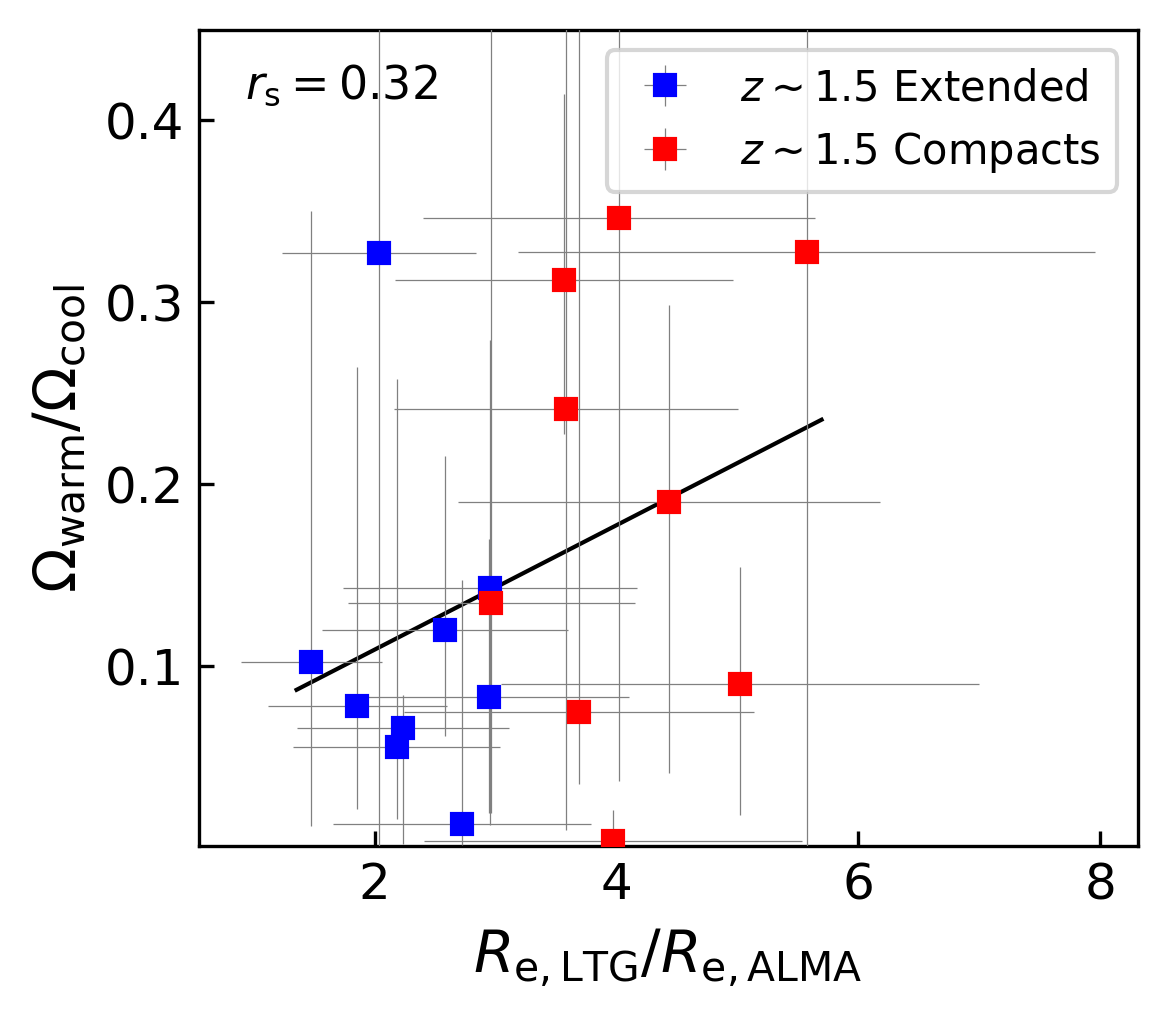}         
        \caption{Warm-to-cool emitting-area ratio, $\Omega_{\rm warm}/\Omega_{\rm cool}$, as a function of ISM compactness, $R_{\rm e,LTG}/R_{\rm e,ALMA}$. Red and blue symbols represent the compact and extended galaxies, respectively. The horizontal error bars show the uncertainties in $R_{\rm e,LTG}/R_{\rm e,ALMA}$. The vertical error bars are propagated from the 16th and 84th percentile uncertainties of the fitted solid angles. The black line represents the linear fit to the individual data points, indicating the possible trend. The Spearman rank correlation coefficient is reported in the upper left.}  
        \label{fig:Omega_compactness}
	\end{figure}

The median $n_\mathrm{H_2}$, $T_\mathrm{k}$, and $P_\mathrm{th}$ of both components are broadly consistent among the MS/starbursts and extended/compact subsamples (Table~\ref{tab:median-bestfit}). In contrast, the relative emitting areas of the warm and cool components show a tentative dependence on ISM compactness. The compact galaxies have a median $\Omega_\mathrm{warm}/\Omega_\mathrm{cool}=0.19_{-0.11}^{+0.13}$, about twice that of the extended galaxies ($0.08_{-0.02}^{+0.05}$; Table~\ref{tab:median-bestfit}). However, individual measurements show substantial scatter, and we find only a modest positive trend between $\Omega_\mathrm{warm}/\Omega_\mathrm{cool}$ and $R_{\rm e,LTG}/R_{\rm e,ALMA}$ ($r_{\rm s}=0.32$), which is not statistically significant ($p=0.19$; see Fig~\ref{fig:Omega_compactness}). A weaker difference is seen between the starbursts and main-sequence galaxies, with median $\Omega_\mathrm{warm}/\Omega_\mathrm{cool}=0.12_{-0.05}^{+0.20}$ and $0.09_{-0.06}^{+0.14}$, respectively, although their distributions overlap substantially. These results suggest that the warm, dense component may occupy a relatively larger fraction of the molecular gas emitting area in compact galaxies, while its characteristic density, temperature, and thermal pressure remain broadly similar. 

This interpretation is qualitatively consistent with spatially resolved observations of local galaxies. In nearby spirals such as M51, low-$J$ CO emission extends across the molecular disk and spiral arms, whereas higher-excitation CO emission is more centrally concentrated \citep{Schirm2017}. In contrast, both CO(1--0) and CO(6--5) are concentrated in the nuclear regions of the compact starburst Arp~220, with the high-$J$ emission particularly bright there \citep{Matsushita2009}. These observations are consistent with a connection between the relative extent of highly excited molecular gas and the overall compactness of the ISM.

We caution, however, that transition-dependent emitting areas can affect the interpretation of integrated line ratios, since variations in source size can contribute to the observed SLED in addition to excitation. A common-emitting-area model may therefore absorb part of this spatial variation into the inferred $n_\mathrm{H_2}$ and $T_\mathrm{k}$. Although allowing separate $\Omega_\mathrm{cool}$ and $\Omega_\mathrm{warm}$ reduces this limitation, the model cannot capture arbitrary transition-to-transition size variations. We therefore interpret the derived LVG parameters as effective, globally representative excitation conditions rather than unique local conditions for individual transitions.

\begin{table}[tbp]
\caption{Best-fit results from two-component modeling}
\label{tab:double-comp}
\centering
\setlength{\tabcolsep}{1pt}
\begin{tabular}{lcccccc}
\hline\hline
ID & \multicolumn{3}{c}{Low-excitation} & \multicolumn{3}{c}{High-excitation} \\
  & log($n_\mathrm{H_2}$)  & log($T_\mathrm{k}$) & $R_\mathrm{LVG,cool}$ & log($n_\mathrm{H_2}$)  & log($T_\mathrm{k}$) &   $R_\mathrm{LVG,warm}$ \\
  & log(cm$^{-3}$)  & log(K) & (kpc)  & log(cm$^{-3}$)  & log(K)  &  (kpc) \\
\hline
15069 & 2.68$^{+0.42}_{-0.04}$ & 1.48$^{+0.27}_{-0.05}$ & 0.42$^{+0.10}_{-0.09}$ & 2.74$^{+0.61}_{-0.79}$ & 2.13$^{+0.53}_{-0.37}$ & 0.24$^{+0.01}_{-0.23}$ \\
1338 & 2.57$^{+0.20}_{-0.56}$ & 1.36$^{+0.26}_{-0.09}$ & 0.81$^{+0.61}_{-0.14}$ & 3.35$^{+0.28}_{-0.09}$ & 1.71$^{+0.22}_{-0.05}$ & 0.31$^{+0.05}_{-0.15}$ \\
20108 & 2.53$^{+0.10}_{-0.13}$ & 1.60$^{+0.15}_{-0.13}$ & 0.60$^{+0.08}_{-0.05}$ & 4.74$^{+0.80}_{-1.45}$ & 2.16$^{+0.47}_{-0.42}$ & 0.04$^{+0.04}_{-0.02}$ \\
31880 & 2.38$^{+0.19}_{-0.37}$ & 1.48$^{+0.23}_{-0.14}$ & 0.69$^{+0.43}_{-0.15}$ & 3.33$^{+0.11}_{-0.06}$ & 1.85$^{+0.09}_{-0.04}$ & 0.20$^{+0.03}_{-0.04}$ \\
5365 & 3.39$^{+0.15}_{-0.08}$ & 1.59$^{+0.02}_{-0.07}$ & 0.24$^{+0.02}_{-0.01}$ & 4.78$^{+0.66}_{-2.48}$ & 2.41$^{+0.24}_{-0.66}$ & 0.03$^{+0.06}_{-0.02}$ \\
51650 & 2.54$^{+0.07}_{-0.64}$ & 1.27$^{+0.30}_{-0.03}$ & 1.09$^{+1.16}_{-0.18}$ & 3.33$^{+0.02}_{-0.03}$ & 1.73$^{+0.02}_{-0.01}$ & 0.48$^{+0.02}_{-0.02}$ \\
20538 & 3.24$^{+0.09}_{-0.25}$ & 1.36$^{+0.37}_{-0.08}$ & 0.41$^{+0.05}_{-0.07}$ & 2.98$^{+0.56}_{-0.28}$ & 2.34$^{+0.24}_{-0.45}$ & 0.20$^{+0.08}_{-0.16}$ \\
21820 & 1.89$^{+0.57}_{-0.23}$ & 1.39$^{+0.10}_{-0.14}$ & 1.22$^{+0.47}_{-0.79}$ & 3.40$^{+0.04}_{-0.03}$ & 1.55$^{+0.02}_{-0.02}$ & 0.33$^{+0.01}_{-0.02}$ \\
13854 & 2.80$^{+0.15}_{-0.07}$ & 1.67$^{+0.15}_{-0.12}$ & 0.48$^{+0.05}_{-0.07}$ & 3.87$^{+0.62}_{-0.10}$ & 1.82$^{+0.43}_{-0.07}$ & 0.14$^{+0.02}_{-0.07}$ \\
\hline
51936 & 2.67$^{+0.08}_{-0.33}$ & 1.23$^{+0.24}_{-0.01}$ & 0.81$^{+0.16}_{-0.15}$ & 3.24$^{+0.06}_{-0.04}$ & 1.77$^{+0.05}_{-0.04}$ & 0.28$^{+0.03}_{-0.04}$ \\
41210 & 2.82$^{+0.10}_{-0.22}$ & 1.49$^{+0.11}_{-0.17}$ & 0.83$^{+0.16}_{-0.07}$ & 3.27$^{+0.19}_{-0.22}$ & 2.17$^{+0.31}_{-0.39}$ & 0.20$^{+0.19}_{-0.07}$ \\
51670 & 3.63$^{+0.00}_{-0.36}$ & 1.40$^{+0.24}_{-0.06}$ & 0.39$^{+0.02}_{-0.03}$ & 2.77$^{+2.14}_{-0.19}$ & 2.47$^{+0.21}_{-0.58}$ & 0.22$^{+0.04}_{-0.21}$ \\
7395 & 2.65$^{+0.09}_{-0.08}$ & 1.47$^{+0.22}_{-0.03}$ & 0.67$^{+0.03}_{-0.07}$ & 3.39$^{+1.82}_{-0.07}$ & 1.65$^{+0.68}_{-0.00}$ & 0.17$^{+0.00}_{-0.14}$ \\
51330 & 2.18$^{+0.64}_{-0.46}$ & 1.50$^{+0.19}_{-0.21}$ & 0.68$^{+0.52}_{-0.35}$ & 3.36$^{+0.15}_{-0.09}$ & 1.76$^{+0.06}_{-0.04}$ & 0.25$^{+0.05}_{-0.08}$ \\
21060 & 3.38$^{+0.20}_{-1.23}$ & 1.44$^{+0.36}_{-0.14}$ & 0.32$^{+0.13}_{-0.05}$ & 3.18$^{+0.32}_{-0.28}$ & 2.31$^{+0.22}_{-0.42}$ & 0.19$^{+0.09}_{-0.10}$ \\
42925 & 2.59$^{+0.24}_{-0.14}$ & 1.61$^{+0.11}_{-0.19}$ & 0.48$^{+0.10}_{-0.11}$ & 3.75$^{+0.28}_{-0.23}$ & 1.89$^{+0.27}_{-0.14}$ & 0.13$^{+0.05}_{-0.05}$ \\
14219 & 2.68$^{+0.15}_{-0.29}$ & 1.59$^{+0.15}_{-0.16}$ & 0.51$^{+0.12}_{-0.05}$ & 3.48$^{+0.49}_{-0.25}$ & 1.81$^{+0.36}_{-0.06}$ & 0.16$^{+0.11}_{-0.10}$ \\
2299 & 2.71$^{+0.10}_{-0.06}$ & 1.54$^{+0.07}_{-0.08}$ & 0.92$^{+0.07}_{-0.07}$ & 3.42$^{+0.05}_{-0.04}$ & 1.68$^{+0.02}_{-0.01}$ & 0.52$^{+0.03}_{-0.04}$ \\
\hline
Med. & 2.67$_{-0.19}^{+0.61}$ & 1.48$_{-0.11}^{+0.12}$ & 0.64$_{-0.23}^{+0.22}$ & 3.36$_{-0.23}^{+0.43}$ & 1.84$_{-0.13}^{+0.48}$ & 0.20$_{-0.06}^{+0.11}$\\
\hline
\end{tabular}
\tablefoot{The upper and lower sections of the table, separated by the horizontal line, correspond to the main-sequence and starburst subsamples, respectively. The equivalent source radius is defined as $R_{\rm LVG}=D_{\rm A} \sqrt{\Omega/\pi}$ \citep[see Sect.~\ref{sect:lvg};][]{Weiss2007}. For the best-fit parameters, the quoted uncertainties represent the 16th-84th percentile range of the posterior distribution. The last row of the table lists the median of the best-fit parameters for the full sample. The corresponding SLED fits are presented in Fig.~\ref{fig:SLED_LVG_fitting_31880} and Fig.~\ref{app-fig:SLED}.  \\
}
\end{table}

\begin{table}[!t]
\caption{Median values of the best-fitting parameters derived from two-component LVG modeling for the different subsamples}
\label{tab:median-bestfit}
\centering
\setlength{\tabcolsep}{1.5pt}
\begin{tabular}{lcccc}
\hline\hline
 Parameter & MS & Starbursts & Extended & Compacts \\
\hline
log($n_\mathrm{H_2, cool}$/[cm$^{-3}$]) & 2.57$_{-0.15}^{+0.54}$  & 2.68$_{-0.07}^{+0.54}$  & 2.67$_{-0.09}^{+0.11}$ & 2.71$_{-0.43}^{+0.63}$  \\
log($n_\mathrm{H_2, warm}$/[cm$^{-3}$])  & 3.35$_{-0.27}^{+1.14}$  & 3.36$_{-0.16}^{+0.10}$  &  3.35$_{-0.10}^{+0.32}$ & 3.36$_{-0.32}^{+0.38}$  \\
$T_\mathrm{k, cool}/[K]$ & 30$_{-7}^{+10}$  & 31$_{-5}^{+7}$  & 30$_{-5}^{+9}$ & 27$_{-4}^{+11}$  \\
$T_\mathrm{k, warm}$/[K]  &  71$_{-20}^{+125}$  & 64$_{-13}^{+125}$  & 71$_{-18}^{+72}$ & 66$_{-16}^{+148}$  \\
log($P_\mathrm{th, cool}$/[K\, cm$^{-3}$])  & 4.1$_{-0.3}^{+0.4}$   & 4.2$_{-0.3}^{+0.4}$  &  4.2$_{-0.2}^{+0.1}$ &  4.2$_{-0.5}^{+0.5}$ \\
log($P_\mathrm{th, warm}$/[K\, cm$^{-3}$]) &  5.2$_{-0.2}^{+1.4}$   & 5.2$_{-0.2}^{+0.2}$   &   5.2$_{-0.2}^{+0.4}$ & 5.2$_{-0.2}^{+0.4}$  \\
$\Omega_\mathrm{warm}$/$\Omega_\mathrm{cool}$ & 0.09$_{-0.06}^{+0.14}$  & 0.12$_{-0.05}^{+0.20}$  & 0.08$_{-0.02}^{+0.05}$  & 0.19$_{-0.11}^{+0.13}$   \\
$M_{\rm warm}/(M_{\rm cool}$+$M_{\rm warm})$ & 0.42$_{-0.17}^{+0.11}$ & 0.31$_{-0.16}^{+0.28}$ & 0.31$_{-0.06}^{+0.14}$ & 0.51$_{-0.38}^{+0.14}$ \\
\hline
\end{tabular}
\tablefoot{The subsamples are defined according to their location relative to the star-forming main-sequence (MS and starbursts) and their submillimeter compactness (extended and compact galaxies). The uncertainties correspond to the 16th and 84th percentiles.}
\end{table}

For the low-excitation component, the equivalent emitting radius derived from the LVG modeling, $R_\mathrm{LVG,cool}$, ranges from $\sim$0.2 to 1.2 kpc, with a median of $\sim$0.6 kpc. These radii are $\sim$2 times smaller than the observed size reported in Table~\ref{tab:general}, suggesting that the gas characterized by the LVG model does not uniformly fill the projected area traced by the observations. To characterize the molecular gas conditions and facilitate comparisons among galaxies, we calculate representative densities, temperatures, and thermal pressures by weighting the two LVG components by their respective solid-angles, $\Omega_\mathrm{cool}$ and $\Omega_\mathrm{warm}$. Uncertainties on these quantities are derived from Monte Carlo error propagation and are reported as the median and the 16th--84th percentiles. These quantities should be regarded as representative, area-weighted measures of the global molecular gas conditions rather than the physical properties of a gas component.  

Using the solid-angle-weighted representative quantities defined above, we find for the full sample $\log(\langle n_\mathrm{H_2}\rangle/\mathrm{cm}^{-3})=2.8_{-0.1}^{+0.4}$ and $\langle T_\mathrm{k}\rangle=40_{-12}^{+12}$ K, with individual galaxies spanning $\langle n_\mathrm{H_2}\rangle\sim10^{2.6}-10^{3.5}\,\mathrm{cm}^{-3}$ and $\langle T_\mathrm{k}\rangle\sim20-70$ K. The starburst and main-sequence galaxies have similar representative gas conditions, with $\log(\langle n_\mathrm{H_2}\rangle/\mathrm{cm}^{-3})=2.9_{-0.1}^{+0.4}$ and $2.8_{-0.1}^{+0.4}$, and $\langle T_\mathrm{k}\rangle=39_{-4}^{+12}$ and $40_{-14}^{+10}$ K, respectively. The compact galaxies show slightly higher median values, with $\log(\langle n_\mathrm{H_2}\rangle/\mathrm{cm}^{-3}=3.0_{-0.3}^{+0.3}$ and $\langle T_\mathrm{k}\rangle=42_{-12}^{+13}$ K, compared to $2.8_{-0.0}^{+0.1}$ and $39_{-9}^{+6}$ K for the extended galaxies. However, the percentile range of the representative density and temperature overlaps between the two subsamples. We find no substantial differences in the area-weighted global gas conditions between the main-sequence and starburst galaxies or between the compact and extended galaxies.

Compared to single-component modeling, the representative $n_\mathrm{H_2}$ and $T_{\mathrm{k}}$ derived from the two-component analysis are systematically lower (see Fig.~\ref{fig:hist-bestfit}), which is mainly due to the larger effective emitting area of the low-excitation component. A single-component model, by contrast, requires a single set of physical conditions to reproduce the full CO SLED and is therefore more strongly influenced by the highly excited gas traced by the higher-$J$ transitions. The area-weighted quantities derived from the two-component modeling provide a consistent characterization of the global molecular gas conditions and enable direct comparisons among different galaxy populations analyzed within the same LVG framework.

\subsection{Warm gas fraction from LVG modeling}
Based on the methodology of \citet{Weiss2007}, the total molecular gas mass from LVG modeling is expressed as:
\begin{equation}
M_\mathrm{gas, LVG} = \pi R^2_\mathrm{LVG} N_\mathrm{H_2} \mu_\mathrm{H_2} = 0.21 R^2_\mathrm{LVG} n_\mathrm{H_2} \frac{\Delta v}{dv/dr}\, M_\odot,
\end{equation}
where $R_\mathrm{LVG}$ is the radius of the gas emitting region, $N_\mathrm{H_2}$ is the H$_2$ column density, and $\mu_\mathrm{H_2}$ is the mean molecular mass per H$_2$ molecule accounting for helium. Note that $\Delta v$ denotes the turbulent velocity dispersion, representing the radiatively effective random motions of the gas along the line of sight. Given that $\Delta v$ cannot be directly disentangled from the global kinematics, we derive the mass ratio between the cool and warm gas components from their respective densities and temperatures. Our modeling assumes that the ratio $\Delta v/(dv/dr)$, which characterizes the effective path length through the molecular gas, is the same for all gas components within a given system. This is physically analogous to the methodology proposed by \citet{Tunnard2015}, in which the molecular gas reservoir is treated as an ensemble of numerous identical clouds, and the total gas mass is then the product of the mass of a single cloud and the total number of clouds required to reproduce the observed line intensities. The resulting gas mass estimate also scales proportionally with both the local gas density and the total emitting area. 

Table~\ref{tab:median-bestfit} summarize the median warm gas mass fractions for the MS/starburst and extended/compact subsamples. The main-sequence and starburst galaxies have comparable warm gas fractions, with median values of $0.42_{-0.17}^{+0.11}$ and $0.31_{-0.16}^{+0.28}$, respectively. A larger difference is seen between the compact and extended subsamples. The compact galaxies have a median warm gas fraction of $0.51_{-0.38}^{+0.14}$, compared to $0.31_{-0.06}^{+0.14}$ for the extended galaxies. However, the broad percentile range of the compact subsample substantially overlaps that of the extended galaxies, indicating considerable source-to-source variation. Together with the higher median $\Omega_\mathrm{warm}/\Omega_\mathrm{cool}$ found for compact galaxies, this suggests that a more compact ISM distribution may be associated with both a larger relative emitting area and a higher mass fraction of the warm, more highly excited molecular gas. This is qualitatively consistent with the spatially resolved high-$J$ CO observations of local galaxies discussed above, including the centrally concentrated CO(6--5) emission in Arp 220 \citep{Matsushita2009}.

   \begin{figure*}[h!]
        \centering
   		\includegraphics[width=0.3\hsize]{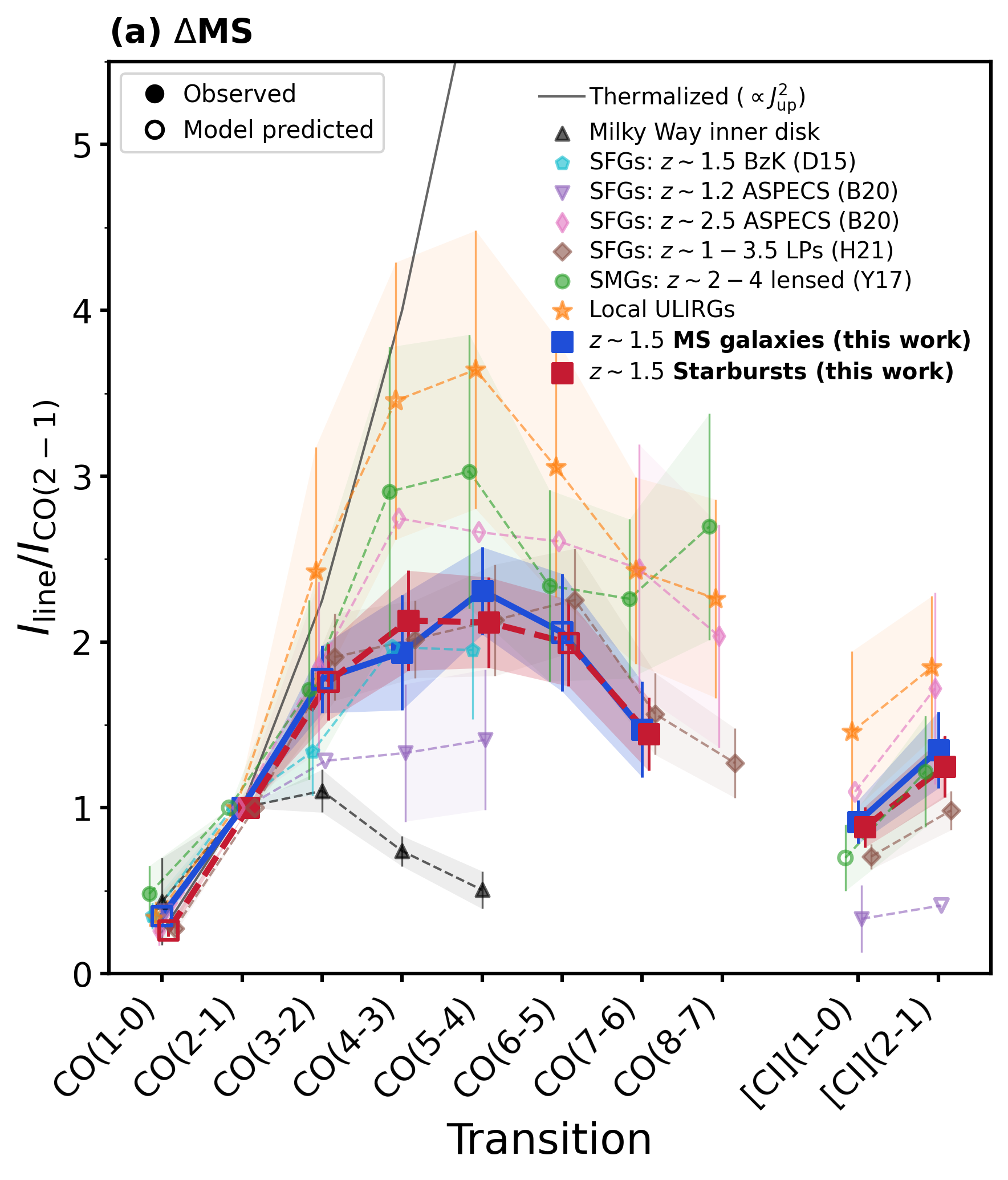}
            \includegraphics[width=0.3\hsize]{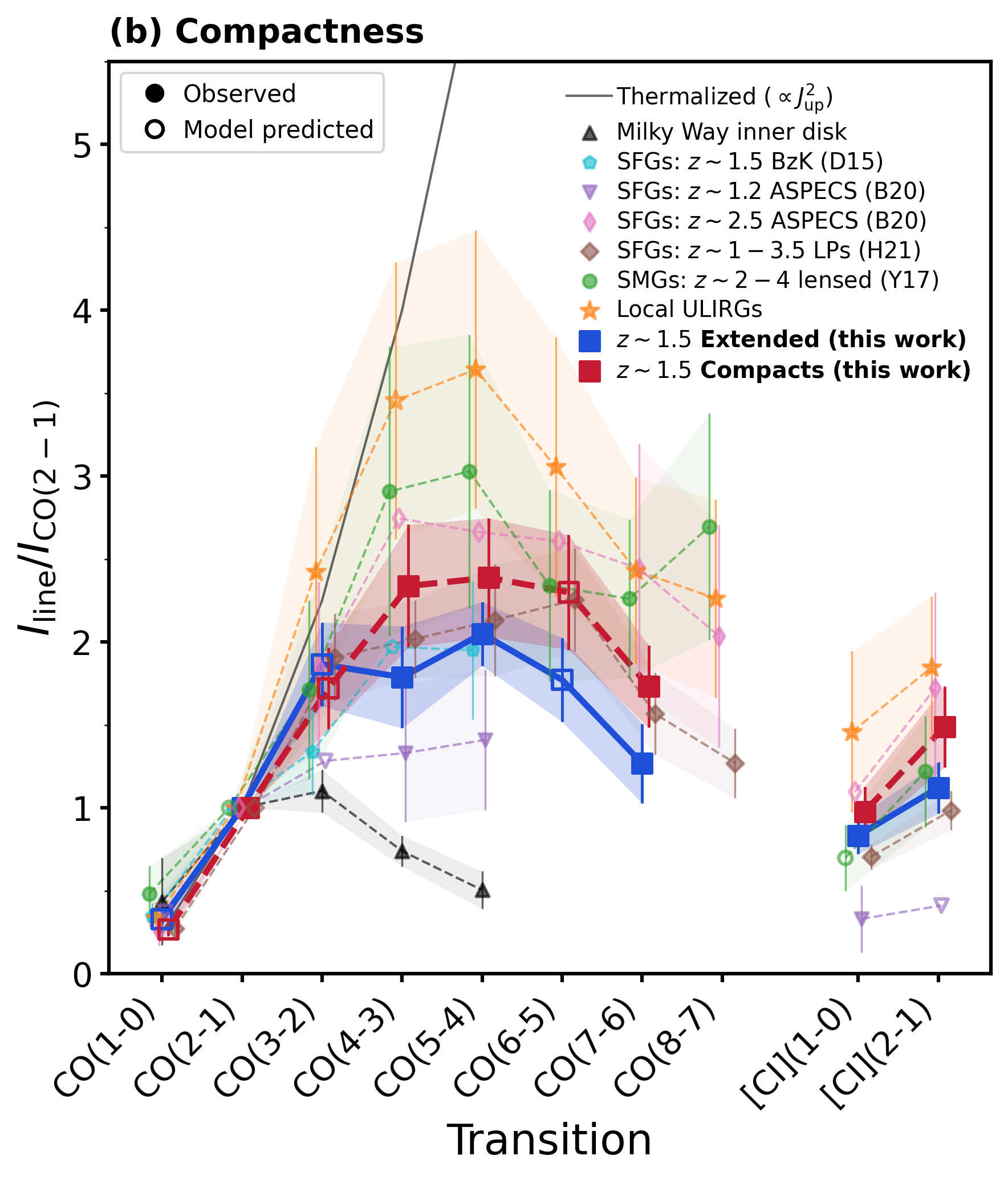}
            \includegraphics[width=0.3\hsize]{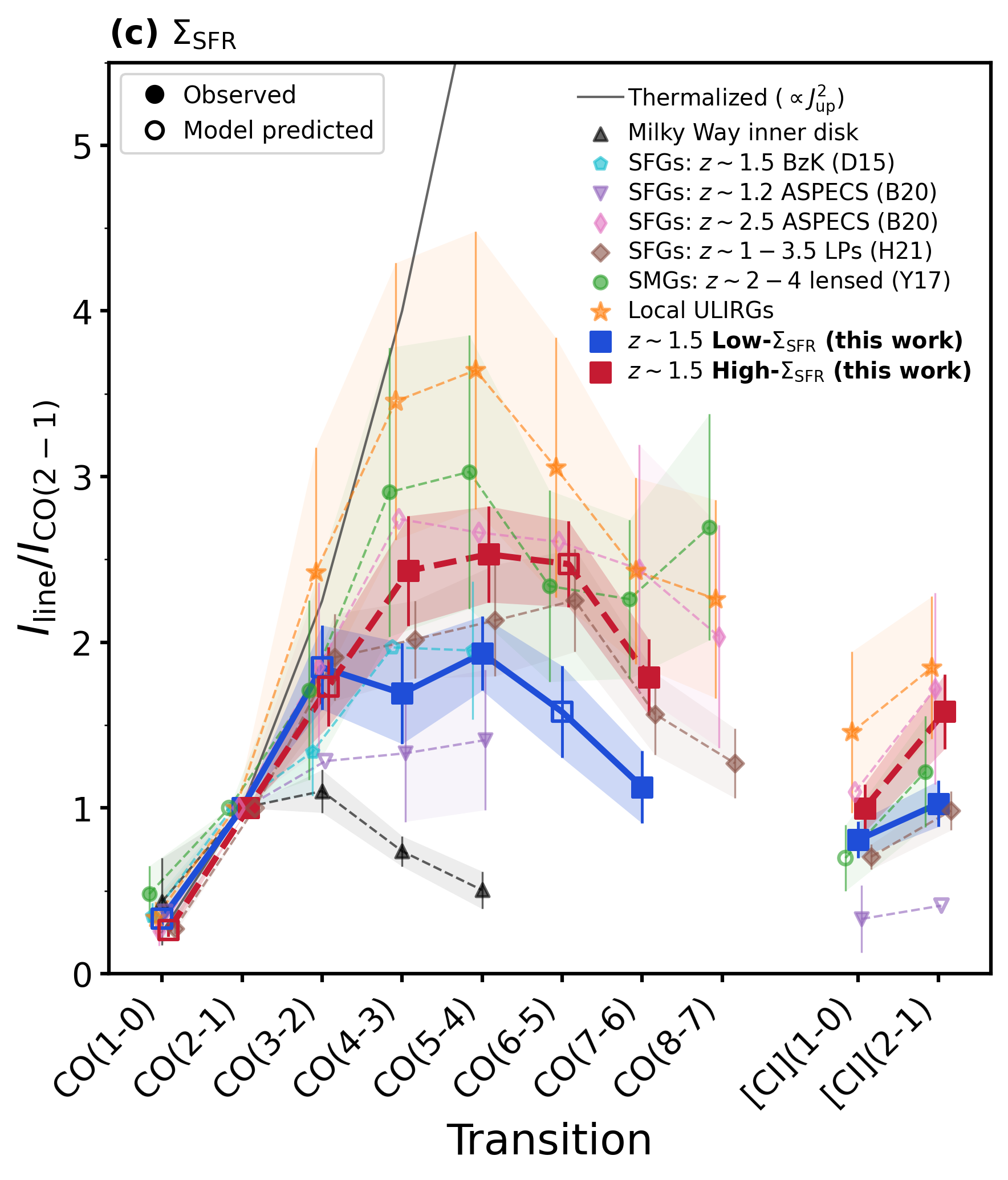}
        \caption{CO and [\CI] SLEDs normalized to CO(2--1) for different galaxy subsamples. The three panels compare galaxies divided according to (a) $\Delta{\rm MS}$, (b) ISM compactness, and (c) $\Sigma_{\rm SFR}$. In each panel, we show the two subsamples from this work as thick blue and red curves with distinct line styles, and the literature comparison samples as thinner curves. Filled symbols denote measured line fluxes, while open symbols indicate transitions inferred from two-component LVG modeling when measurements are unavailable or insufficient to provide a representative sample average. For our $z\sim1.5$ samples, CO(1--0), CO(3--2), and CO(6--5) are model predicted. The corresponding model-predicted transitions for the literature samples are CO(4--3) for the average $z=1.5$ $BzK$s; CO(3--2) and [\CI](2--1) for the ASPECS $z=1.2$ stack; and CO(2--1), CO(4--3), CO(5--4), CO(6--5), and [\CI](1--0) for the ASPECS $z=2.5$ stack; CO(2--1) for the LPs; CO(2--1) and [\CI](1--0) for the lensed SMGs; and CO(4--3) for the local ULIRGs. The black curve shows the thermailzed expectation, and the Milky Way inner-disk SLED is included for reference. Error bars and shaded regions indicate the corresponding uncertainties.}  
        \label{fig:SLED-comparison}%
	\end{figure*}

\begin{table*}[h!]
\caption{Average CO and [\CI] line luminosity ratios normalized to CO(2--1) for the different subsamples of our $z\sim 1.5$ galaxies}
\label{tab:luminosity-ratio-subsamples}
\centering
\setlength{\tabcolsep}{2pt}
\begin{tabular}{lcccccc}
\hline\hline
Line ratio & MS  & Starbursts & Extended  & Compacts   & Low-$\Sigma_{\rm SFR}$ & High-$\Sigma_{\rm SFR}$   \\
\hline
$r_{21}$ & 0.72$\pm$0.15  & 0.96$\pm$0.18 & 0.76$\pm$0.16 & 0.94$\pm$0.18 & 0.75$\pm$0.16 & 0.95$\pm$0.18  \\
$r_{32}$ & 0.79$\pm$0.15  & 0.78$\pm$0.14  & 0.83$\pm$0.18 & 0.76$\pm$0.14 & 0.82$\pm$0.18 & 0.77$\pm$0.14  \\
$r_{42}$ & 0.48$\pm$0.11  & 0.53$\pm$0.10  & 0.45$\pm$0.11 & 0.58$\pm$0.12 & 0.42$\pm$0.11 & 0.61$\pm$0.11  \\
$r_{52}$ & 0.37$\pm$0.07  & 0.34$\pm$0.06  & 0.33$\pm$0.06 & 0.38$\pm$0.07 & 0.31$\pm$0.06 & 0.40$\pm$0.07  \\
$r_{62}$ & 0.23$\pm$0.05  & 0.22$\pm$0.04  & 0.20$\pm$0.04 & 0.26$\pm$0.05 & 0.18$\pm$0.04 & 0.27$\pm$0.04  \\
$r_{72}$ & 0.12$\pm$0.03  & 0.12$\pm$0.02  & 0.10$\pm$0.03 & 0.14$\pm$0.03 & 0.09$\pm$0.02 & 0.15$\pm$0.03  \\
$r_{[\ion{C}{i}]10/{\rm CO21}}$ & 0.20$\pm$0.04 & 0.19$\pm$0.04 & 0.18$\pm$0.04 & 0.21$\pm$0.04 & 0.18$\pm$0.04 & 0.22$\pm$0.04  \\
$r_{[\ion{C}{i}]21/{\rm CO21}}$ & 0.11$\pm$0.03 & 0.10$\pm$0.02 & 0.09$\pm$0.02 & 0.12$\pm$0.02 & 0.08$\pm$0.02 & 0.13$\pm$0.02  \\
\hline
\end{tabular}
\tablefoot{All line luminosity ratios are normalized to $L^\prime_\mathrm{CO(2-1)}$ for each subsample, and $r_{21}$ is also provided for comparison. For transitions of CO ($J_{\rm up}=1,3,6$) without direct observational constraints, we adopt the line fluxes predicted by our LVG modeling (see Fig.~\ref{fig:SLED-comparison})}
\end{table*}

\section{Discussion}\label{sect:discussion}
\subsection{Comparison of the average SLEDs with local and high-redshift populations}\label{subsec:comparison_average_sleds}

In Fig.~\ref{fig:SLED} we present the CO and [\CI] SLEDs for individuals in our sample, revealing clear variations in their shapes, particularly at high-$J$ transitions. To characterize the typical excitation properties, we construct average SLEDs by first normalizing each individual SLED and then computing the mean at each transition. Figure~\ref{fig:SLED-comparison} (left) shows the resulting average SLEDs for the main-sequence and starburst populations, normalized by their respective mean CO(2--1) fluxes. These population-averaged SLEDs characterize the typical excitation conditions of each sample. For transitions without observational coverage, namely CO(3--2) and CO(6--5), and for CO(1--0), for which only two detections are available, we adopt the fluxes predicted by our two-component LVG models, providing continuous coverage up to $J_\mathrm{up}=7$. Figure~\ref{fig:SLED-comparison} also includes a comparison with $z\sim 1.5$ $BzK$ galaxies \citep{Daddi2015}, $z\sim 1-3$ ASPECS star-forming galaxies \citep{Boogaard2020}, $z\sim 2-4$ lensed SMGs \citep{Yang2017}, $z\sim 1-3.5$ lensed star-forming galaxies \citep{Harrington2021}, local ULIRGs \citep{Papadopoulos2012, Liu2015, Kamenetzky2016, Montoya-Arroyave2023}, and the Milky Way \citep{Fixsen1999}, using CO and [\CI] data compiled from the literature (see Sect.~\ref{subsec:literature}). To ensure methodological consistency, we perform two-component LVG modeling for these literature samples and similarly supplement missing transitions with LVG-based predictions. 

The average SLEDs of our $z\sim1.5$ galaxies rise gradually toward $J_\mathrm{up}\sim5$. We find that the main-sequence and starburst galaxies in our sample show remarkably similar CO(2--1)-normalized SLEDs over $J_{\rm up}=2-7$, with modest differences in their line ratios (see Table~\ref{tab:luminosity-ratio-subsamples}), suggesting no clear separation in the mid- to high-$J$ CO excitation between the two populations. We note, however, that our main-sequence subsample predominantly probes the upper MS rather than the typical main-sequence galaxies around $\Delta$MS$\sim1$, which may partly reduce the excitation contrast with the starburst population. A difference is seen at the lowest-$J$ transition, where the model-predicted CO(1--0) fluxes give $r_{21}=0.72\pm0.15$ and $0.96\pm0.18$ for the main-sequence and starburst galaxies, respectively. However, this difference should be interpreted with caution, because CO(1--0) is detected in only one galaxy in each population, both of which have $r_{21}\sim0.6$. Therefore, additional CO(1--0) measurements are required to determine whether the two populations differ systematically in their low-$J$ excitation.

However, we find a clearer difference when separating galaxies by ISM compactness. Compact galaxies show higher average line ratios than extended galaxies at $J_\mathrm{up}\geq4$ (see the middle panel in Fig.~\ref{fig:SLED-comparison}). The difference becomes more apparent toward higher-$J$ transitions, although the uncertainties remain substantial. This trend is consistent with \citet{Puglisi2021}, who find enhanced CO excitation in galaxies with more compact molecular gas reservoirs in the parent sample. The enhanced excitation of compact galaxies can be examined in the context of our two-component LVG modeling. As shown in Table~\ref{tab:median-bestfit}, the characteristic densities and temperature of both the cool and warm components are broadly similar between the compact and extended subsamples, the compact galaxies tend to have higher warm-to-cool emitting-area ratios and warm gas mass fractions (Sect.~\ref{subsect:2-comp_lvg}). Despite the substantial scatter, this suggests that enhanced CO excitation in compact galaxies may be associated with a larger relative spatial and mass contribution from the warm, high-excitation component, rather than substantially different physical conditions within the individual gas components.

The presence of compact galaxies within the main-sequence may also explain the similar CO SLEDs of the main-sequence and starburst subsamples in our sample. \citet{Puglisi2021} showed that the CO excitation of compact main-sequence galaxies can be comparable to that of galaxies above the MS, and that their inclusion increases the scatter in the relation between CO excitation and MS offset. Similarly, part of our main-sequence subsample consists of galaxies with compact ISM distributions and relatively high CO excitation, which may reduce the contrast between the average SLEDs of the main-sequence and starburst populations. Our results therefore support the picture that ISM compactness is an important additional dimension, beyond the MS offset, for characterizing molecular gas excitation of high-redshift star-forming galaxies \citep{Puglisi2021}.

In addition, we divide the sample at the median $\Sigma_\mathrm{SFR}$, and find that the high-$\Sigma_\mathrm{SFR}$ galaxies (median $\Sigma_\mathrm{SFR}$=22$_{-10}^{+21}\, M_\odot \, {\rm yr}^{-1}\, {\rm kpc}^{-2}$) have higher CO excitation than the low-$\Sigma_\mathrm{SFR}$ ones (median $\Sigma_\mathrm{SFR}$=5$_{-1}^{+3}\, M_\odot \, {\rm yr}^{-1}\, {\rm kpc}^{-2}$) throughout $J_\mathrm{up}=4-7$. We find that this separation is somewhat stronger than that obtained from ISM compactness alone (see the right panel in Fig.~\ref{fig:SLED-comparison}). This is qualitatively consistent with previous studies suggesting that excitation of the mid- to high-$J$ CO ladder is linked to the intensity of star formation. In particular, \citet{Daddi2015} found that the enhanced CO(5--4) emission of $z\sim1.5$ $BzK$ galaxies is closely related to $\Sigma_\mathrm{SFR}$, while \citet{Valentino2020a} argue that the combination of high SFR and compact molecular gas distributions, and hence high $\Sigma_\mathrm{SFR}$, plays an important role in regulating CO excitation. 

It should be noted that the compact and high-$\Sigma_\mathrm{SFR}$ subsamples in our sample strongly overlap, but are not identical. Seven of the nine compact galaxies are also included in the high-$\Sigma_\mathrm{SFR}$ subsample. The two classifications differ for ID20108 and ID42925, with the former classified as compact and the latter as high-$\Sigma_\mathrm{SFR}$. Their individual SLEDs differ substantially. While ID42925 shows an increase in CO flux from CO(4--3) to CO(5--4) and CO(7--6), indicative of relatively strong high-$J$ emission, ID20108 has a substantially weaker CO(5--4) flux than CO(4--3) and lacks a CO(7--6) measurement. Replacing ID20108 with ID42925 therefore contributes to the higher average excitation of the high-$\Sigma_\mathrm{SFR}$ subsample relative to the compact subsample. Given the small number of galaxies and the substantial overlap between these two classifications, we cannot independently establish whether ISM compactness or $\Sigma_\mathrm{SFR}$ is more closely related to CO excitation. Nevertheless, the consistent enhancement of the high-$J$ emission in both compact and high-$\Sigma_\mathrm{SFR}$ systems suggests that spatially concentrated star formation is associated with more highly excited molecular gas.

The average SLEDs of our $z\sim 1.5$ galaxies are broadly consistent with those of $Bzk$ galaxies at similar redshifts and IR luminosities. In particular, the $r_{52}$ ratios of $\sim 0.3$ in our subsamples of extended and low-$\Sigma_{\rm SFR}$ galaxies are comparable to those measured for $BzK$ galaxies (see Fig.~\ref{fig:SLED-comparison} and Table~\ref{tab:luminosity-ratio-comparison}). Our stacking analysis also gives $r_{21}=0.78\pm0.14$, consistent with $r_{21}=0.76\pm0.09$ for the $BzK$ galaxies, although the $r_{32}\sim0.8$ inferred from our LVG-predicted CO(3--2) fluxes is somewhat higher than their measured value of $\sim$0.6. The enhanced mid-$J$ emission relative to the low-$J$ ladder is consistent with an additional, more highly excited molecular gas component in high-redshift star-forming galaxies, as suggested by \citet{Daddi2015}. This interpretation is also consistent with our two-component LVG modeling, in which the observed SLEDs are reproduced by a low-excitation component together with a warmer, denser component.

Compared with galaxies with lower IR luminosities, e.g., the $z\sim 1.2$ ASPECS galaxies ($L_{\rm IR}\sim10^{11}$--$10^{12}\,L_\odot$) and the Milky Way, our galaxies show stronger CO emission at $J_\mathrm{up}\geq3$, indicating more highly excited molecular gas. However, the excitation remains lower than observed in more luminous ($L_{\rm IR}\gtrsim10^{12}\,L_\odot$) star-forming galaxies at $z\gtrsim2$, including the $z\sim2.5$ ASPECS galaxies and SMGs, as well as local ULIRGs undergoing intense starbursts. Although their SLEDs also peak around $J_\mathrm{up}\sim5$, these populations typically have higher $r_{52}$ values of $\sim$0.4-0.6, compared to $\sim$0.3-0.4 in our sample. The enhanced mid- to high-$J$ emission is likely associated with the more intense star formation and stronger radiation fields in these systems, although CO SLED alone does not uniquely constrain the excitation mechanism. In particular, radiative and mechanical heating can produce highly excited CO emission under appropriate physical conditions \citep[e.g.,][]{Lee2019}.

Taken together, these comparisons place the CO excitation of our $z\sim 1.5$ galaxies between that of less luminous, more weakly excited systems and that of extreme star-forming galaxies and starbursts. This intermediate excitation is qualitatively consistent with the simulations by \citet{Bournaud2015}, in which high-redshift star-forming disks contain a diffuse low-excitation component along with a more highly excited component associated with giant star-forming clumps. The enhanced high-$J$ emission from these clumps is mainly attributed to an excess of warm molecular gas heated by stellar feedback and shocks, rather than to an excess of the high-density gas. Furthermore, \citet{Daddi2015} provides observational evidence, finding enhanced CO excitation spatially associated with massive star-forming clumps in a $z\sim 1.5$ $BzK$ galaxy. The elevated excitation of our galaxies relative to lower-luminosity systems may therefore reflect a larger contribution from warm, highly excited molecular gas associated with intense star formation, while still lacking the more extreme ISM conditions characteristic of strong starbursts.

At higher transitions ($J_\mathrm{up}>7$), extreme starbursts often show relatively flat or slowly decreasing CO SLEDs \citep{Rosenberg2015, Harrington2021}. Similar high-$J$ excitation has been observed in some of the most IR-luminous galaxies at high redshift, many of which host heavily dust-obscured AGN \citep{Tadaki2026}. In such systems, additional energy sources, including X-ray heating associated with AGN and mechanical heating from shocks, may contribute to the excitation of the highest-$J$ CO emission \citep{Meijerink2013}. Our sample lacks CO measurements beyond $J_\mathrm{up} > 7$, so we cannot probe a similarly excited component. Observations of higher-$J$ transitions will be required to constrain the full CO SLED and the physical conditions of the most highly excited molecular gas. Table~\ref{tab:luminosity-ratio-comparison} summarizes the mean CO and [\CI] line luminosity ratios relative to CO(2--1) for the literature samples shown in Fig.~\ref{fig:SLED-comparison}.

   \begin{figure}[tbp]
        \centering
   		\includegraphics[width=0.9\hsize]{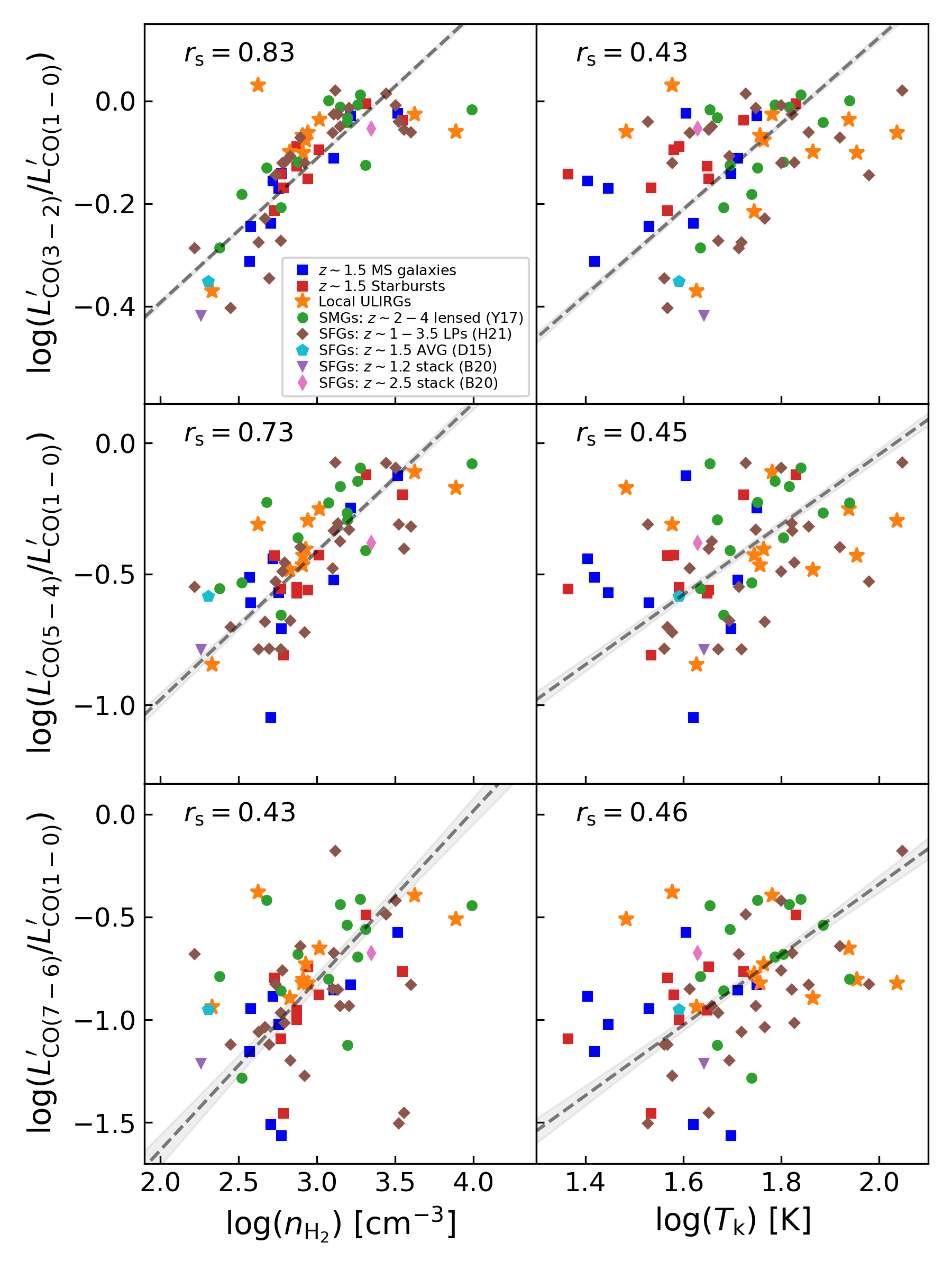}           
        \caption{Correlation between CO line ratios and physical conditions derived from two-component LVG modeling. From top to bottom, panels show the line luminosity ratios $r_{31}$, $r_{51}$, and $r_{71}$ as functions of $n_\mathrm{H_2}$ (left panels) and $T_\mathrm{k}$ (right panels) for our $z\sim 1.5$ main-sequence and starburst galaxy samples, lensed SMGs, lensed starbursts, and local ULIRGs. All CO luminosities are computed from the best-fit two-component LVG model predictions. Dashed lines and shaded regions indicate the best-fitting linear regressions and their 95\% confidence intervals, respectively. Spearman rank correlation coefficients ($r_{\rm s}$) are shown in the upper-left corners, with all associated $p$-values $<$10$^{-3}$.} 
        \label{fig:model-CO-ratio}
	\end{figure}

   \begin{figure*}[h!]
        \centering
   		\includegraphics[width=\hsize]{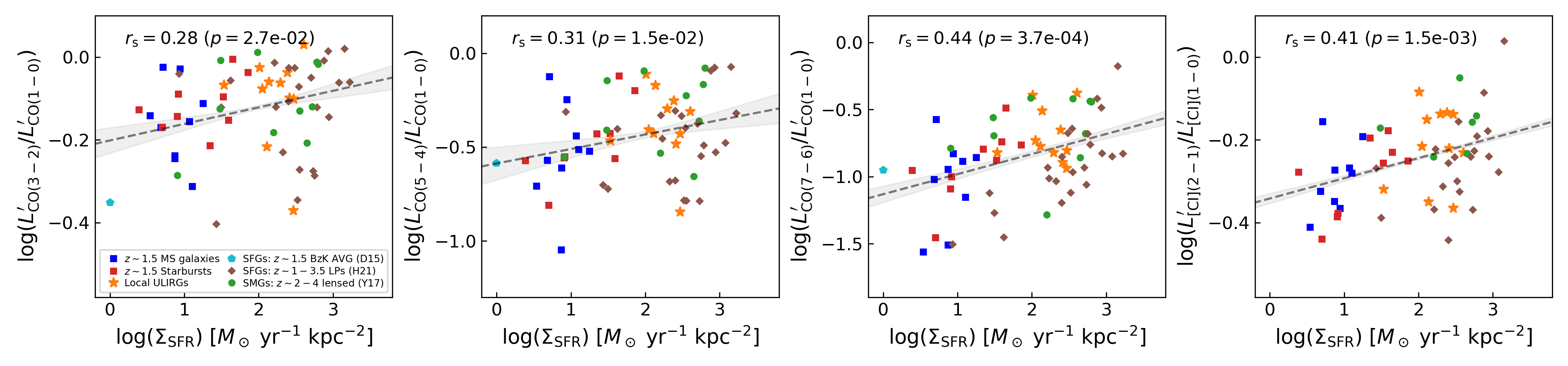}           
        \caption{CO excitation ratios as a function of $\Sigma_\mathrm{SFR}$. From left to right, the panels show $r_{31}$, $r_{51}$, $r_{71}$, and $r_{[\ion{C}{i}]}$, derived from the best-fit two-component LVG models. The dashed lines show the linear fits, with the shaded regions indicating the 95\% confidence intervals. Each panel reports the Spearman rank correlation coefficient ($r_{\rm s}$) and the corresponding $p$-value. } 
        \label{fig:model-ratio-sigSFR}%
	\end{figure*}

   \begin{figure*}
   \sidecaption
   		\includegraphics[width=12cm]{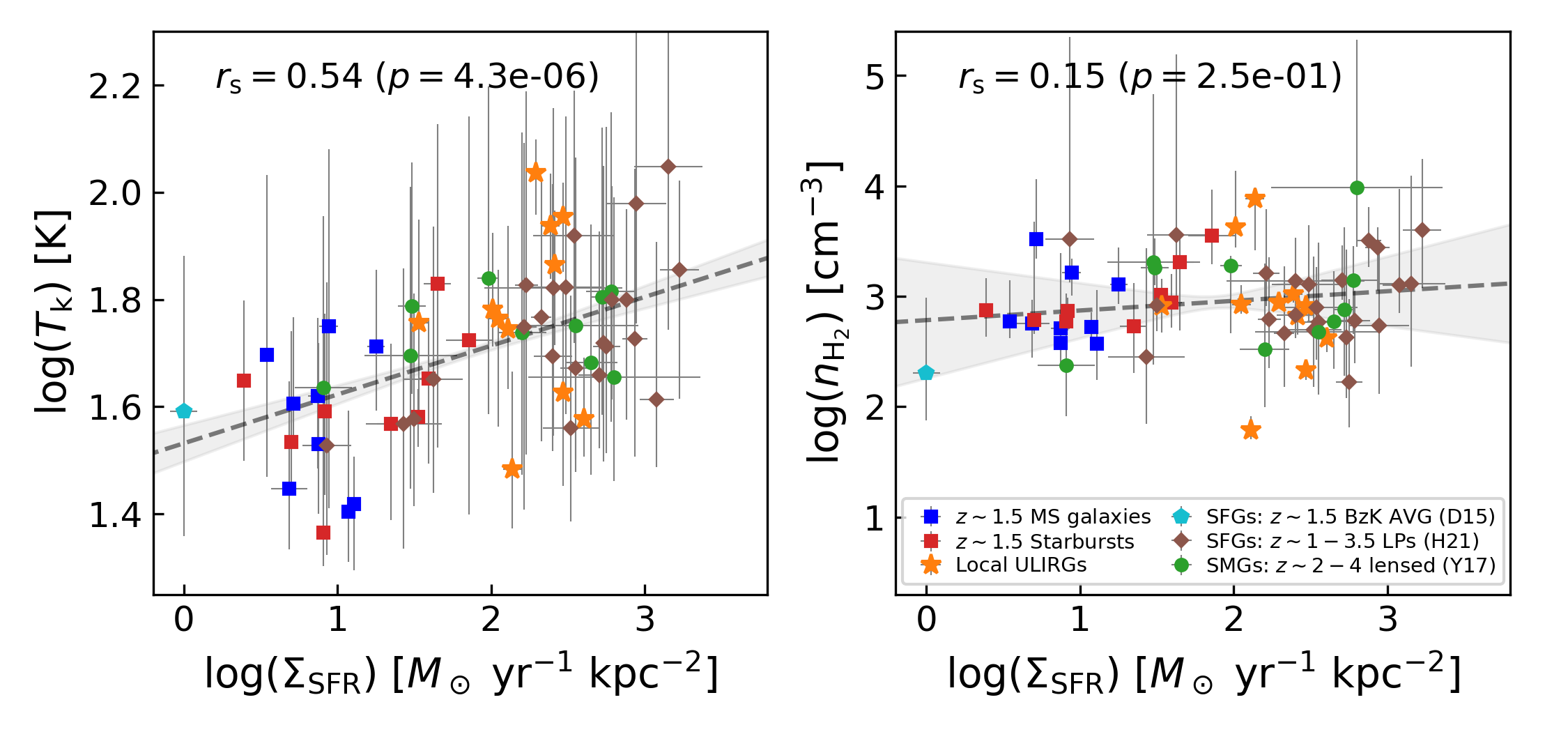}           
        \caption{Gas physical conditions as a function of $\Sigma_\mathrm{SFR}$. The representative gas temperature $T_\mathrm{k}$ (left) and gas density $n_\mathrm{H_2}$ (right) are derived from the two-component LVG modeling. The dashed lines show the linear fits, with the shaded regions indicating the 95\% confidence intervals. Spearman rank correlation coefficients ($r_{\rm s}$) and their $p$-values are given in each panel. } 
        \label{fig:density-tk-sigSFR}
	\end{figure*}

\subsection{The role of $\Sigma_\mathrm{SFR}$ in high-$J$ CO excitation}\label{subsec:empirical-correlation}

The comparison above shows that our $z\sim1.5$ galaxies span a range of CO excitation, with the compact and high-$\Sigma_\mathrm{SFR}$ subsamples showing enhanced mid- to high-$J$ emission relative to the extended and low-$\Sigma_\mathrm{SFR}$ galaxies. This motivates us to investigate more directly which galaxy properties are associated with the CO excitation. A number of studies have suggested different drivers of CO excitation, including the strength of the interstellar radiation field \cite[as traced by dust temperature; e.g.,][]{Magdis2012, Daddi2015, Liu2021}, the SFR surface density \citep[e.g.,][]{Boogaard2020, Valentino2020a}, and the dense gas fraction or star formation efficiency \citep{Daddi2010, Papadopoulos2012}. The compactness of the molecular gas reservoir has also been proposed as a tracer of the ISM conditions associated with enhanced CO excitation \citep{Puglisi2021}. Individual line ratios provide useful measures of excitation, but probe only selected parts of the CO ladder. Our two-component LVG modeling instead provides a consistent description of the CO SLED over a broad range of rotational transitions, allowing us to examine these relations using the overall excitation of the molecular gas.

The CO SLED is primarily governed by the gas density and temperature within molecular clouds, which determine the collisional excitation and de-excitation rates and hence the level populations \citep{Goldreich1974, Evans1999}. In addition, the excitation also depends on the  optical depth of the gas, as photon trapping at high optical depths lowers the effective critical density required for thermalization \citep{Shirley2015}. The relative contribution of gas components with different physical conditions therefore determines the overall shape of the observed CO SLED. For the following correlation analysis, we use the CO line fluxes predicted by the best-fit two-component LVG models. This provides a complete and internally consistent CO ladder for each galaxy, including transitions that are undetected or lack observational coverage. The best-fit models reproduce the observed line fluxes with no significant systematic residuals and scatter comparable to the observational uncertainties (see Fig.~\ref{app-fig:comparison_obs_model}), supporting the use of the model-predicted fluxes for a homogeneous comparison of CO excitation across the sample.

In Fig.~\ref{fig:model-CO-ratio}, we examine how the CO line luminosity ratios predicted by the best-fit LVG models vary with the corresponding gas density and temperature. Since the same CO measurements constrain the LVG parameters, these relations are not fully independent and should be regarded primarily as diagnostics of how individual line ratios trace the excitation conditions derived from the full CO SLED. Including our sample together with the comparison samples, we find that the correlation with the gas density weakens toward higher $J$, from $r_{\rm s}=0.83$ for CO(3--2)/CO(1--0) to $r_{\rm s}=0.43$ for CO(7--6)/CO(1--0). In contrast, moderate correlations with gas temperature $r_{\rm s} \sim 0.4-0.5$, persist across the CO ladder. This behavior is broadly consistent with molecular excitation models, in which low-$J$ transitions are readily excited at typical molecular gas densities, while populating the higher-$J$ levels requires increasingly warm gas in addition to sufficient density \citep{Draine2011, Narayanan2014}. It is also consistent with \citet{Lamperti2020}, who find that low-$J$ CO excitation is primarily sensitive to gas density.

In addition, we find that the correlation between the CO line ratios and $\Sigma_\mathrm{SFR}$ strengthens toward higher $J$, becoming statistically significant at $J_\mathrm{up}\gtrsim 5$ ($r_{\rm s} \gtrsim 0.3$, $p<0.05$; Fig.~\ref{fig:model-ratio-sigSFR}). The stronger dependence of the high-$J$ CO ratios on $\Sigma_\mathrm{SFR}$ may therefore primarily reflect the increasing importance of warm molecular gas in regions of intense star formation. This is consistent with the CO SLED models of \citet{Narayanan2014}, which predict a close connection between CO excitation and $\Sigma_\mathrm{SFR}$, with galaxies at higher $\Sigma_\mathrm{SFR}$ exhibiting increasingly excited CO SLEDs. In their models, this relation arises because the gas density, temperature, and optical-depth distributions that determine the CO SLED are themselves correlated with $\Sigma_\mathrm{SFR}$. Observational studies have also found evidence for increasing high-$J$/low-$J$ CO line ratios with $\Sigma_\mathrm{SFR}$ in different galaxy populations \citep[e.g.,][]{Boogaard2020, Valentino2020a, Lenkic2023, Taylor2025}. A similar trend is found for [\CI], with the ratio [\CI](2--1)/[\CI](1--0) increasing with $\Sigma_\mathrm{SFR}$ ($r_{\rm s}=0.41$, $p<0.002$). This trend is consistent with previous studies showing that the $r_{[\ion{C}{i}]}$ ratio increases with dust temperature and that [\CI](2--1) is more closely linked to a warmer molecular gas than [\CI](1--0) \citep{Jiao2019, Crocker2019}. This correlation suggests that a higher $\Sigma_\mathrm{SFR}$ is associated with stronger gas heating and/or a higher fraction of warm molecular gas. We will present a more detailed analysis of [\CI] emission in future work.

To explore the physical origin of this relation, we compare $\Sigma_\mathrm{SFR}$ with the gas properties derived from our LVG modeling (Fig.~\ref{fig:density-tk-sigSFR}). We find that the representative gas temperature increases with $\Sigma_{\rm SFR}$ ($r_{\rm s} =0.54$, $p<10^{-3}$), while the representative gas density shows no significant correlation with $\Sigma_{\rm SFR}$ ($r_{\rm s} =0.15$, $p=0.25$). The trend in temperature is consistent with \citet{Liu2021}, who find that the gas kinetic temperature increases with the intensity of the interstellar radiation field. Higher $\Sigma_\mathrm{SFR}$ is expected to be associated with stronger radiative heating, while turbulence, shocks, and cosmic rays related to intense star formation may provide additional heating \citep{Papadopoulos2010,Meijerink2013}. The lack of a significant correlation between the representative gas density and $\Sigma_\mathrm{SFR}$ does not preclude an important role for dense molecular gas in star formation, as suggested by the tight relation between SFR and dense gas content \citep{Gao2004}. Rather, our results suggest that variations in the characteristic density of the CO-emitting gas are less closely associated with star formation intensity than variations in gas temperature. This is also consistent with our two-component LVG results, where differences in excitation are more apparent in the relative contribution of the warm, high-excitation component than in the characteristic densities of the individual gas components.

\section{Summary and conclusions}\label{sect:summary}

In this work, we investigated the molecular gas excitation properties of 20 star-forming galaxies on and above the main-sequence at $z=1.2-1.7$. By combining VLA and ALMA observations, we constructed comprehensive CO and [\CI] SLEDs covering multiple CO transitions ($J_\mathrm{up}=$1, 2, 4, 5  and 7) and [\CI]($^3P_1 \rightarrow ^3P_0$ and $^3P_2 \rightarrow ^3P_1$) lines. We present new observations of the CO(1--0), CO(4--3), and [\CI](1--0) transitions for the whole sample, together with new measurements for a substantial fraction of the CO(2--1), CO(7--6), and [\CI](2--1) lines, while the rest of the observations were taken from \citet{Puglisi2019} and \citet{Valentino2020a}. Our main findings are as follows:

\begin{itemize}
\item We report 70 CO ($J_\mathrm{up}=1-7$) and 35 [\CI] line detections (including 11 and three upper limits, respectively) with a median S/N$\sim$11, corresponding to a detection rate of $\sim 90\%$. For 17 of the 20 galaxies, we achieve high-significance detections in at least five CO and [CI] transitions, while the remaining three are detected in up to three lines.

\item The majority of our sample galaxies show symmetric CO and [\CI] line profiles, while a subset shows more complex velocity structures, including asymmetric double peaks. For individual galaxies, the line profiles are generally consistent across different gas tracers, suggesting that the various CO and [\CI] transitions probe broadly similar global gas kinematics. The measured FWHM line widths range from 70 to 610 \kms\, with a median of 308$_{-64}^{+70}$ \kms.

\item The CO SLEDs of our $z\sim1.5$ galaxies show moderate excitation, peaking at $J_\mathrm{up}=4-6$, with increasing diversity toward higher-$J$ transitions. The mid- to high-$J$ CO emission remains subthermally excited, with median line ratios decreasing from $r_{42}=0.48\pm0.03$ to $r_{72}=0.12\pm0.01$. Stacking the CO(1--0) observations yields $r_{21}=0.78\pm0.14$. The median [\CI](2--1)/[\CI](1--0) luminosity ratio is $0.52\pm0.03$, comparable to those of SMGs and local ULIRGs and higher than those of typical local star-forming galaxies. 

\item The molecular ISM in our sample is compact, with a median of $R_\mathrm{e}=1.5_{-0.1}^{+0.5}$ kpc. For 16 of the 20 galaxies, the ISM sizes are more than $2\sigma$ smaller than expected for typical late-type galaxies of the same stellar mass. The compact galaxies preferentially have higher $\Sigma_{\rm SFR}$ than extended galaxies, with median $\Sigma_{\rm SFR}$ values of $18_{-8}^{+24}$ and $5_{-2}^{+3}$ $M_\odot\,\mathrm{yr}^{-1}\,\mathrm{kpc}^{-2}$, respectively. However, the $\Sigma_{\rm SFR}$ values remain below those of local ULIRGs, indicating that intense star formation in our galaxies occurs over larger spatial scales.

\item We performed the LVG modeling for 18 of the 20 galaxies in our sample. The CO and [\CI] SLEDs are better described by a two-component LVG model, which identifies a cool, low-excitation component with median $n_\mathrm{H_2}\sim10^{2.7}$ cm$^{-3}$ and $T_\mathrm{k}\sim30$ K, and a warm, high-excitation component with $n_\mathrm{H_2}\sim10^{3.4}$ cm$^{-3}$ and $T_\mathrm{k}\sim68$ K.

\item The characteristic densities, temperatures, and thermal pressures of both components are broadly similar among the MS/starburst and compact/extended subsamples. However, the compact galaxies tend to have higher warm-to-cool emitting-area ratios and warm gas mass fractions than the extended galaxies, suggesting a larger relative contribution from warm, high-excitation molecular gas, though with substantial source-to-source scatter.

\item The main-sequence and starburst galaxies show broadly similar CO(2--1)-normalized SLEDs, whereas the compact and high-$\Sigma_{\rm SFR}$ subsamples show enhanced mid- to high-$J$ CO excitation relative to the extended and low-$\Sigma_{\rm SFR}$ subsamples. The excitation of our $z\sim 1.5$ galaxies is intermediate between that of less luminous, more weakly excited systems and that of more extreme star-forming galaxies and starbursts, consistent with an increasing contribution from warm, high-excitation molecular gas component toward more intense star-forming systems.

\item Combining our galaxies with literature samples, we find that the correlation between CO excitation and $\Sigma_{\rm SFR}$ strengthens toward higher $J$ and becomes statistically significant at $J_{\rm up}\gtrsim 5$. The representative gas kinetic temperature increases with $\Sigma_{\rm SFR}$ ($r_{\rm s}=0.54$, $p<10^{-3}$), whereas the representative molecular gas density shows no significant correlation ($r_{\rm s}=0.15$, $p=0.25$). These results suggest that the enhanced high-$J$ excitation is more closely associated with variations in gas temperature and the relative contribution of the high-excitation component than with variations in the representative gas density. We caution, however, that the high-$\Sigma_{\rm SFR}$ and compact subsamples overlap substantially, preventing us from independently establishing whether $\Sigma_{\rm SFR}$ or ISM compactness is the more fundamental parameter associated with the excitation.

\end{itemize}

Overall, this study presents a systematic analysis of molecular gas excitation in a sizeable sample of star-forming galaxies at $z\sim 1.2-1.7$, based on CO transitions spanning $J_{\rm up}=1-7$ and both [\CI] fine-structure lines, combined with two-component LVG modeling. Our results suggest that heating processes associated with intense star formation play an important role in shaping molecular gas excitation, with stronger excitation being associated with a larger contribution from warm, highly excited molecular gas. Future observations extending the CO ladders to higher-$J$ transitions and targeting dense gas tracers such as HCN and HCO$^+$ will provide complementary constraints on the warm and dense molecular gas components, enabling a more complete picture of how star formation and molecular gas excitation are connected across cosmic time.

\begin{acknowledgements}
We thank the anonymous referee for constructive comments that improved the paper. This paper makes use of the following ALMA data: ADS/JAO.ALMA\#2024.1.00029.S, ADS/JAO.ALMA\#2019.1.01072.S, ADS/JAO.ALMA\#2018.1.00635.S, ADS/JAO.ALMA\#2016.1.01040.S, ADS/JAO.ALMA\#2016.1.00171.S, ADS/JAO.ALMA\#2015.1.00260.S. ALMA is a partnership of ESO (representing its member states), NSF (USA) and NINS (Japan), together with NRC (Canada), NSTC and ASIAA (Taiwan), and KASI (Republic of Korea), in cooperation with the Republic of Chile. The Joint ALMA Observatory is operated by ESO, AUI/NRAO and NAOJ. This work also makes use of observations obtained with the Karl G. Jansky Very Large Array (VLA) under project codes 21A-133 and 22B-124. The National Radio Astronomy Observatory and Green Bank Observatory are facilities of the U.S. National Science Foundation operated under cooperative agreement by Associated Universities, Inc. QT acknowledges support from the NSFC under grant 12573013. This work is partly supported by the China Manned Space Program with grant no. CMS-CSST-2025-A08. FV acknowledges support from the Independent Research Fund Denmark (DFF) under grant 3120-00043B and the Danish National Research Foundation under grant DNRF140. MA is supported by FONDECYT grant number 1252054, and gratefully acknowledges support from ANID Basal Project FB210003, ANID MILENIO NCN2024\_112 and ANID + Vinculaci\'{o}n Internacional + FOVI250261.
\end{acknowledgements}

   \bibliographystyle{aa} 
   \bibliography{reference}

\begin{appendix}

\FloatBarrier

\onecolumn

\section{Observed parameters}\label{app-sect:measurements}
In this Appendix, we summarize the CO and [\CI] line measurements for the main-sequence and starburst galaxies in our sample at $z\sim 1.5$. Table~\ref{table:measurements} lists, for each source and transition, the observed frequency, synthesized beam size, line-based redshift, FWHM line width, velocity-integrated line flux, and corresponding line luminosity. Most galaxies have multiple CO transitions, along with [\CI] lines, providing the observational basis for the molecular gas excitation analysis presented in the main text.

For detected transitions, the line redshift, $z_{\rm line}$, is derived from the intensity-weighted centroid of the emission profile, $z_{\rm line}=\Sigma[I(z)z]/\Sigma I(z)$. For each galaxy, $z_{\rm spec}$ is the error-weighted mean redshift determined from the available CO and [\CI] detections. The consistency among the redshifts measured from different transitions provides an internal check on the line identifications and the relative velocity calibration of individual observations. No value of $z_{\rm line}$ is reported when the line centroid is poorly constrained by the fit. We derived the FWHM line widths, $\Delta v_{\rm FWHM}$, from the total line profiles described by double-Gaussian fits whenever the data quality allowed the emission line profile to be constrained. For lines that could not be robustly fitted with a double-Gaussian model, we instead measured $\Delta v_{\rm FWHM}$ from a single-Gaussian model (see Fig.~\ref{app-fig:spectra}). In cases where an independent line width measurement was not robust, the line width was fixed to a representative value, which is the mean linewidth of other detected lines, to improve the accuracy of the integrated flux measurement. The velocity-integrated line flux, $I_{\rm line}$, was measured using an extraction optimized for signal-to-noise ratio, as shown in Fig.~\ref{fig:spec-31880} and Fig.~\ref{app-fig:spectra}. The uncertainties quoted are derived from the measurements. For non-detections, we report $3\sigma$ upper limits on $L^\prime_{\rm line}$, calculated using the assumed line width described above (see also Sect.~\ref{subsect:measurements}). 

\begin{figure*}
        \sidecaption
        \includegraphics[width=12cm]{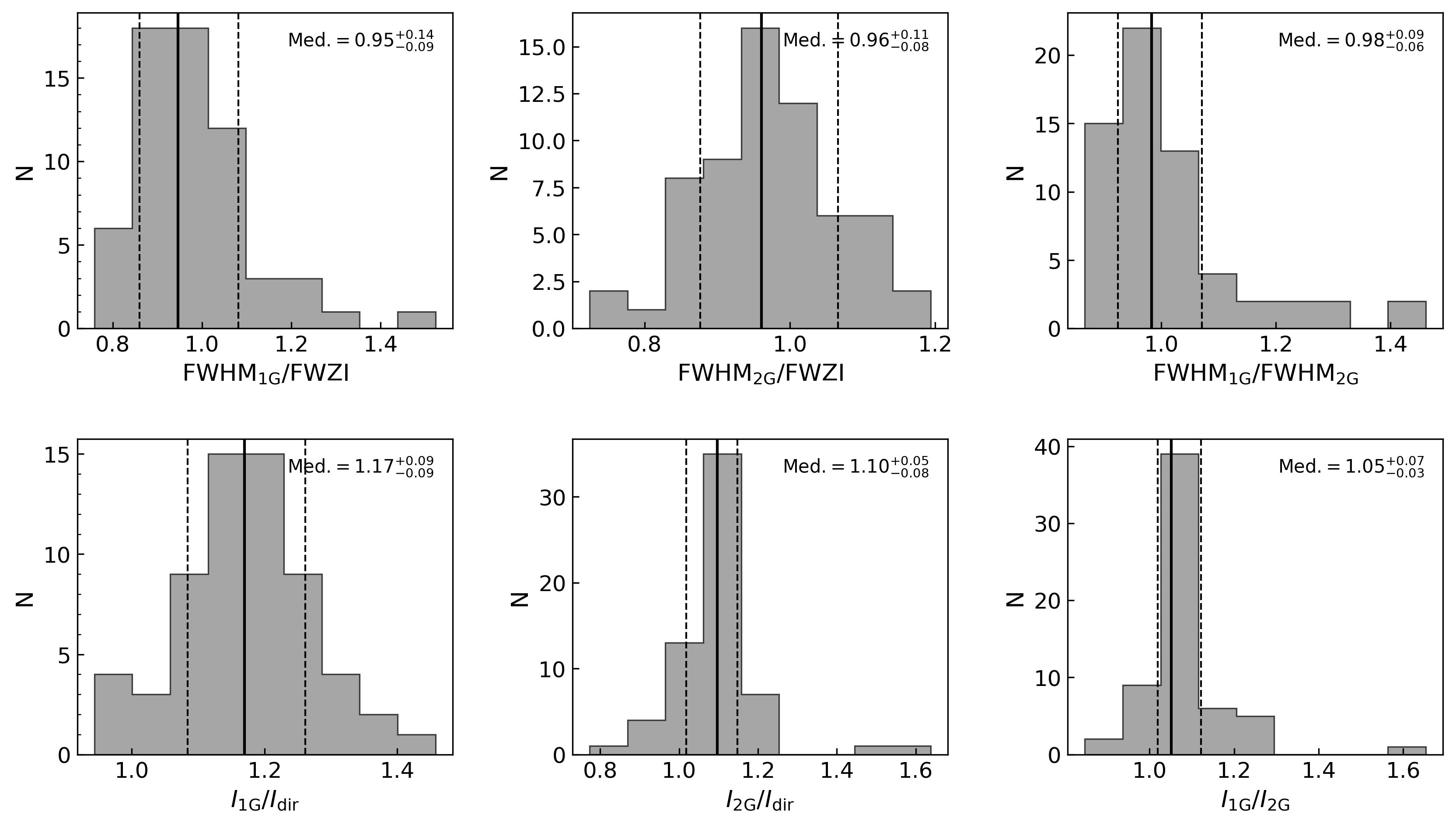}      
        \caption{Comparison of line width (top) and integrated flux (bottom) measurements. From left to right, the panels show the ratios of the single-Gaussian measurement to the direct measurement (FWZI or $I_{\rm dir}$), the double-Gaussian measurement to the direct measurement, and the double- to single-Gaussian measurements. Solid vertical lines indicate the medians, while dashed lines mark the 16th and 84th percentiles. The corresponding values are given in the upper-right corner of each panel. } 
        \label{app-fig:comparison_linewidth_flux}
	\end{figure*}

To assess the robustness of the line width and integrated flux measurements against the measurement method, we compare results from single- and double-Gaussian fits with those measured directly from the observed line profiles (Fig.~\ref{app-fig:comparison_linewidth_flux}). For Gaussian-based measurements, we fit each line profile with a single- or double-Gaussian, from which we derive the FWHM and integrated line fluxes, $I_{\rm 1G}$ and $I_{\rm 2G}$. In addition, we determine the line width of FWZI, defined as the velocity width of the optimal S/N window, and the directly integrated line flux, $I_{\rm dir}$, obtained by integrating the flux density over the FWZI width (see Sect.~\ref{subsect:measurements}). 

Figure~\ref{app-fig:comparison_linewidth_flux} compares the FWHM values derived from the single- and double-Gaussian fits with the FWZI, and $I_{\rm 1G}$ and $I_{\rm 2G}$ with $I_{\rm dir}$. Line width measurements show good consistency between methods, with median ratios of FWHM$_{\rm 1G}$/FWZI $=0.95_{-0.09}^{+0.14}$, FWHM$_{\rm 2G}$/FWZI $=0.96_{-0.08}^{+0.11}$, and FWHM$_{\rm 1G}$/FWHM$_{\rm 2G}$ $=0.98_{-0.06}^{+0.09}$. Both Gaussian models thus recover line widths close to the FWZI-based measurements, with the double-Gaussian fits showing slightly smaller dispersion. For the integrated line fluxes, the median ratios are $I_{\rm 1G}/I_{\rm dir}=1.17_{-0.09}^{+0.09}$, $I_{\rm 2G}/I_{\rm dir}=1.10_{-0.08}^{+0.05}$, and $I_{\rm 1G}/I_{\rm 2G}=1.05_{-0.03}^{+0.07}$. The Gaussian-based fluxes are systematically higher than the directly integrated values, and the double-Gaussian measurements agree more closely with $I_{\rm dir}$ than the single-Gaussian results. These comparisons indicate that the adopted method affects the measurements of line width and integrated flux only weakly. The double-Gaussian fits show slightly better agreement with the directly measured quantities, as indicated by their smaller deviations from unity and narrower percentile ranges.

\footnotesize
\begin{longtable}{lcccccccc}
\caption{CO and [\CI] data for our sample of $z\sim 1.5$ star-forming galaxies}
\label{table:measurements} \\
\hline
ID & Line & $\nu_\mathrm{obs}$ & Beam size & $z_\mathrm{line}$ & $z_\mathrm{spec}$ & $\Delta v_{\mathrm{FWHM}}$ & $I_\mathrm{line}$ & $L^\prime_\mathrm{line}$  \\
   &   & (GHz) & (arcsec) &   &     & (km s$^{-1}$) & (Jy km s$^{-1}$) & ($\times$10$^9$ K km s$^{-1}$ pc$^2$) \\ 
\hline
\endfirsthead

\multicolumn{9}{c}{{\tablename}~\thetable\ (continued)} \\
\hline
ID & Line & $\nu_\mathrm{obs}$ &  Beam size & $z_\mathrm{line}$ & $z_\mathrm{spec}$ & $\Delta v_{\mathrm{FWHM}}$ & $I_\mathrm{line}$ & $L^\prime_\mathrm{line}$  \\
   &   & (GHz) &  (arcsec) &   &     & (km s$^{-1}$) & (Jy km s$^{-1}$) & ($\times$10$^9$ K km s$^{-1}$ pc$^2$) \\  
\hline
\endhead

\hline
\multicolumn{9}{r}{\small \textit{Continued on next page}} \\
\endfoot

\hline
\multicolumn{9}{p{\textwidth}}{\footnotesize
Notes. 3$\sigma$ upper limits are given in parentheses for non-detected lines and are calculated using a source-specific velocity width inferred from the significantly detected transition(s) in the same galaxy. For ID15069, we adopt $\Delta v_\mathrm{line}=300$ km s$^{-1}$ for the non-detected lines, while for ID50397, for which only CO(5--4) is significantly detected, we adopt its FWZI of 160 km s$^{-1}$ for the non-detected transitions. For CO(1--0), both the integrated fluxes and the $3\sigma$ upper limits for non-detections were measured using the FWZI derived from the higher-S/N CO(2--1) or [\CI](1--0) transition in the same galaxy. $z_\mathrm{line}$ is the redshift derived from the detected lines, defined as the intensity-weighted centroid redshift, $z_\mathrm{line} = \frac{\Sigma(I(z)z)}{\Sigma I(z)}$. $z_\mathrm{spec}$ is the error-weighted average redshift from the CO and [\CI] emission lines for each source. The FWHM line widths, $\Delta v_{\rm FWHM}$, were derived from double-Gaussian fits where reliable, and from single-Gaussian fits otherwise. $I_\mathrm{line}$ represents the velocity-integrated flux for each molecular line, measured using an S/N-optimized extraction (see Figs.~\ref{fig:spec-31880} and \ref{app-fig:spectra}). All uncertainties are estimated from the measurements. "--" indicates that no well-constrained value is available.} \\
\endlastfoot
15069 & CO(2$-$1) & 104.266 & 1.7$\times$1.3 & 1.2111$\pm$0.0059 & 1.2105$\pm$0.0011 & 234$\pm$87 & 0.37$\pm$0.10 & 7.5$\pm$2.1 \\
 & CO(5$-$4) & 260.441 & 0.8$\times$0.7 & 1.2126$\pm$0.0035 &  & 336$\pm$102 & 0.78$\pm$0.20 & 2.6$\pm$0.7 \\ 
 & CO(7$-$6) & 364.618 & 0.7$\times$0.6 & -- &  & -- & 0.20$\pm$0.13 (< 0.40) & < 0.7 \\
 & [\CI](1$-$0) & 222.647  & 1.5$\times$1.3 & 1.2102$\pm$0.0012 &  & -- & 0.28$\pm$0.04 & 1.3$\pm$0.2 \\
 & [\CI](2$-$1) & 365.722 & 0.7$\times$0.6 & -- &  & -- & 0.33$\pm$0.13 (< 0.40) & < 0.7 \\
50397 & CO(1$-$0) & 48.421 & 0.6$\times$0.5 & -- & 1.3806$\pm$0.0017 & -- & -0.03$\pm$0.12 (< 0.35)  & < 27.1 \\
 & CO(2$-$1) & 96.842 & 3.8$\times$2.8 & -- &  & -- & 0.06$\pm$0.03 (< 0.09)  & < 2.1 \\
 & CO(4$-$3) & 193.684 & 1.3$\times$1.0 & -- &  & -- & 0.03$\pm$0.03 (< 0.08) & < 0.5 \\
 & CO(5$-$4) & 242.105 & 0.8$\times$0.8 & 1.3806$\pm$0.0017 &  & 163$\pm$30  & 0.67$\pm$0.09 & 2.8$\pm$0.4 \\
 & CO(7$-$6) & 338.947 & 0.7$\times$0.6 & -- &  & -- & 0.06$\pm$0.04 (< 0.12) & < 0.3 \\
 & [\CI](1$-$0) & 206.738 & 1.3$\times$1.0 & -- &  & -- & 0.02$\pm$0.03 (< 0.10) & < 0.5 \\
 & [\CI](2$-$1) & 339.974 & 0.7$\times$0.6 & -- &  & -- & 0.03$\pm$0.04 (< 0.12) & < 0.3 \\
1338 & CO(2$-$1) & 103.202 & 4.5$\times$2.9 & 1.2339$\pm$0.0026 & 1.2341$\pm$0.0008 & 90$\pm$10 & 0.26$\pm$0.02  & 5.6$\pm$0.5 \\
 & CO(4$-$3) & 206.376 & 1.3$\times$1.0 & 1.2342$\pm$0.0019 &  & 71$\pm$8 & 0.49$\pm$0.03 & 2.6$\pm$0.2 \\
 & CO(5$-$4) & 257.981 & 0.8$\times$0.7 & 1.2341$\pm$0.0051 &  & 92$\pm$23 & 0.54$\pm$0.08 & 1.8$\pm$0.3 \\
 & CO(7$-$6) & 361.077 & 1.0$\times$0.8 & 1.2347$\pm$0.0018 &  & 83$\pm$26 & 0.35$\pm$0.07 & 0.6$\pm$0.1 \\
 & [\CI](1$-$0) & 220.344 & 1.6$\times$1.3 & 1.2337$\pm$0.0016 &  & 107$\pm$19 & 0.27$\pm$0.04 & 1.2$\pm$0.2 \\
 & [\CI](2$-$1) & 362.316 & 1.0$\times$0.8 & 1.2338$\pm$0.0018 &  & 68$\pm$18 & 0.29$\pm$0.05 & 0.5$\pm$0.1 \\
6913 & CO(1$-$0) & 47.017 & 0.6$\times$0.5 & -- & 1.4524$\pm$0.0013 & -- & 0.18$\pm$0.10 (< 0.29) & < 32.9 \\
 & CO(2$-$1) & 94.038 & 4.0$\times$2.8 & 1.4516$\pm$0.0020 &  & 499$\pm$37 & 0.77$\pm$0.06 & 22.1$\pm$1.7 \\
 & CO(5$-$4) & 235.092 & 0.9$\times$0.8 & 1.4531$\pm$0.0018 &  & 435$\pm$37 & 1.50$\pm$0.17 & 6.9$\pm$0.8 \\
20108 & CO(1$-$0) & 48.026 & 0.6$\times$0.5 & -- & 1.4007$\pm$0.0006 & -- & 0.14$\pm$0.13 (< 0.38) & < 40.7 \\
 & CO(2$-$1) & 96.051 & 3.9$\times$2.8 & 1.4002$\pm$0.0020 &  & 392$\pm$37 & 0.60$\pm$0.06 & 16.3$\pm$1.5 \\
 & CO(4$-$3) & 192.039 & 1.3$\times$1.0 & 1.4010$\pm$0.0011 &  & 427$\pm$26 & 0.73$\pm$0.05 & 4.9$\pm$0.3 \\
 & CO(5$-$4) & 239.988 & 0.9$\times$0.7 & 1.4014$\pm$0.0023 &  & 441$\pm$197 & 0.44$\pm$0.15 & 1.9$\pm$0.7 \\
 & [\CI](1$-$0) & 205.016 & 1.3$\times$1.0 & 1.4006$\pm$0.0016 &  & 401$\pm$75 & 0.39$\pm$0.05 & 2.3$\pm$0.3 \\
 & [\CI](2$-$1) & 337.142 & 0.8$\times$0.6 & 1.4006$\pm$0.0008 &  & 439$\pm$73 & 0.44$\pm$0.06 & 1.0$\pm$0.1 \\
31880 & CO(1$-$0) & 48.030 & 0.7$\times$0.5 & 1.4005$\pm$0.0074 & 1.3999$\pm$0.0004 & 725$\pm$163 & 0.31$\pm$0.08 & 33.8$\pm$9.0 \\
 & CO(2$-$1) & 96.083 & 1.5$\times$1.0 & 1.3994$\pm$0.0038 &  & 496$\pm$95 & 0.82$\pm$0.11 & 22.0$\pm$2.9 \\
 & CO(4$-$3) & 192.135 & 1.3$\times$1.0 & 1.3998$\pm$0.0007 &  & 495$\pm$18 & 1.50$\pm$0.05 & 10.1$\pm$0.3 \\
 & CO(5$-$4) & 240.138 & 0.9$\times$0.7 & 1.4001$\pm$0.0020 &  & 531$\pm$62 & 1.64$\pm$0.16 & 7.0$\pm$0.7 \\
 & CO(7$-$6) & 336.166 & 1.1$\times$0.9 & 1.4003$\pm$0.0007 &  & 580$\pm$36 & 1.47$\pm$0.08 & 3.2$\pm$0.2 \\
 & [\CI](1$-$0) & 205.084 & 1.3$\times$1.0 & 1.3998$\pm$0.0012 &  & 527$\pm$66 & 0.63$\pm$0.06 & 3.7$\pm$0.3 \\
 & [\CI](2$-$1) & 337.282 & 1.1$\times$0.9 & 1.3996$\pm$0.0008 &  & 503$\pm$39 & 0.89$\pm$0.07 & 1.9$\pm$0.1 \\
5365 & CO(2$-$1) & 97.329 & 1.4$\times$1.0 & 1.3687$\pm$0.0070 & 1.3698$\pm$0.0006 & -- & 0.25$\pm$0.08 & 6.5$\pm$2.0 \\
 & CO(4$-$3) & 194.551 & 0.9$\times$0.7 & 1.3700$\pm$0.0012 &  & 410$\pm$27 & 0.78$\pm$0.07 & 5.0$\pm$0.4 \\
 & CO(5$-$4) & 243.240 & 0.9$\times$0.7 & 1.3695$\pm$0.0015 &  & 463$\pm$79 & 1.28$\pm$0.18 & 5.3$\pm$0.7 \\
 & CO(7$-$6) & 340.420 & 1.1$\times$0.9 & 1.3703$\pm$0.0014 &  & 389$\pm$100 & 0.70$\pm$0.05 & 1.5$\pm$0.1 \\
 & [\CI](1$-$0) & 207.671 & 0.9$\times$0.7 & 1.3699$\pm$0.0017 &  & 352$\pm$79 & 0.44$\pm$0.07 & 2.5$\pm$0.4 \\
 & [\CI](2$-$1) & 341.567 & 1.1$\times$0.9 & 1.3695$\pm$0.0013 &  & 379$\pm$68 & 0.89$\pm$0.05 & 1.9$\pm$0.1 \\
51650 & CO(2$-$1) & 98.409 & 1.5$\times$1.0 & 1.3427$\pm$0.0031 & 1.3436$\pm$0.0003 & 139$\pm$17 & 0.61$\pm$0.06 & 15.3$\pm$1.6 \\
 & CO(4$-$3) & 196.751 & 0.9$\times$0.7 & 1.3435$\pm$0.0007 &  & 120$\pm$3 & 1.31$\pm$0.03 & 8.2$\pm$0.2 \\
 & CO(5$-$4) & 245.896 & 0.8$\times$0.7 & 1.3439$\pm$0.0014 &  & 109$\pm$8 & 1.60$\pm$0.09 & 6.4$\pm$0.4 \\
 & CO(7$-$6) & 344.255 & 1.1$\times$0.9 & 1.3439$\pm$0.0005 &  & 106$\pm$4 & 1.09$\pm$0.03 & 2.2$\pm$0.0 \\
 & [\CI](1$-$0) & 210.029 & 0.9$\times$0.7 & 1.3433$\pm$0.0012 &  & 111$\pm$9 & 0.62$\pm$0.04 & 3.4$\pm$0.2 \\
 & [\CI](2$-$1) & 345.400 & 1.1$\times$0.9 & 1.3432$\pm$0.0006 &  & 102$\pm$5 & 0.88$\pm$0.03 & 1.8$\pm$0.0 \\
20538 & CO(2$-$1) & 99.243 & 4.8$\times$3.2 & 1.3230$\pm$0.0024 & 1.3231$\pm$0.0006 & 218$\pm$23 & 0.36$\pm$0.04 & 8.8$\pm$0.9 \\
 & CO(5$-$4) & 248.002 & 0.9$\times$0.8 & 1.3240$\pm$0.0019 &  & 197$\pm$67 & 1.13$\pm$0.13 & 4.4$\pm$0.5 \\
 & CO(7$-$6) & 347.307 & 1.1$\times$0.9 & 1.3233$\pm$0.0009 &  & 203$\pm$16 & 0.56$\pm$0.05 & 1.1$\pm$0.1 \\
 & [\CI](1$-$0) & 211.901 & 1.3$\times$0.9 & 1.3226$\pm$0.0013 &  & 271$\pm$54 & 0.34$\pm$0.04 & 1.8$\pm$0.2 \\
 & [\CI](2$-$1) & 348.419 & 1.1$\times$0.9 & 1.3229$\pm$0.0011 &  & 168$\pm$38 & 0.40$\pm$0.05 & 0.8$\pm$0.1 \\
21820 & CO(2$-$1) & 96.915 & 1.4$\times$1.0 & 1.3788$\pm$0.0042 & 1.3788$\pm$0.0005 & 370$\pm$89 & 0.60$\pm$0.10 & 15.6$\pm$2.6 \\
 & CO(4$-$3) & 193.847 & 1.3$\times$1.0 & 1.3786$\pm$0.0008 &  & 379$\pm$13 & 1.20$\pm$0.05 & 7.8$\pm$0.3 \\
 & CO(5$-$4) & 242.207 & 0.9$\times$0.7 & 1.3796$\pm$0.0016 &  & 379$\pm$53 & 1.48$\pm$0.17 & 6.2$\pm$0.7 \\
 & CO(7$-$6) & 339.118 & 1.1$\times$0.9 & 1.3794$\pm$0.0011 &  & 401$\pm$85 & 0.67$\pm$0.05 & 1.4$\pm$0.1 \\
 & [\CI](1$-$0) & 206.929 & 1.3$\times$1.0 & 1.3784$\pm$0.0012 &  & 351$\pm$42 & 0.73$\pm$0.05 & 4.2$\pm$0.3 \\
 & [\CI](2$-$1) & 340.274 & 1.1$\times$0.9 & 1.3785$\pm$0.0010 &  & 397$\pm$33 & 1.10$\pm$0.05 & 2.3$\pm$0.1 \\
13854 & CO(2$-$1) & 101.578 & 1.5$\times$1.3 & 1.2696$\pm$0.0040 & 1.2696$\pm$0.0003 & 279$\pm$49 & 0.68$\pm$0.08 & 15.3$\pm$1.7 \\
 & CO(4$-$3) & 203.166 & 1.3$\times$1.0 & 1.2695$\pm$0.0009 &  & 339$\pm$14 & 1.52$\pm$0.07 & 8.5$\pm$0.4 \\
 & CO(5$-$4) & 253.913 & 0.9$\times$0.7 & 1.2699$\pm$0.0017 &  & 313$\pm$57 & 1.44$\pm$0.13 & 5.1$\pm$0.5 \\
 & CO(7$-$6) & 355.462 & 0.7$\times$0.6 & 1.2700$\pm$0.0006 &  & 308$\pm$15 & 1.14$\pm$0.07 & 2.1$\pm$0.1 \\
 & [\CI](1$-$0) & 216.820 & 1.8$\times$1.3 & 1.2699$\pm$0.0012 &  & 308$\pm$25 & 0.70$\pm$0.08 & 3.4$\pm$0.4 \\
 & [\CI](2$-$1) & 356.648 & 0.7$\times$0.6 & 1.2693$\pm$0.0005 &  & 325$\pm$15 & 1.22$\pm$0.07 & 2.2$\pm$0.1 \\
\hline
51936 & CO(2$-$1) & 95.955 & 1.5$\times$1.0 & 1.4026$\pm$0.0043 & 1.4030$\pm$0.0004 & 251$\pm$60 & 0.73$\pm$0.08 & 19.9$\pm$2.2 \\
 & CO(4$-$3) & 191.887 & 1.3$\times$1.0 & 1.4029$\pm$0.0009 &  & 271$\pm$10 & 1.36$\pm$0.04 & 9.2$\pm$0.3 \\
 & CO(5$-$4) & 239.868 & 0.9$\times$0.7 & 1.4028$\pm$0.0018 &  & 279$\pm$26 & 1.49$\pm$0.14 & 6.4$\pm$0.6 \\
 & CO(7$-$6) & 335.718 & 1.1$\times$0.9 & 1.4035$\pm$0.0009 &  & 240$\pm$19 & 0.79$\pm$0.05 & 1.7$\pm$0.1 \\
 & [\CI](1$-$0) & 204.828 & 1.3$\times$1.0 & 1.4028$\pm$0.0012 &  & 308$\pm$29 & 0.67$\pm$0.05 & 4.0$\pm$0.3 \\
 & [\CI](2$-$1) & 336.847 & 1.1$\times$0.9 & 1.4027$\pm$0.0008 &  & 253$\pm$18 & 0.71$\pm$0.05 & 1.6$\pm$0.1 \\
41210 & CO(1$-$0) & 49.802 & 0.4$\times$0.3 & -- & 1.3144$\pm$0.0004 & -- & 0.30$\pm$0.10 (< 0.31) & < 30.1 \\
 & CO(2$-$1) & 99.604 & 1.5$\times$1.3 & 1.3146$\pm$0.0038 &  & 143$\pm$17 & 0.79$\pm$0.08 & 18.8$\pm$1.9 \\
 & CO(5$-$4) & 248.998 & 0.8$\times$0.8 & 1.3147$\pm$0.0011 &  & 173$\pm$13 & 1.51$\pm$0.09 & 5.8$\pm$0.3 \\
 & CO(7$-$6) & 348.582 & 1.1$\times$0.9 & 1.3148$\pm$0.0007 &  & 179$\pm$11 & 0.83$\pm$0.08 & 1.6$\pm$0.2 \\
 & [\CI](1$-$0) & 212.688 & 1.3$\times$0.9 & 1.3140$\pm$0.0008 &  & 186$\pm$9 & 0.65$\pm$0.03 & 3.4$\pm$0.2 \\
 & [\CI](2$-$1) & 349.744 & 1.1$\times$0.9 & 1.3141$\pm$0.0008 &  & 134$\pm$12 & 0.75$\pm$0.08 & 1.5$\pm$0.2 \\
51670 & CO(1$-$0) & 44.061 & 0.7$\times$0.5 & -- & 1.6164$\pm$0.0005 & -- & 0.11$\pm$0.05 (< 0.15) & < 21.5 \\
 & CO(2$-$1) & 88.128 & 1.5$\times$1.3 & 1.6160$\pm$0.0056 &  & 231$\pm$57 & 0.49$\pm$0.08 & 17.1$\pm$2.7 \\
 & CO(4$-$3) & 176.235 & 1.4$\times$1.0 & 1.6163$\pm$0.0009 &  & 238$\pm$8 & 0.94$\pm$0.03 & 8.3$\pm$0.3 \\
 & CO(5$-$4) & 220.227 & 0.9$\times$0.8 & 1.6171$\pm$0.0020 &  & 290$\pm$43 & 1.20$\pm$0.11 & 6.8$\pm$0.6 \\
 & CO(7$-$6) & 308.365 & 1.3$\times$0.9 & 1.6167$\pm$0.0011 &  & 221$\pm$33 & 0.59$\pm$0.05 & 1.7$\pm$0.1 \\
 & [\CI](1$-$0) & 188.113 & 1.4$\times$1.0 & 1.6163$\pm$0.0014 &  & 222$\pm$17 & 0.45$\pm$0.03 & 3.5$\pm$0.2 \\
 & [\CI](2$-$1) & 309.346 & 1.3$\times$0.9 & 1.6163$\pm$0.0010 &  & 241$\pm$23 & 0.67$\pm$0.05 & 1.9$\pm$0.2 \\
7395 & CO(2$-$1) & 102.372 & 4.6$\times$2.9 & 1.2520$\pm$0.0015 & 1.2523$\pm$0.0004 & 466$\pm$25 & 1.01$\pm$0.06 & 22.0$\pm$1.3 \\
 & CO(4$-$3) & 204.708 & 1.3$\times$1.0 & 1.2524$\pm$0.0010 &  & 439$\pm$24 & 1.59$\pm$0.11 & 8.7$\pm$0.6 \\
 & CO(5$-$4) & 255.794 & 0.9$\times$0.7 & 1.2532$\pm$0.0018 &  & 360$\pm$79 & 1.15$\pm$0.17 & 4.0$\pm$0.6 \\
 & CO(7$-$6) & 358.192 & 0.7$\times$0.6 & 1.2527$\pm$0.0007 &  & 244$\pm$23 & 0.44$\pm$0.06  & 0.8$\pm$0.1 \\
 & [\CI](1$-$0) & 218.583 & 1.6$\times$1.3 & 1.2516$\pm$0.0012 &  & 435$\pm$43 & 0.69$\pm$0.07 & 3.3$\pm$0.4 \\
 & [\CI](2$-$1) & 359.356 & 0.7$\times$0.6 & 1.2522$\pm$0.0006 &  & 398$\pm$38 & 0.67$\pm$0.07 & 1.2$\pm$0.1 \\
51330 & CO(1$-$0) & 43.796 & 0.4$\times$0.2 & -- & 1.6323$\pm$0.0004 & -- & -0.16$\pm$0.11 (< 0.32) & < 45.6 \\
 & CO(2$-$1) & 87.565 & 1.5$\times$1.3 & 1.6328$\pm$0.0051 &  & 478$\pm$108 & 0.64$\pm$0.10 & 22.8$\pm$3.5 \\
 & CO(4$-$3) & 175.178 & 1.4$\times$1.0 & 1.6321$\pm$0.0008 &  & 449$\pm$16 & 1.42$\pm$0.05 & 12.8$\pm$0.4 \\
 & CO(7$-$6) & 306.479 & 1.4$\times$0.9 & 1.6328$\pm$0.0007 &  & 499$\pm$30 & 1.16$\pm$0.08 & 3.4$\pm$0.2 \\
 & [\CI](1$-$0) & 187.005 & 1.4$\times$1.0 & 1.6318$\pm$0.0013 &  & 389$\pm$172 & 0.52$\pm$0.04 & 4.1$\pm$0.3 \\
 & [\CI](2$-$1) & 307.501 & 1.4$\times$0.9 & 1.6320$\pm$0.0007 &  & 382$\pm$24 & 1.01$\pm$0.07 & 2.9$\pm$0.2 \\
21060 & CO(2$-$1) & 101.013 & 1.5$\times$1.3 & 1.2823$\pm$0.0054 & 1.2818$\pm$0.0004 & 222$\pm$68 & 0.33$\pm$0.08 & 7.6$\pm$1.7 \\
 & CO(5$-$4) & 252.533 & 0.8$\times$0.7 & 1.2823$\pm$0.0012 &  & 229$\pm$21 & 1.41$\pm$0.12 & 5.1$\pm$0.4 \\
 & CO(7$-$6) & 353.562 & 0.7$\times$0.6 & 1.2822$\pm$0.0005 &  & 235$\pm$13 & 1.18$\pm$0.06 & 2.2$\pm$0.1 \\
 & [\CI](1$-$0) & 215.746 & 1.8$\times$1.3 & 1.2812$\pm$0.0016 &  & -- & 0.31$\pm$0.07 & 1.5$\pm$0.4 \\
 & [\CI](2$-$1) & 354.741 & 0.7$\times$0.6 & 1.2815$\pm$0.0008 &  & 209$\pm$21 & 0.51$\pm$0.05 & 1.0$\pm$0.1 \\
42925 & CO(1$-$0) & 44.289 & 0.7$\times$0.5 & -- & 1.6029$\pm$0.0003 & -- & 0.14$\pm$0.08 (< 0.24) & < 32.9 \\
 & CO(2$-$1) & 88.592 & 1.5$\times$1.3 & 1.6023$\pm$0.0051 &  & 489$\pm$118 & 0.66$\pm$0.11 & 22.9$\pm$3.8 \\
 & CO(4$-$3) & 177.150 & 1.4$\times$1.0 & 1.6028$\pm$0.0007 &  & 519$\pm$21 & 1.23$\pm$0.05 & 10.7$\pm$0.4 \\
 & CO(5$-$4) & 221.488 & 0.9$\times$0.8 & 1.6024$\pm$0.0021 &  & 480$\pm$116 & 1.25$\pm$0.15 & 7.0$\pm$0.8 \\
 & CO(7$-$6) & 309.964 & 1.1$\times$0.9 & 1.6032$\pm$0.0005 &  & 575$\pm$30 & 1.47$\pm$0.07 & 4.2$\pm$0.2 \\
 & [\CI](1$-$0) & 189.089 & 1.4$\times$1.0 & 1.6028$\pm$0.0011 &  & 615$\pm$109 & 0.58$\pm$0.06 & 4.4$\pm$0.4 \\
 & [\CI](2$-$1) & 310.962 & 1.1$\times$0.9 & 1.6027$\pm$0.0006 &  & 494$\pm$30 & 1.04$\pm$0.07 & 2.9$\pm$0.2 \\
14219 & CO(2$-$1) & 98.233 & 4.6$\times$3.2 & 1.3469$\pm$0.0021 & 1.3474$\pm$0.0005 & 297$\pm$26 & 0.48$\pm$0.04 & 12.1$\pm$0.9 \\
 & CO(4$-$3) & 196.432 & 0.8$\times$0.7 & 1.3473$\pm$0.0011 &  & 262$\pm$21 & 1.03$\pm$0.06 & 6.5$\pm$0.4 \\
 & CO(5$-$4) & 245.540 & 0.8$\times$0.7 & 1.3473$\pm$0.0027 &  & 218$\pm$49 & 0.94$\pm$0.17 & 3.8$\pm$0.7 \\
 & CO(7$-$6) & 343.697 & 1.1$\times$0.9 & 1.3477$\pm$0.0008 &  & 239$\pm$29 & 0.59$\pm$0.05 & 1.2$\pm$0.1 \\
 & [\CI](1$-$0) & 209.662 & 0.8$\times$0.7 & 1.3474$\pm$0.0022 &  & 240$\pm$61 & 0.41$\pm$0.03 & 2.2$\pm$0.4 \\
 & [\CI](2$-$1) & 344.797 & 1.1$\times$0.9 & 1.3473$\pm$0.0008 &  & 165$\pm$21 & 0.58$\pm$0.05 & 1.2$\pm$0.1 \\
2299 & CO(1$-$0) & 48.130 & 0.7$\times$0.5 & 1.3950$\pm$0.0195 & 1.3954$\pm$0.0003 & 161$\pm$59 & 0.47$\pm$0.13 & 50.0$\pm$13.9 \\
 & CO(2$-$1) & 96.224 & 1.5$\times$1.0 & 1.3959$\pm$0.0029 &  & 152$\pm$13 & 1.10$\pm$0.06 & 29.5$\pm$1.7 \\
 & CO(4$-$3) & 192.488 & 1.3$\times$1.0 & 1.3954$\pm$0.0005 &  & 143$\pm$2 & 2.72$\pm$0.03 & 18.2$\pm$0.2 \\
 & CO(5$-$4) & 240.549 & 0.9$\times$0.7 & 1.3960$\pm$0.0012 &  & 153$\pm$8 & 2.79$\pm$0.09 & 11.9$\pm$0.4 \\ 
 & CO(7$-$6) & 336.797 & 1.1$\times$0.9 & 1.3958$\pm$0.0007 &  & 134$\pm$6 & 1.93$\pm$0.04 & 4.2$\pm$0.1 \\
 & [\CI](1$-$0) & 205.486 & 1.3$\times$1.0 & 1.3951$\pm$0.0007 &  & 151$\pm$6 & 1.23$\pm$0.03 & 7.2$\pm$0.2 \\
 & [\CI](2$-$1) & 337.902 & 1.1$\times$0.9 & 1.3952$\pm$0.0007 &  & 144$\pm$7 & 1.84$\pm$0.04 & 4.0$\pm$0.1 \\  
\end{longtable}

\section{CO and [\CI] spectra}\label{app-sect:spectra}
Figure~\ref{app-fig:spectra} displays the continuum-subtracted CO and [\CI] spectra for the remaining 19 galaxies in our sample. Together with ID31880, whose spectra are shown in Fig.~\ref{fig:spec-31880} as an example, these sources comprise the full sample of 20 galaxies analyzed in this work.

The spectra in Fig.~\ref{app-fig:spectra} were extracted using the same procedure adopted for ID31880 (see Section~\ref{subsect:measurements}). For each galaxy, we performed the extraction in the $uv$-plane using a fixed emission size constrained by the full set of available observations for that source. The shaded regions indicate detected line emission and mark the velocity intervals over which the integrated signal-to-noise ratio is maximized. For detected transitions, the red curves show double-Gaussian fits where these models robustly describe the line profiles, and single-Gaussian fits otherwise. Each panel is labeled with the source ID, spectral binning, and corresponding CO or [\CI] transition. Together, these spectra provide a visual overview of line detections, line profiles, line widths, and non-detections across the sample, and complement the measurements reported in Table~\ref{table:measurements}.

   \begin{figure*}[h!]
        \includegraphics[width=0.145\hsize]{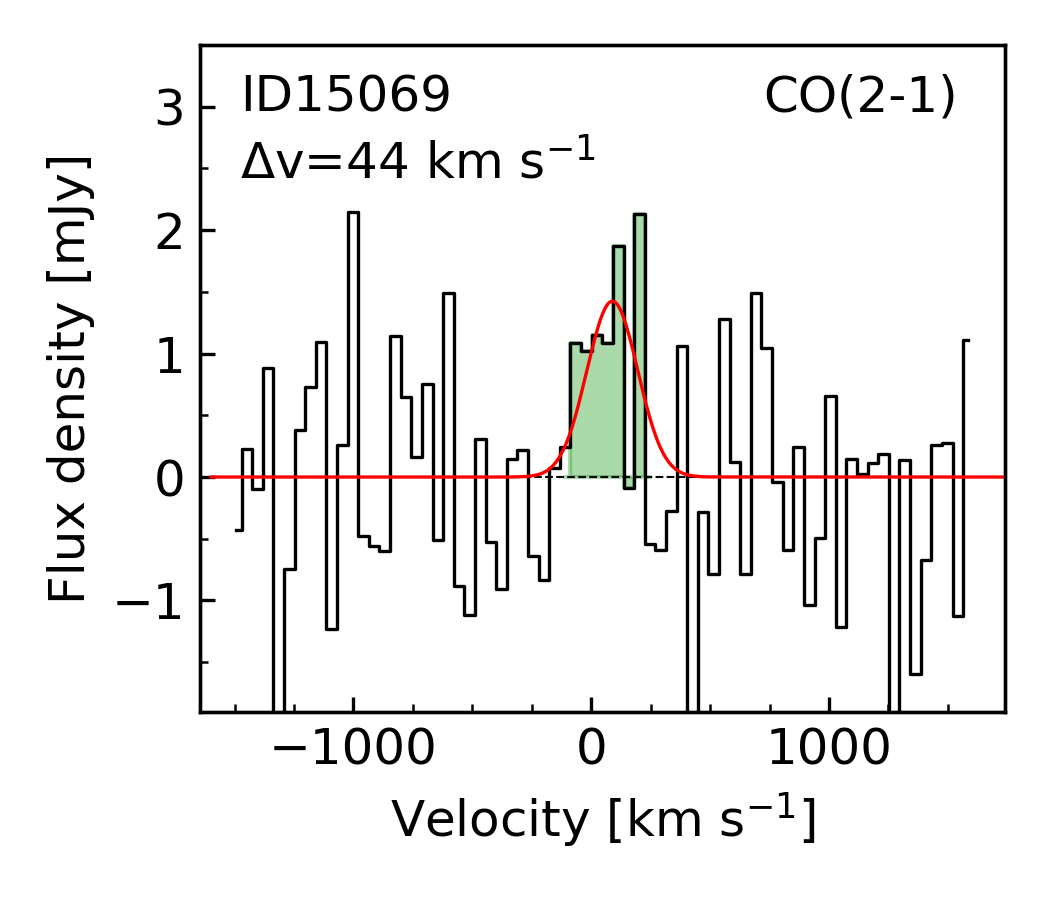}
        \hspace{-8pt}
        \includegraphics[width=0.145\hsize]{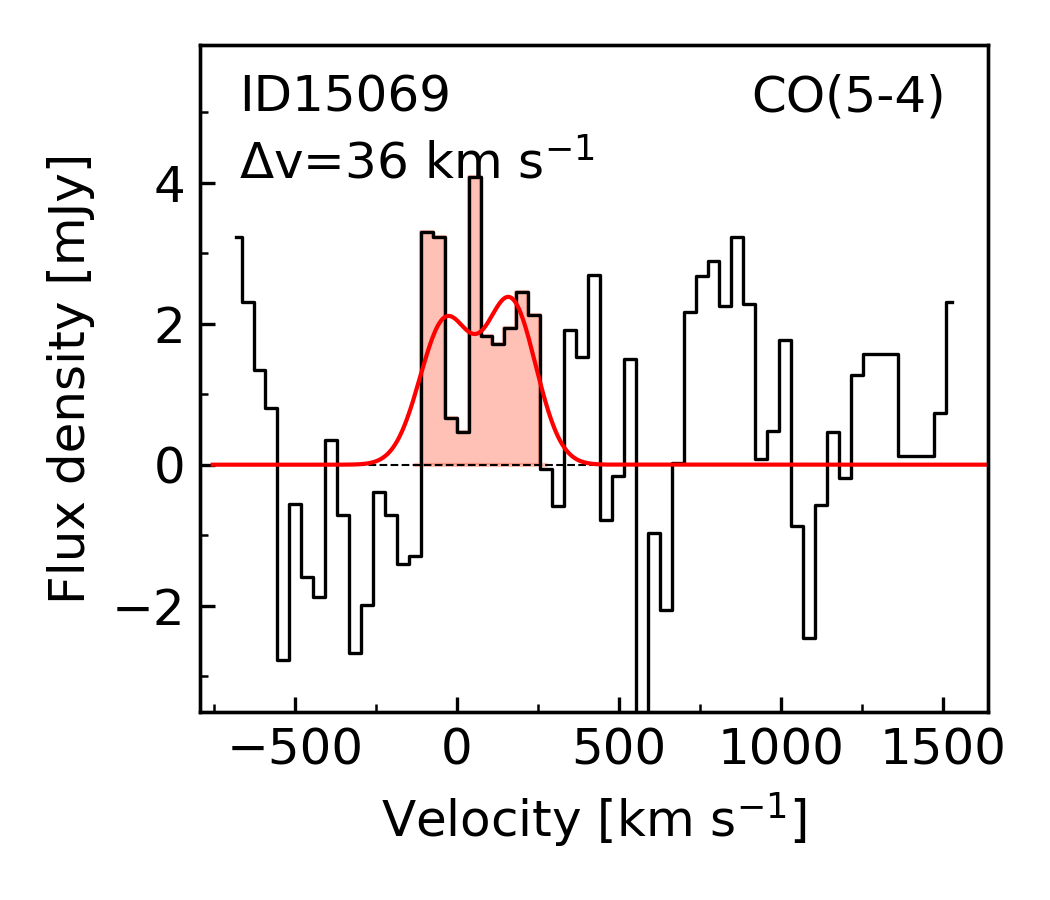}
        \hspace{-8pt}
        \includegraphics[width=0.145\hsize]{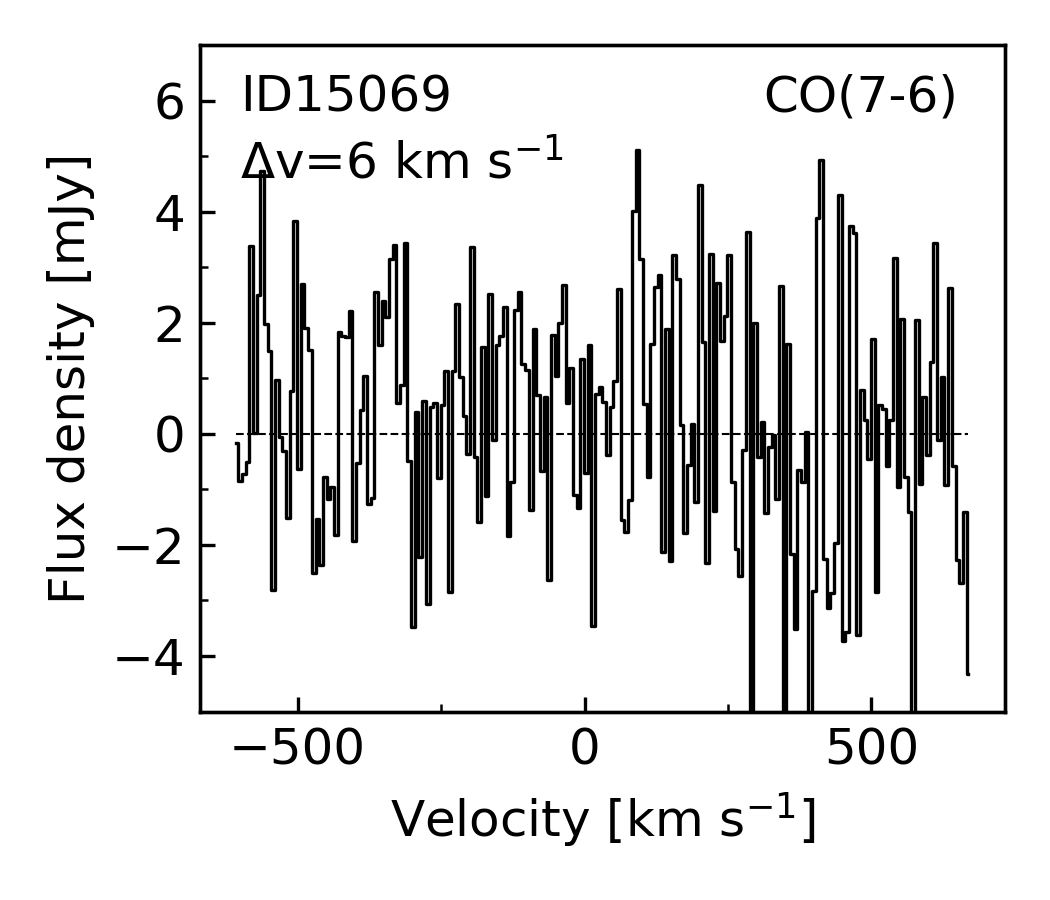}
        \hspace{-8pt}
        \includegraphics[width=0.145\hsize]{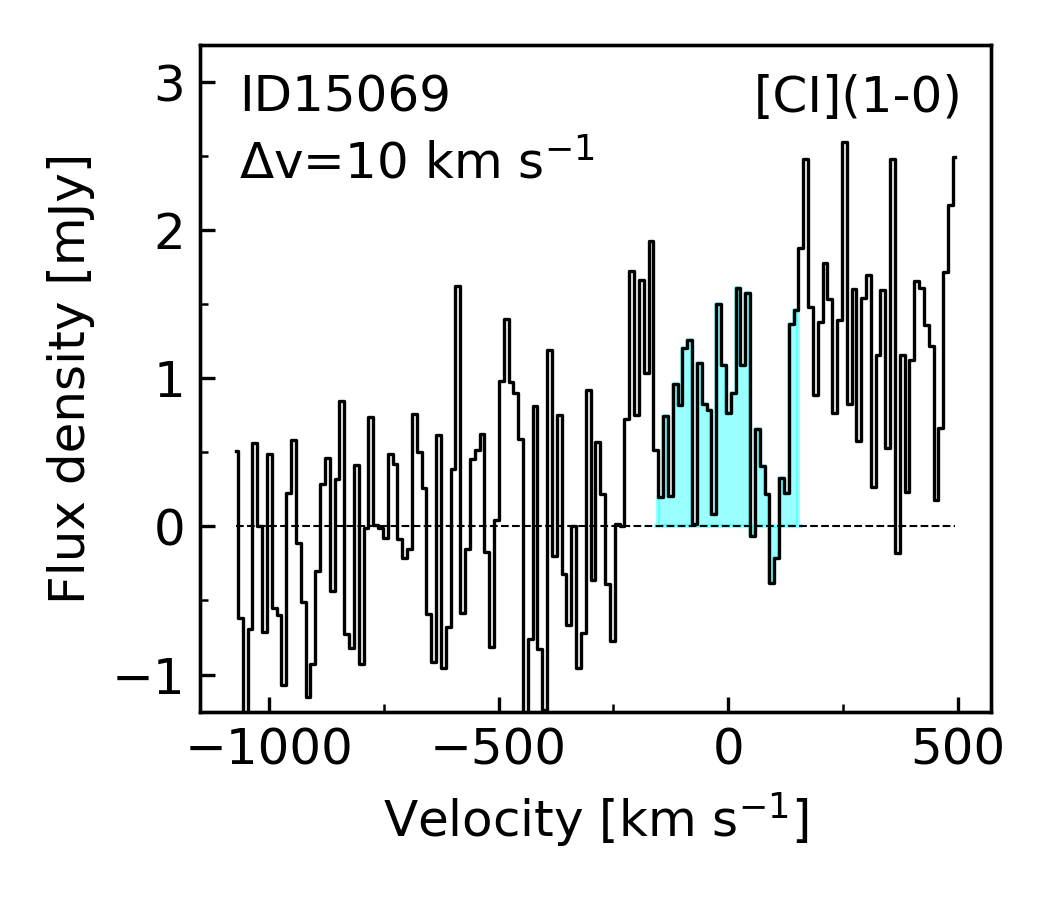}
        \hspace{-8pt}
        \includegraphics[width=0.145\hsize]{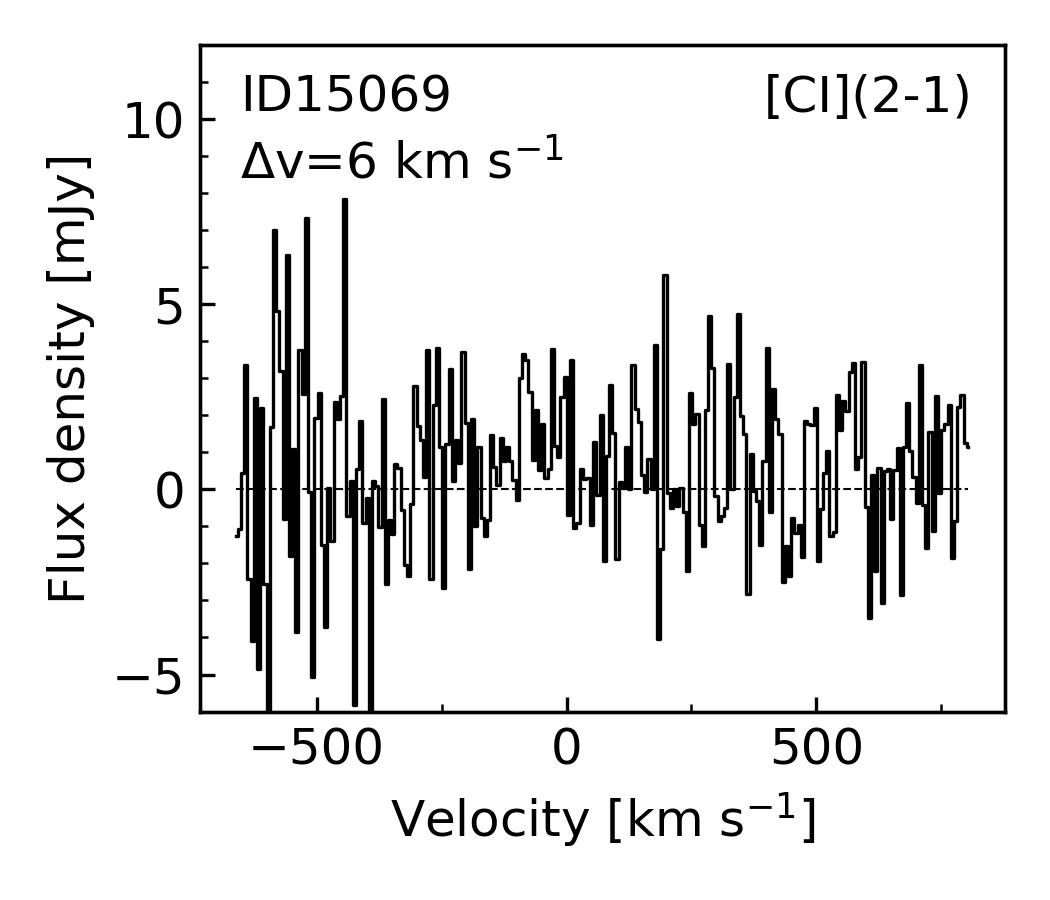}\\
        \vspace{-5pt}
        \includegraphics[width=0.145\hsize]{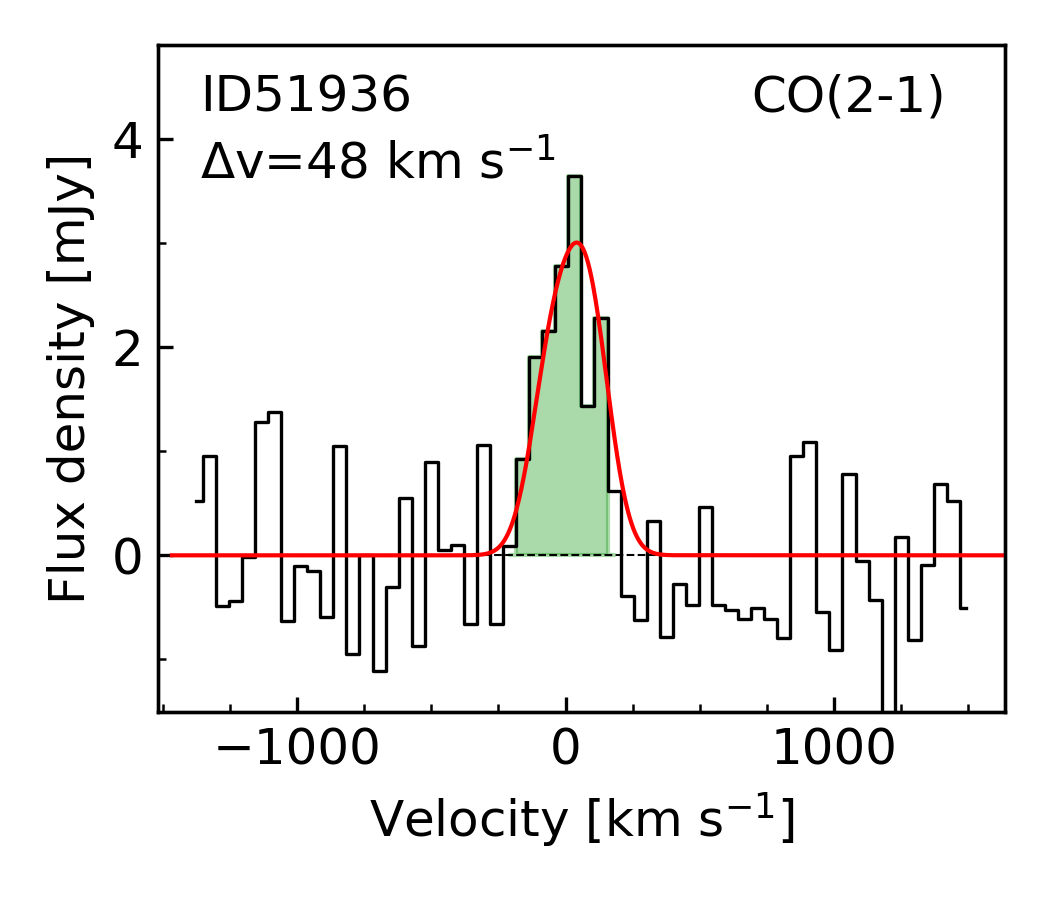} 
        \hspace{-8pt}
        \includegraphics[width=0.145\hsize]{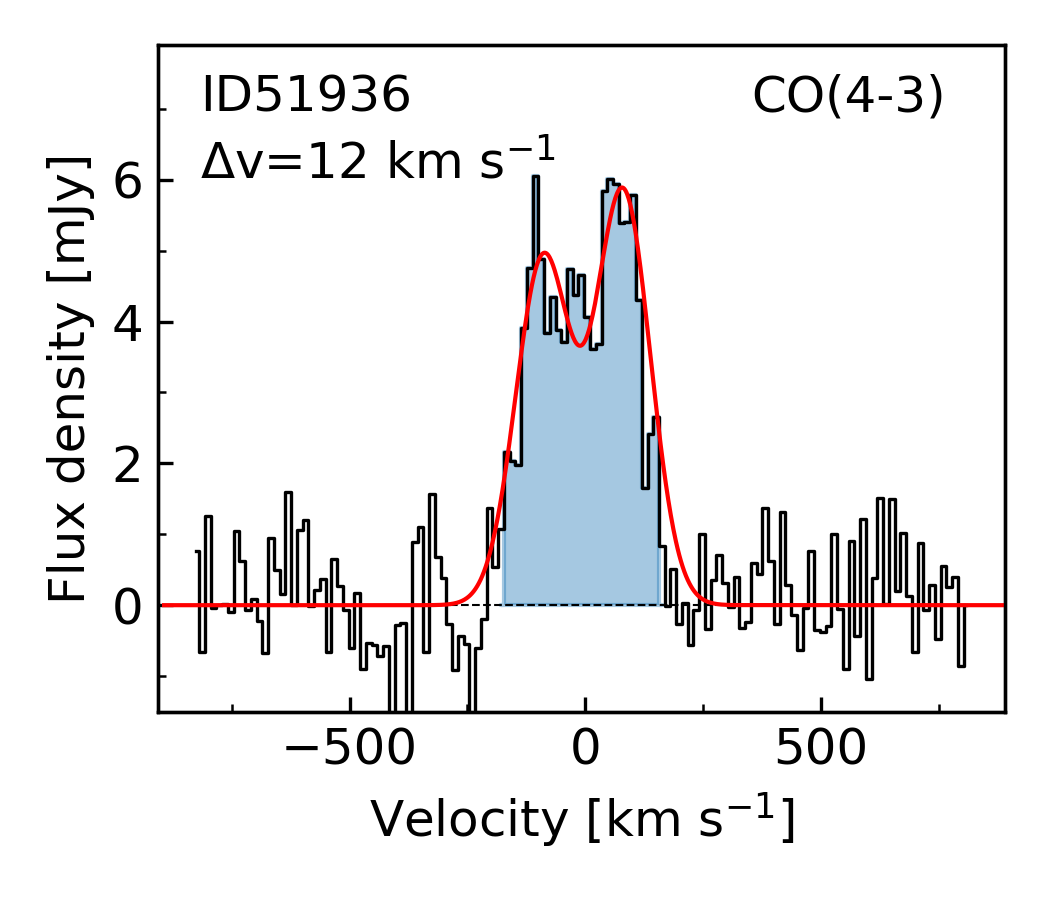} 
        \hspace{-8pt}
        \includegraphics[width=0.145\hsize]{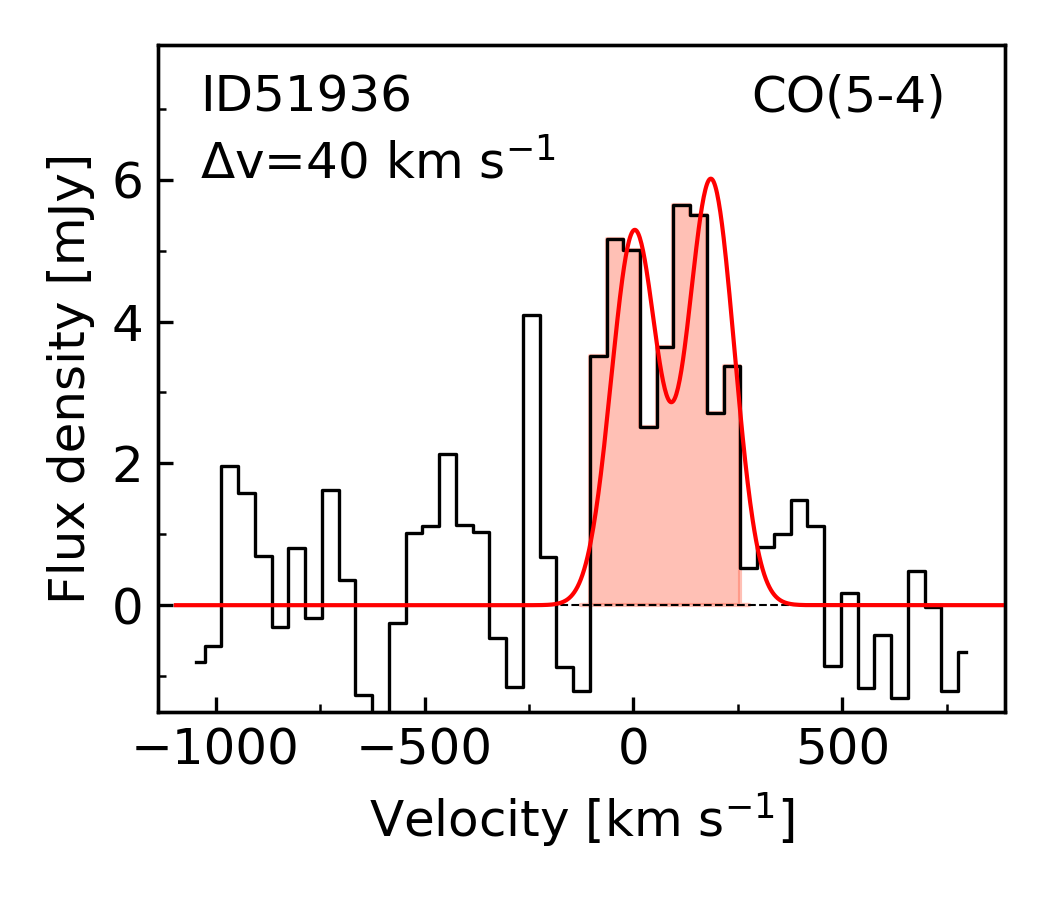} 
        \hspace{-8pt}
        \includegraphics[width=0.145\hsize]{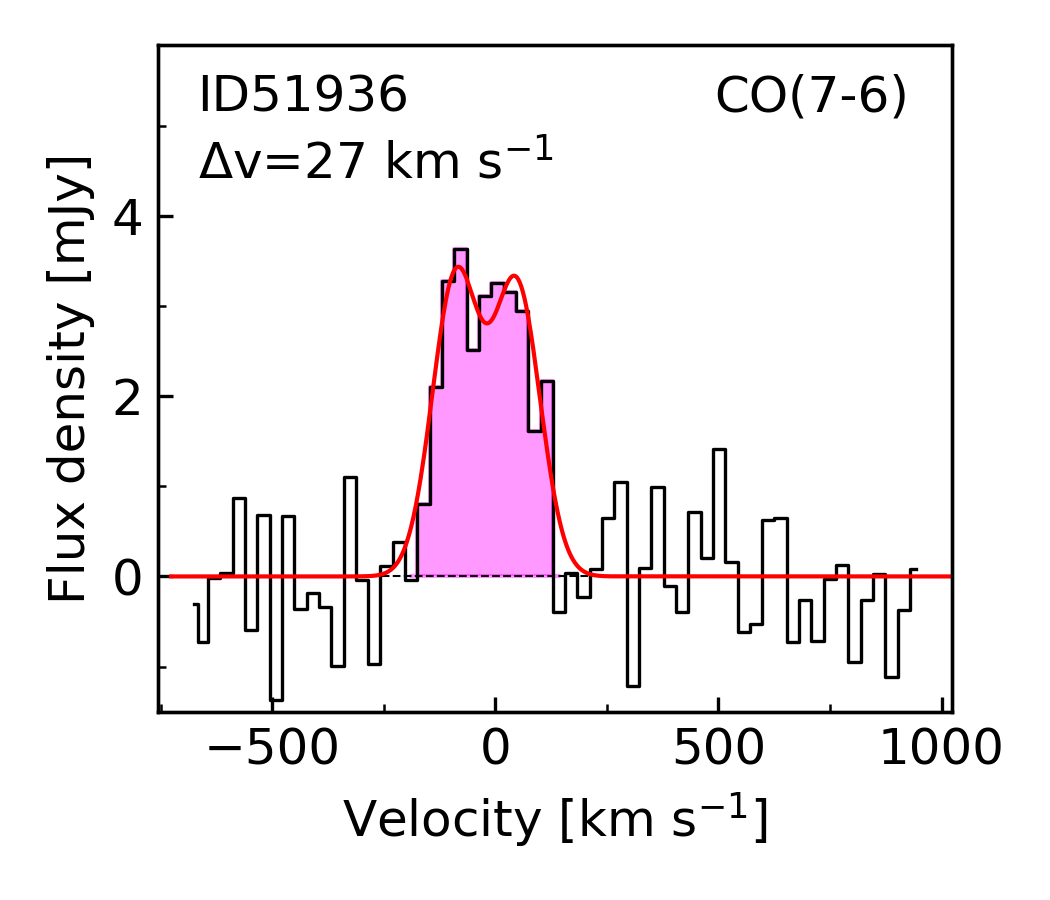}
        \hspace{-8pt}
        \includegraphics[width=0.145\hsize]{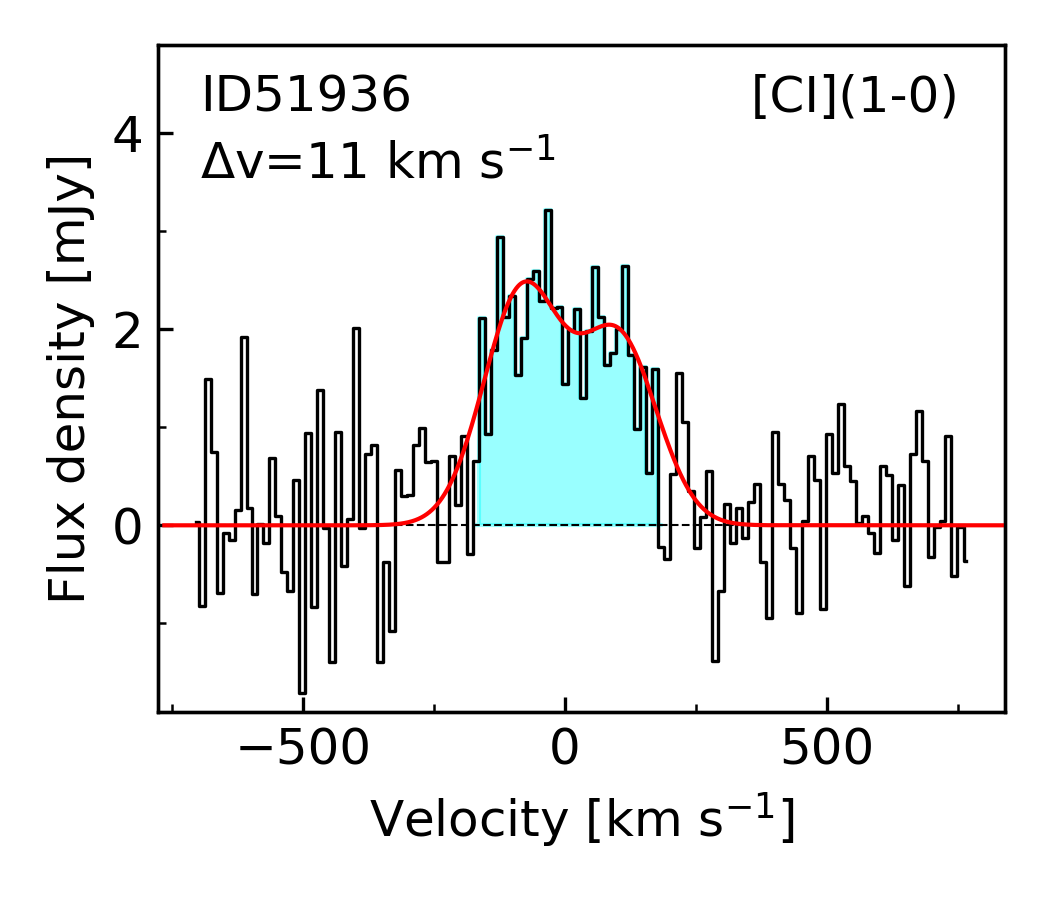} 
        \hspace{-8pt}
        \includegraphics[width=0.145\hsize]{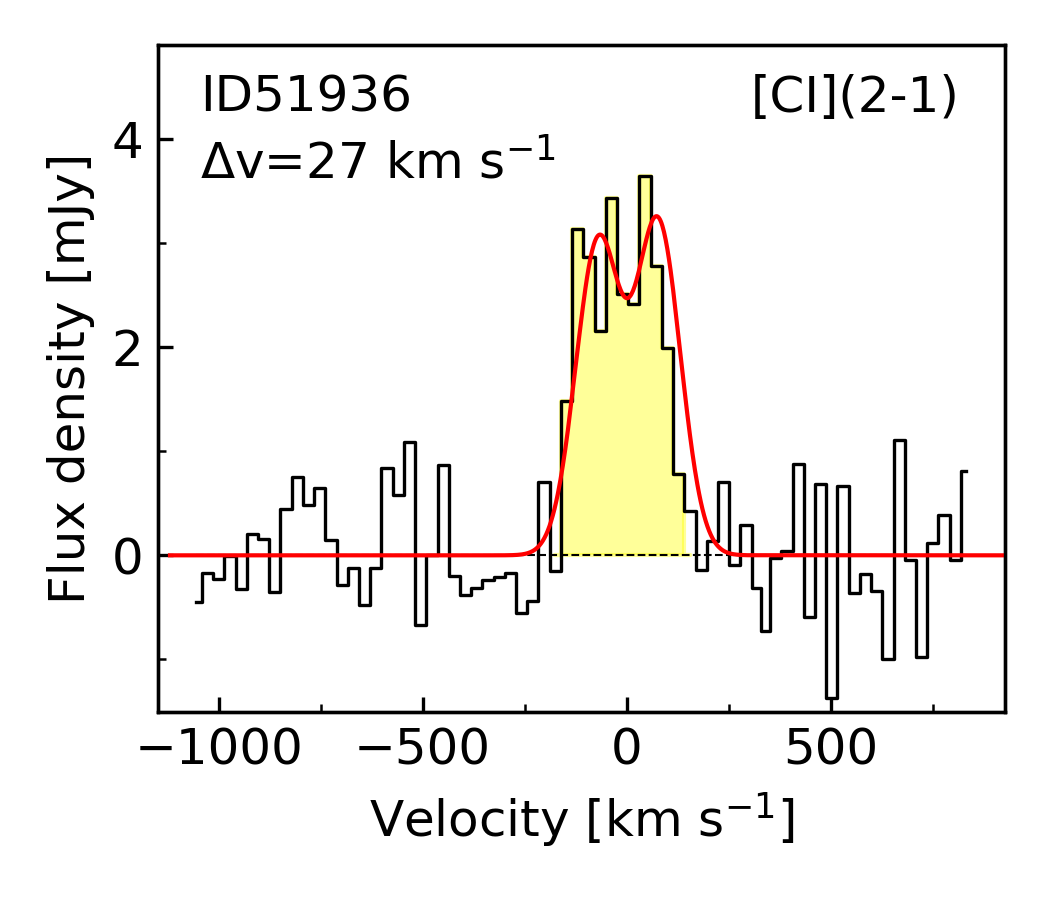} \\
        \vspace{-5pt}
        \includegraphics[width=0.145\hsize]{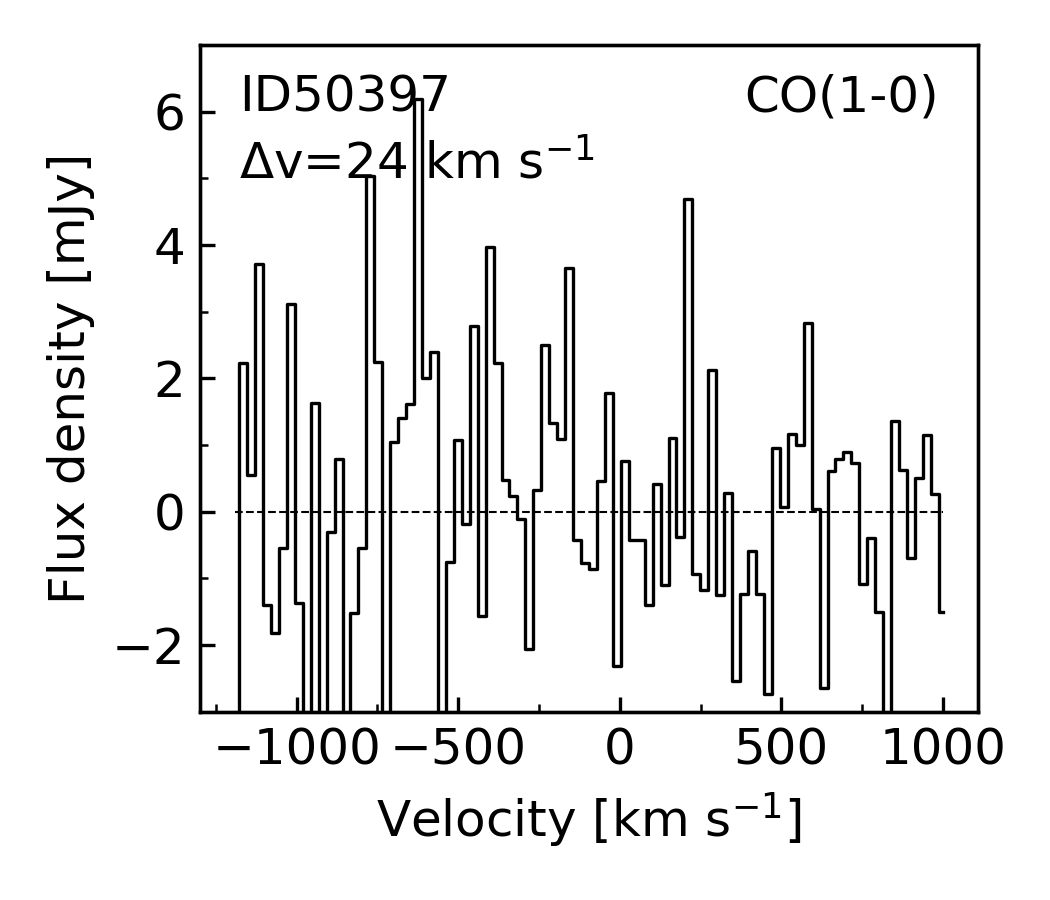}
        \hspace{-8pt}
        \includegraphics[width=0.145\hsize]{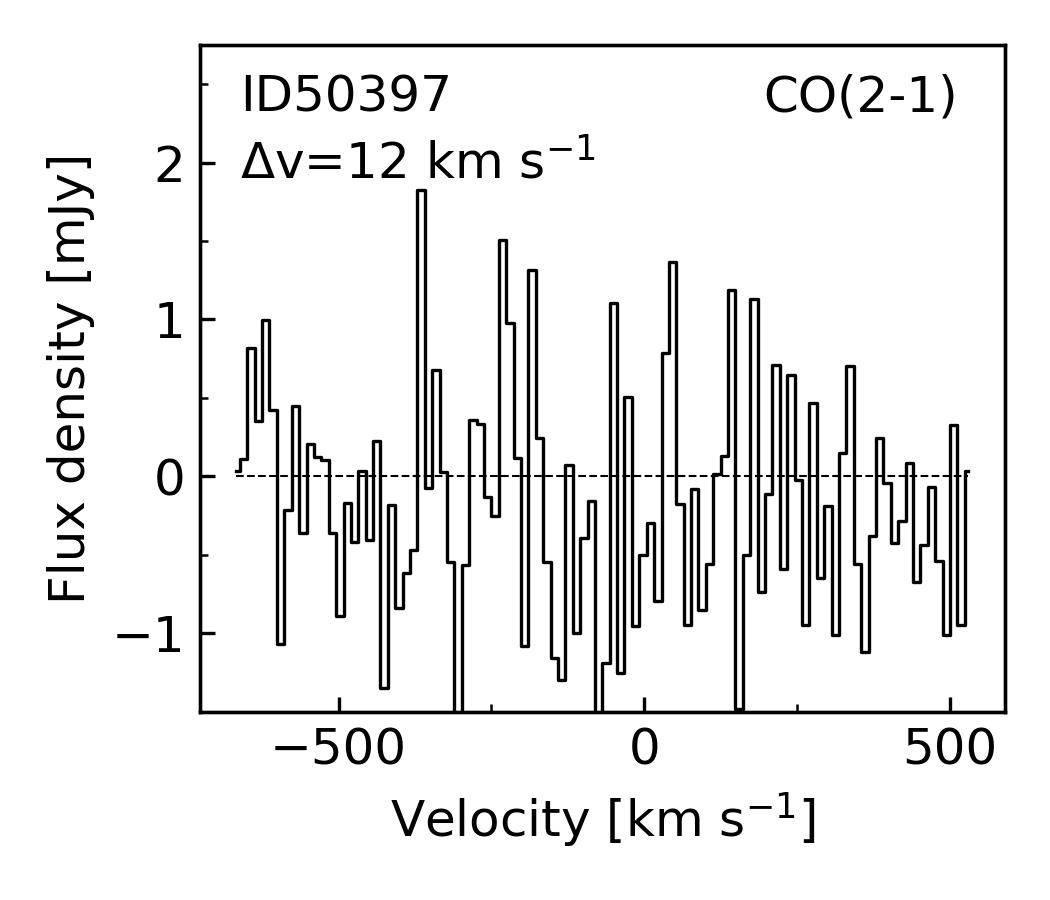}
        \hspace{-8pt}
        \includegraphics[width=0.145\hsize]{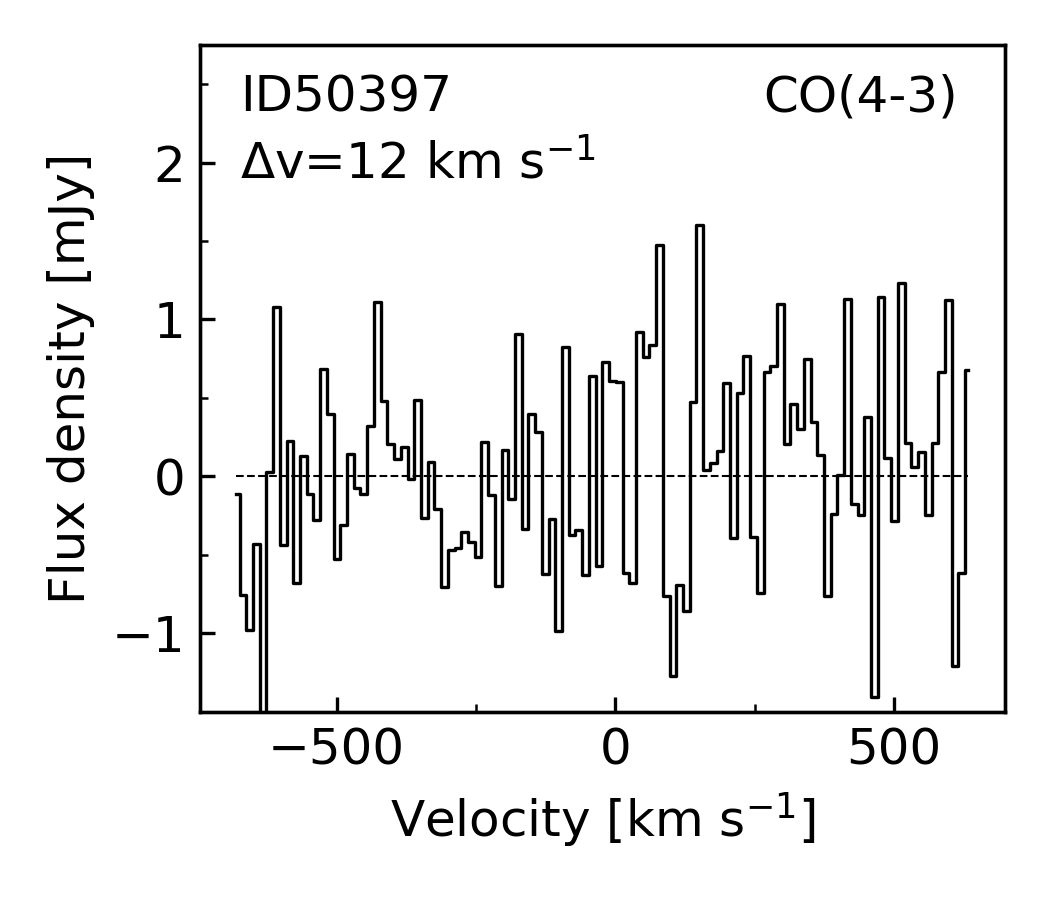} 
        \hspace{-8pt}
        \includegraphics[width=0.145\hsize]{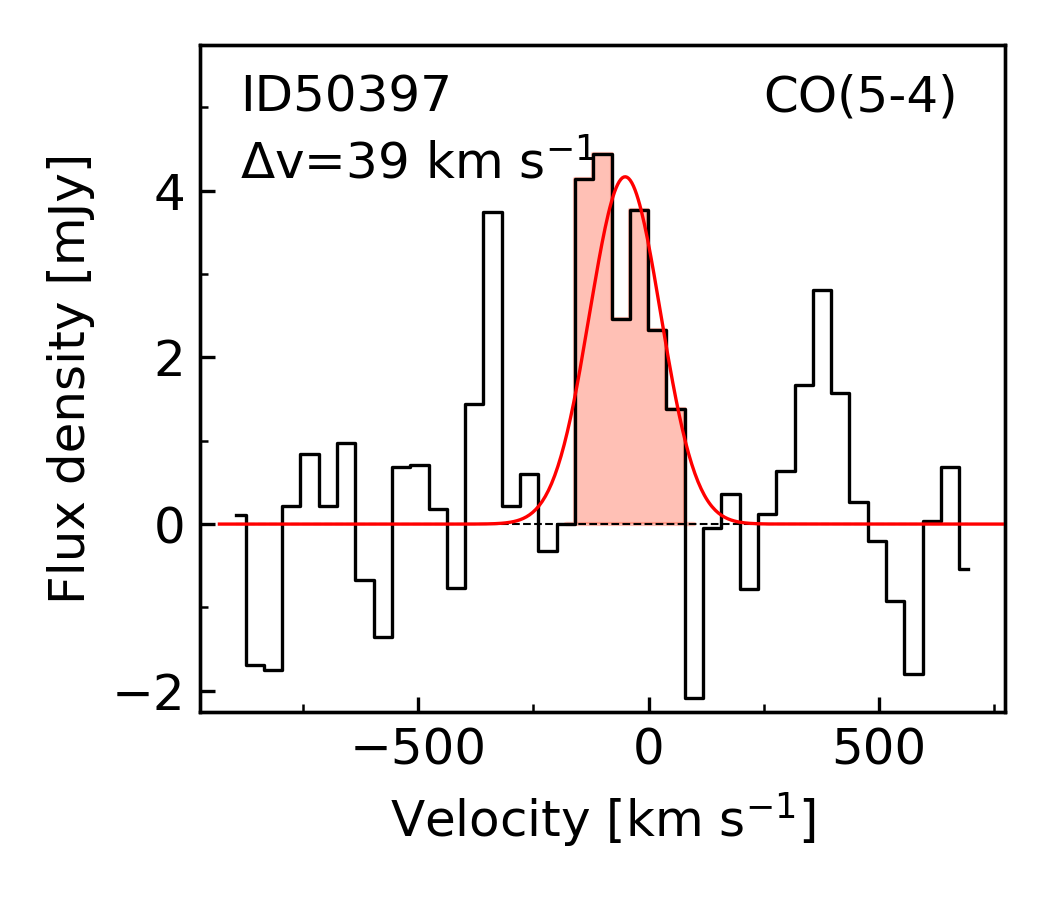}
        \hspace{-8pt}
        \includegraphics[width=0.145\hsize]{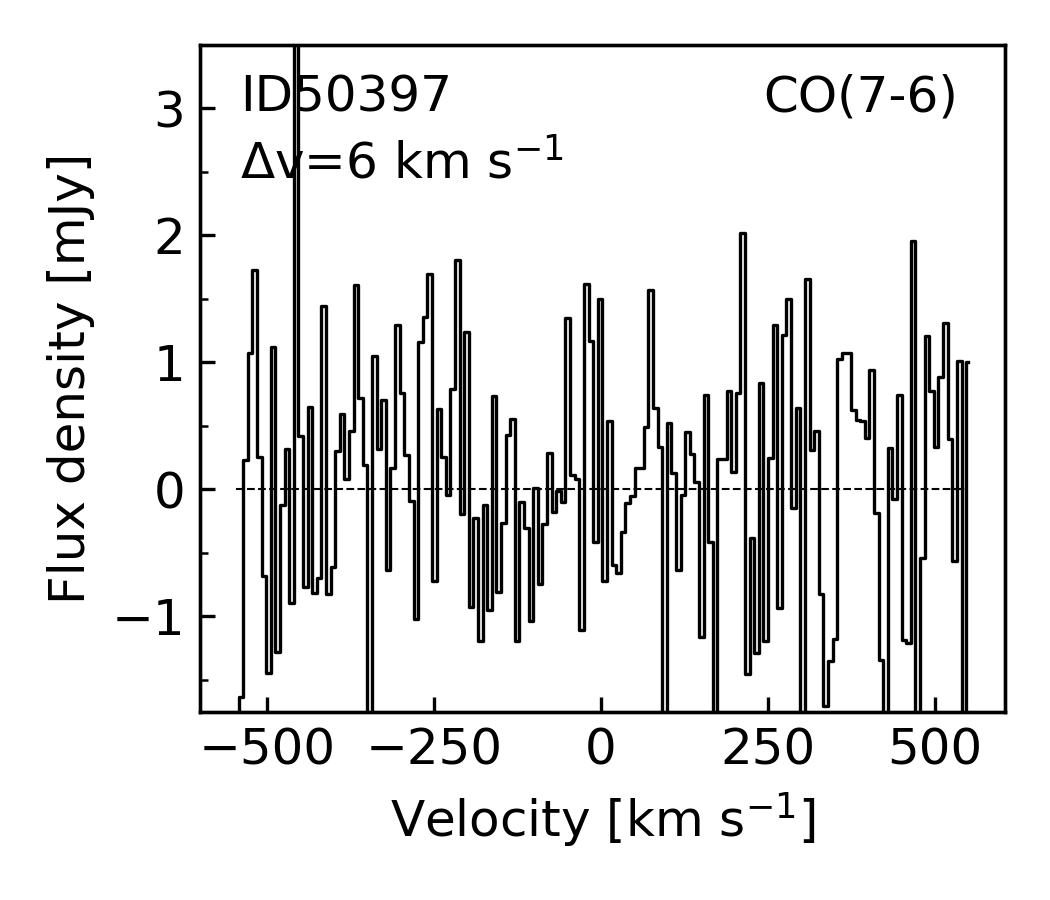}
        \hspace{-8pt}
        \includegraphics[width=0.145\hsize]{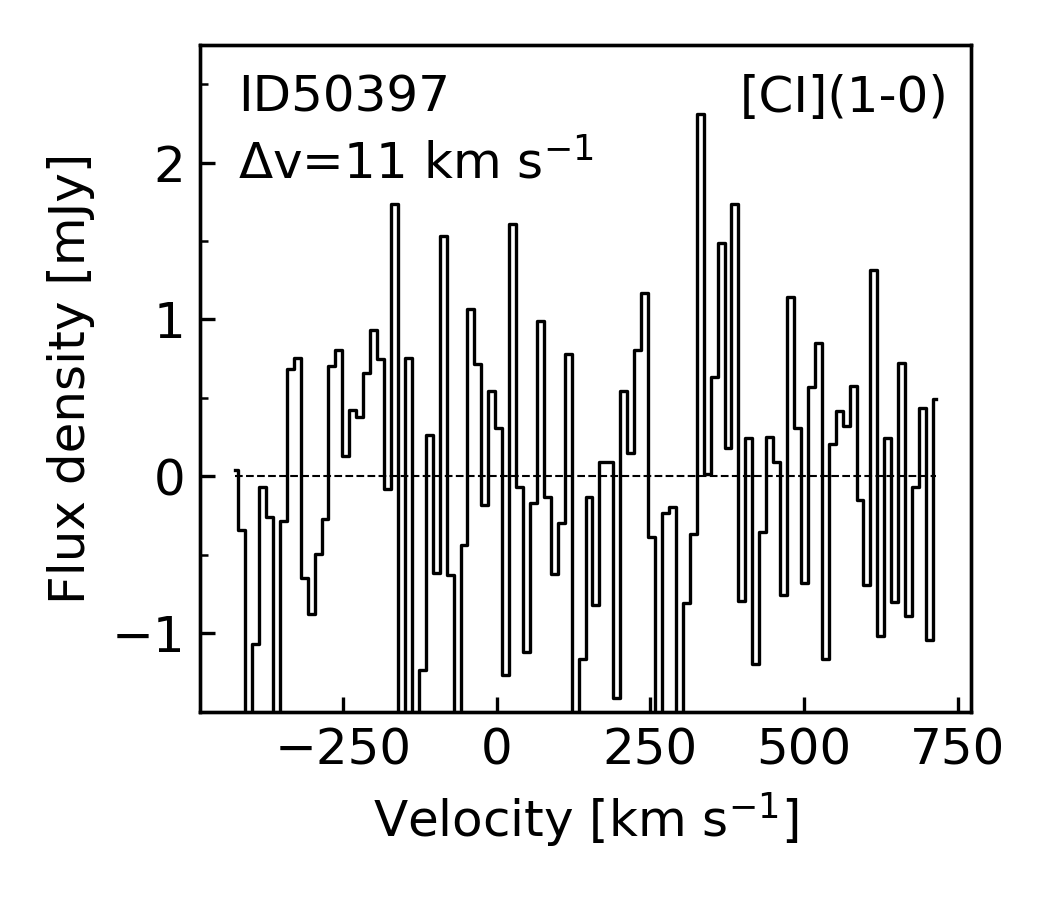} 
        \hspace{-8pt}
        \includegraphics[width=0.145\hsize]{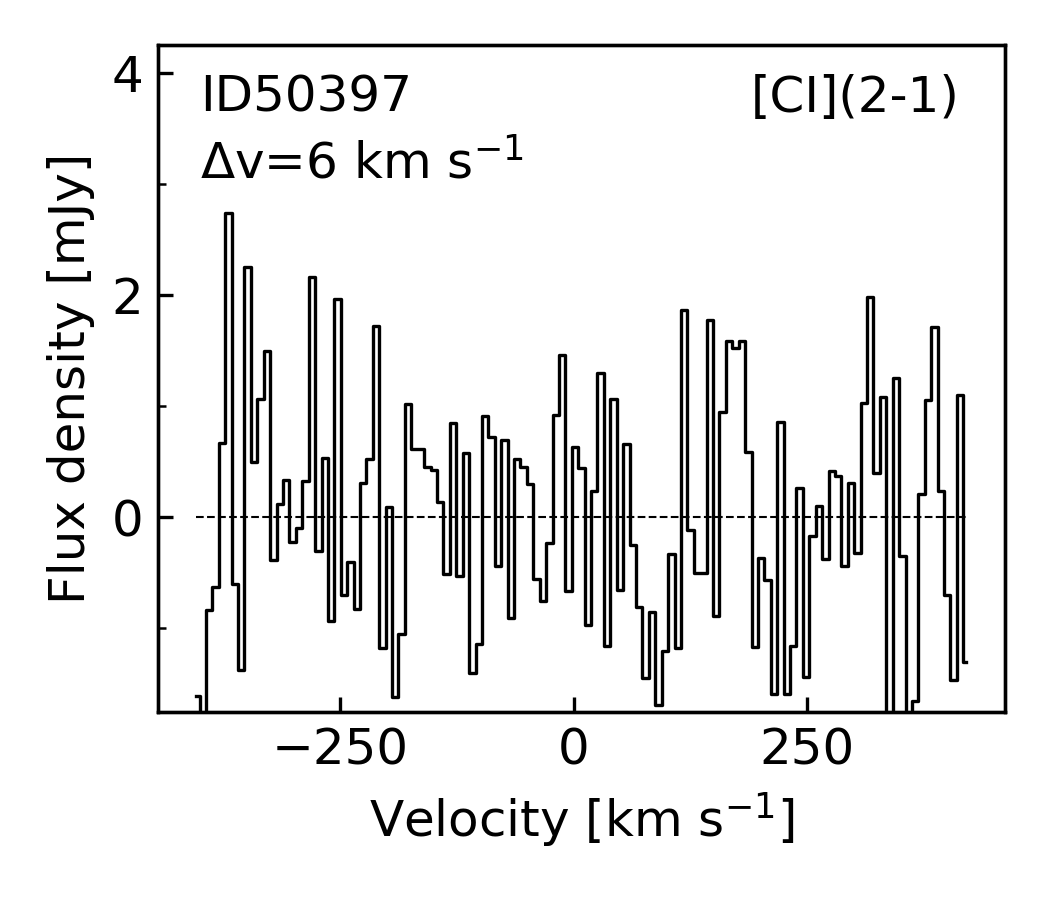} \\
        \vspace{-5pt}
        \includegraphics[width=0.145\hsize]{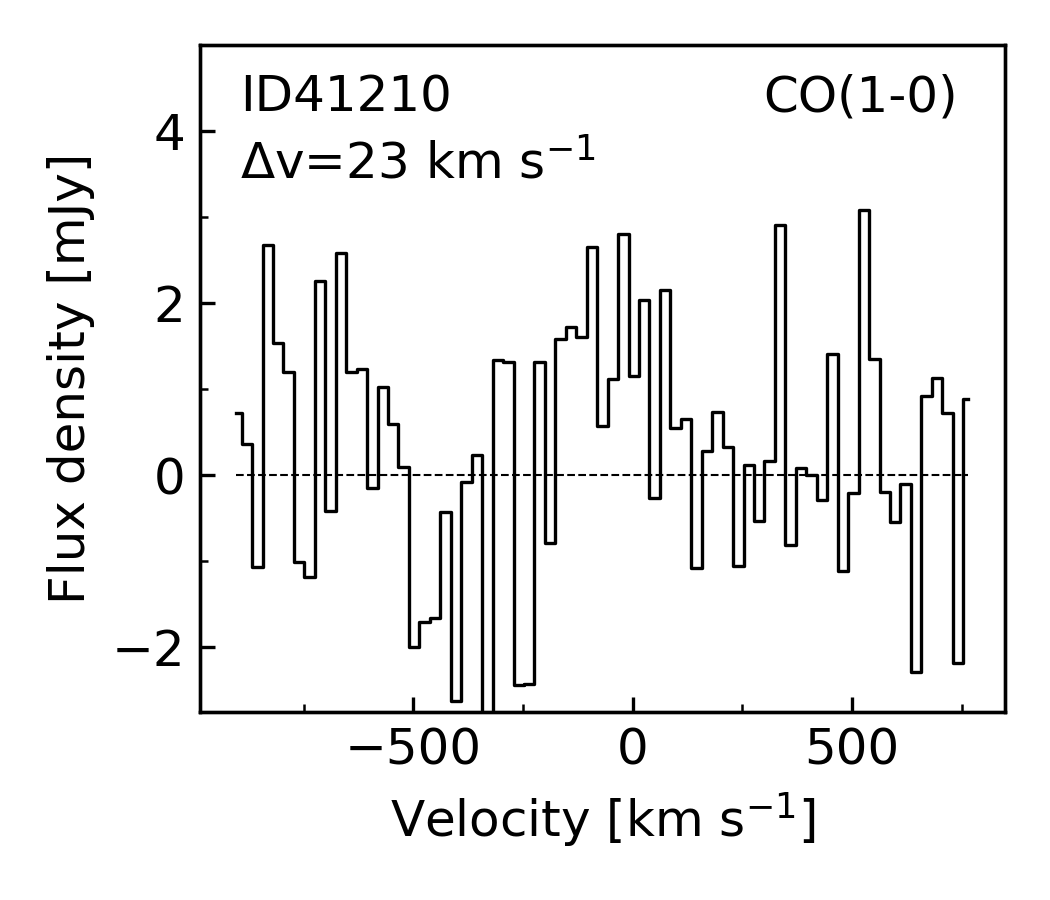}
        \hspace{-8pt}
        \includegraphics[width=0.145\hsize]{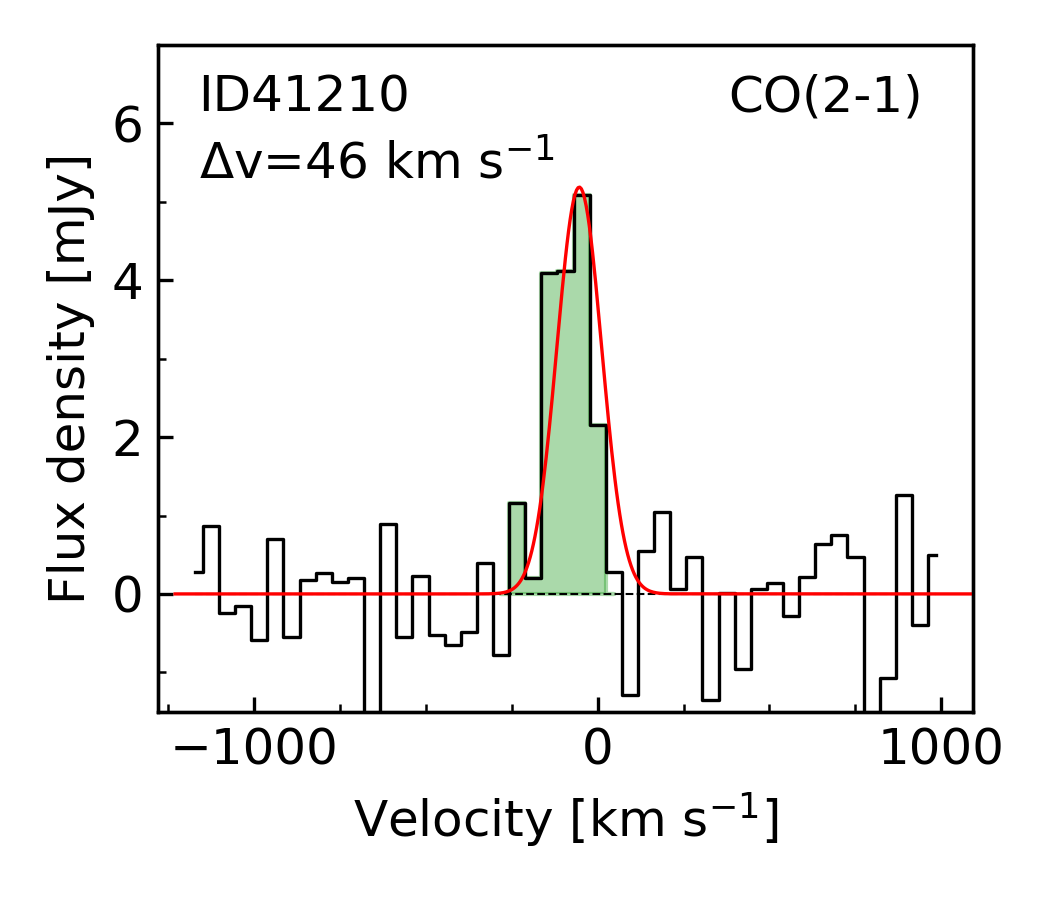}
        \hspace{-8pt}
        \includegraphics[width=0.145\hsize]{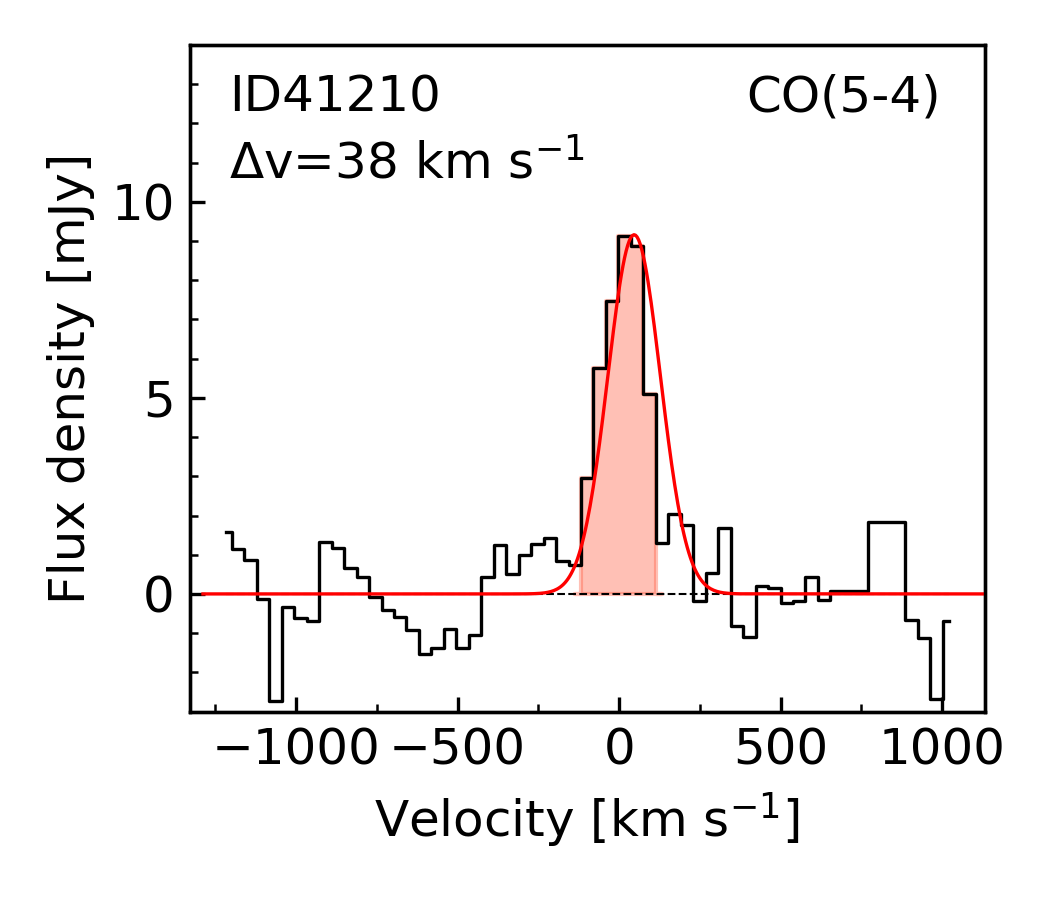}
        \hspace{-8pt}
        \includegraphics[width=0.145\hsize]{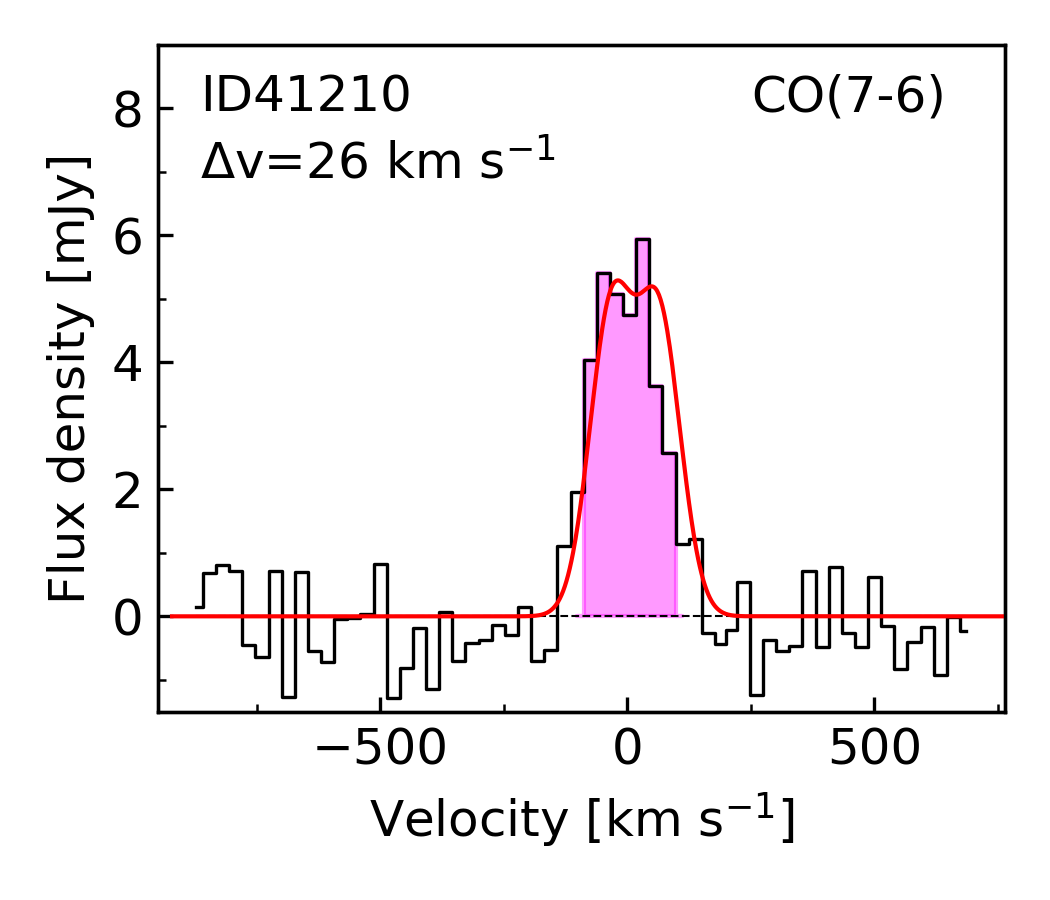}
        \hspace{-8pt}
        \includegraphics[width=0.145\hsize]{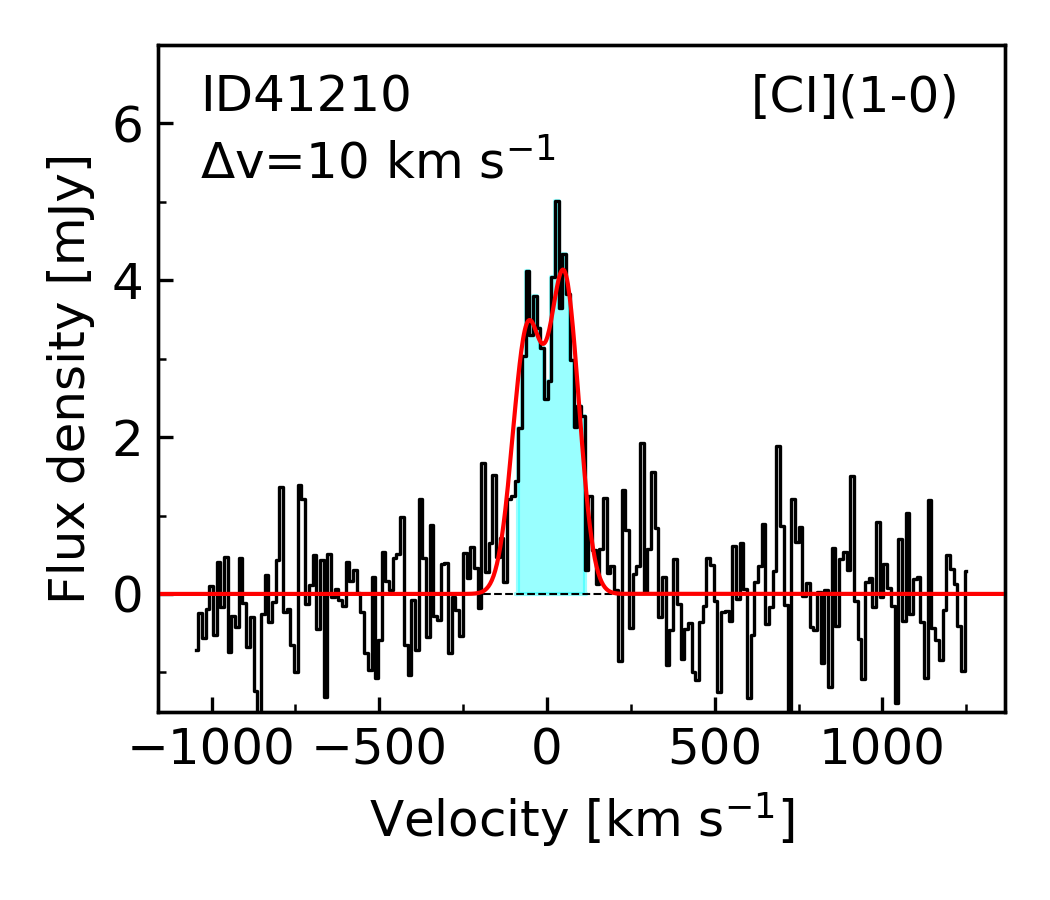}
        \hspace{-8pt}
        \includegraphics[width=0.145\hsize]{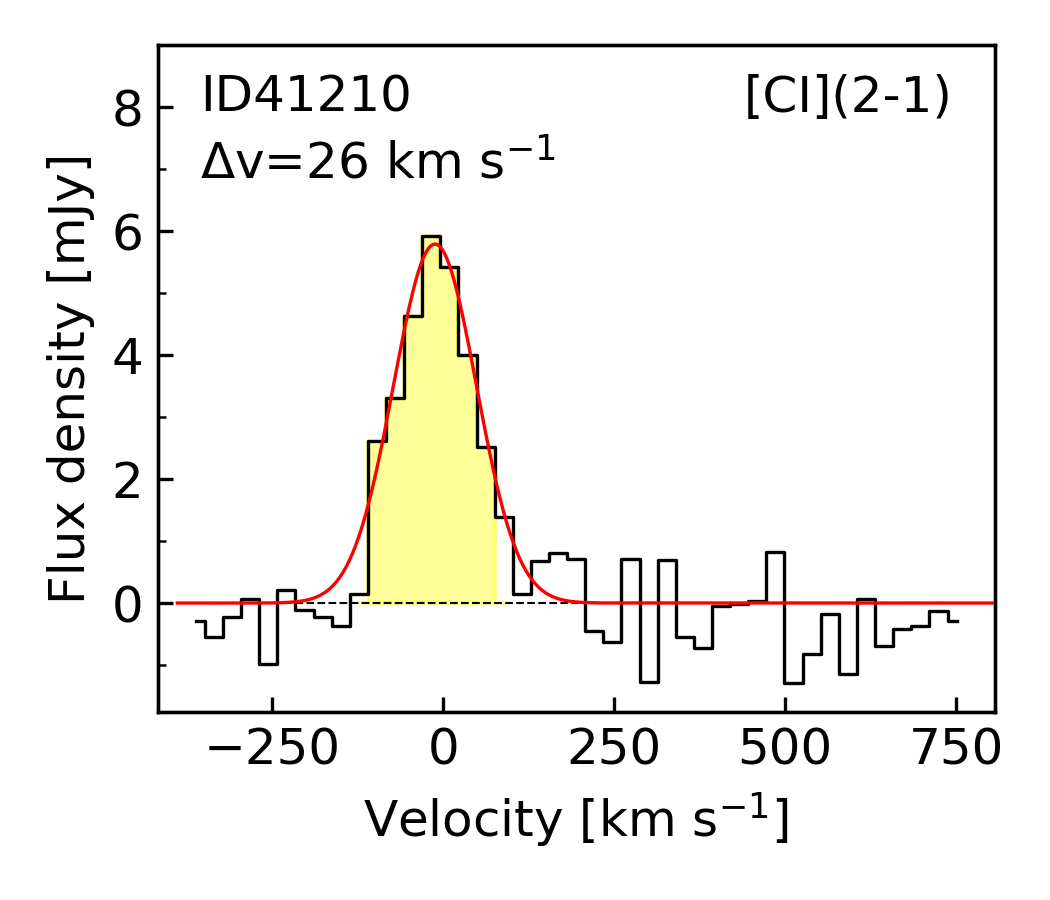} \\ 
        \vspace{-5pt}
   	\includegraphics[width=0.145\hsize]{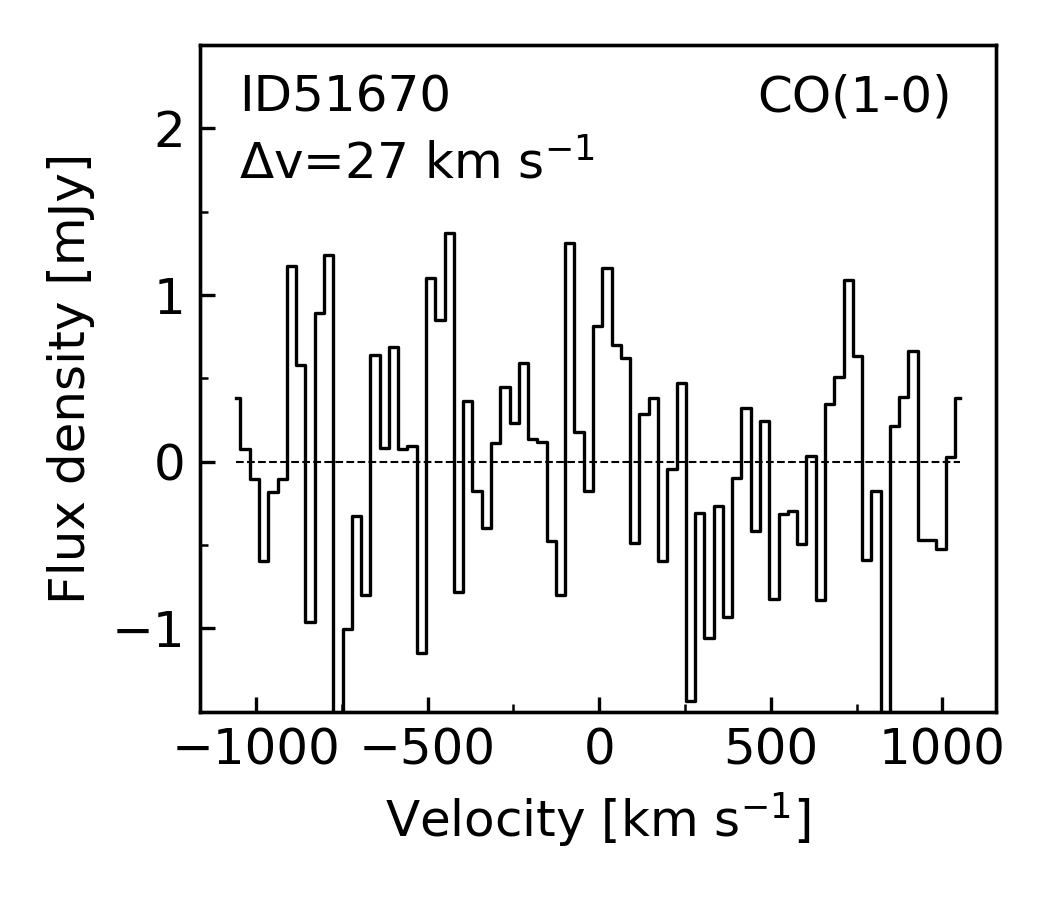}
        \hspace{-8pt}
        \includegraphics[width=0.145\hsize]{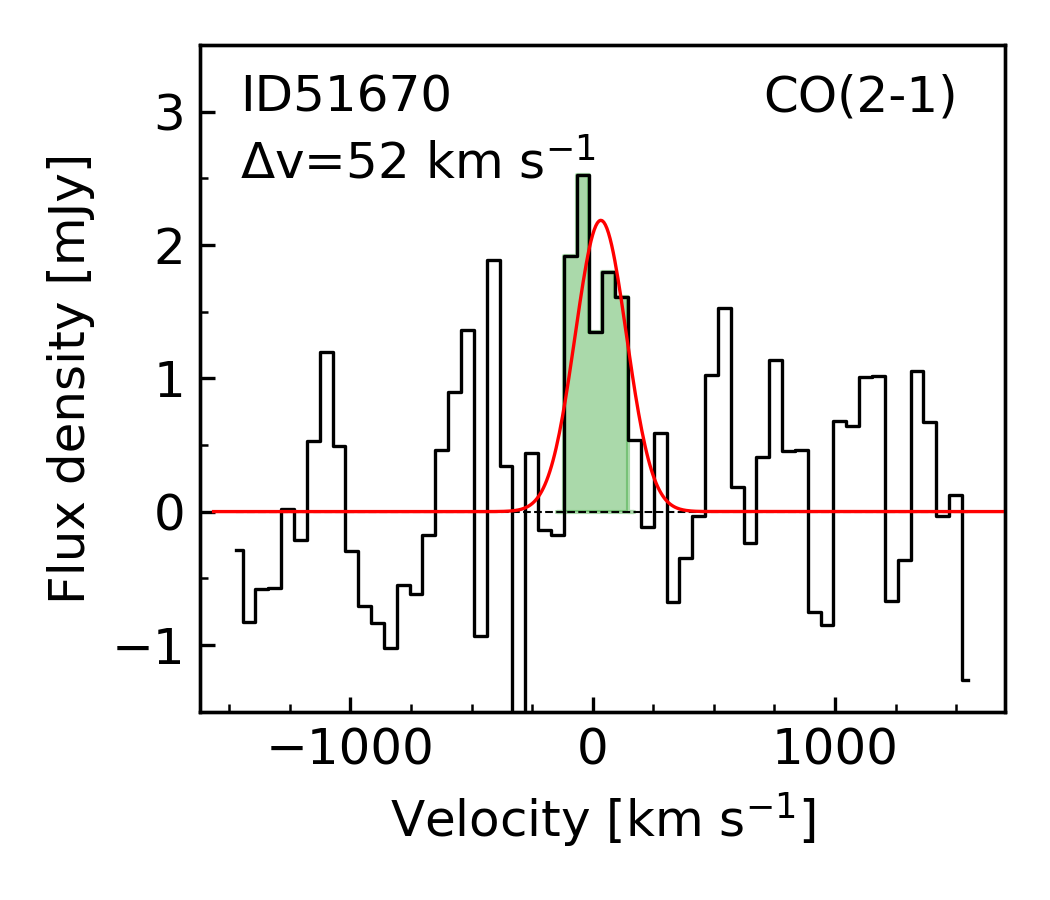}
        \hspace{-8pt}
        \includegraphics[width=0.145\hsize]{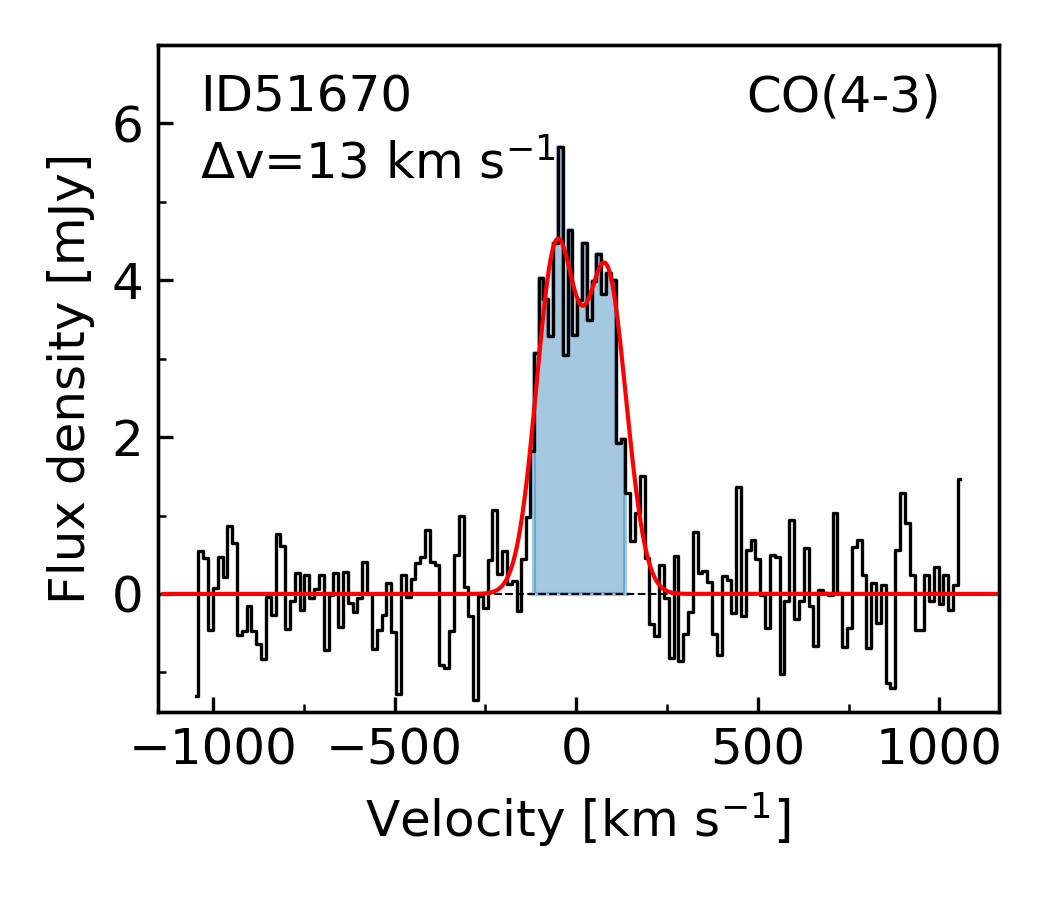}
        \hspace{-8pt}
        \includegraphics[width=0.145\hsize]{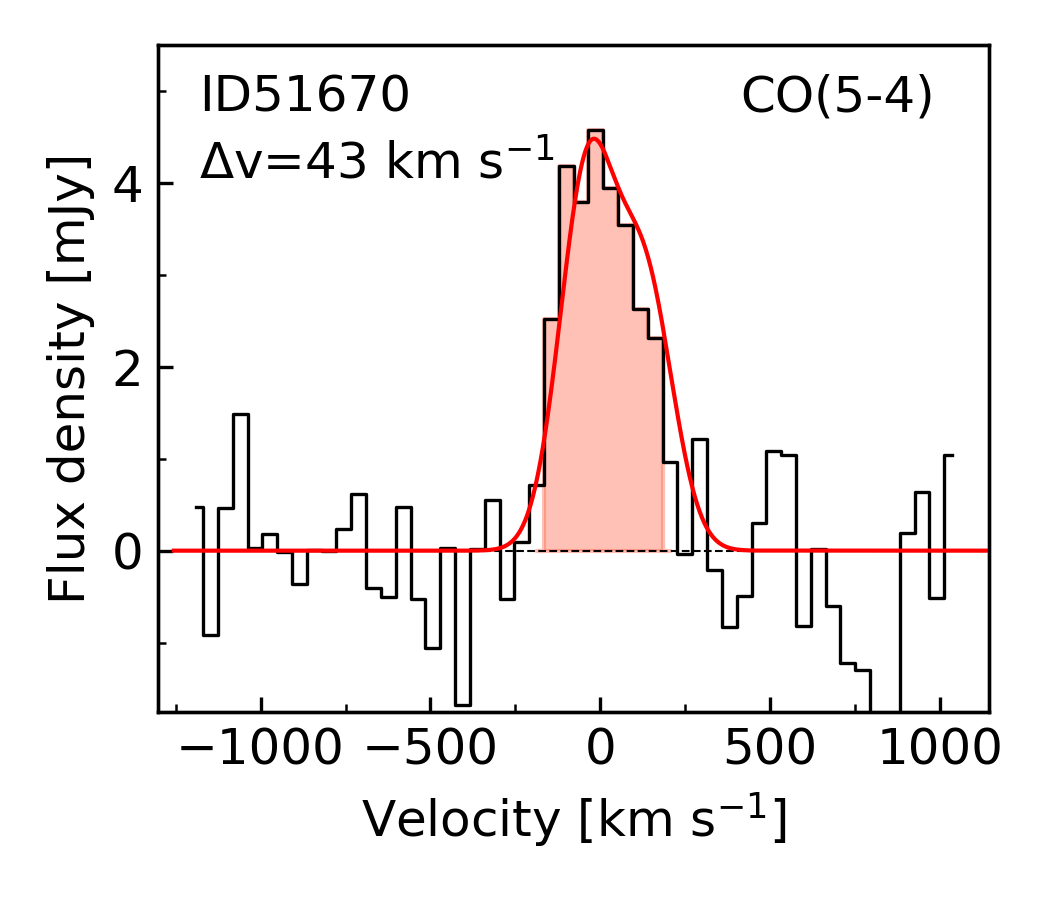}
        \hspace{-8pt}
        \includegraphics[width=0.145\hsize]{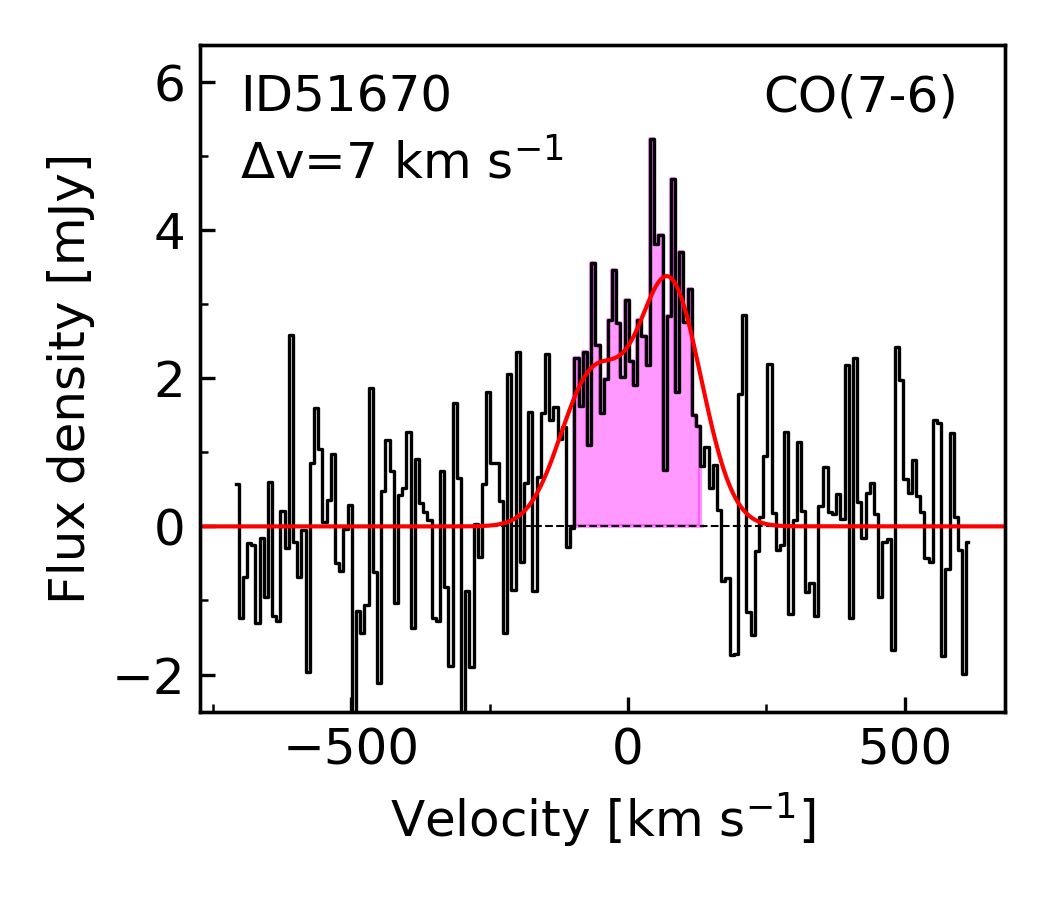}
        \hspace{-8pt}
        \includegraphics[width=0.145\hsize]{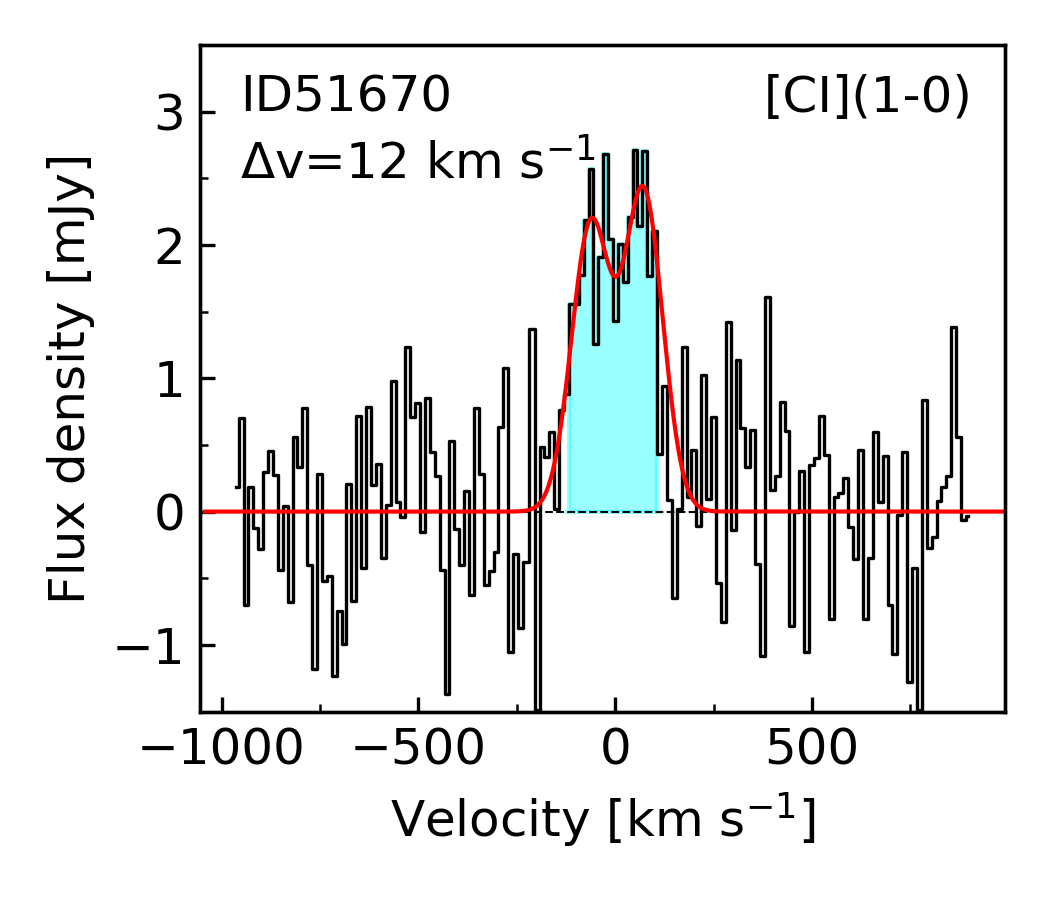}
        \hspace{-8pt}
        \includegraphics[width=0.145\hsize]{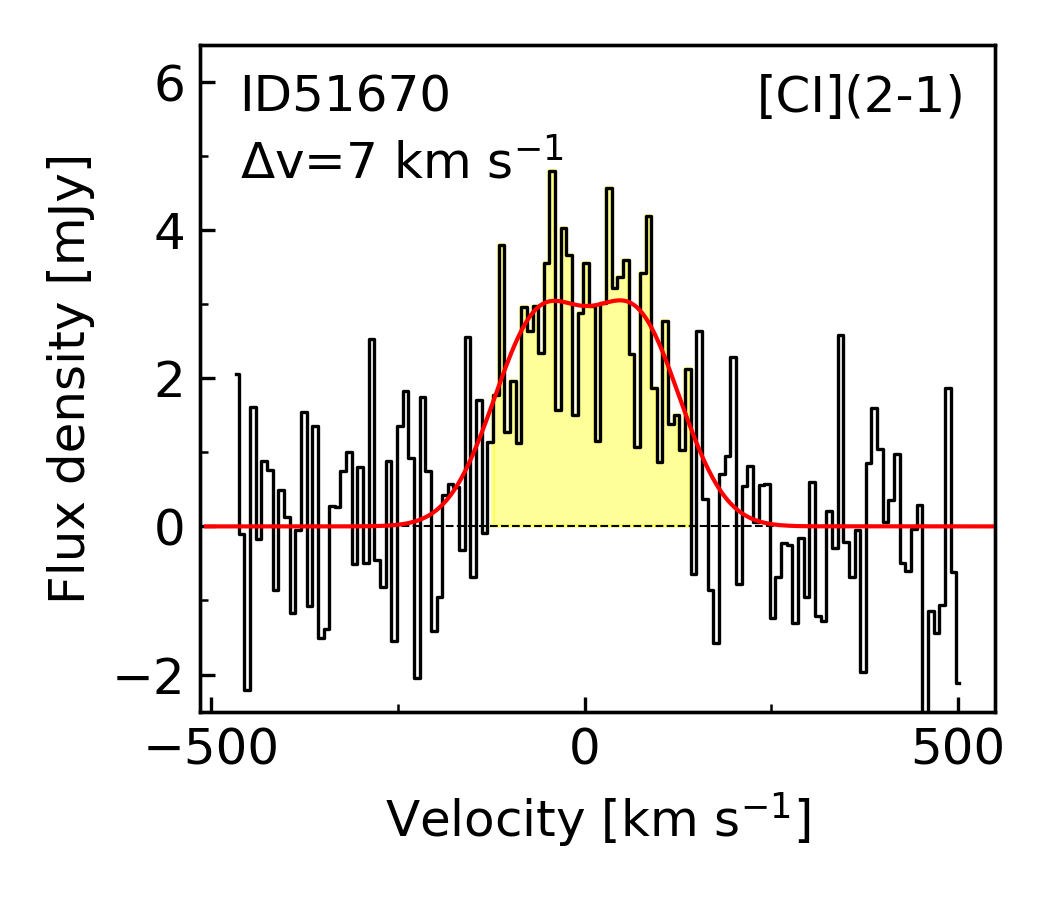} \\
        \vspace{-5pt}
        \includegraphics[width=0.145\hsize]{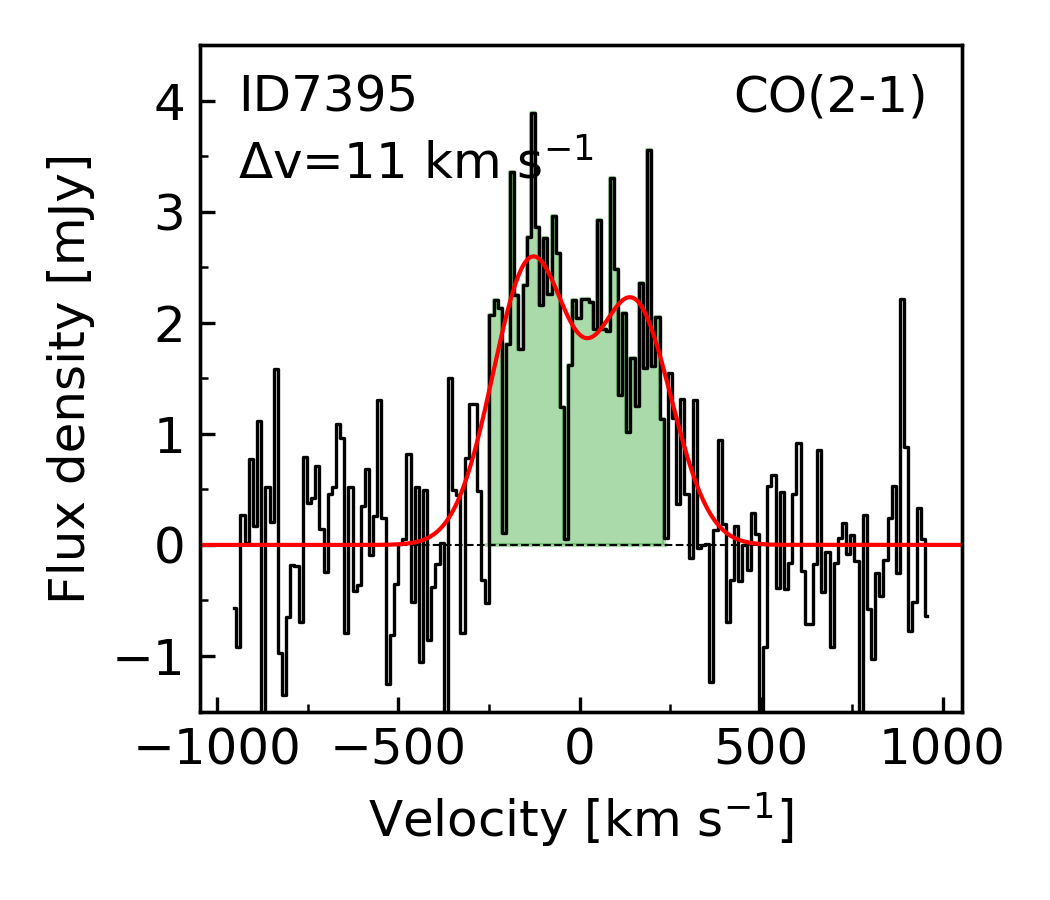}
        \hspace{-8pt}
        \includegraphics[width=0.145\hsize]{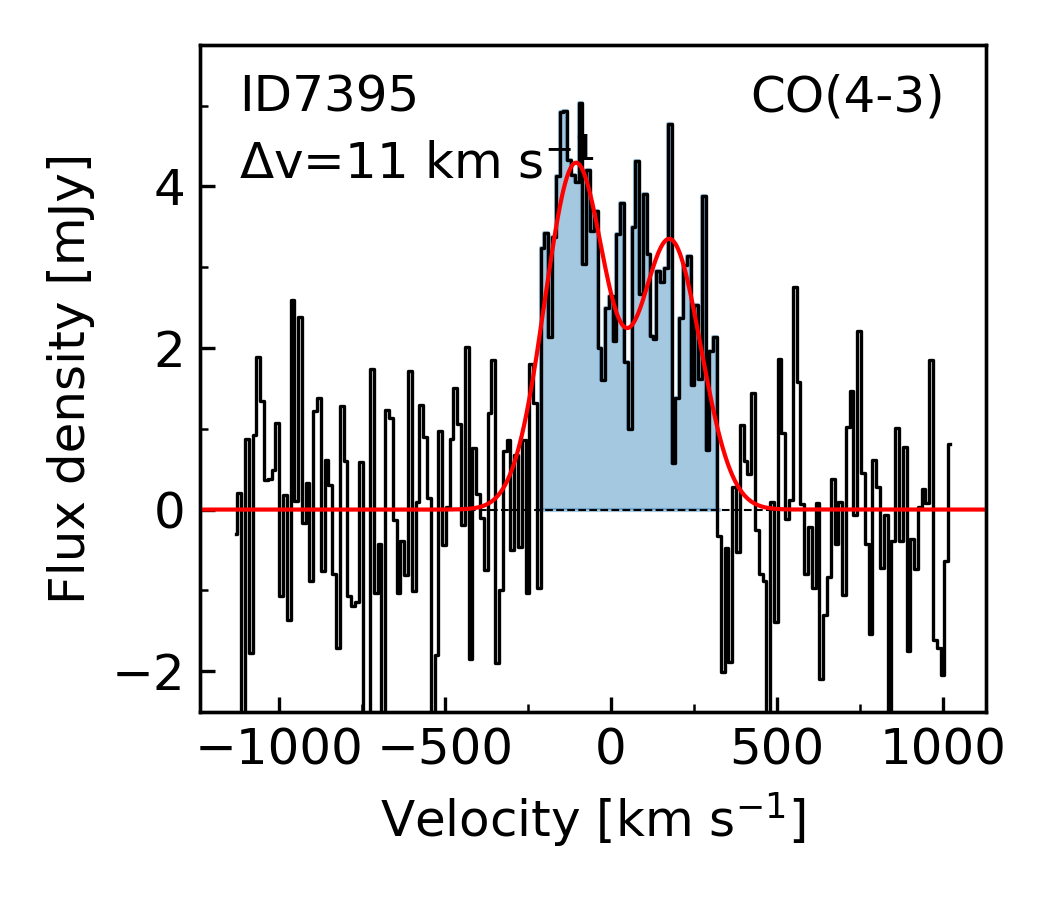}
        \hspace{-8pt}
        \includegraphics[width=0.145\hsize]{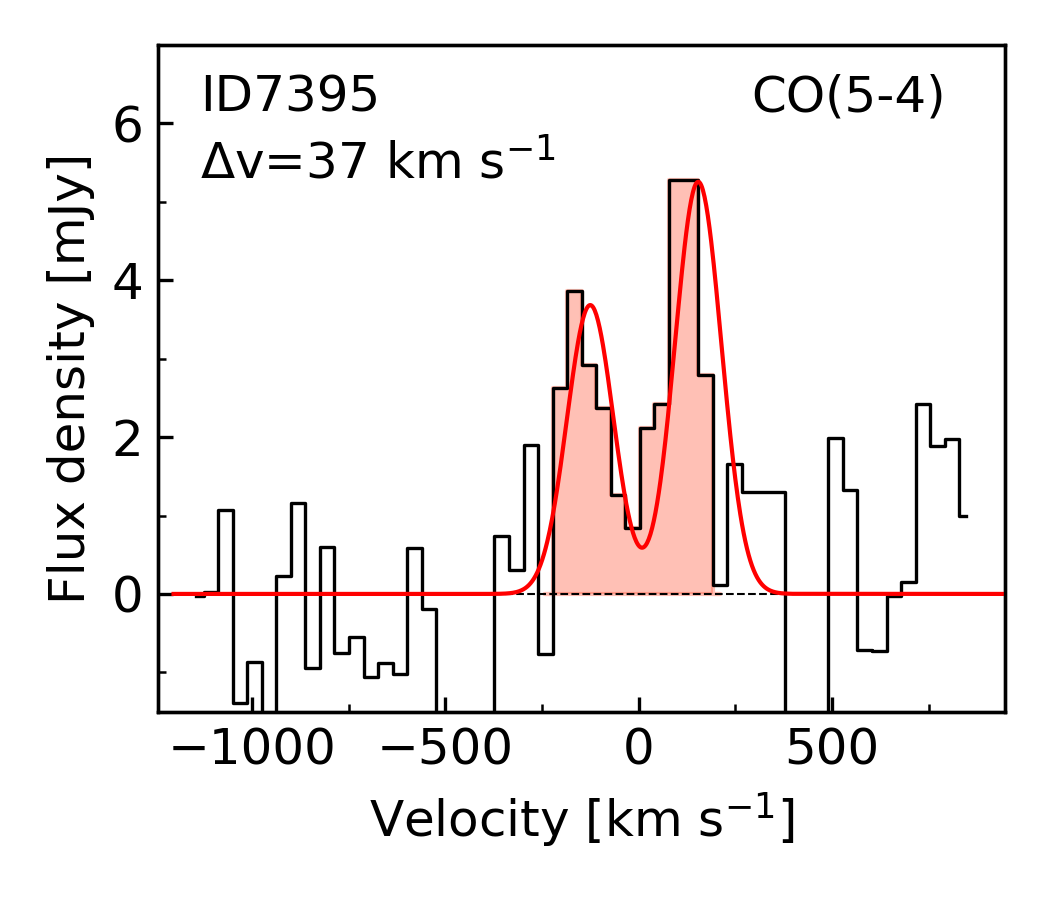}
        \hspace{-8pt}
        \includegraphics[width=0.145\hsize]{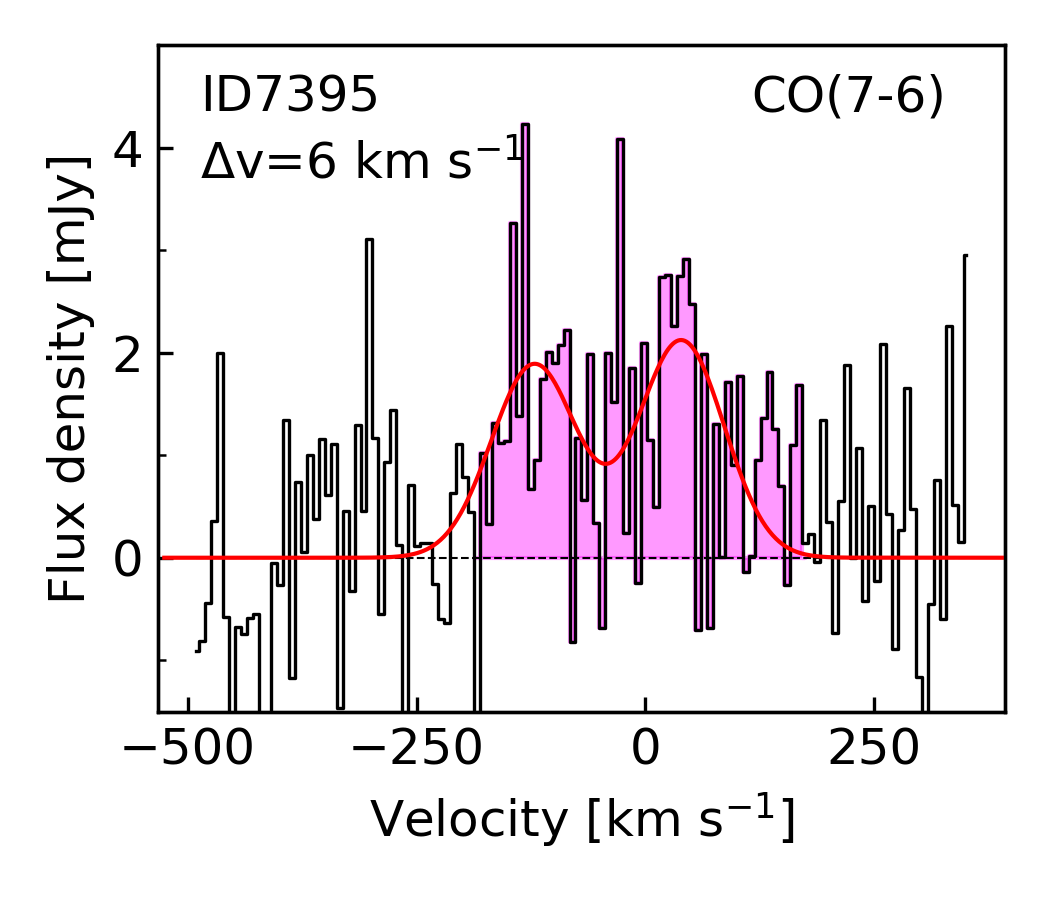}
        \hspace{-8pt}
        \includegraphics[width=0.145\hsize]{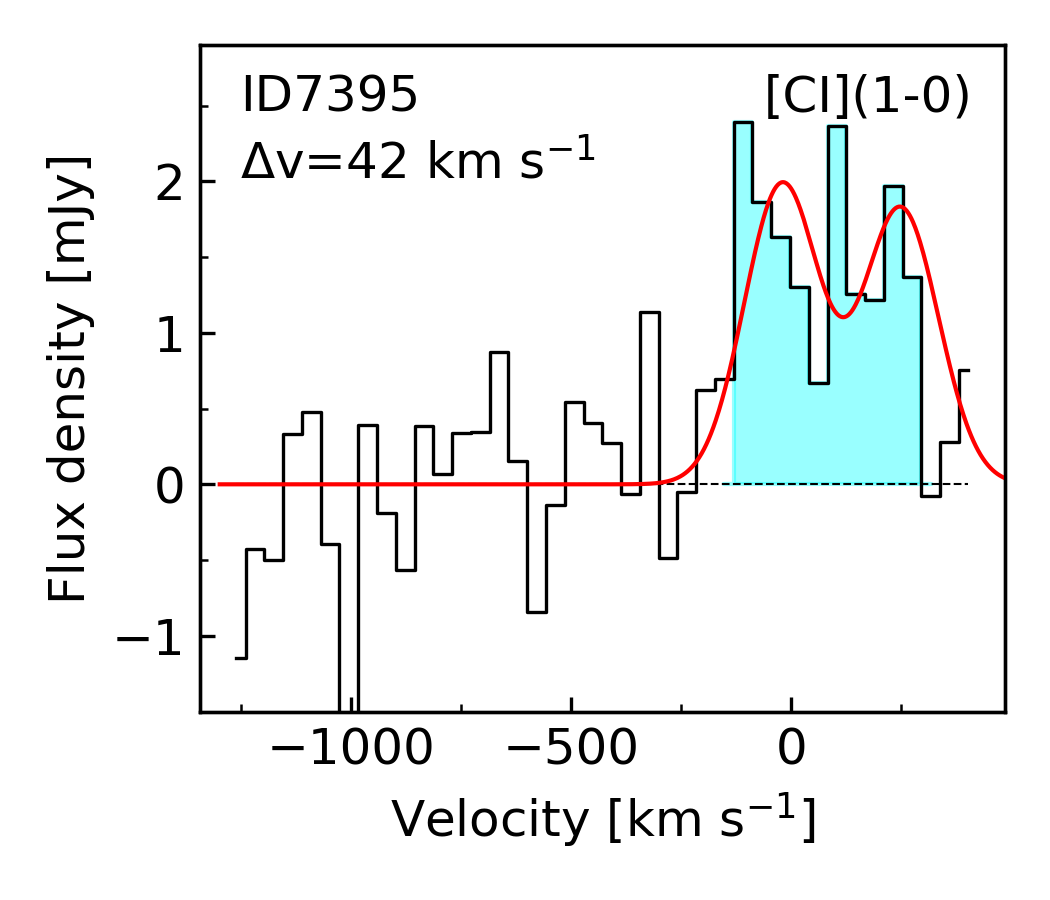}
        \hspace{-8pt}
        \includegraphics[width=0.145\hsize]{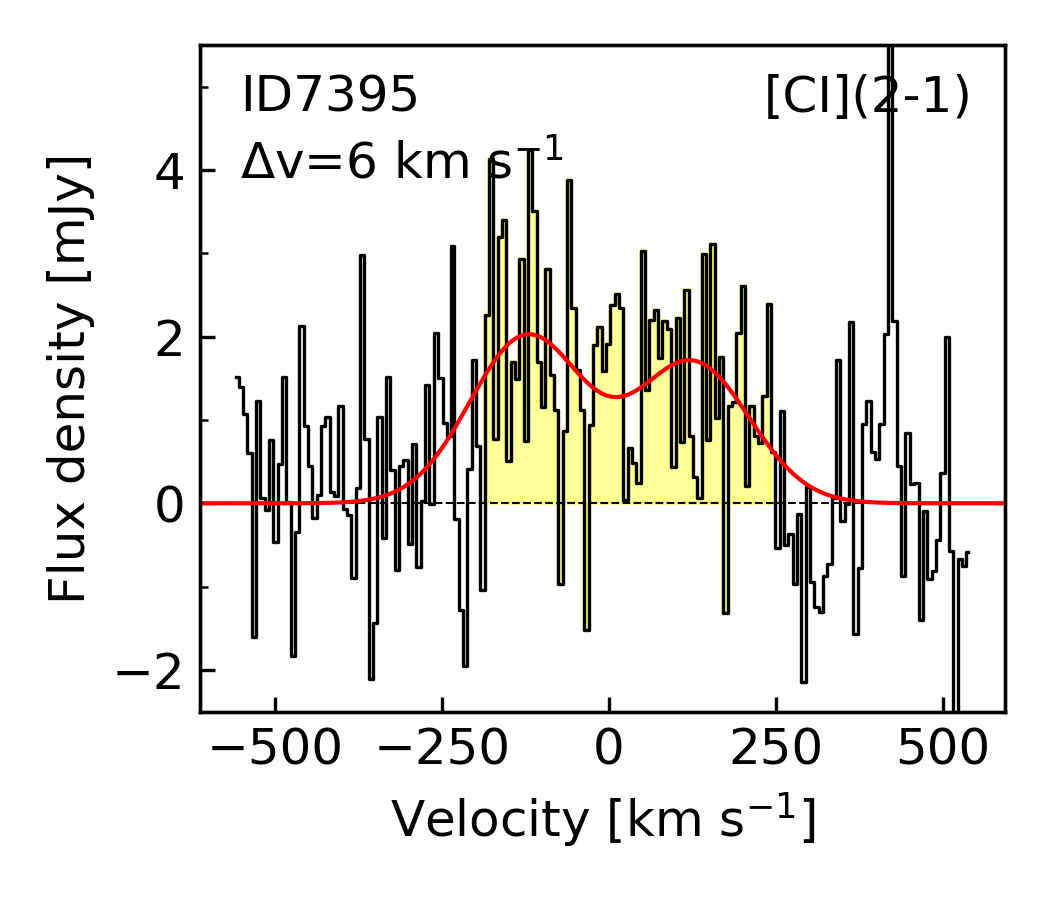} \\  
        \vspace{-5pt}
   	    \includegraphics[width=0.145\hsize]{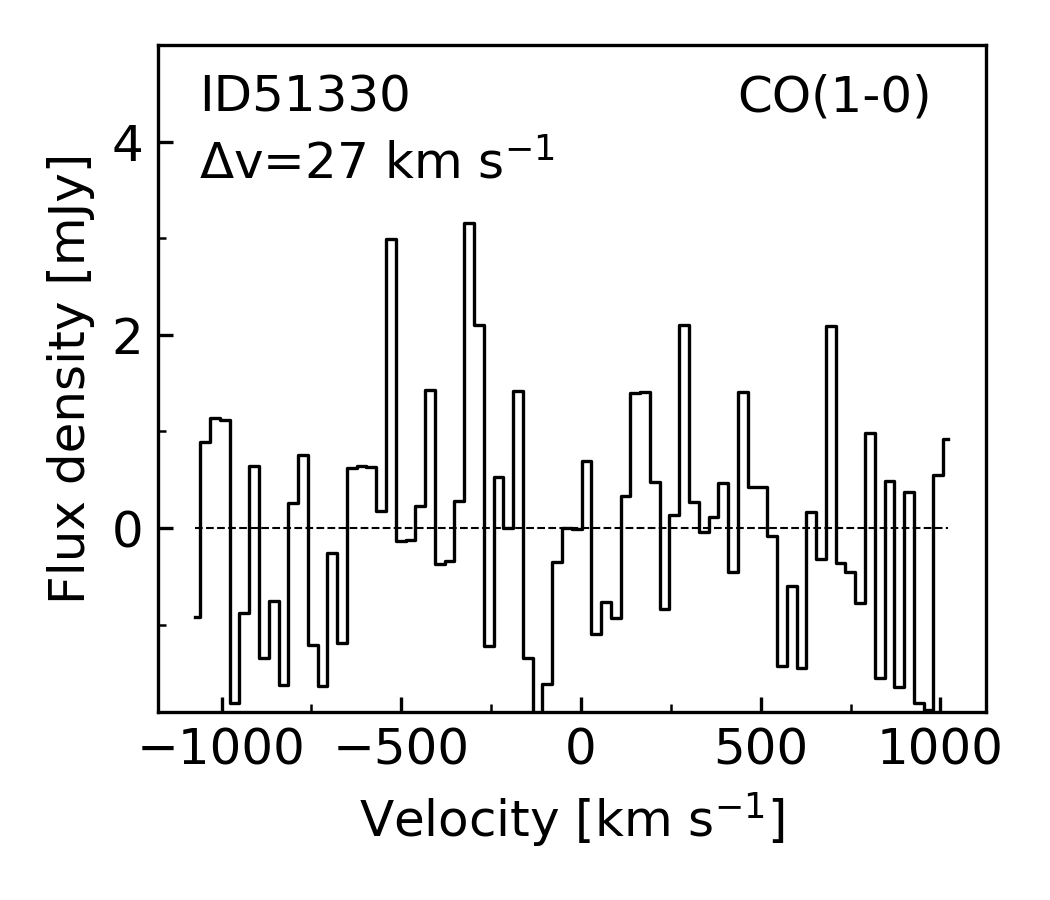} 
        \hspace{-8pt}
        \includegraphics[width=0.145\hsize]{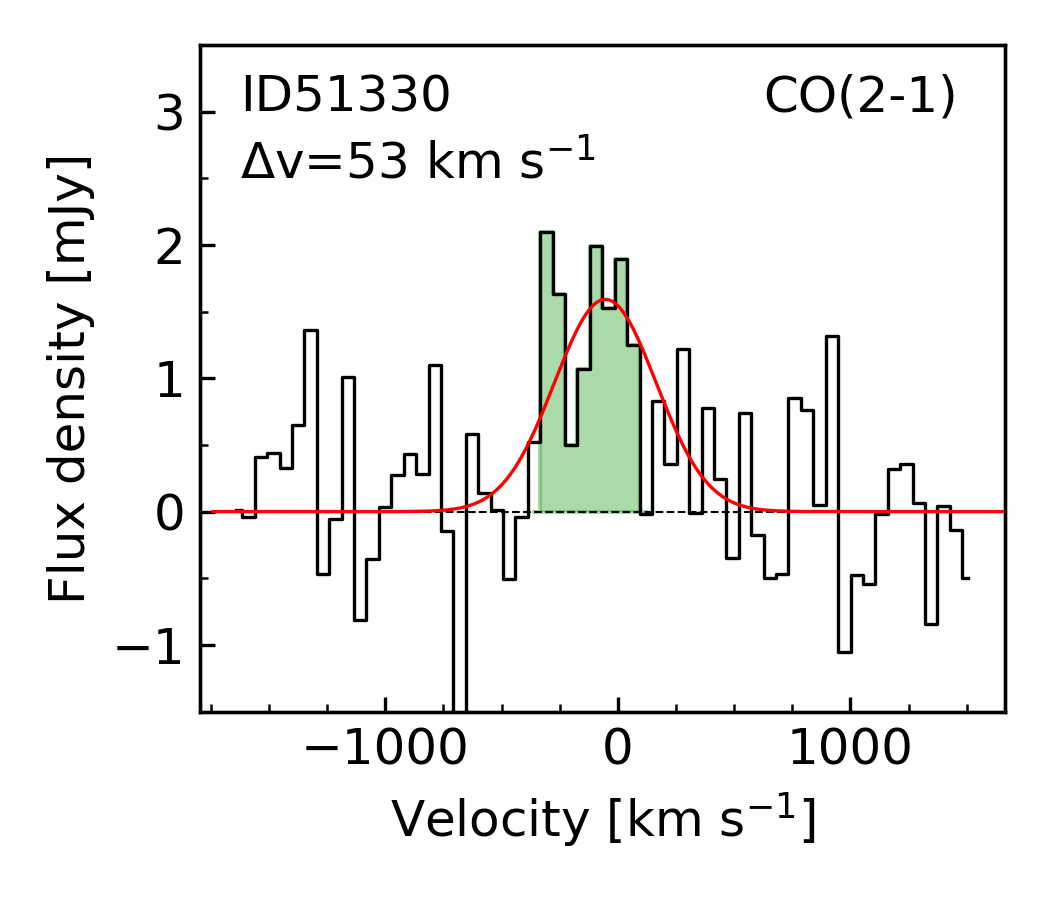}
        \hspace{-8pt}
        \includegraphics[width=0.145\hsize]{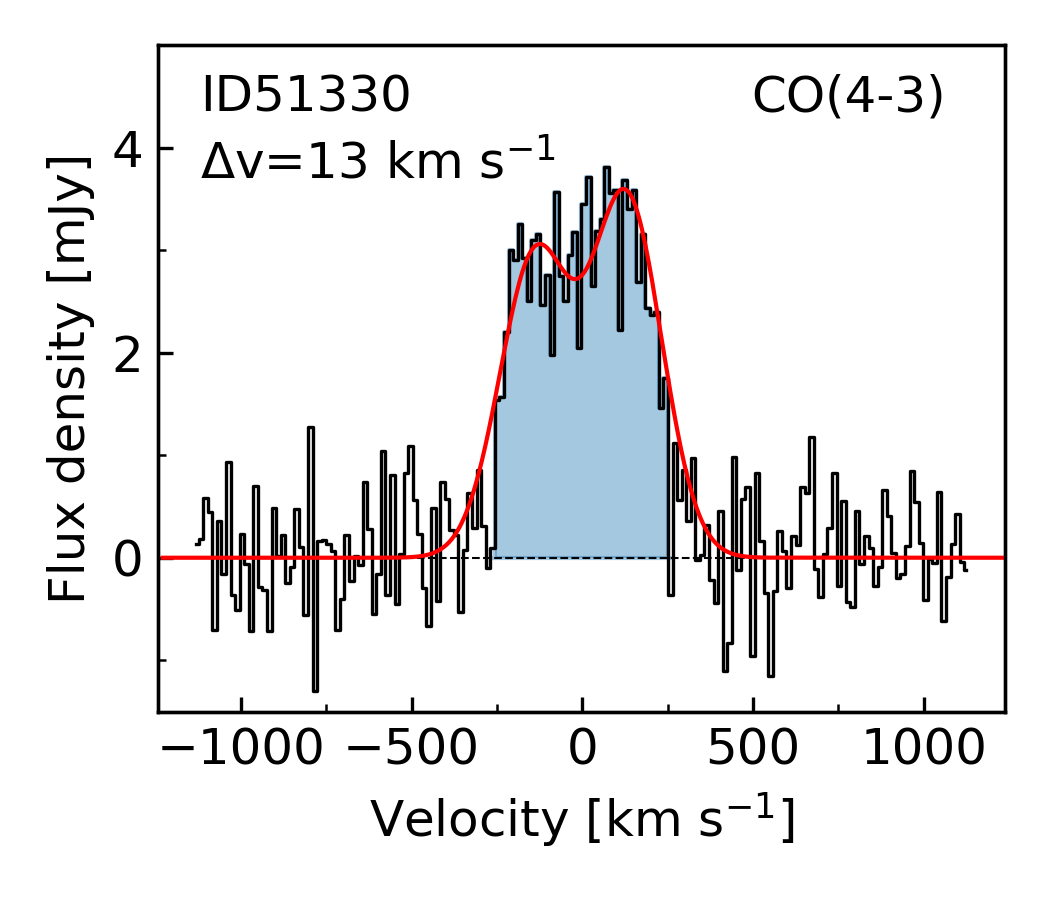}
        \hspace{-8pt}
        \includegraphics[width=0.145\hsize]{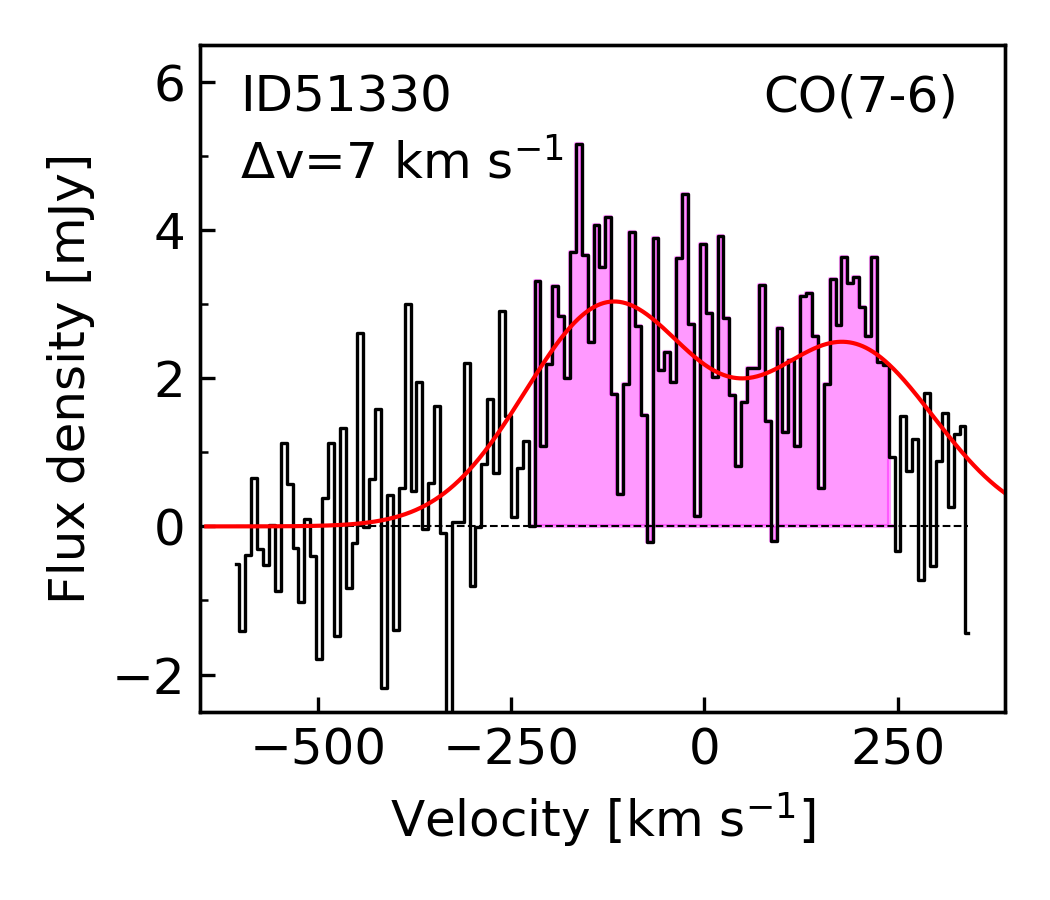}
        \hspace{-8pt}
        \includegraphics[width=0.145\hsize]{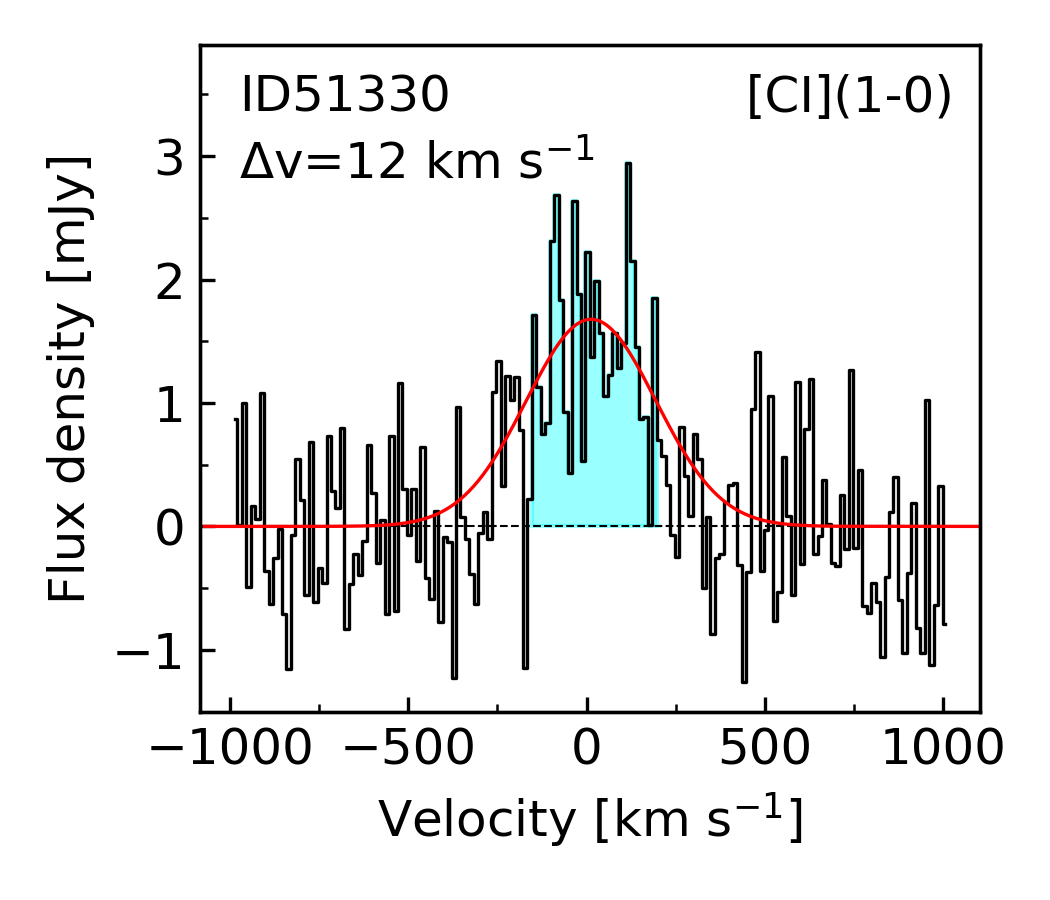}
        \hspace{-8pt}
        \includegraphics[width=0.145\hsize]{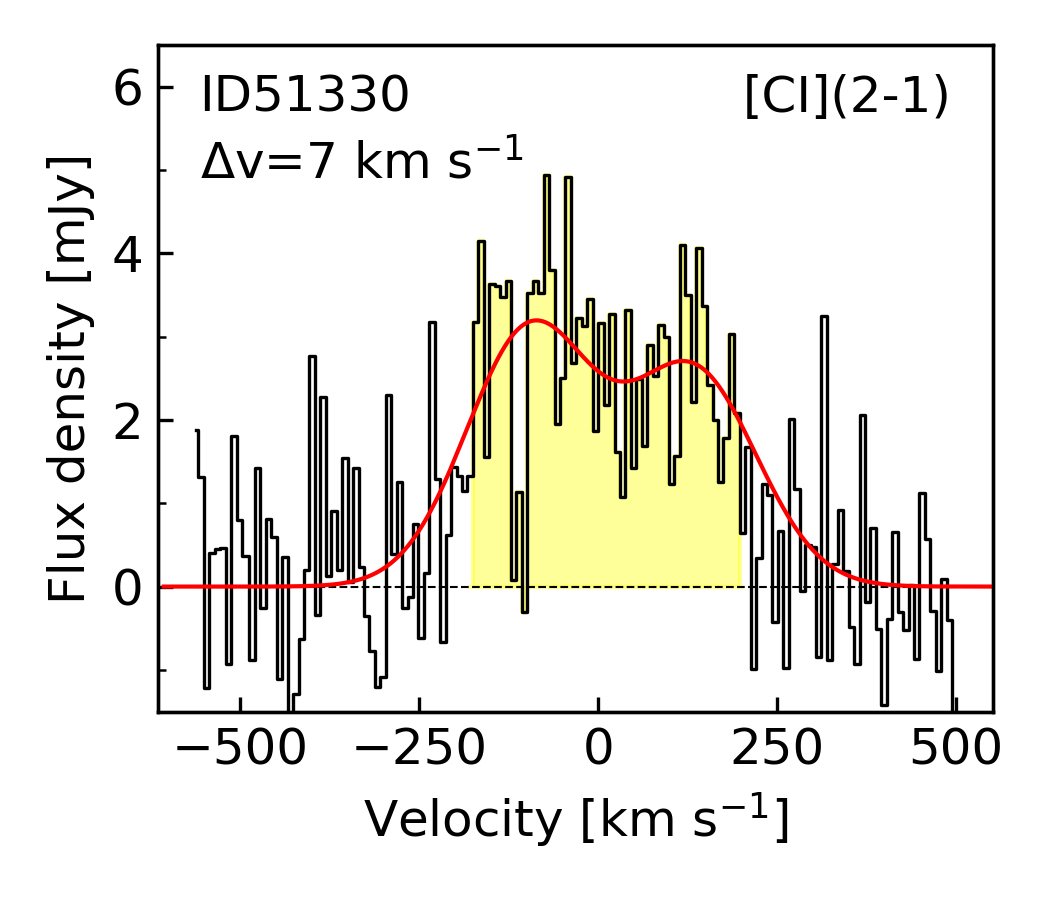} \\ 
        \vspace{-5pt}
        \includegraphics[width=0.145\hsize]{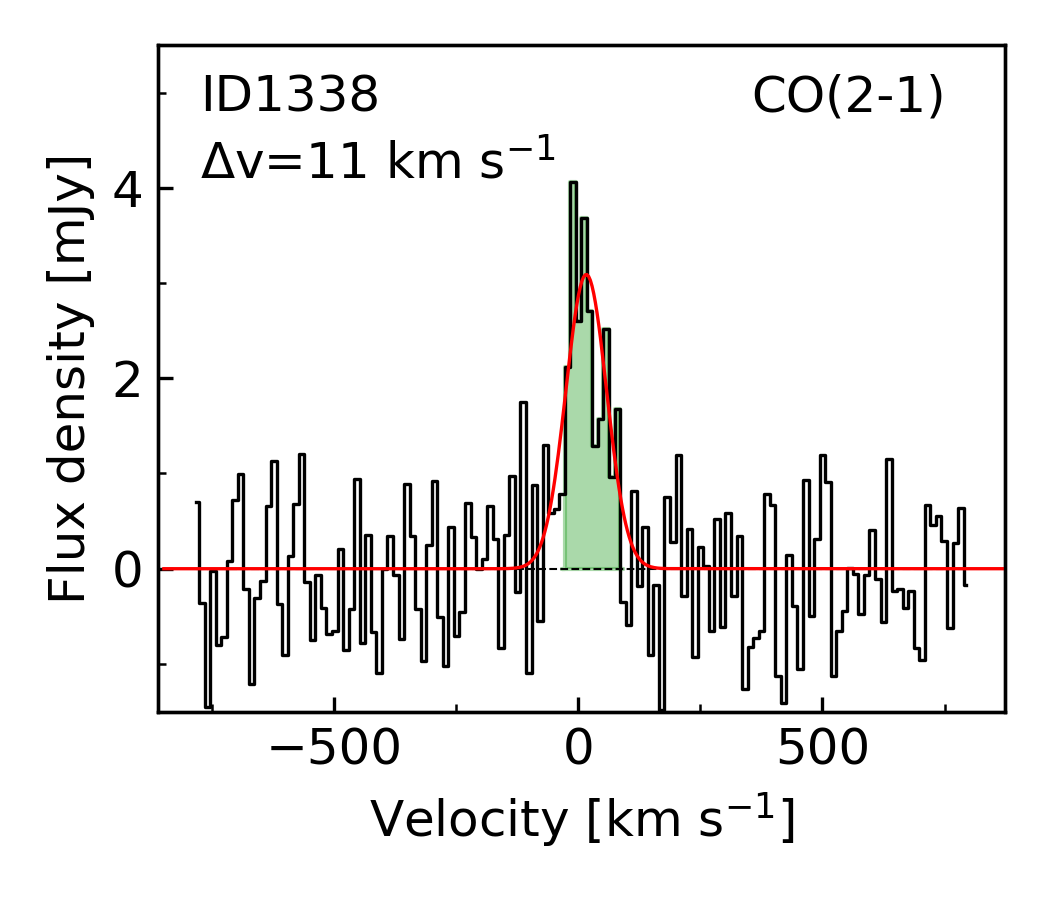}
        \hspace{-8pt}
        \includegraphics[width=0.145\hsize]{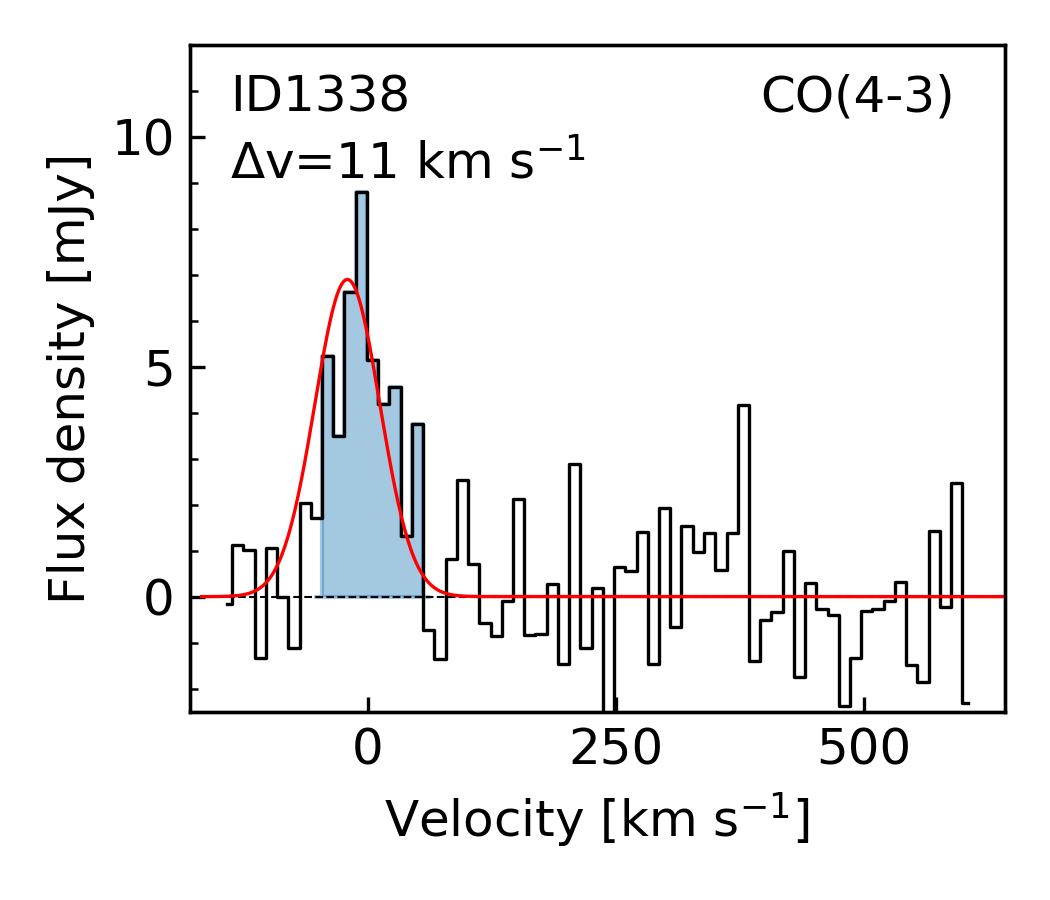}
        \hspace{-8pt}
        \includegraphics[width=0.145\hsize]{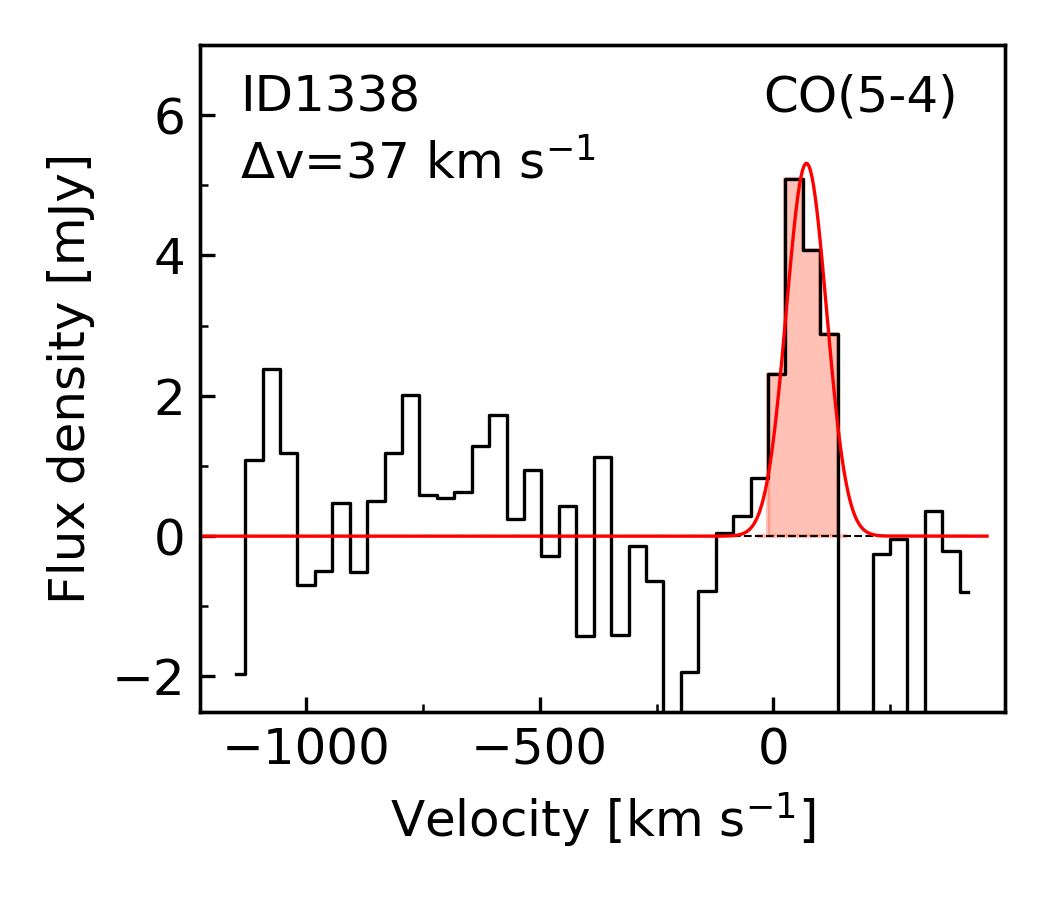}
        \hspace{-8pt}
        \includegraphics[width=0.145\hsize]{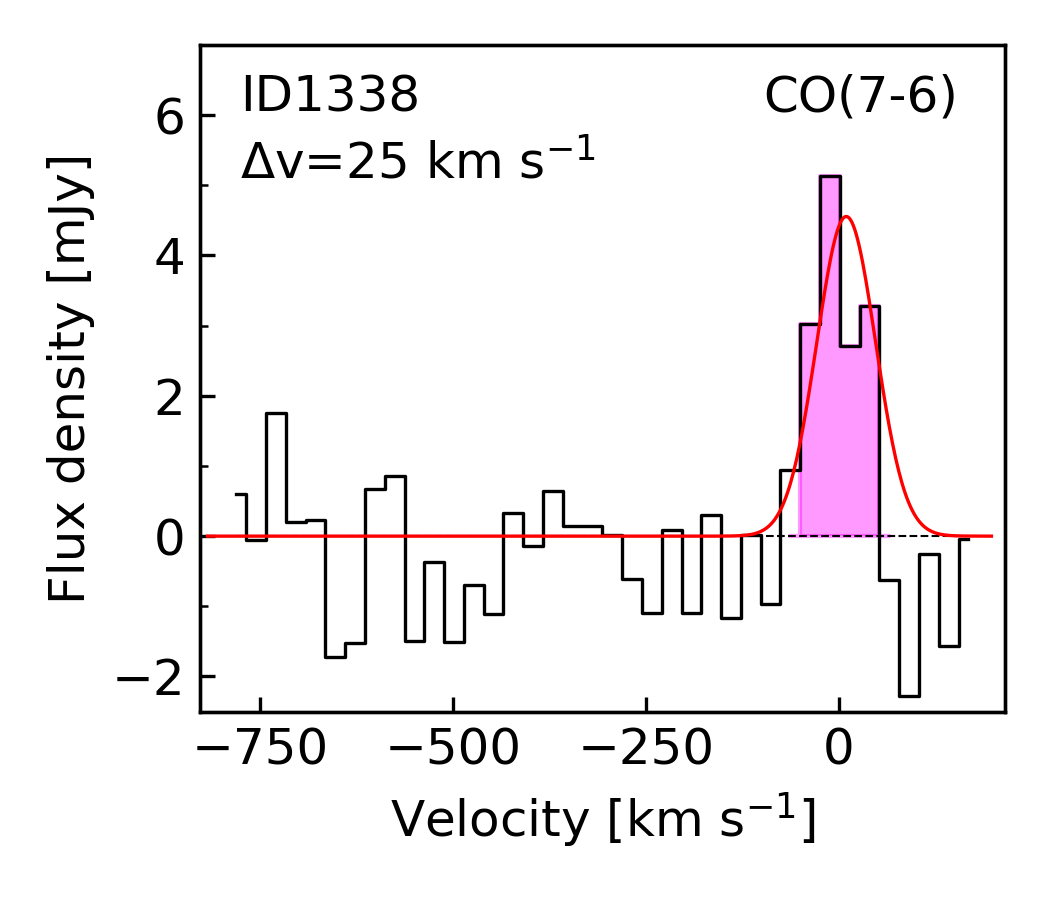}
        \hspace{-8pt}
        \includegraphics[width=0.145\hsize]{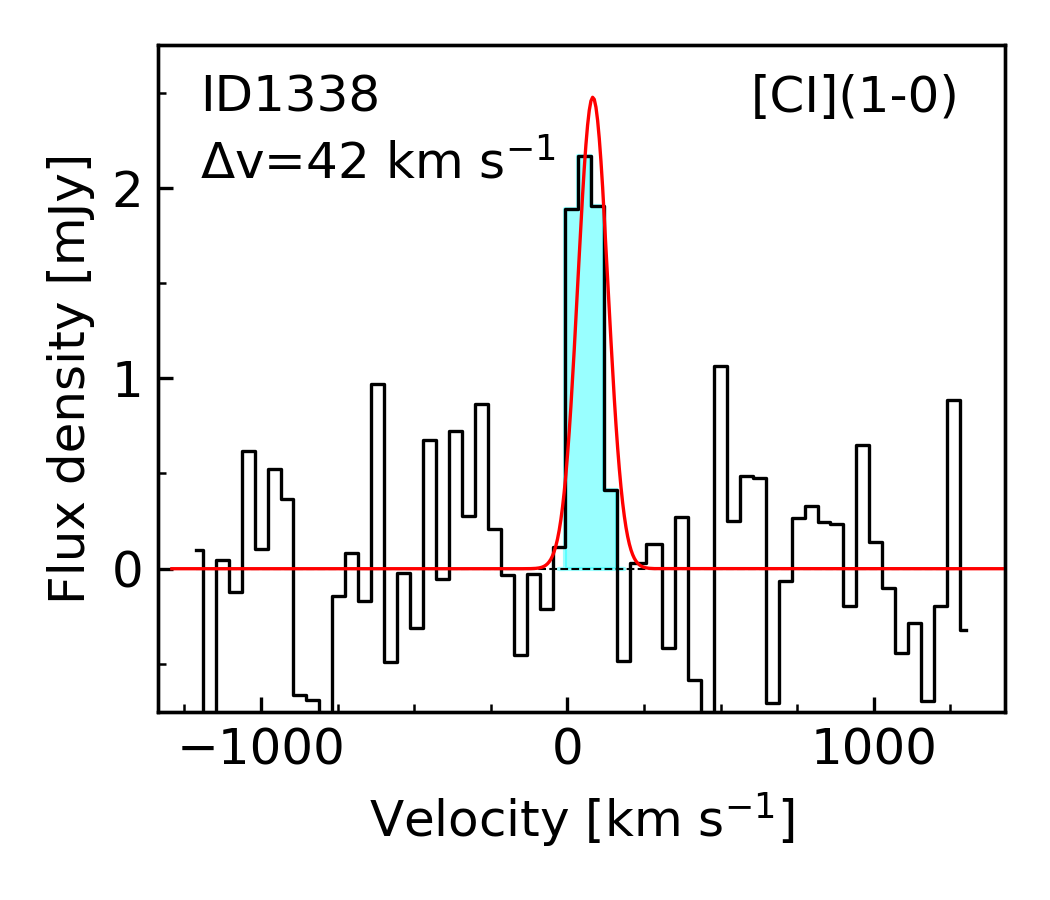}
        \hspace{-8pt}
        \includegraphics[width=0.145\hsize]{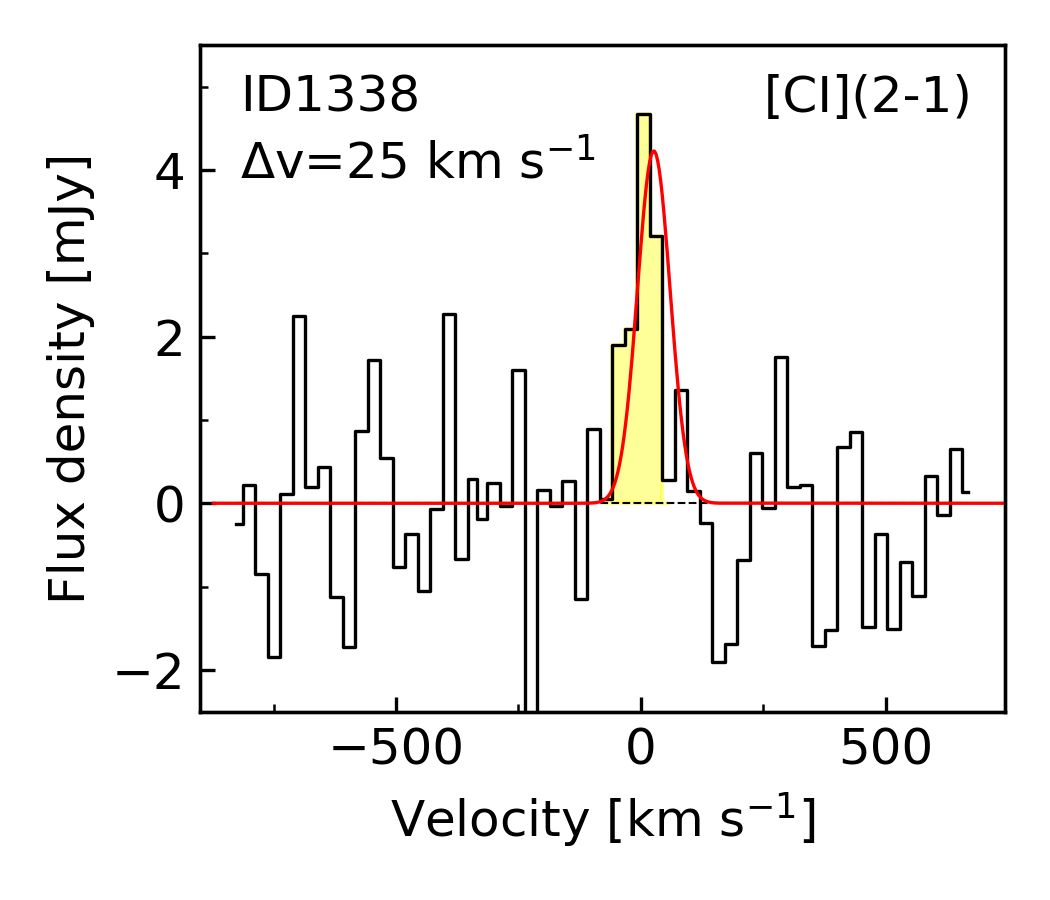} \\
        \vspace{-5pt}
        \includegraphics[width=0.145\hsize]{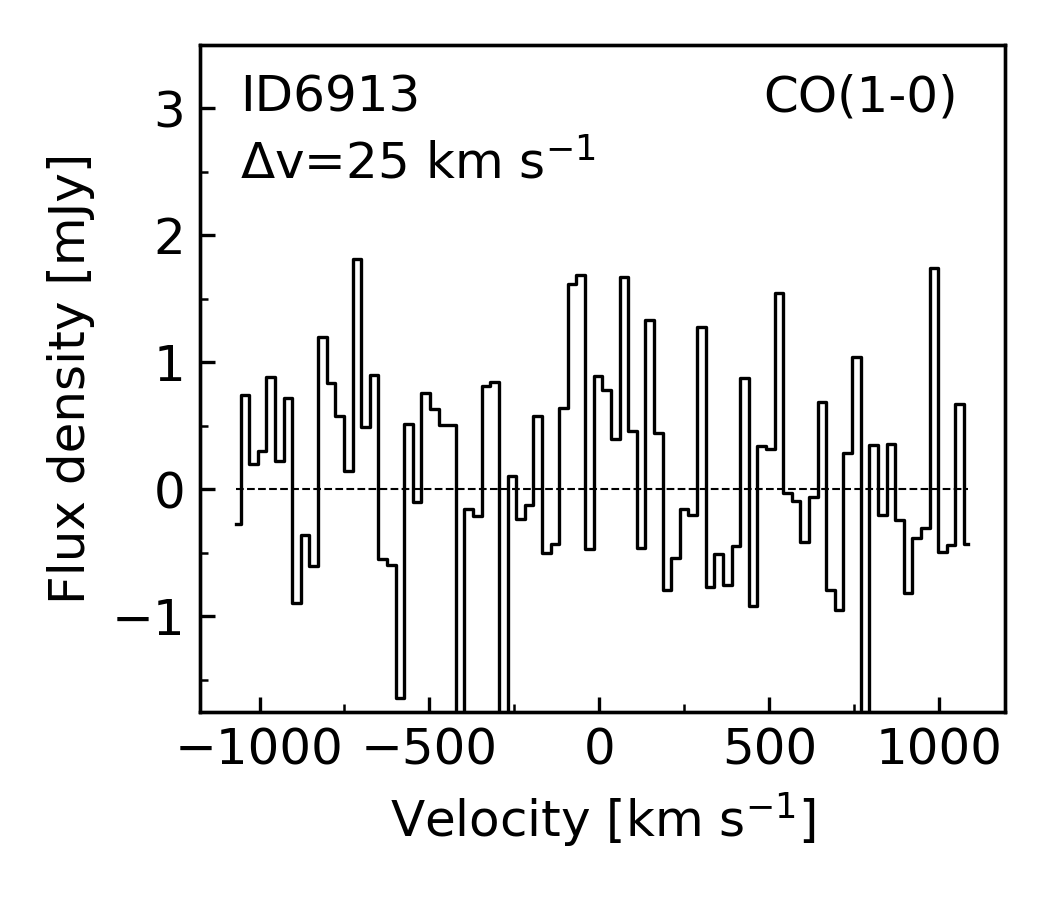}
        \hspace{-8pt}
        \includegraphics[width=0.145\hsize]{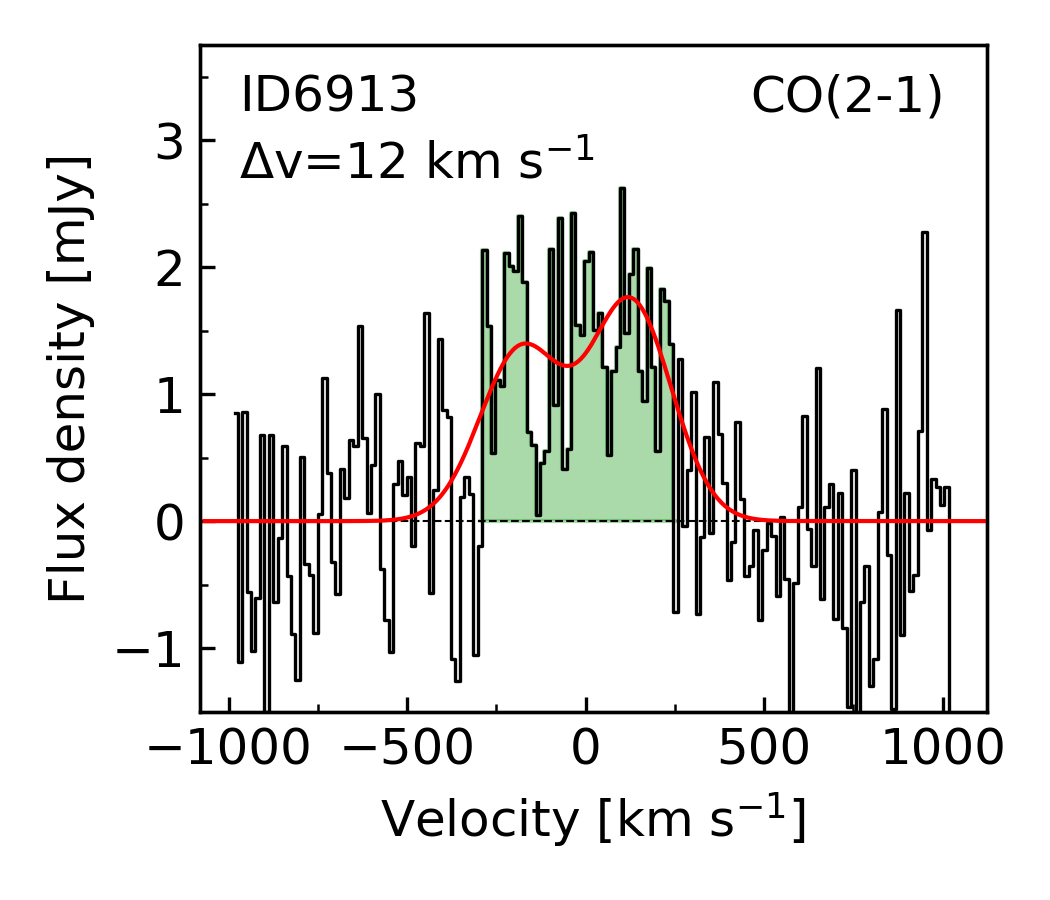}
        \hspace{-8pt}
        \includegraphics[width=0.145\hsize]{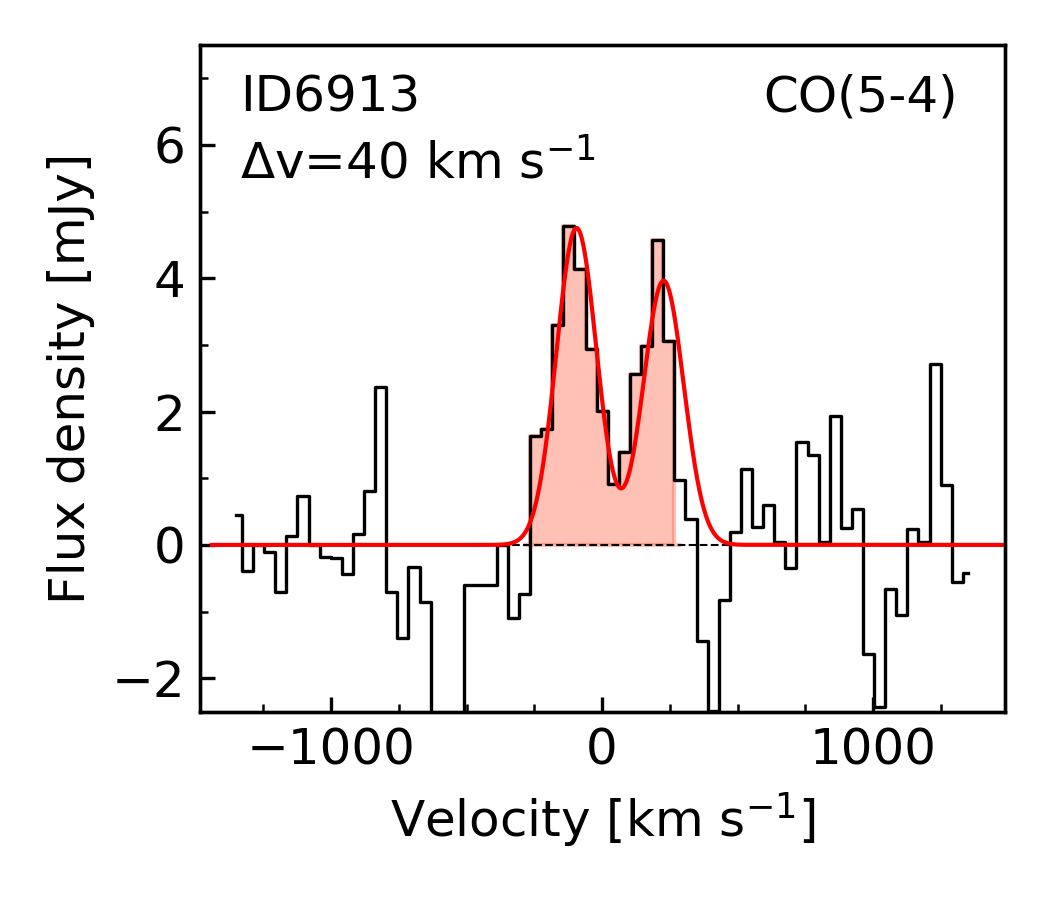} \\
        \vspace{-5pt}
        \includegraphics[width=0.145\hsize]{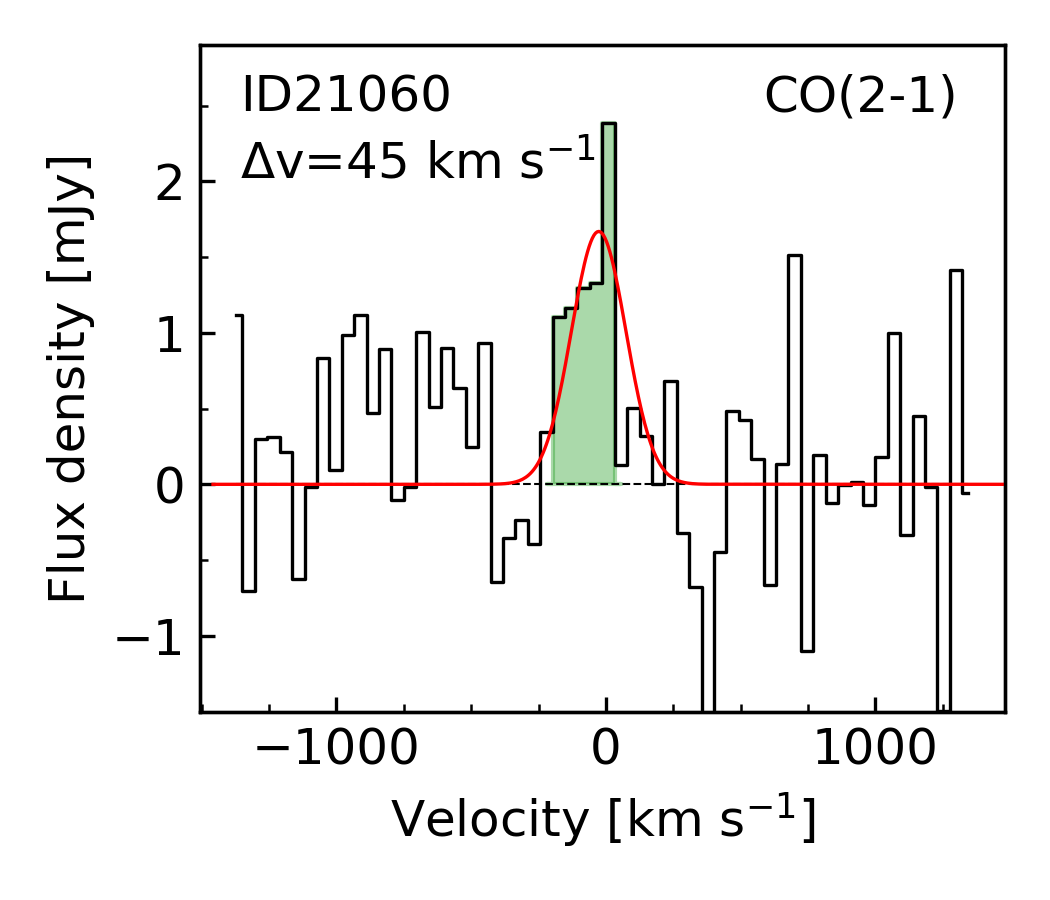}
        \hspace{-8pt}
        \includegraphics[width=0.145\hsize]{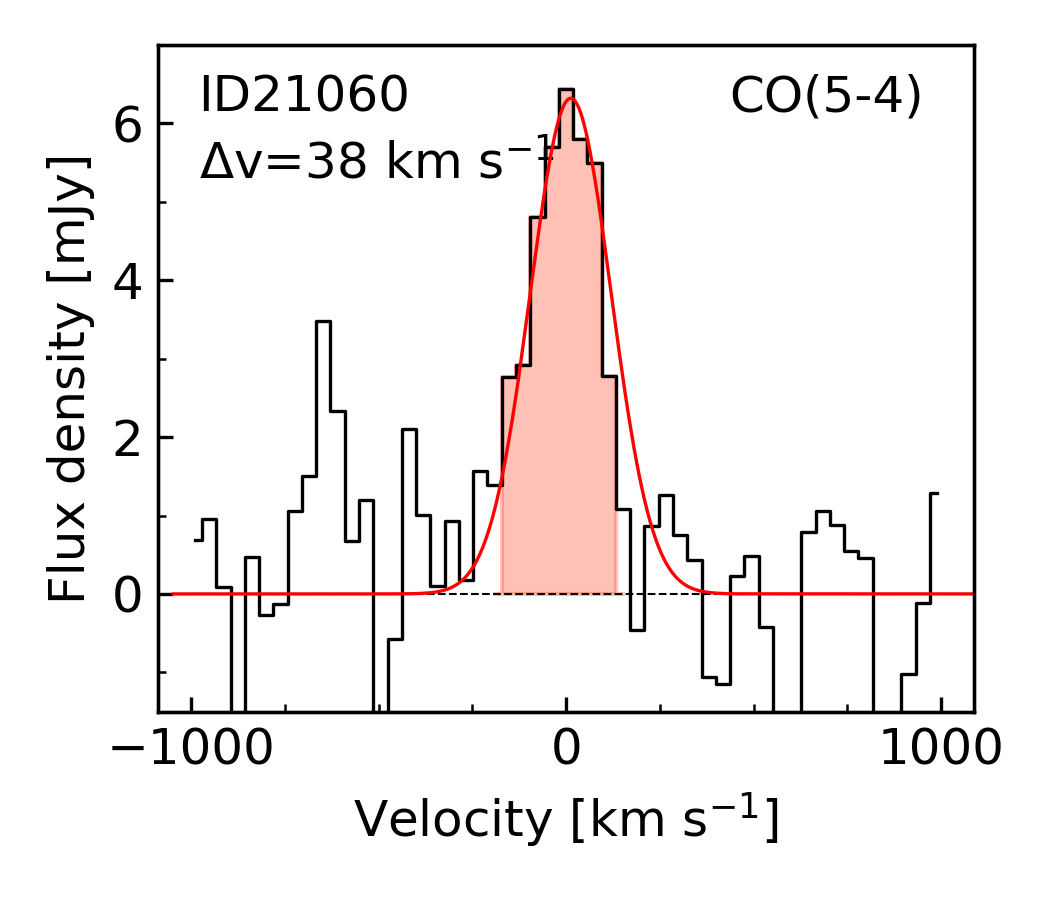}
        \hspace{-8pt}
        \includegraphics[width=0.145\hsize]{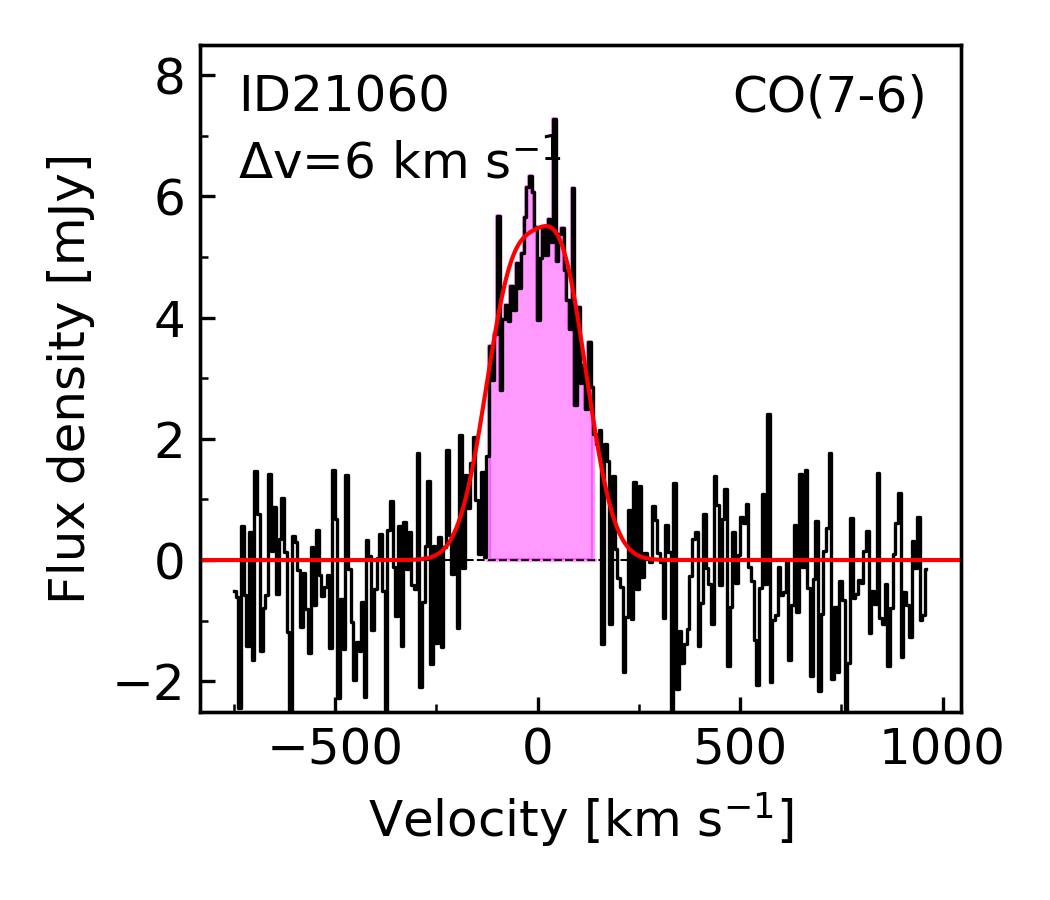}
        \hspace{-8pt}
        \includegraphics[width=0.145\hsize]{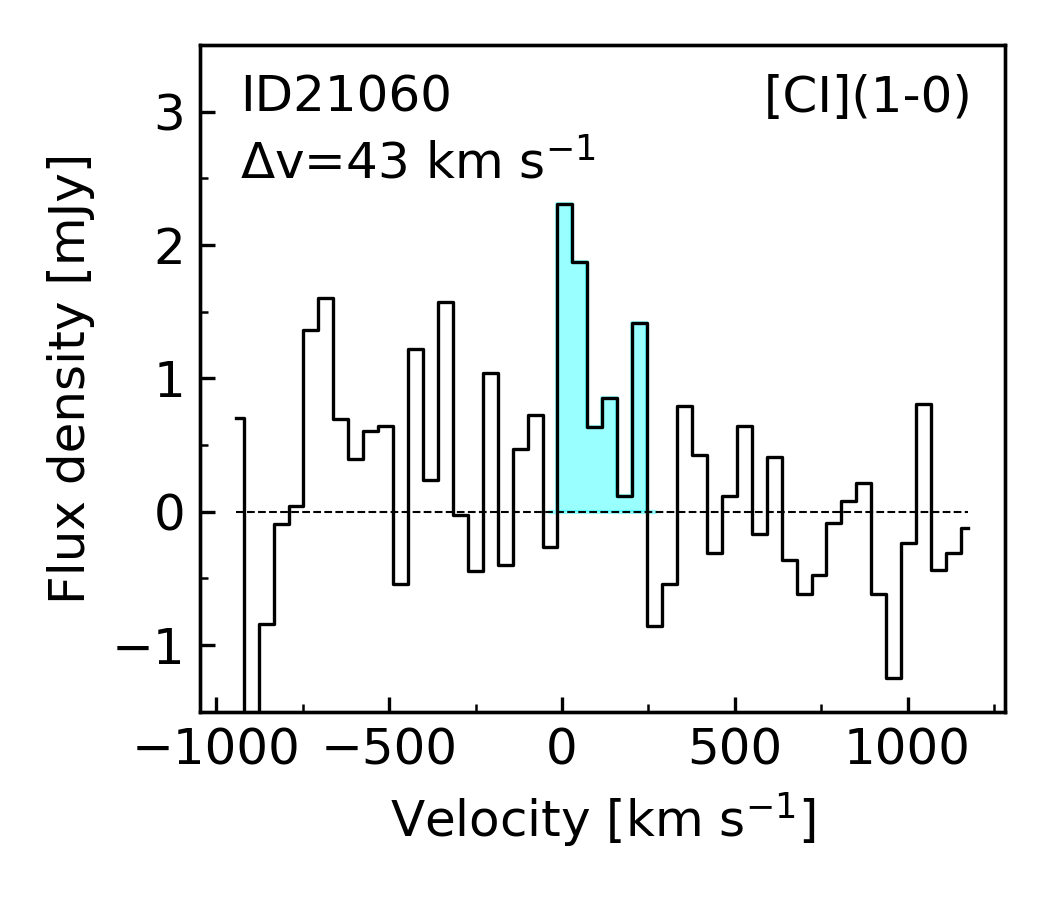} 
        \hspace{-8pt}
        \includegraphics[width=0.145\hsize]{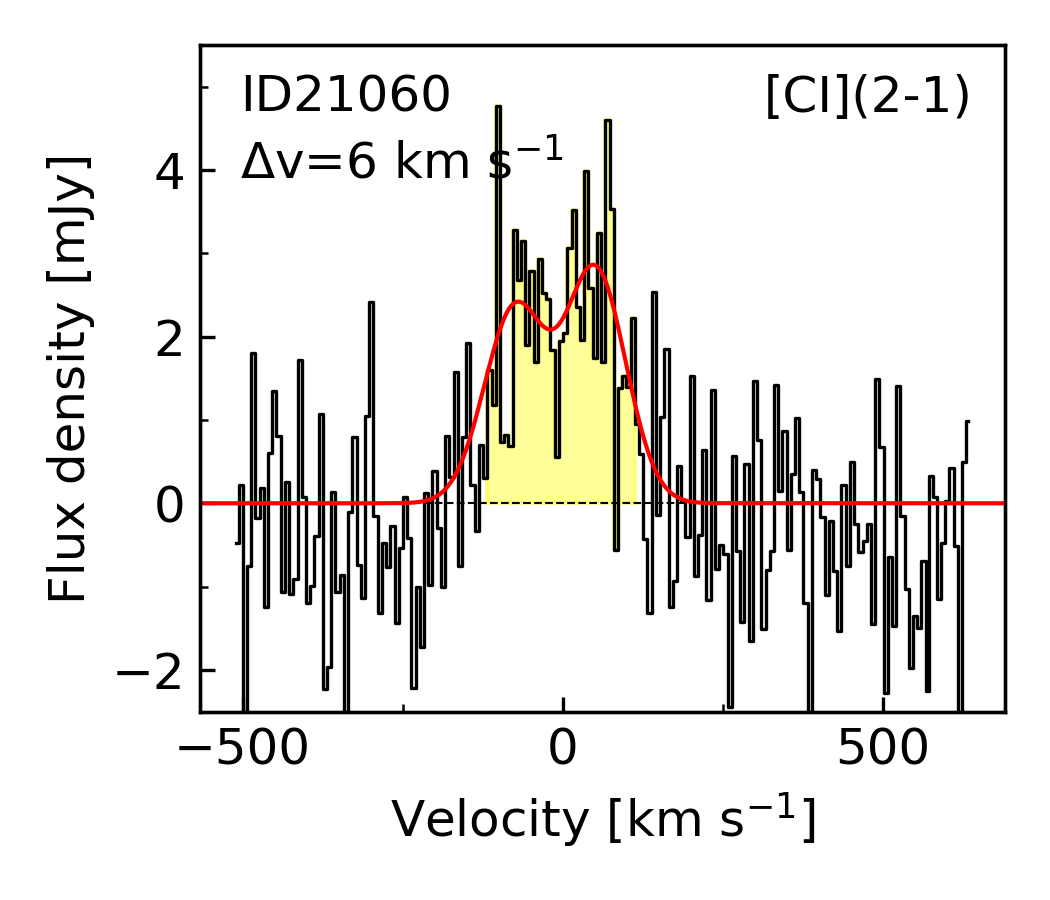} \\        
        \caption{Same as Fig~\ref{fig:spec-31880}, but for the remaining $z\sim1.5$ galaxies in our sample.}
        \label{app-fig:spectra}
	\end{figure*}
    
     \setcounter{figure}{0}
   \begin{figure*}[h!]        		     
   	    \includegraphics[width=0.145\hsize]{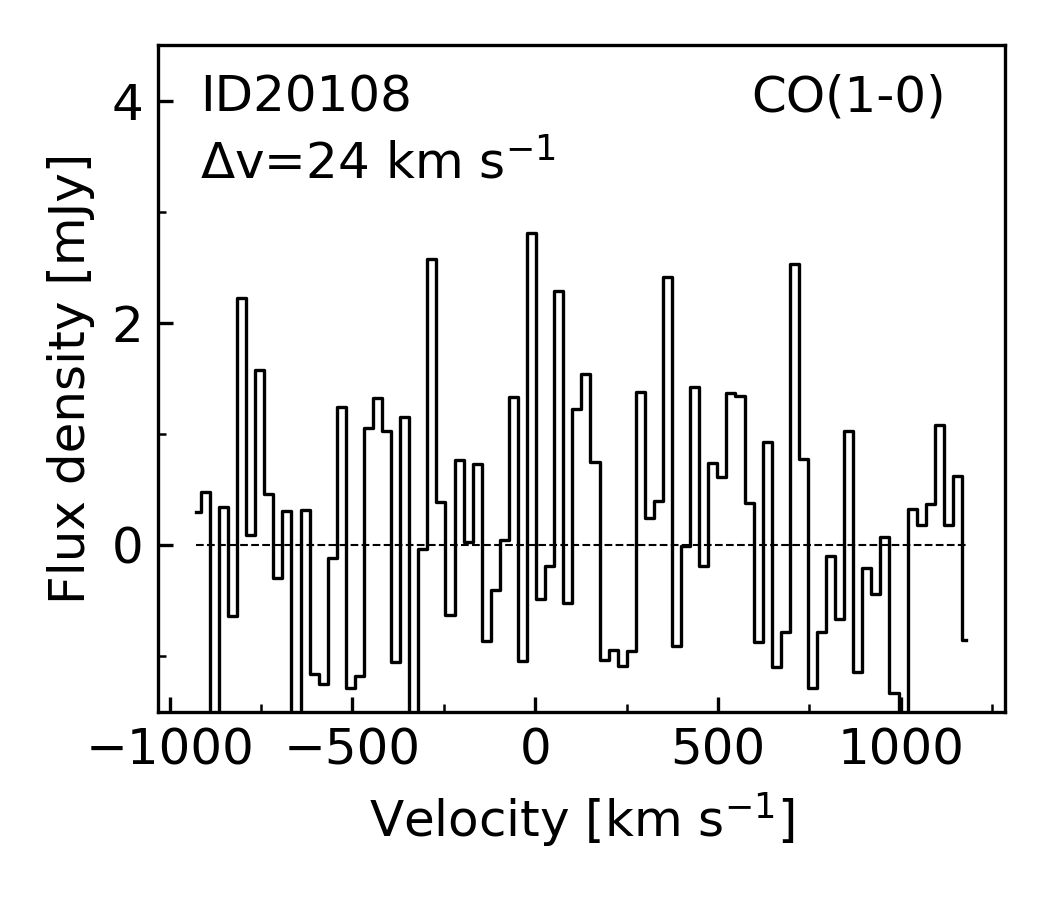}  
        \hspace{-8pt}
        \includegraphics[width=0.145\hsize]{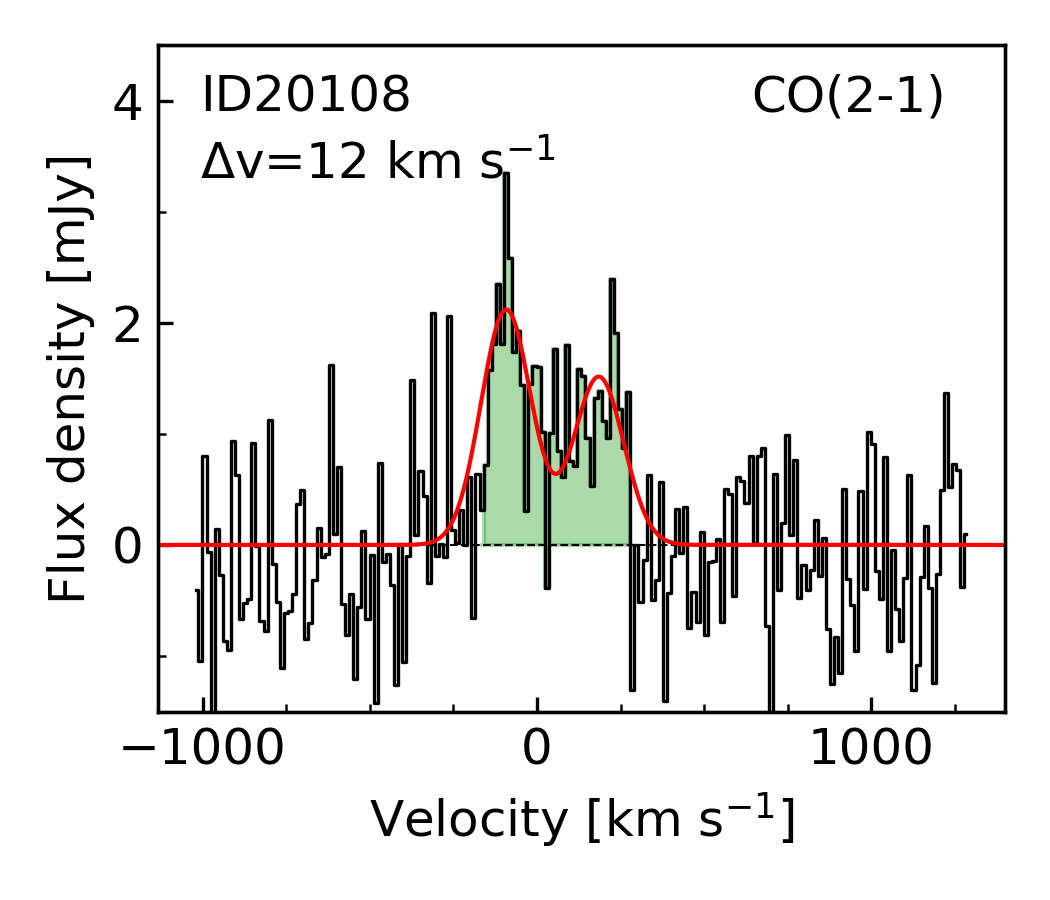}
        \hspace{-8pt}
        \includegraphics[width=0.145\hsize]{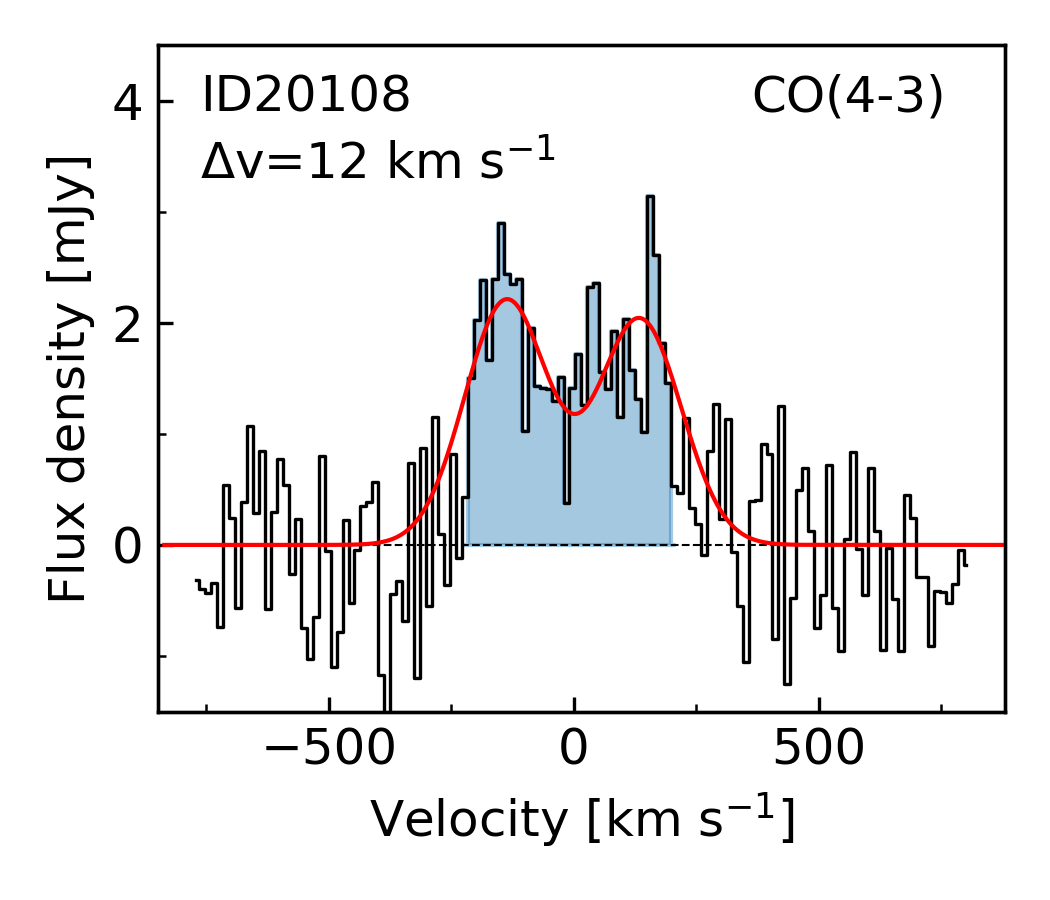}
        \hspace{-8pt}
        \includegraphics[width=0.145\hsize]{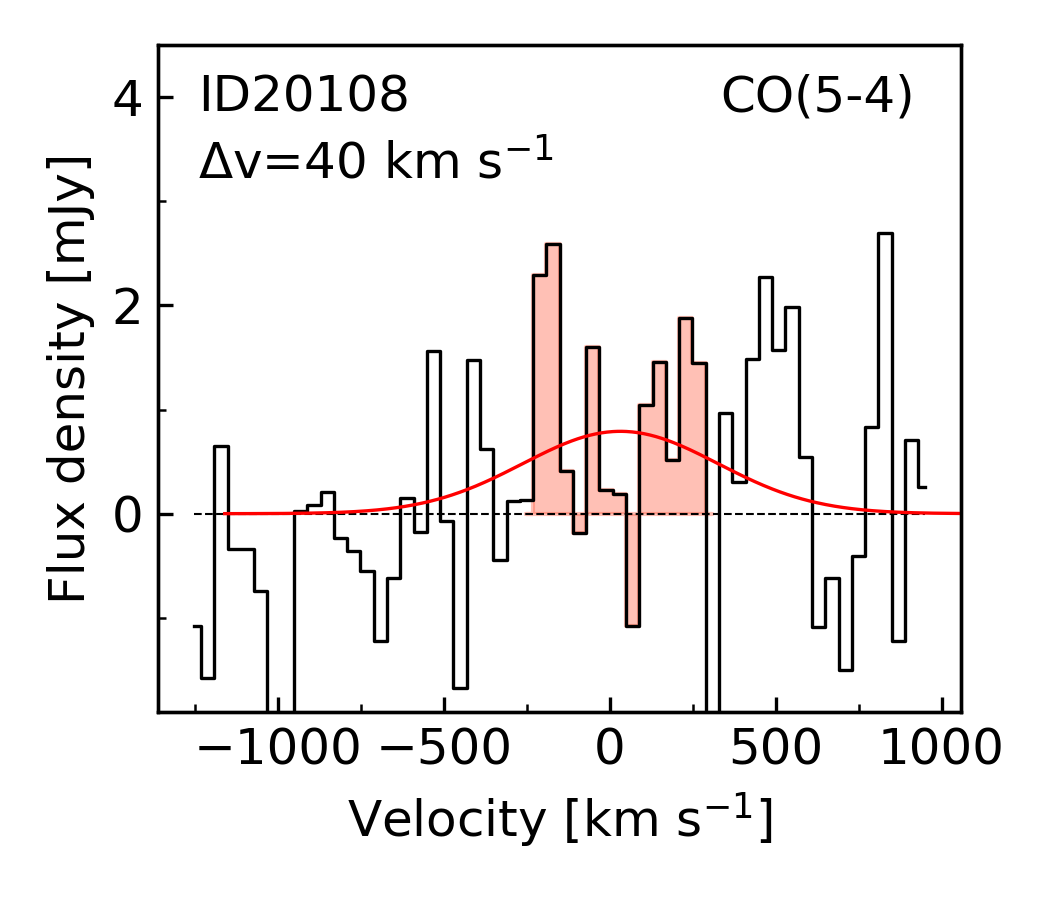}
        \hspace{-8pt}
        \includegraphics[width=0.145\hsize]{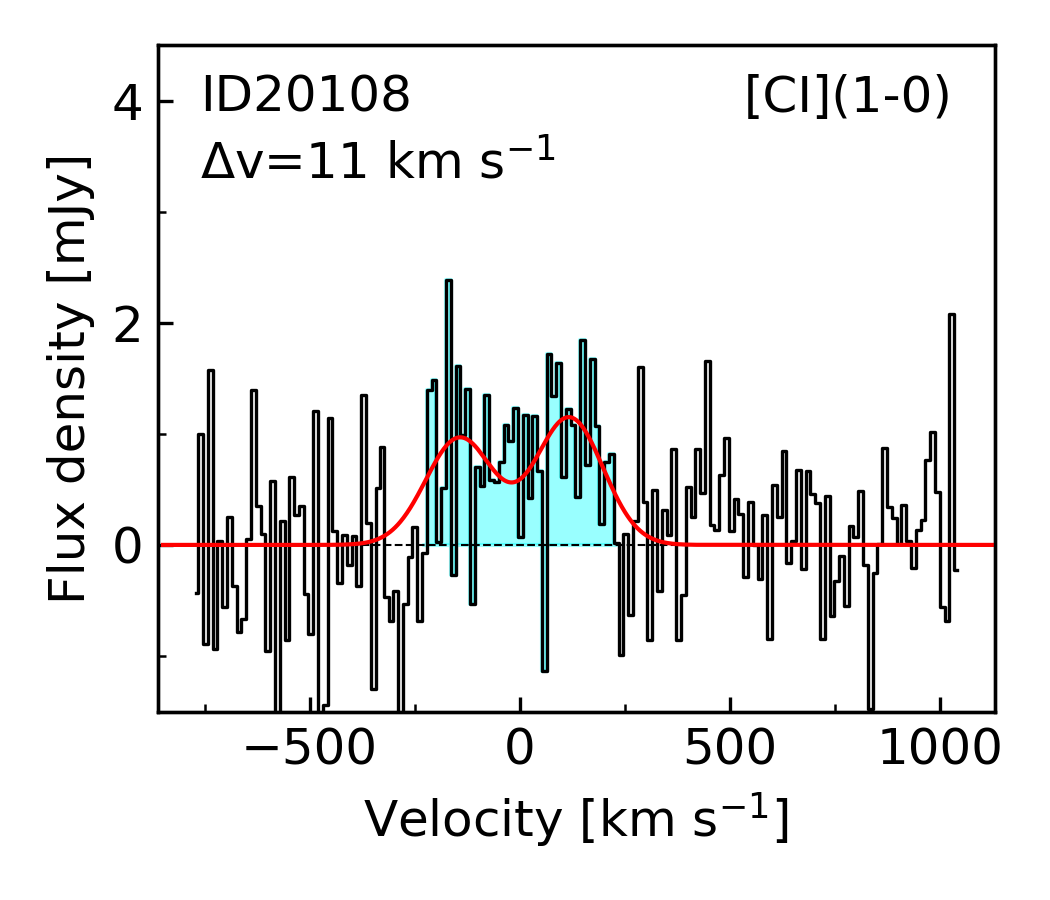}
        \hspace{-8pt}
        \includegraphics[width=0.145\hsize]{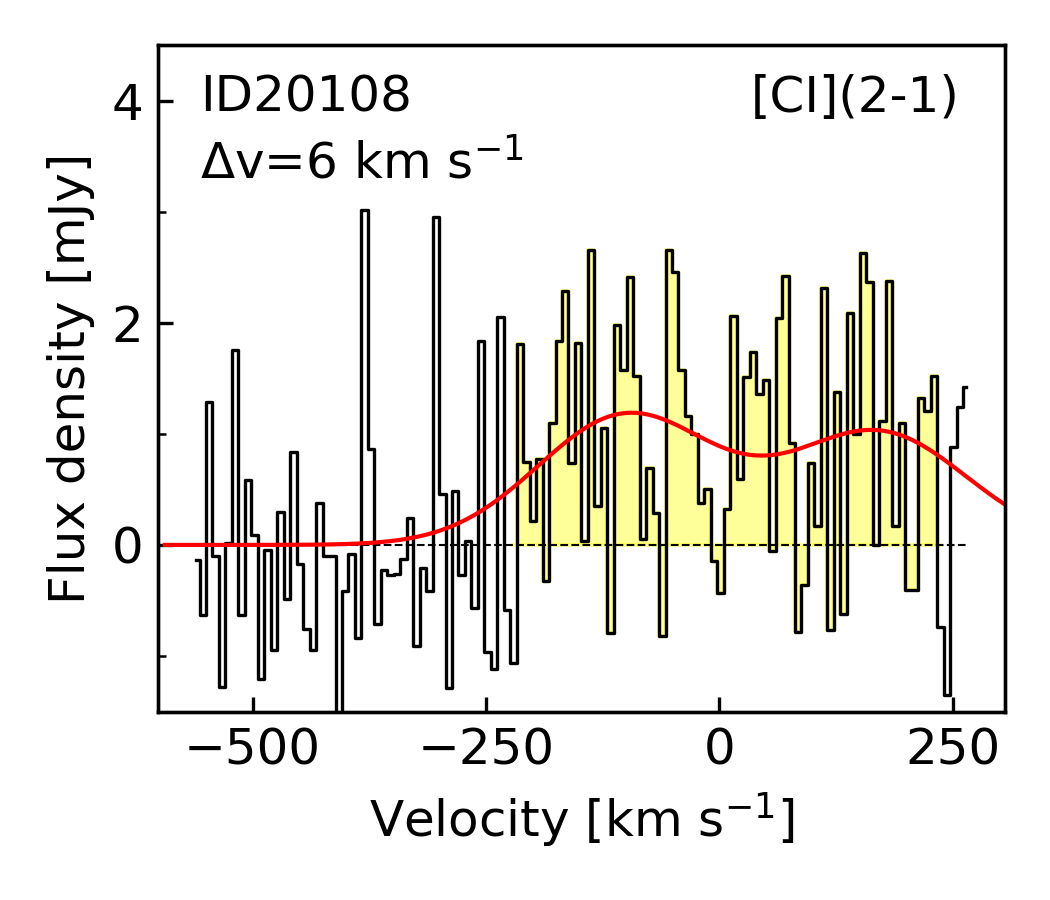} \\
        \vspace{-5pt}
        \includegraphics[width=0.145\hsize]{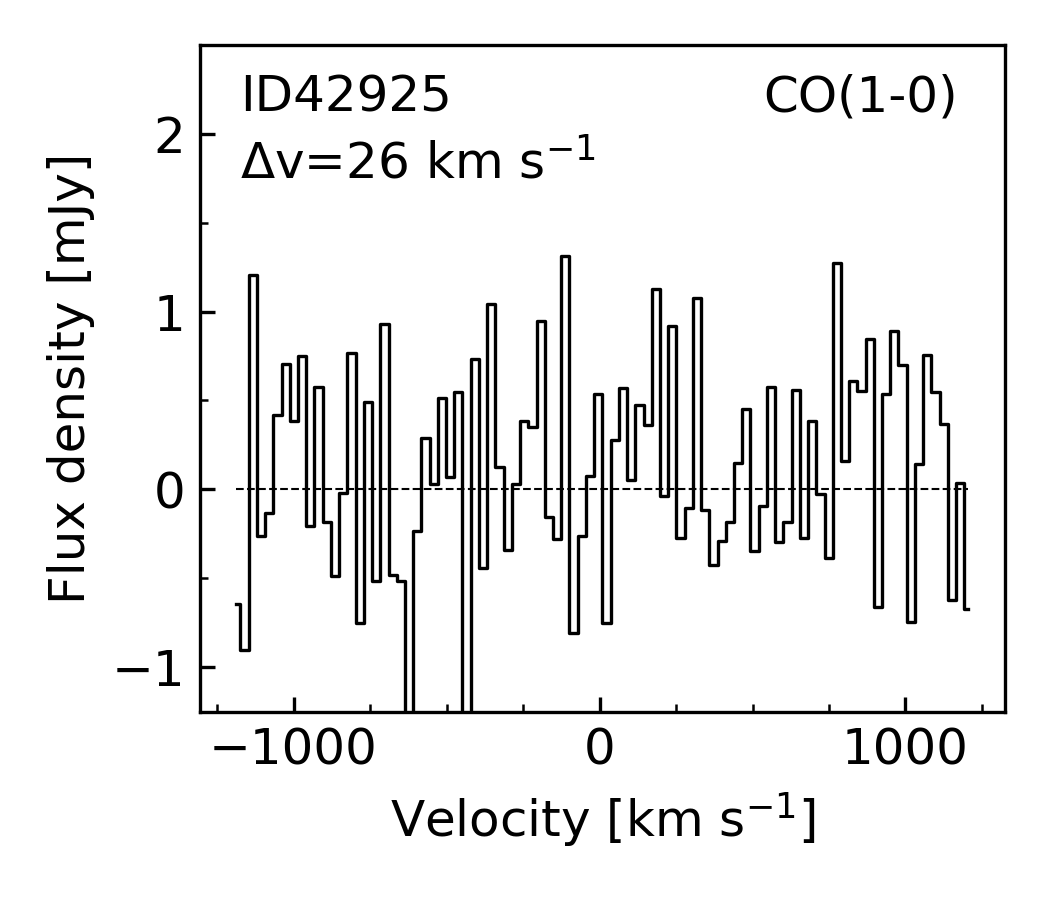}
        \hspace{-8pt}
        \includegraphics[width=0.145\hsize]{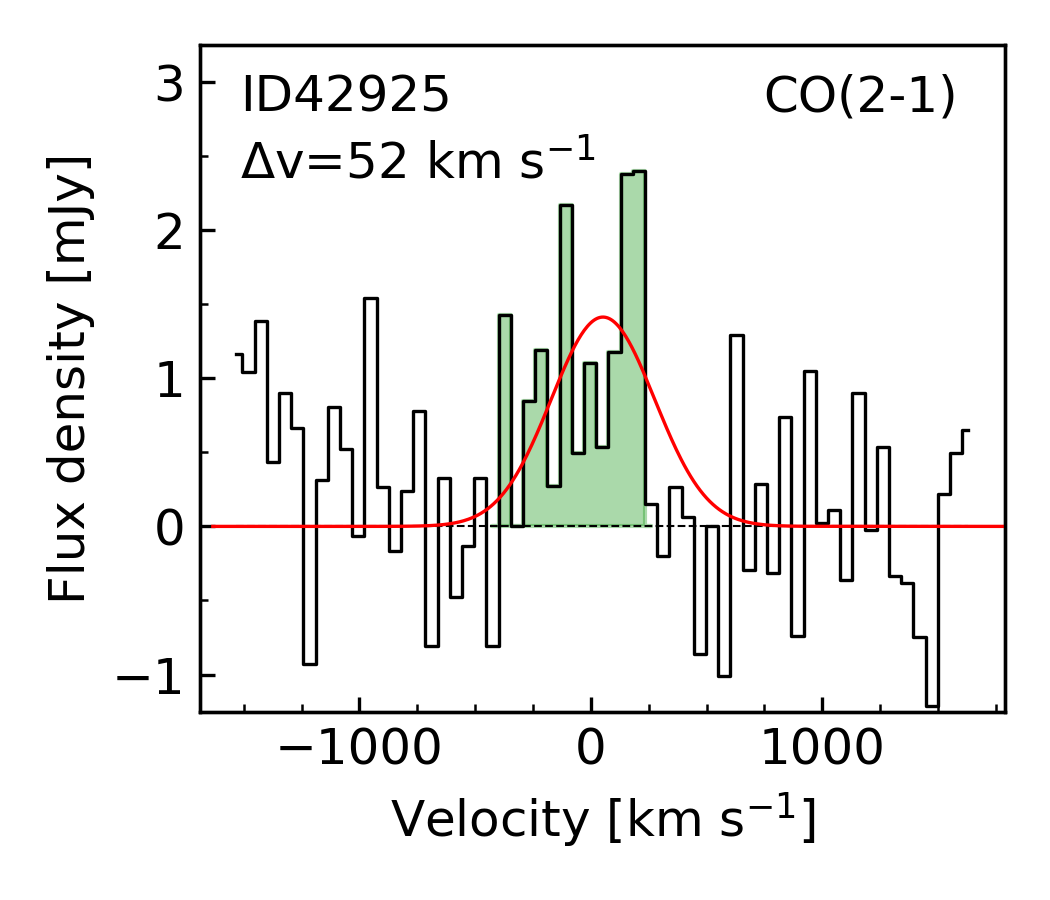}
        \hspace{-8pt}
        \includegraphics[width=0.145\hsize]{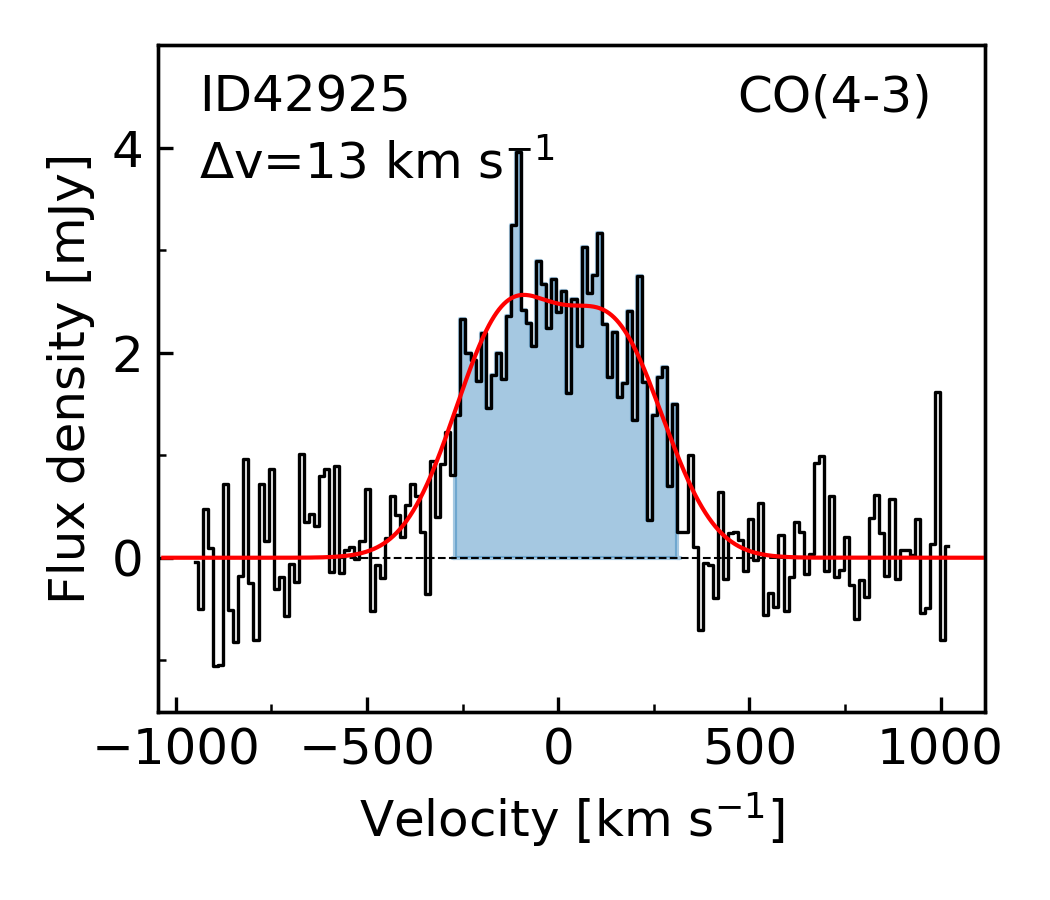}
        \hspace{-8pt}
        \includegraphics[width=0.145\hsize]{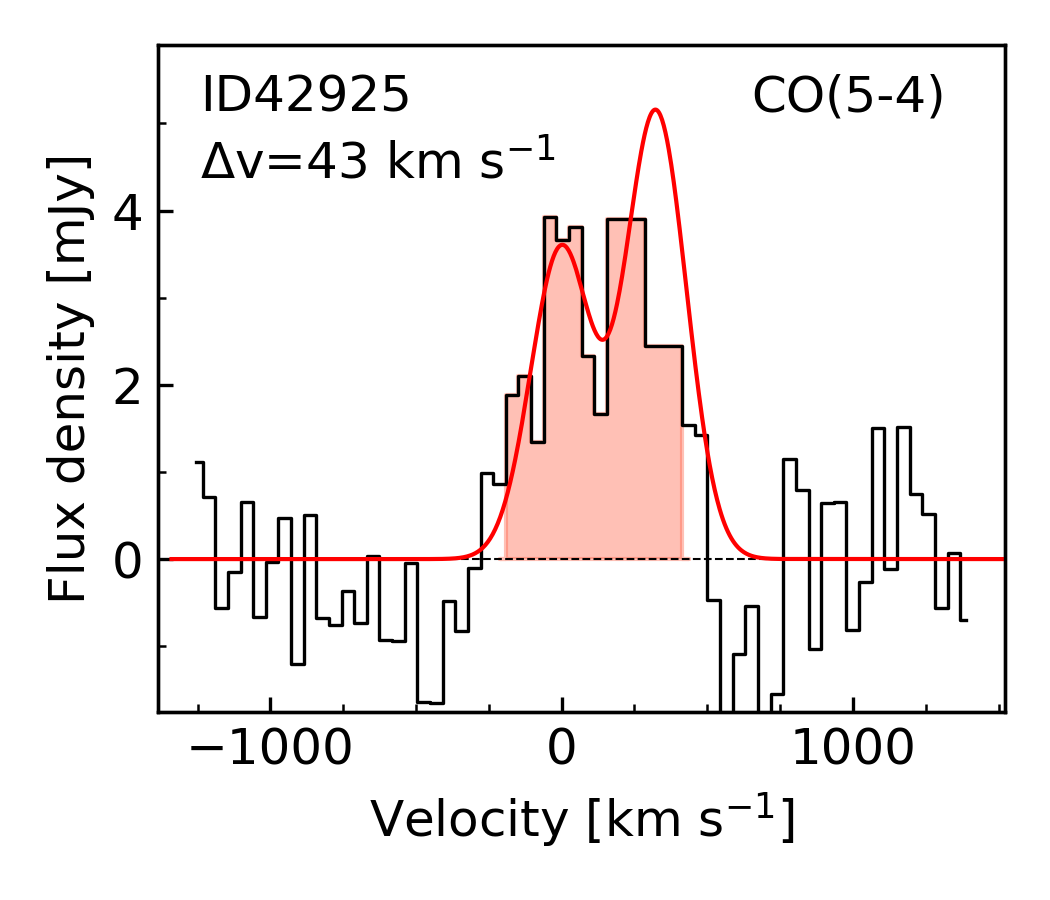}
        \hspace{-8pt}
        \includegraphics[width=0.145\hsize]{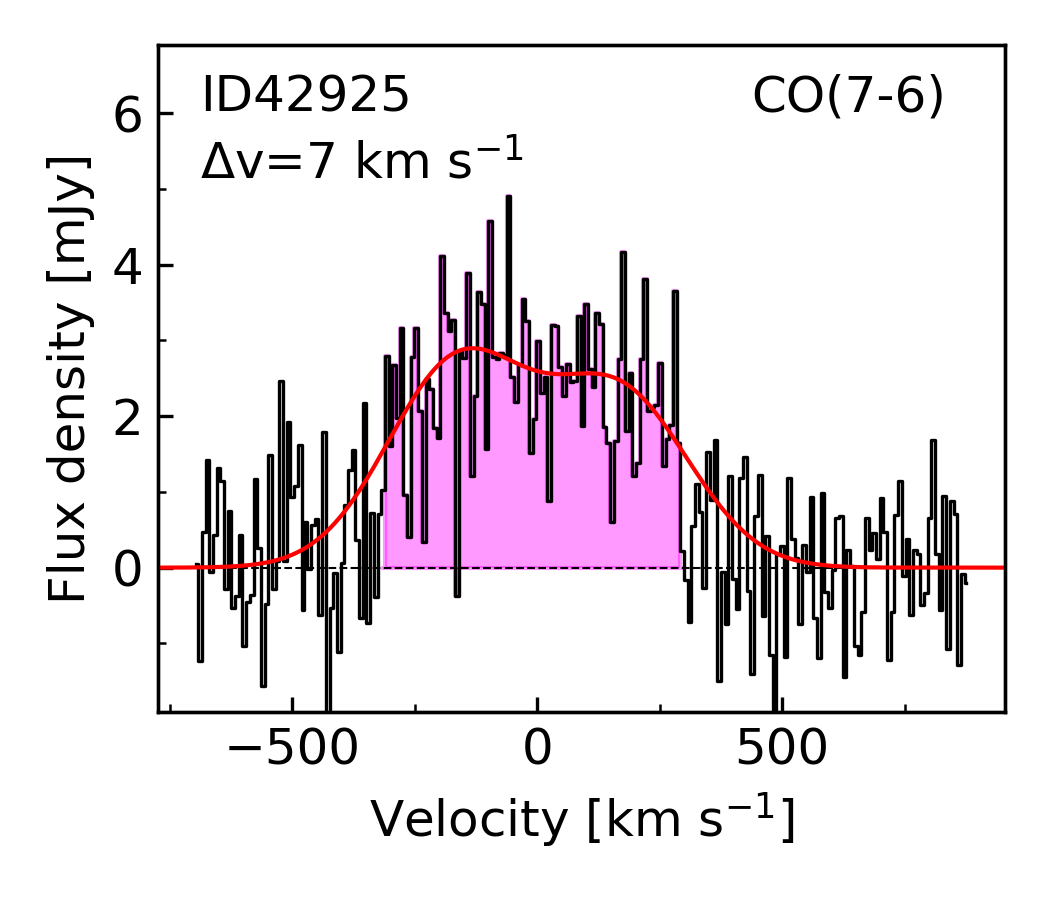}
        \hspace{-8pt}
        \includegraphics[width=0.145\hsize]{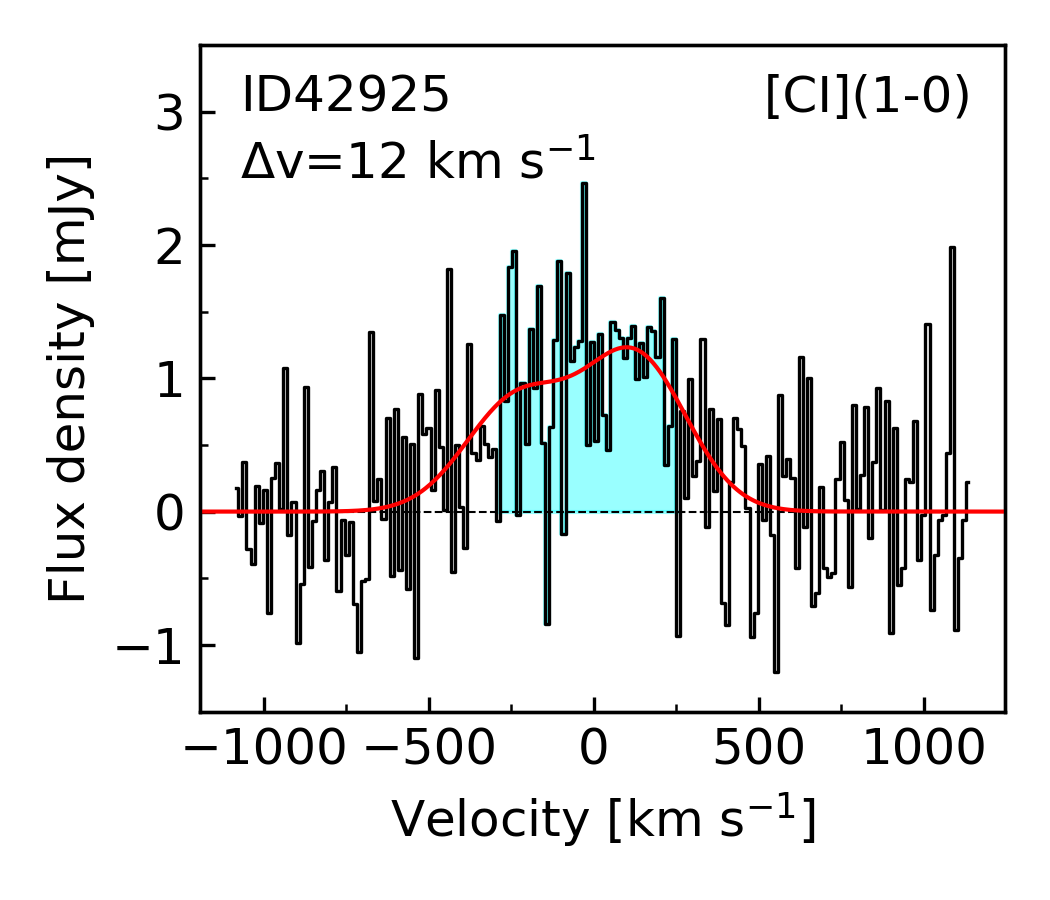} 
        \hspace{-8pt}
        \includegraphics[width=0.145\hsize]{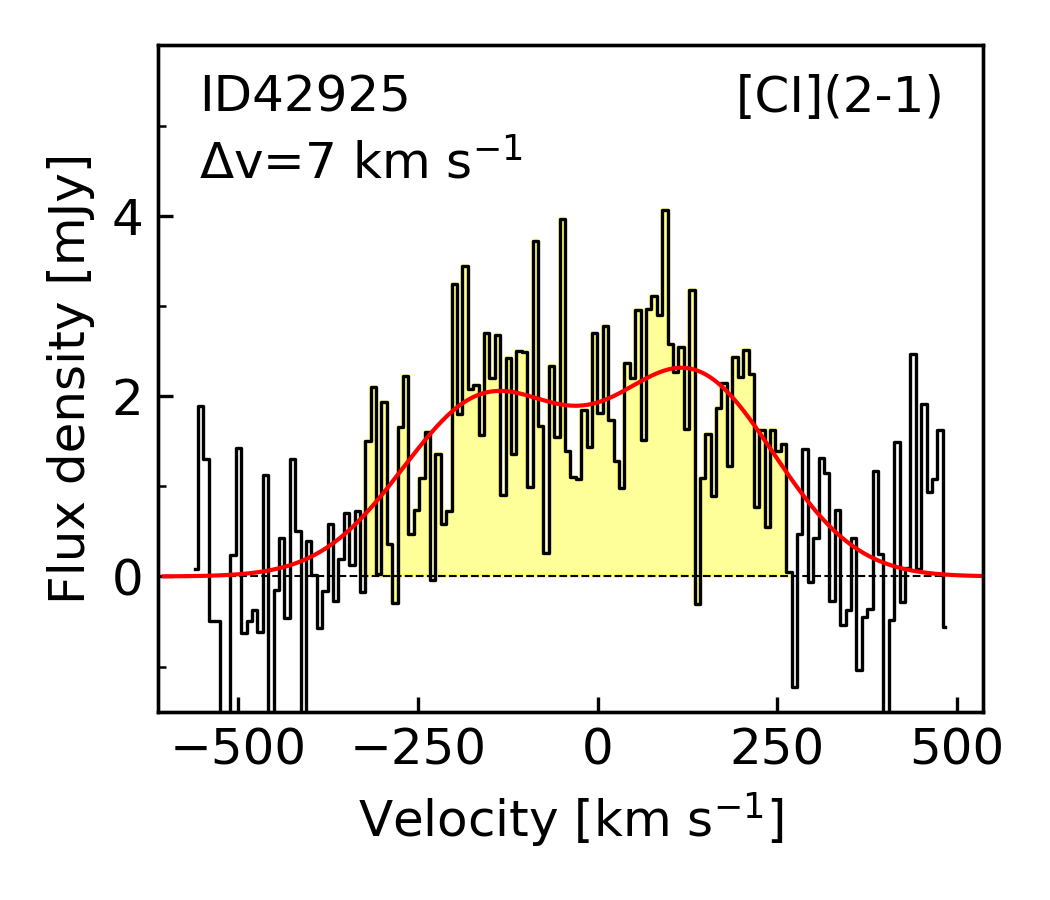} \\ 
        \vspace{-5pt}
        \includegraphics[width=0.145\hsize]{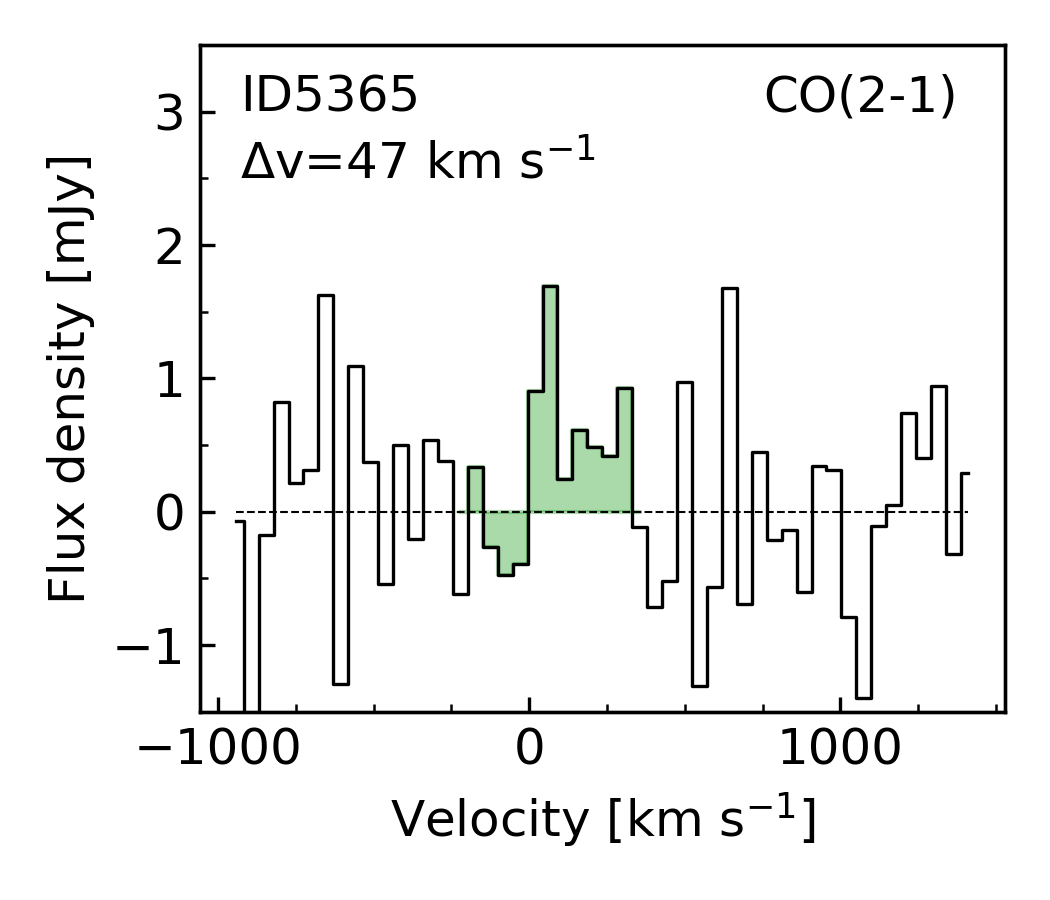}
        \hspace{-8pt}
        \includegraphics[width=0.145\hsize]{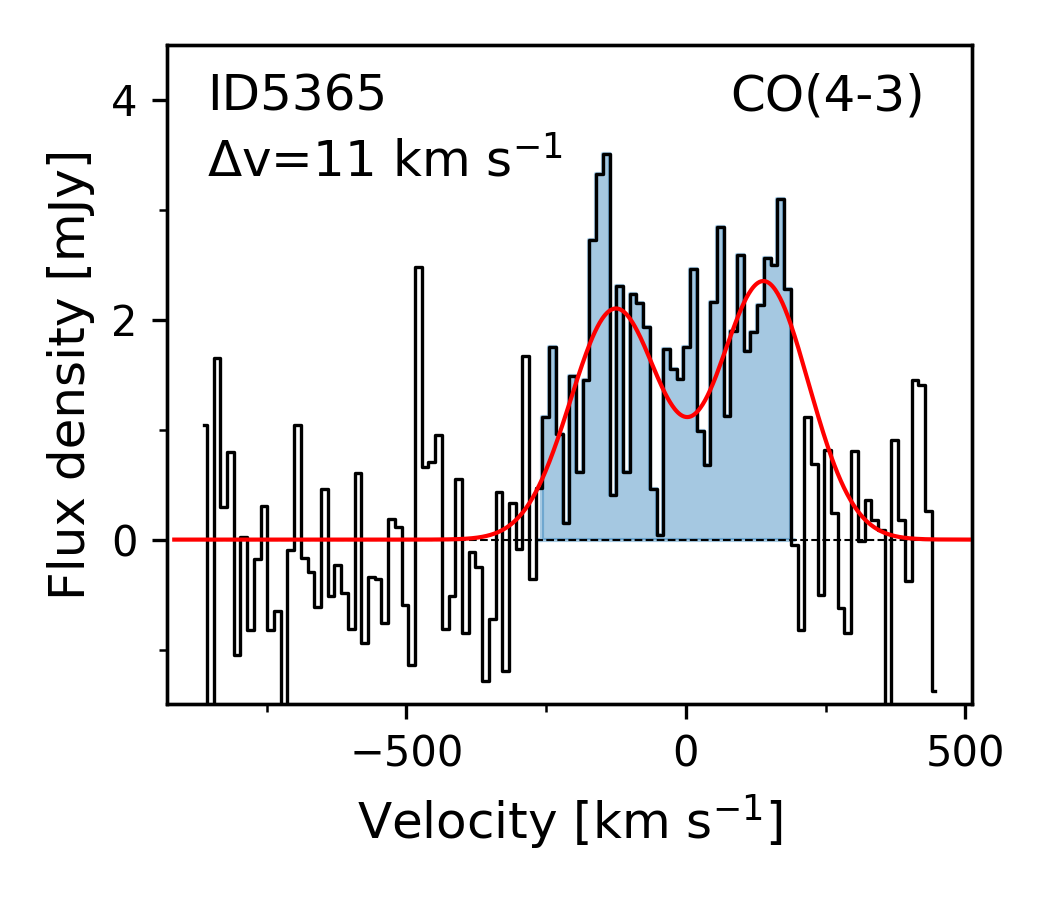}
        \hspace{-8pt}
        \includegraphics[width=0.145\hsize]{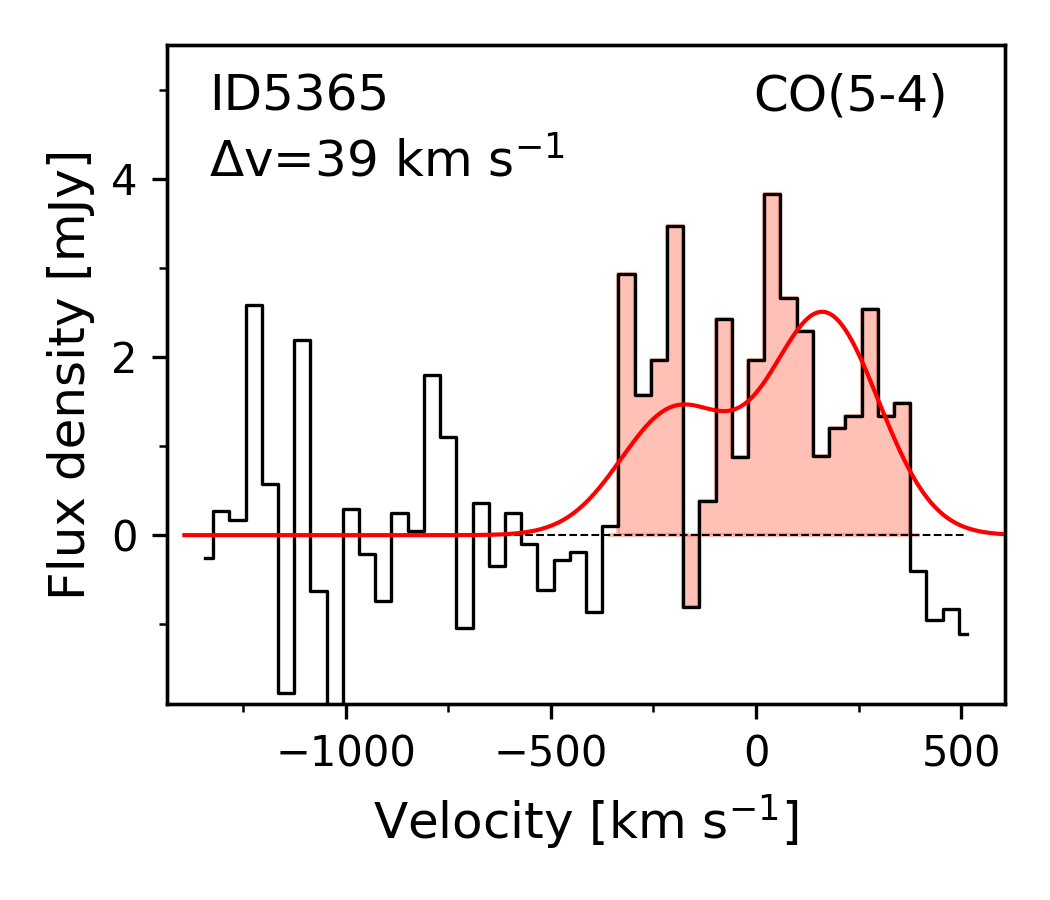}  
        \hspace{-8pt}
        \includegraphics[width=0.145\hsize]{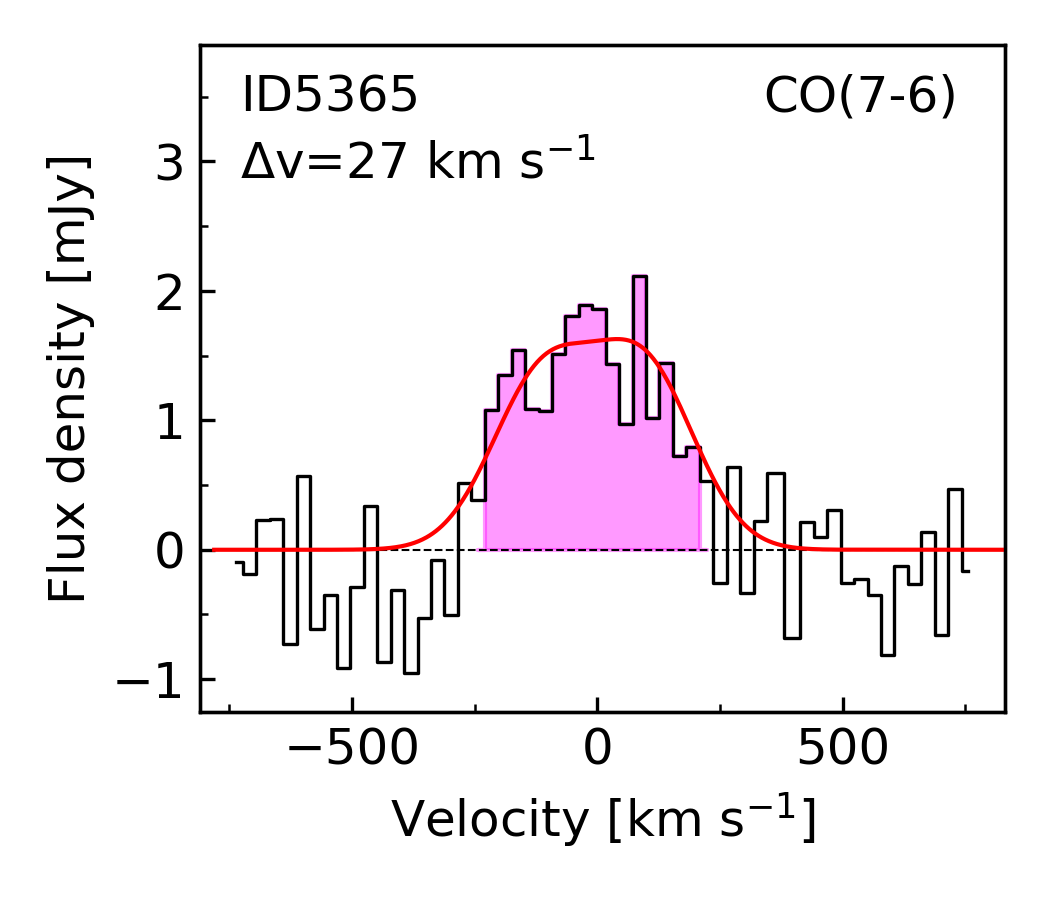}
        \hspace{-8pt}
        \includegraphics[width=0.145\hsize]{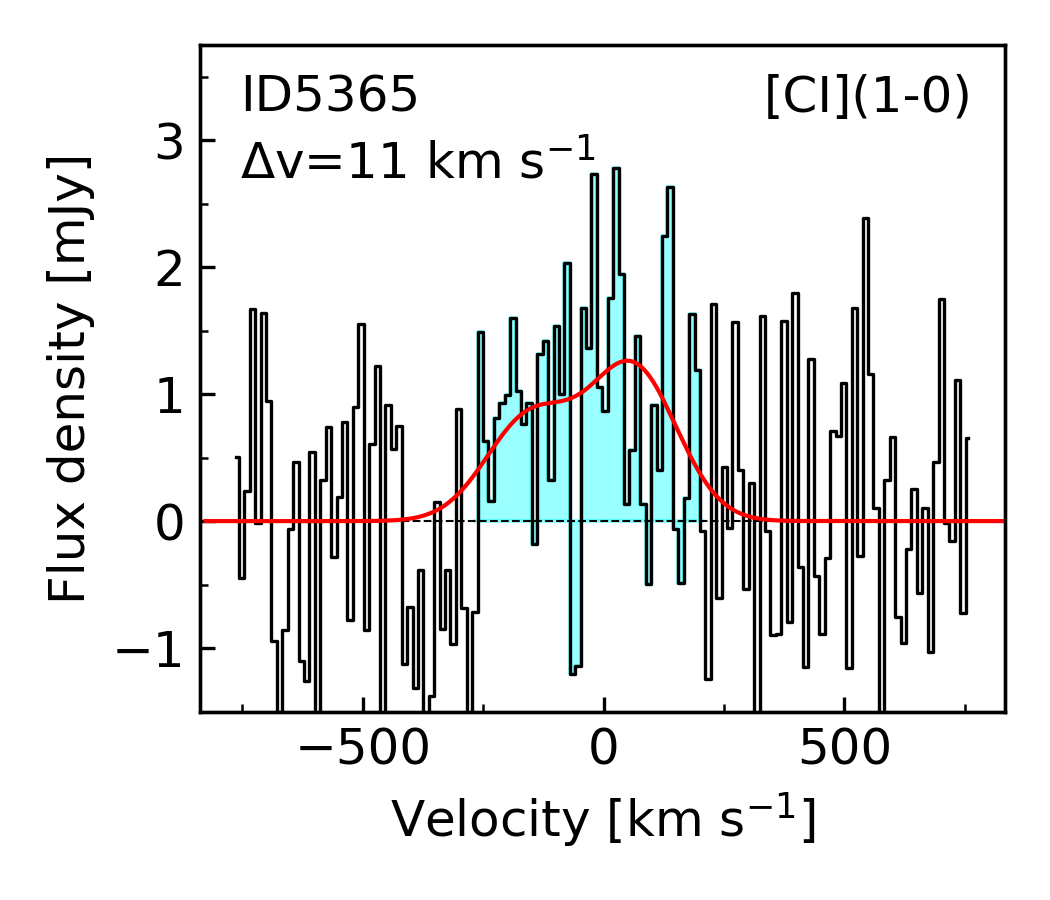}
        \hspace{-8pt}
        \includegraphics[width=0.145\hsize]{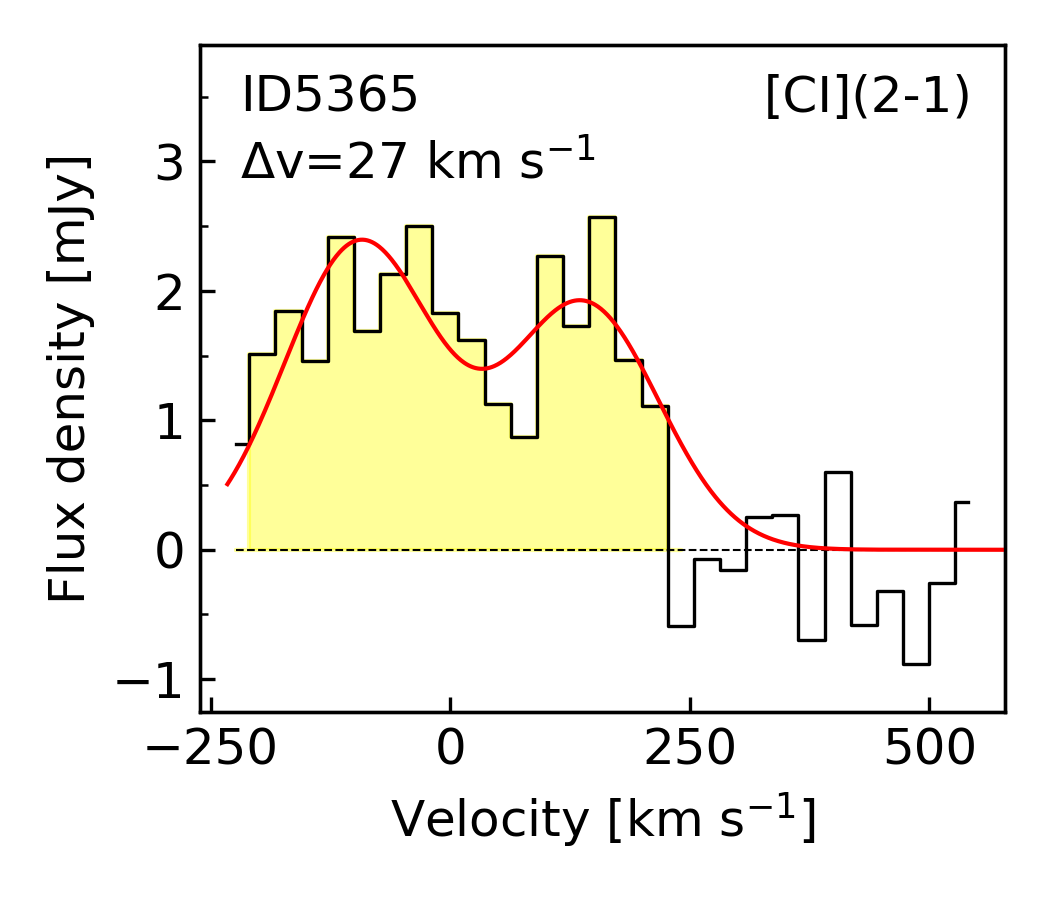} \\
        \vspace{-5pt}
        \includegraphics[width=0.145\hsize]{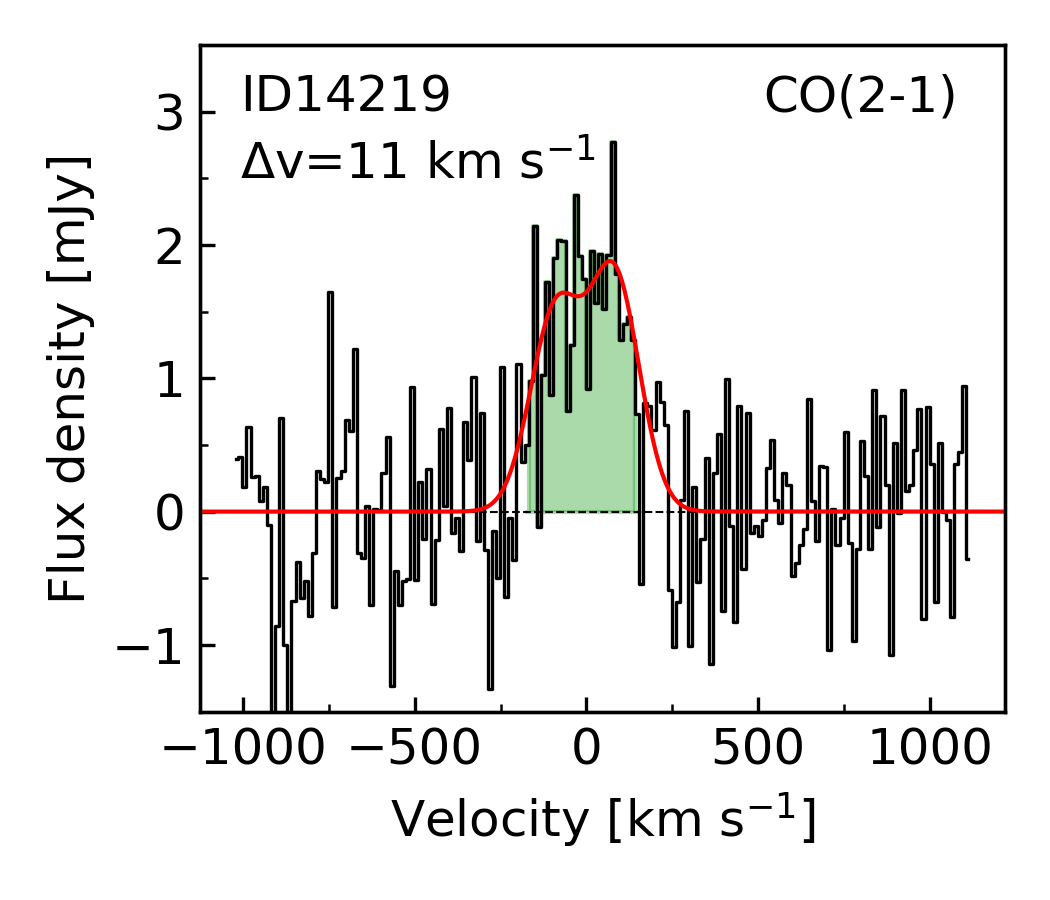}
        \hspace{-8pt}
        \includegraphics[width=0.145\hsize]{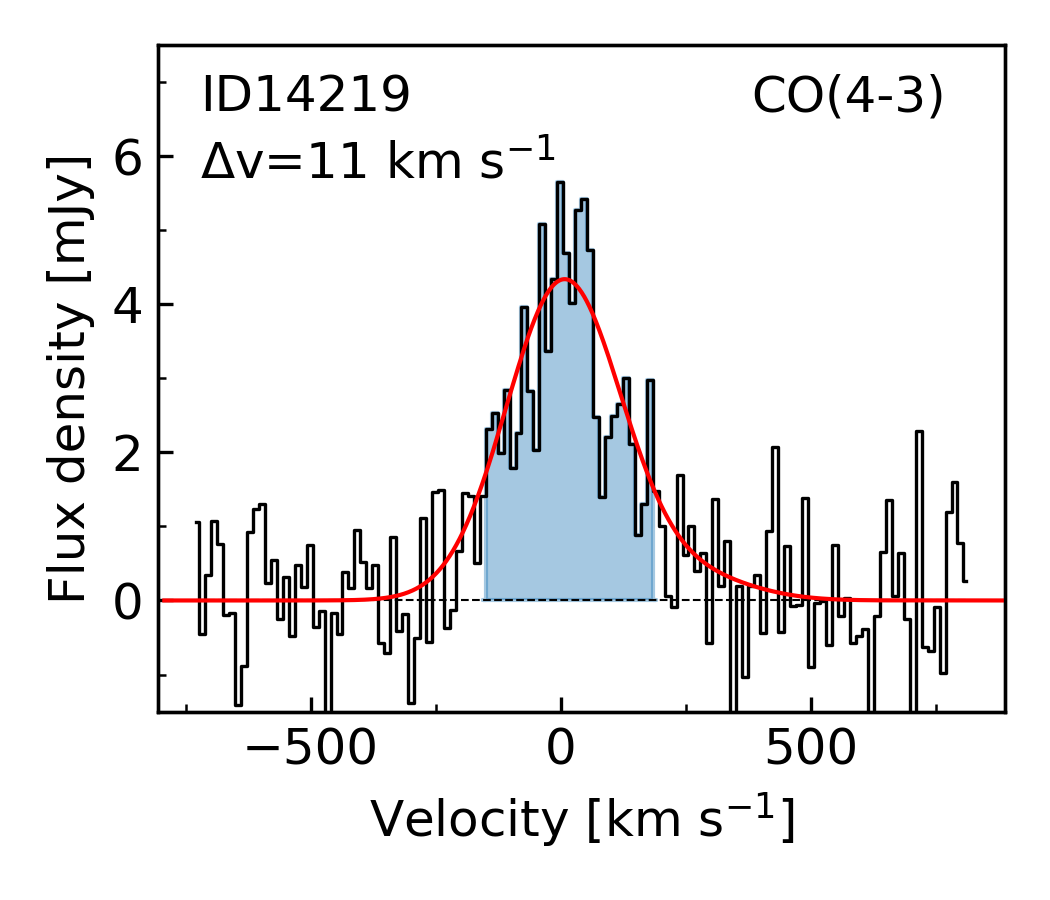}
        \hspace{-8pt}
        \includegraphics[width=0.145\hsize]{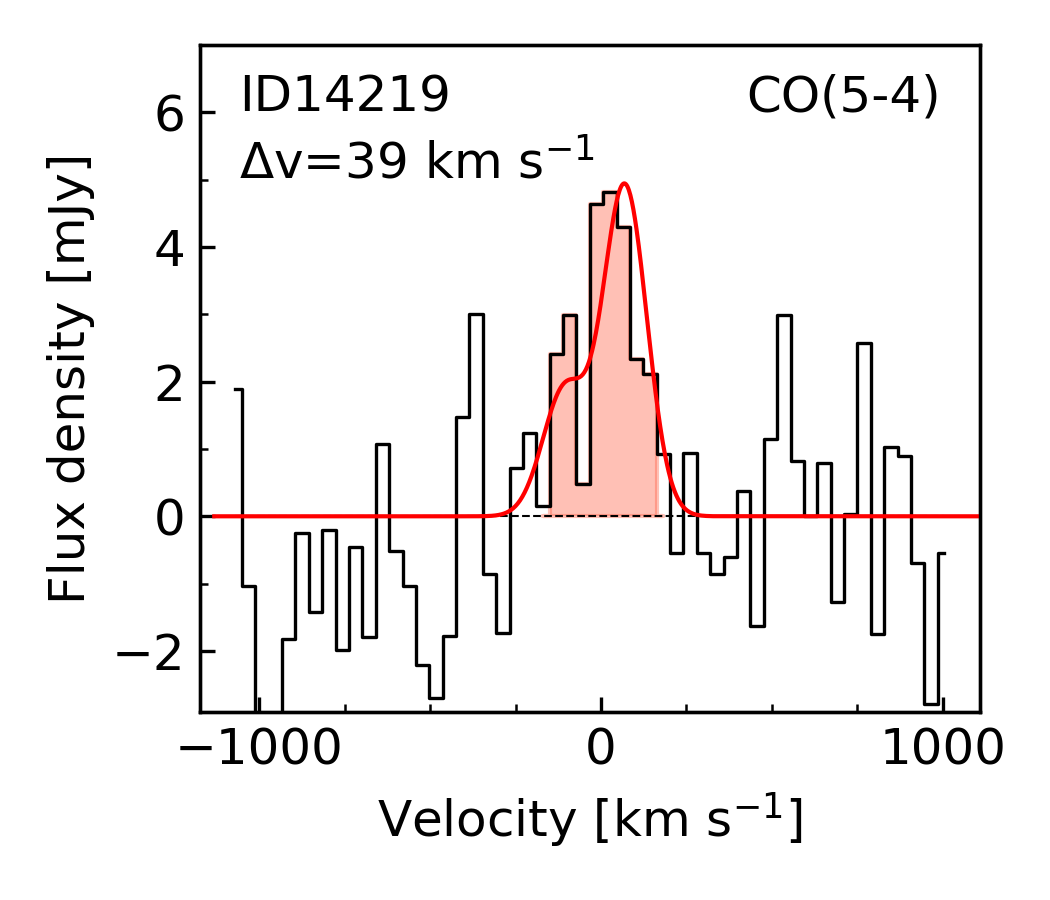} 
        \hspace{-8pt}
        \includegraphics[width=0.145\hsize]{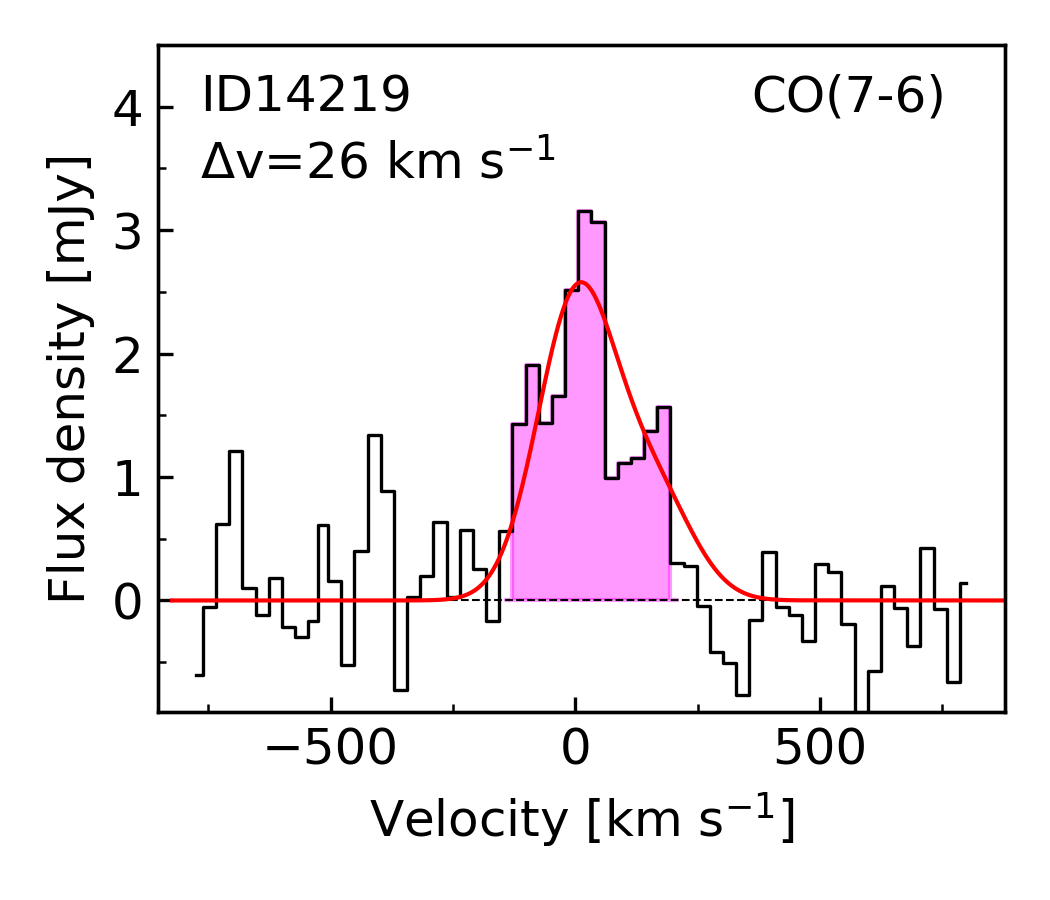}
        \hspace{-8pt}
        \includegraphics[width=0.145\hsize]{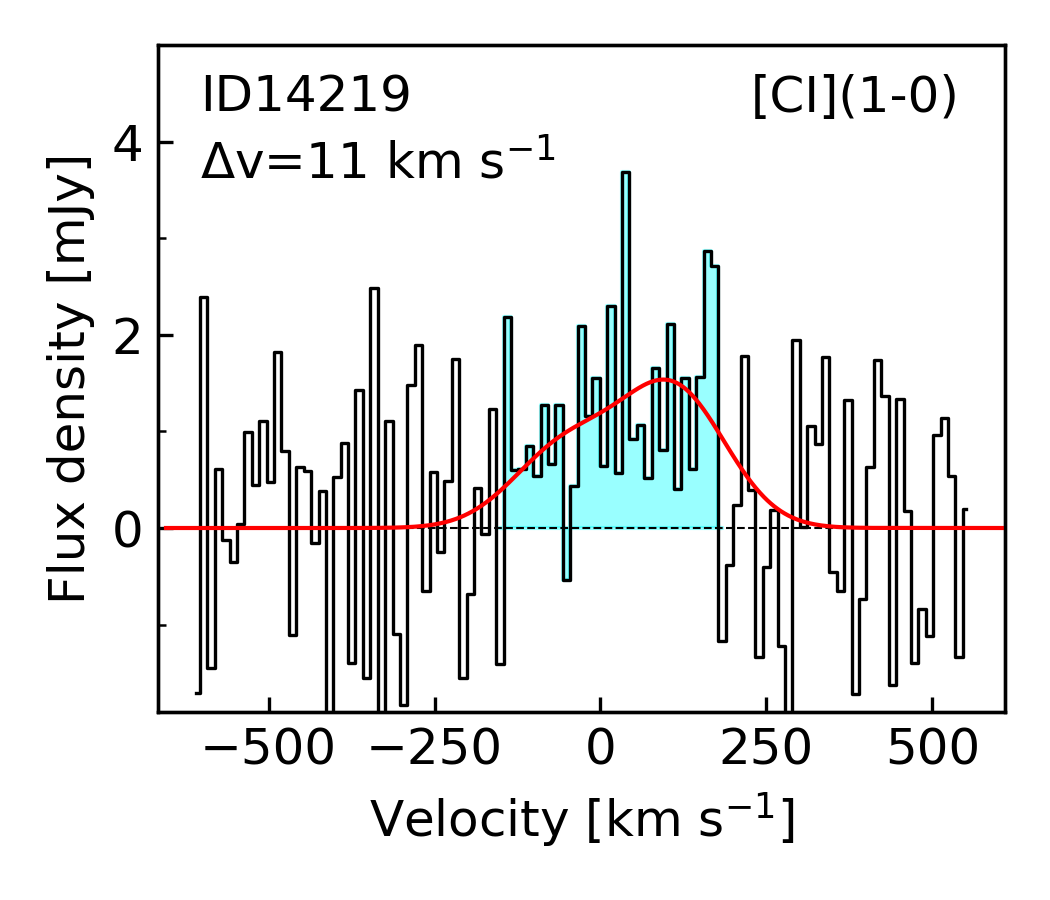}
        \hspace{-8pt}
        \includegraphics[width=0.145\hsize]{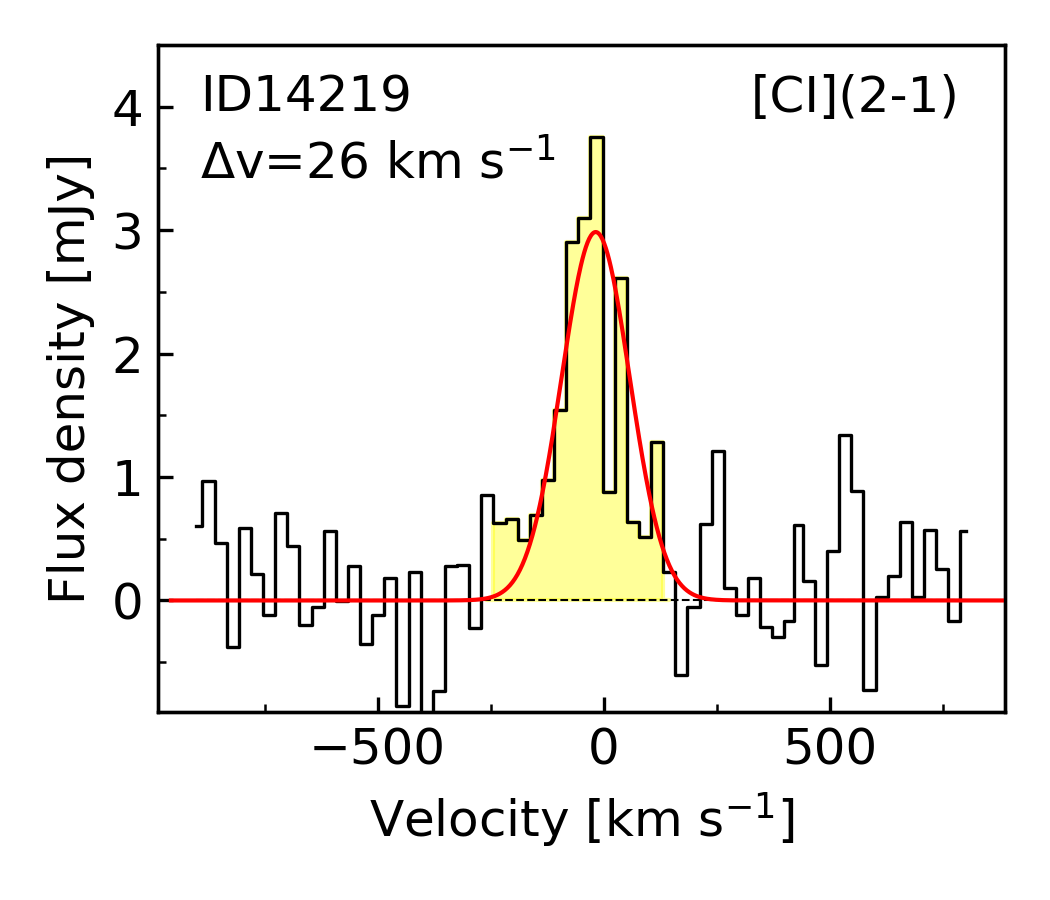} \\ 
        \vspace{-5pt}
        \includegraphics[width=0.145\hsize]{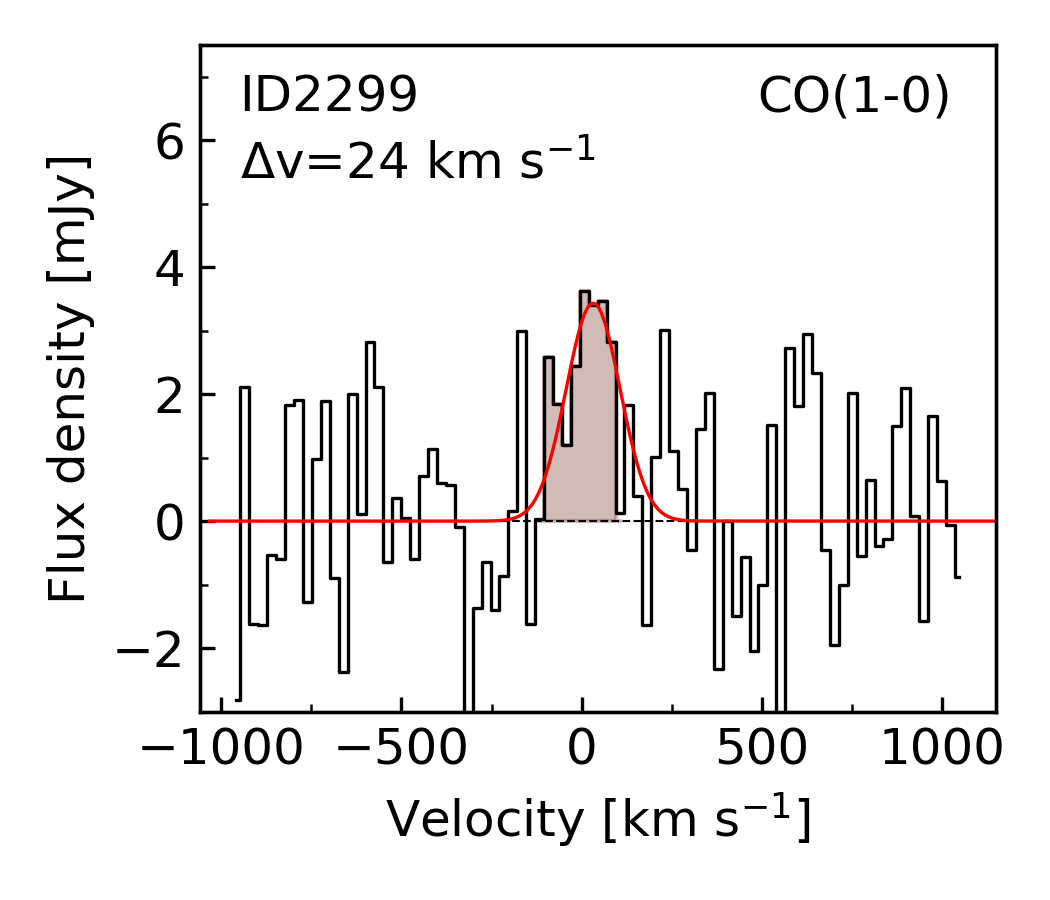}
        \hspace{-8pt}
        \includegraphics[width=0.145\hsize]{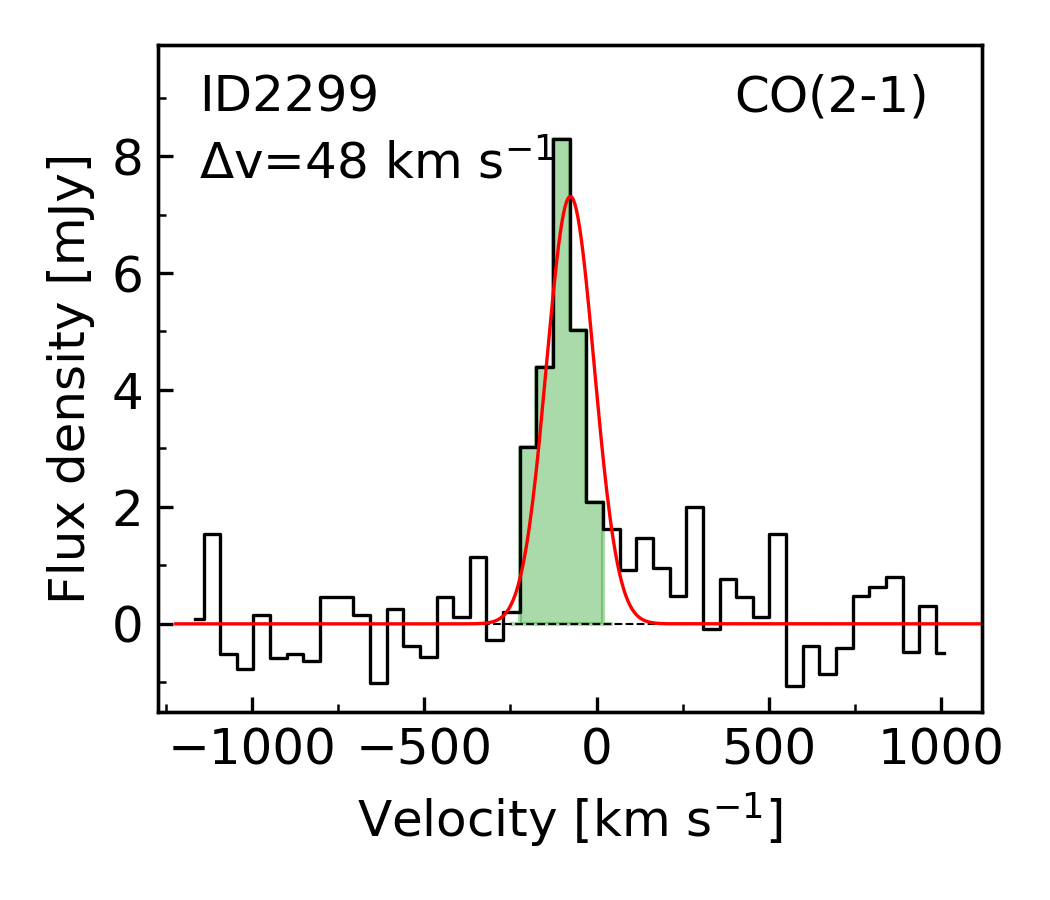}
        \hspace{-8pt}
        \includegraphics[width=0.145\hsize]{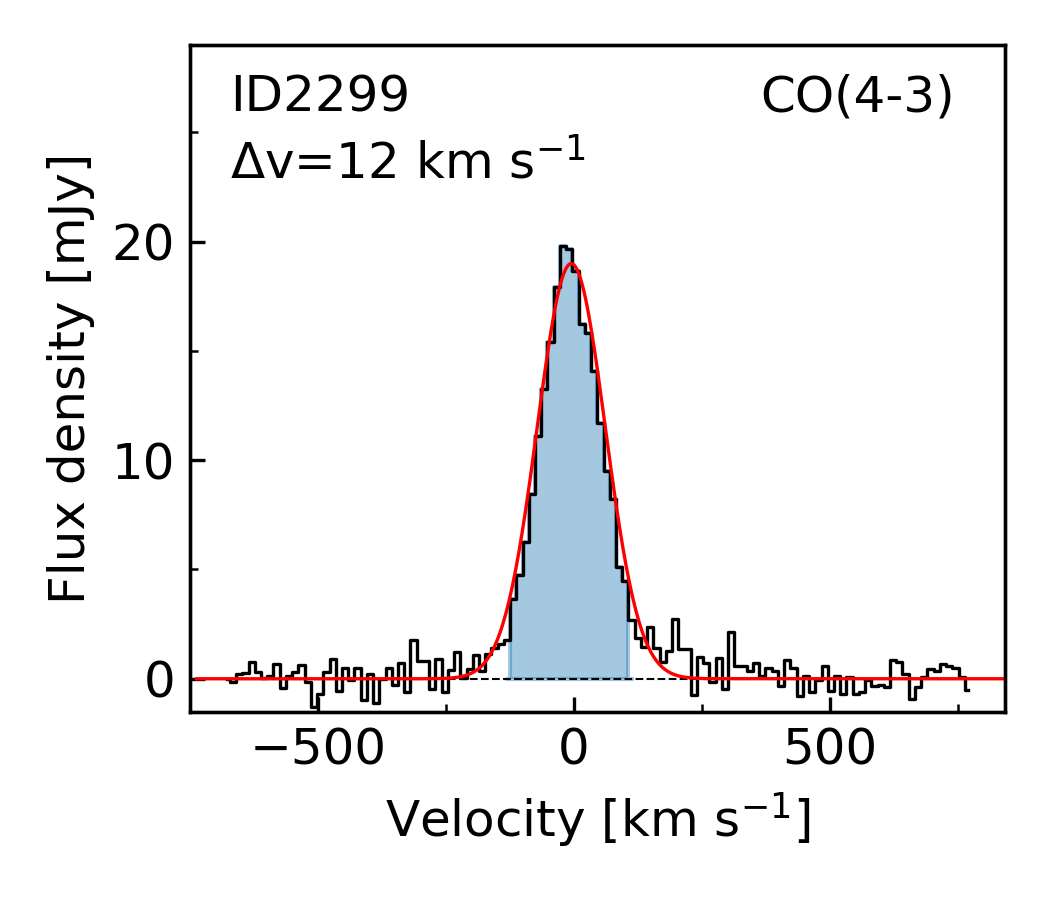}
        \hspace{-8pt}
        \includegraphics[width=0.145\hsize]{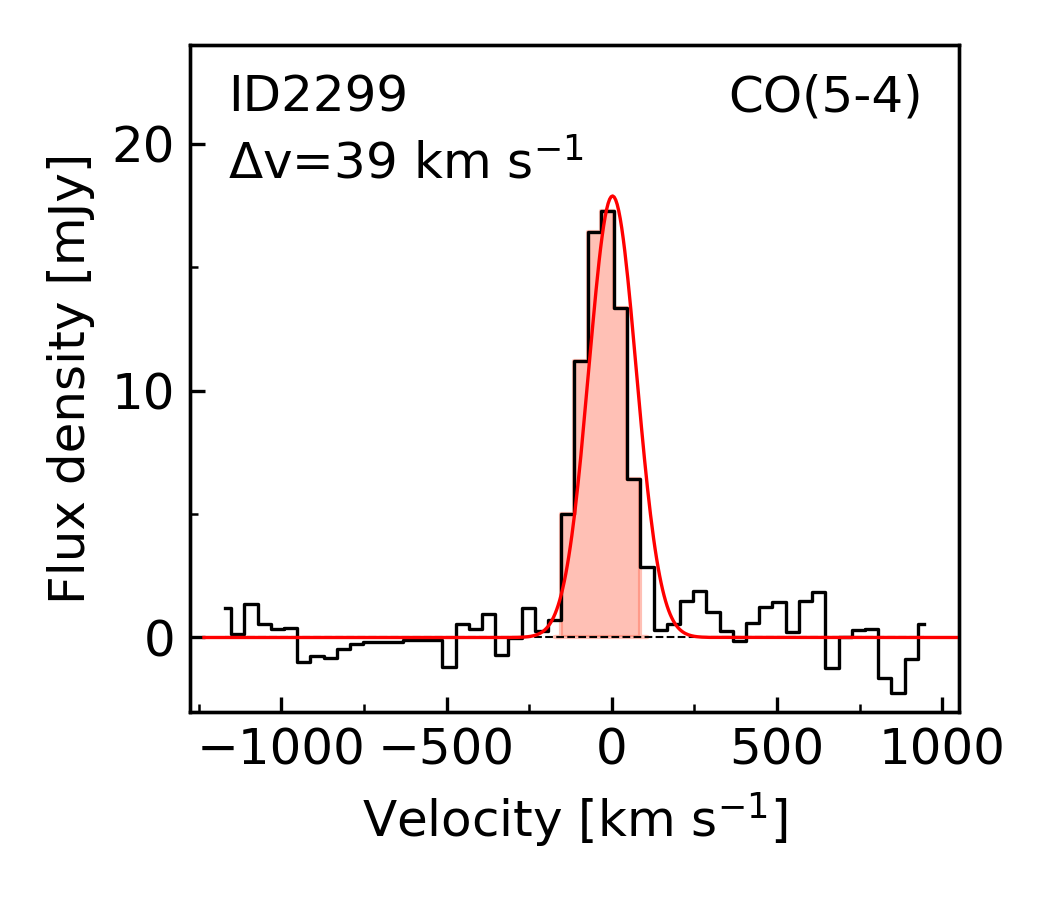}
        \hspace{-8pt}
        \includegraphics[width=0.145\hsize]{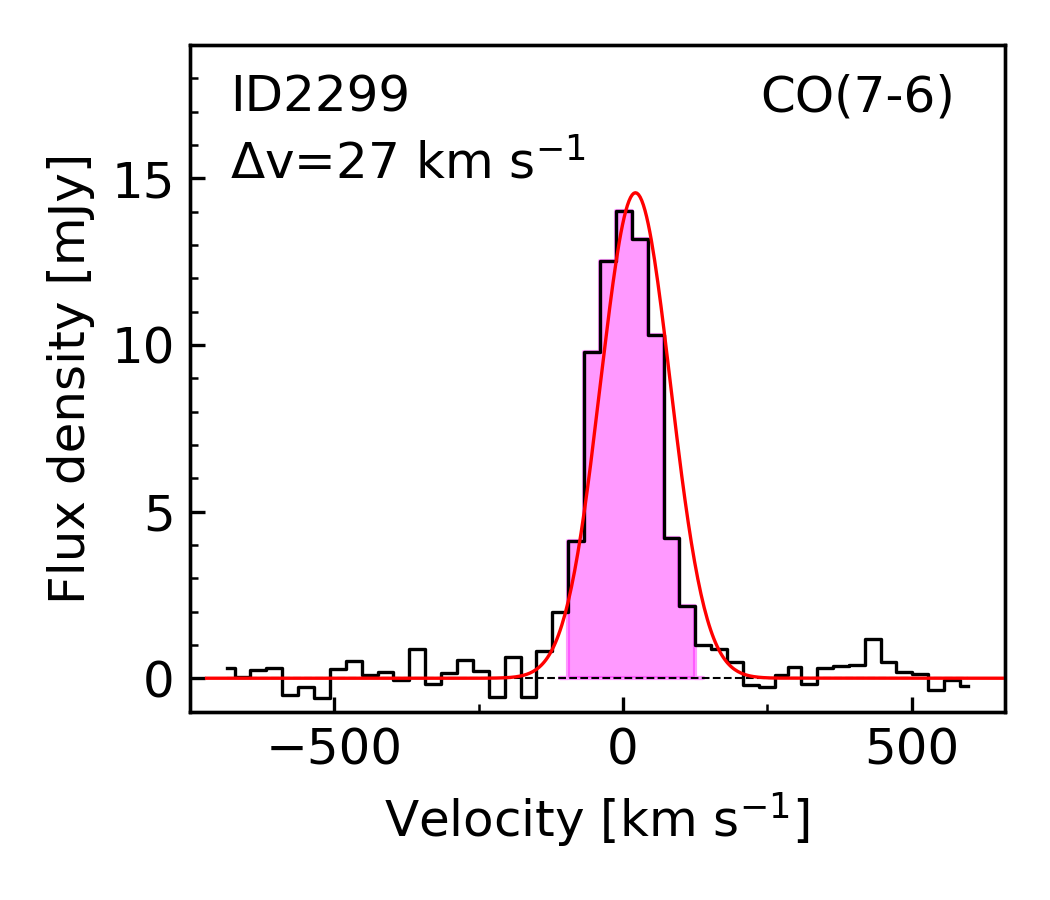}
        \hspace{-8pt}
        \includegraphics[width=0.145\hsize]{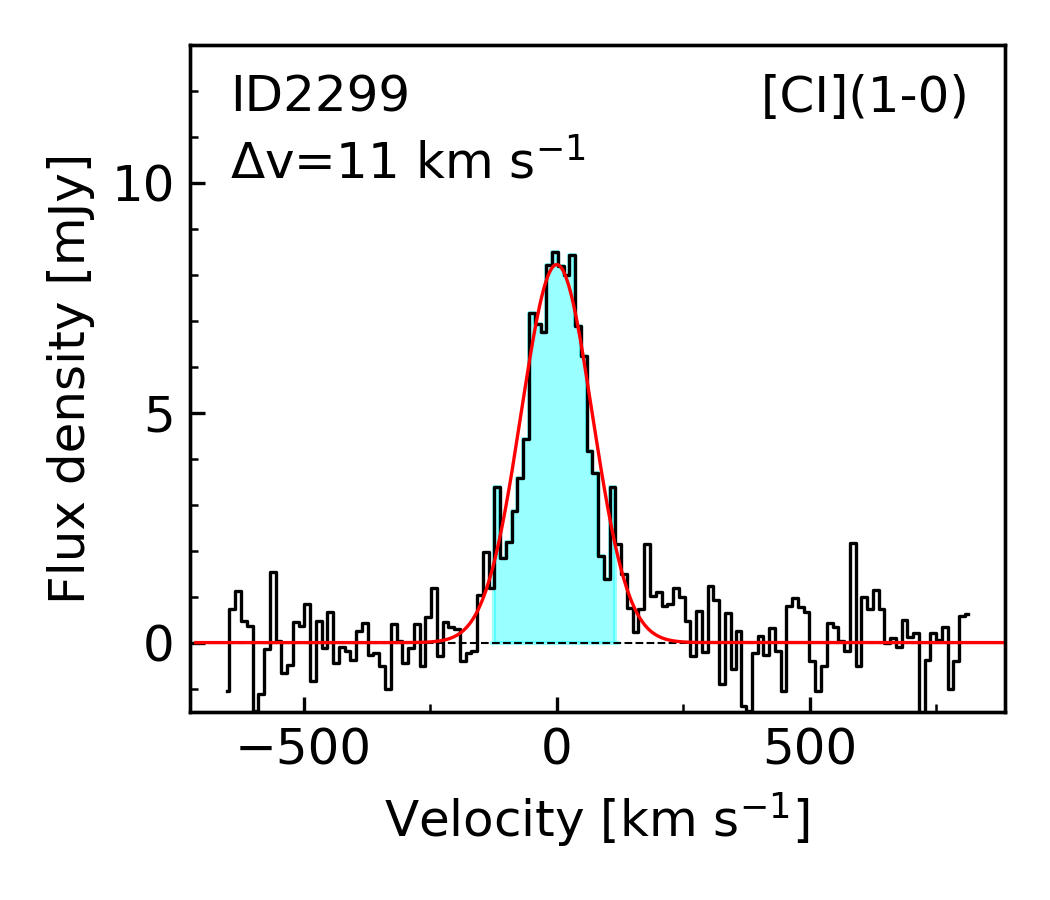} 
        \hspace{-8pt}
        \includegraphics[width=0.145\hsize]{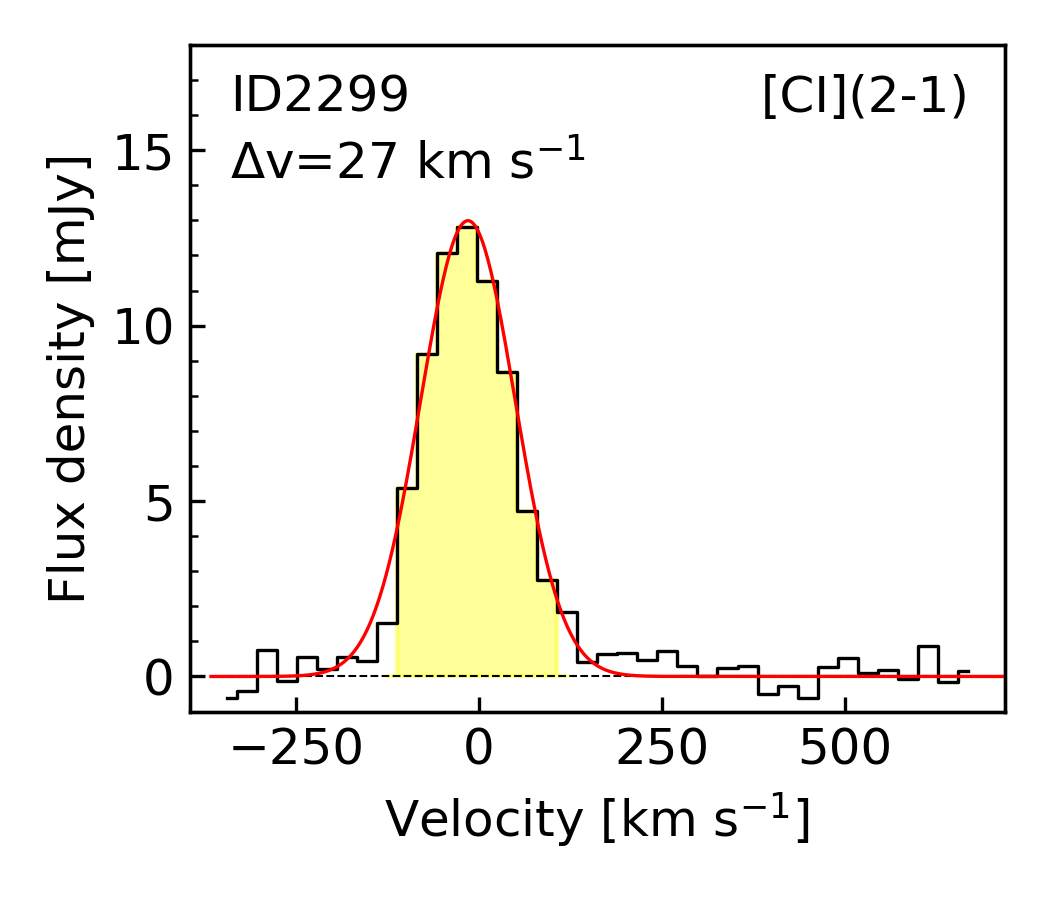} \\ 
        \vspace{-5pt}
        \includegraphics[width=0.145\hsize]{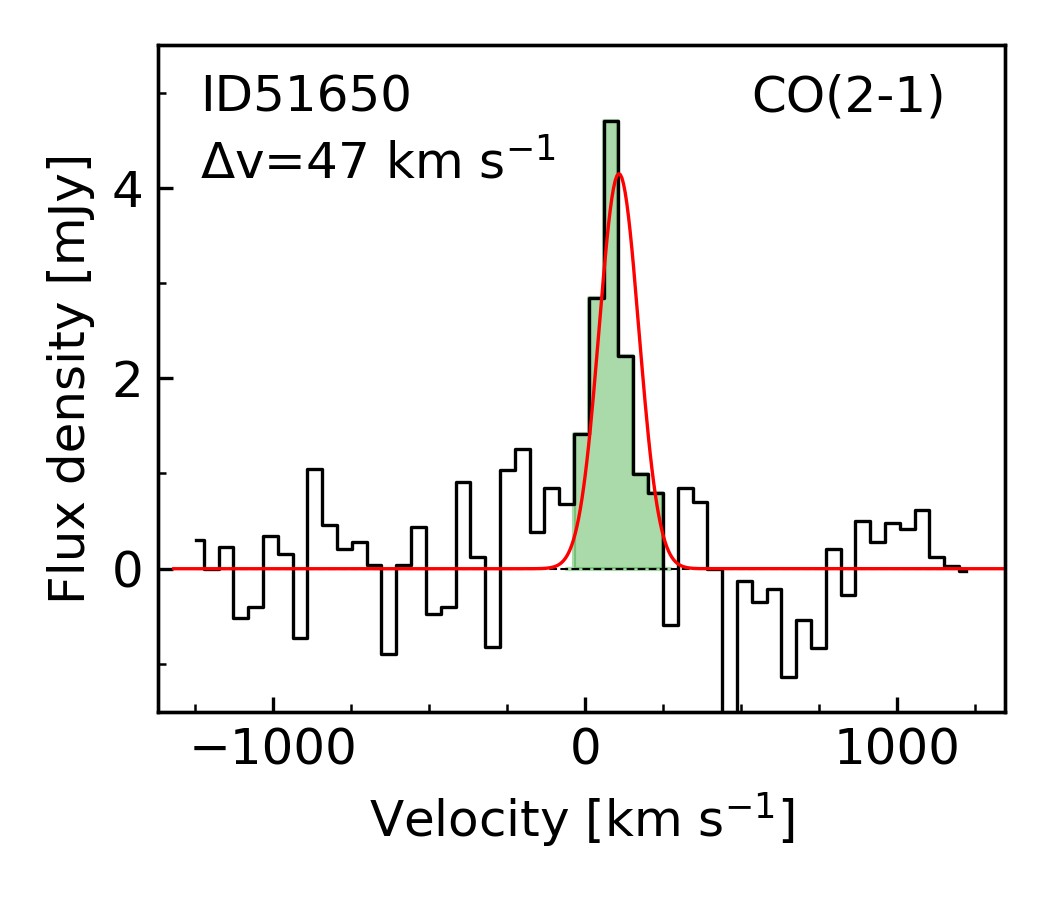}
        \hspace{-8pt}
        \includegraphics[width=0.145\hsize]{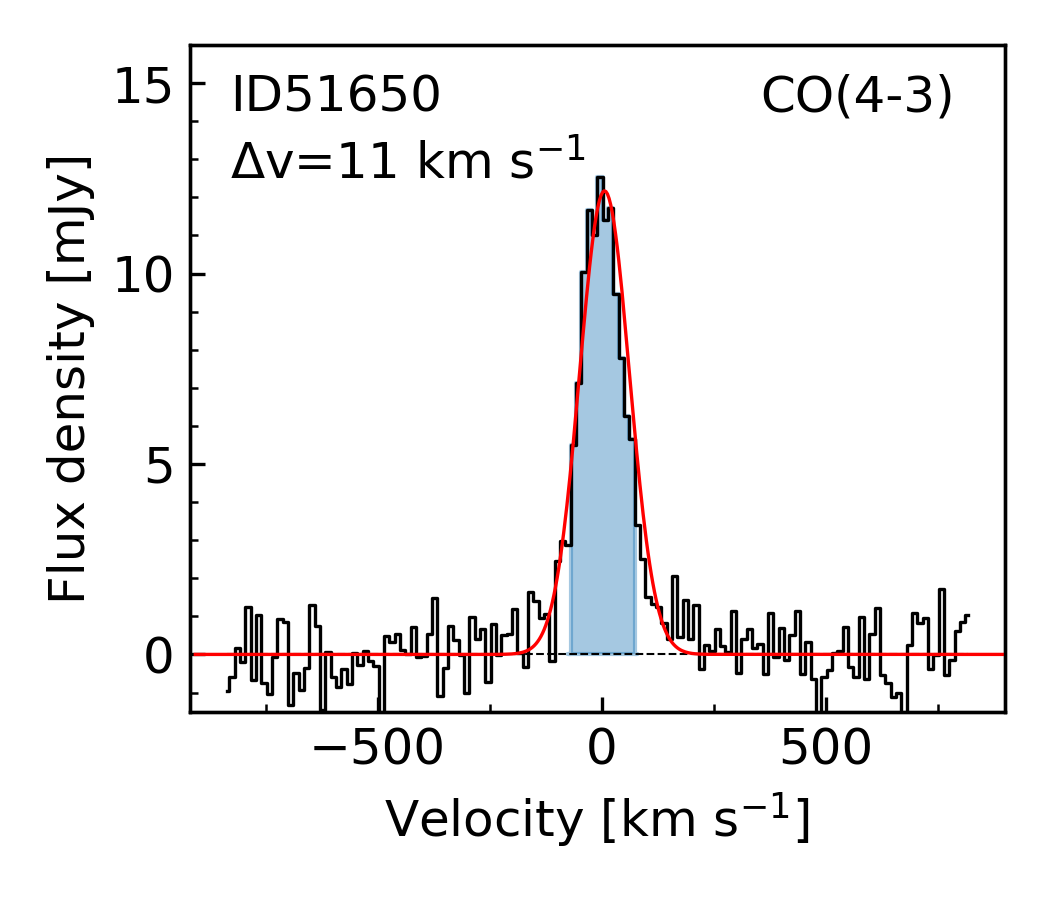}
        \hspace{-8pt}
        \includegraphics[width=0.145\hsize]{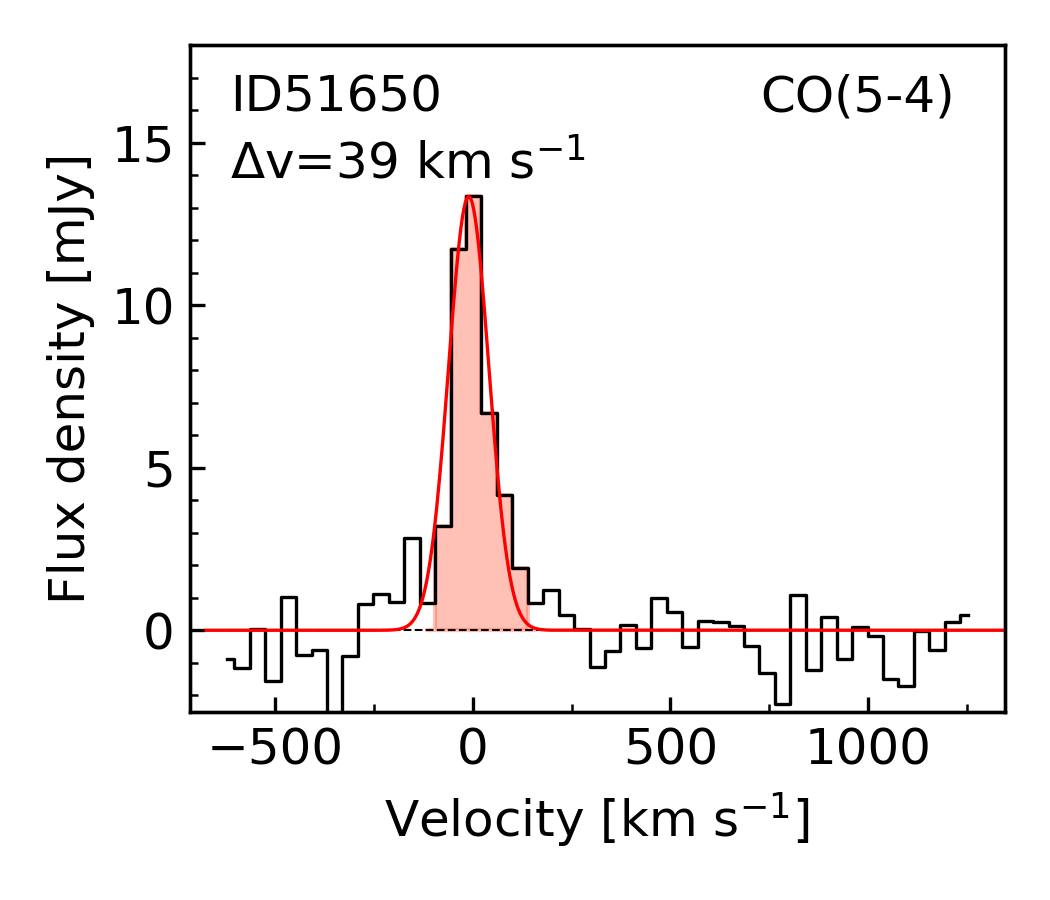}
        \hspace{-8pt}
        \includegraphics[width=0.145\hsize]{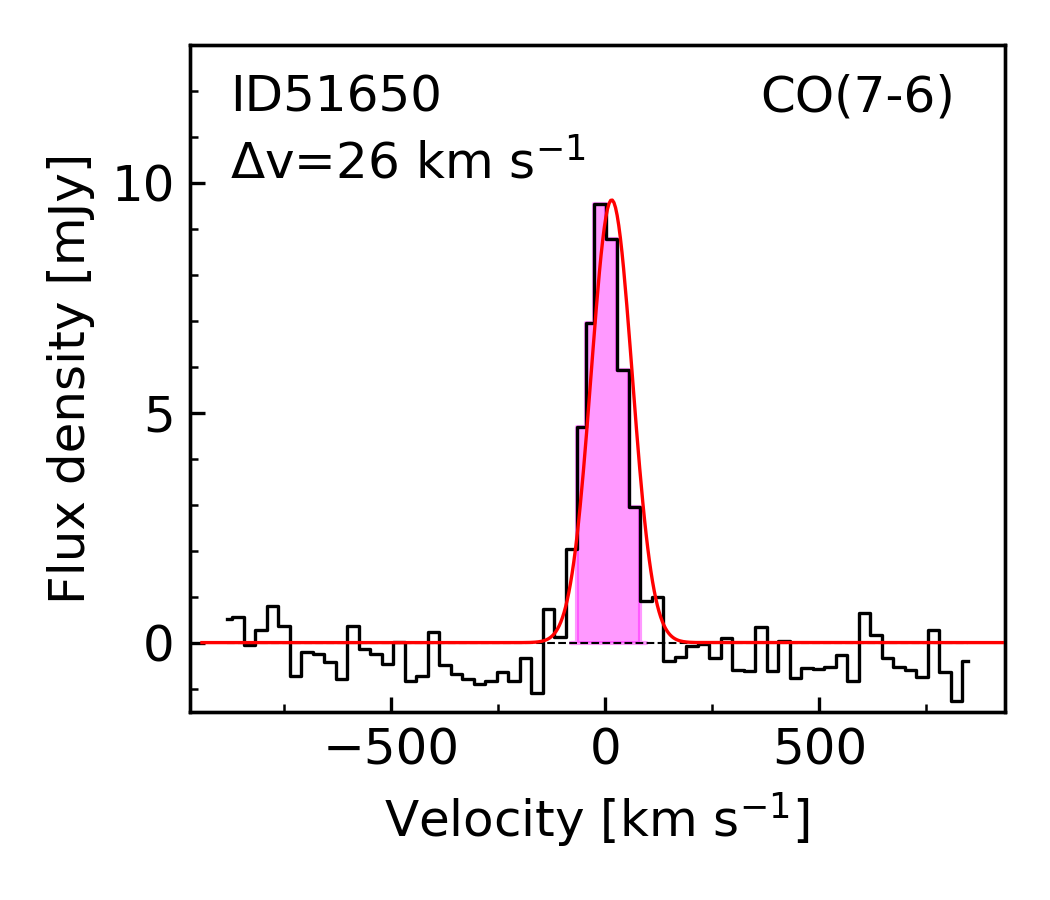}
        \hspace{-8pt}
        \includegraphics[width=0.145\hsize]{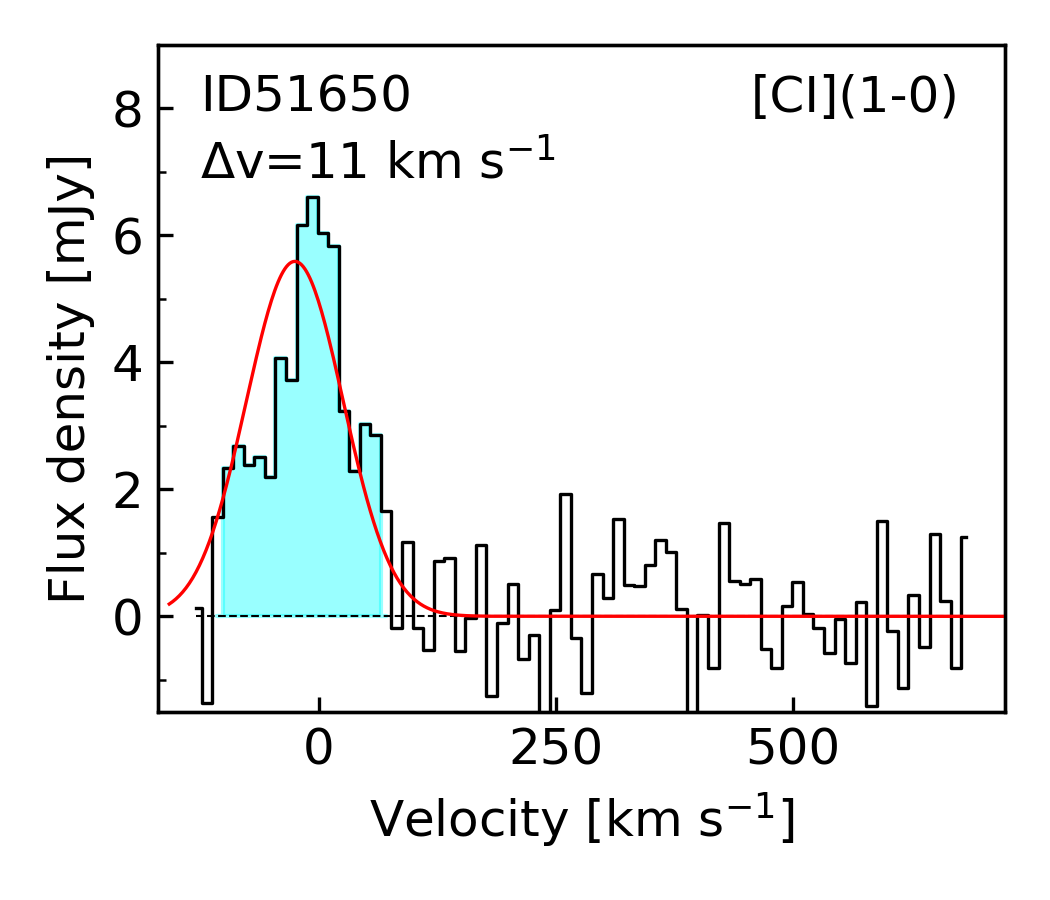} 
        \hspace{-8pt}
        \includegraphics[width=0.145\hsize]{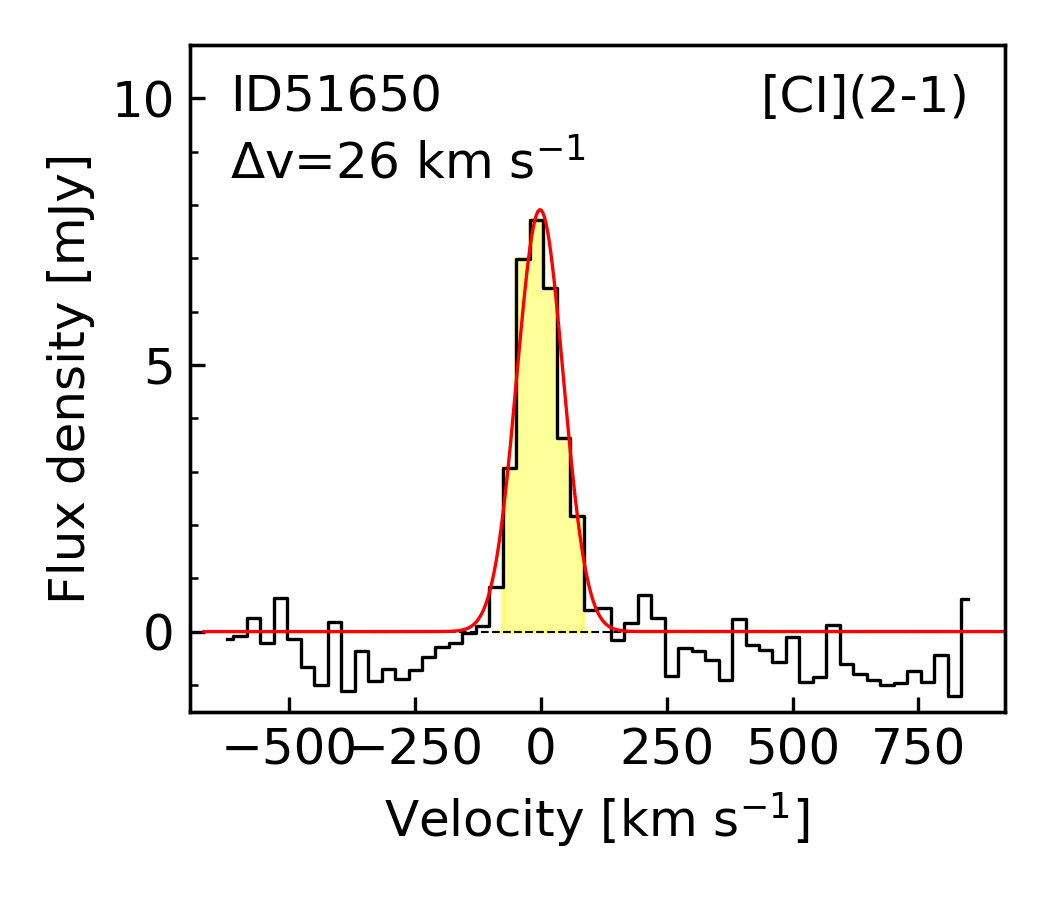} \\ 
        \vspace{-5pt}
        \includegraphics[width=0.145\hsize]{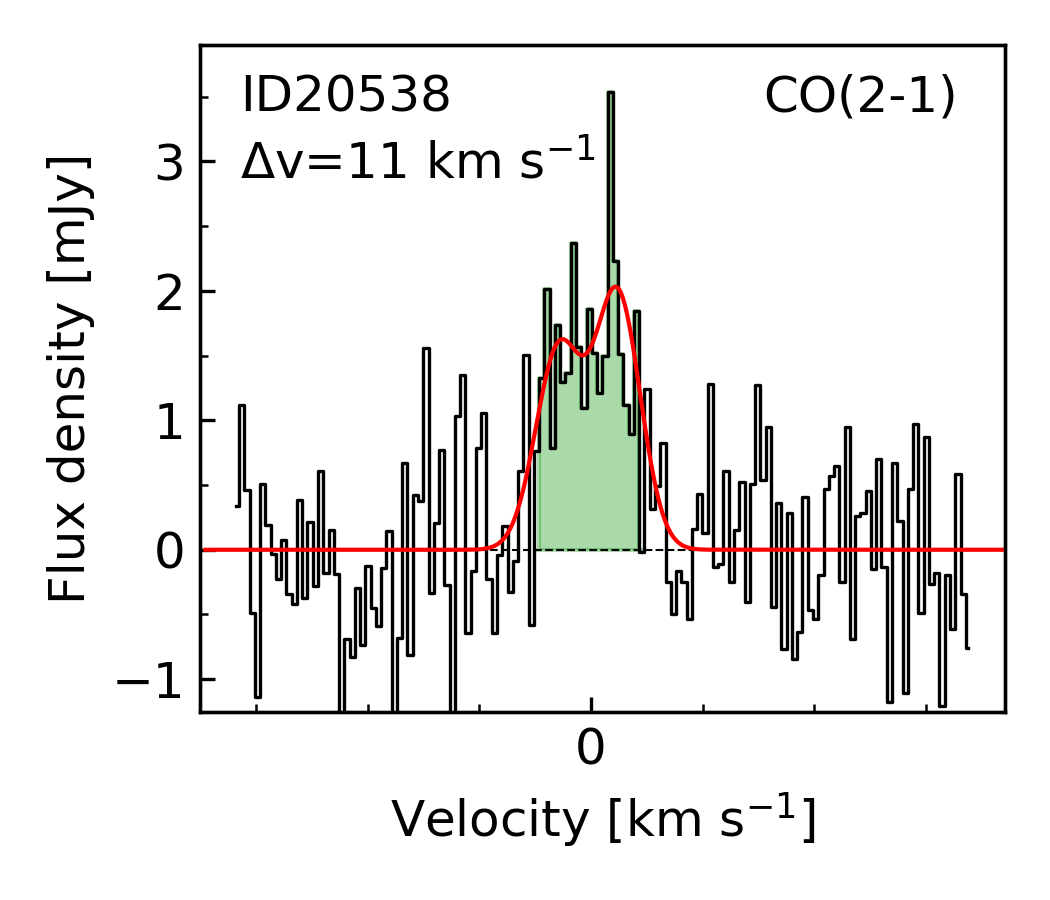}
        \hspace{-8pt}
        \includegraphics[width=0.145\hsize]{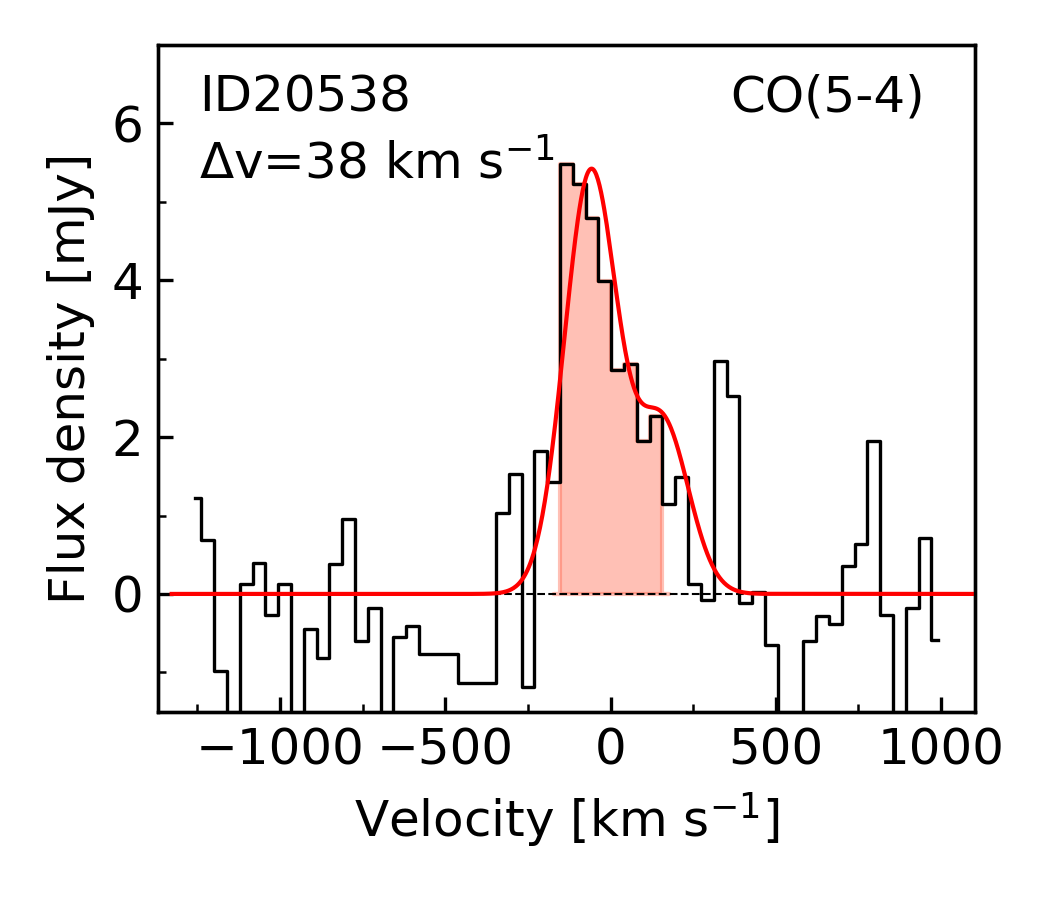}
        \hspace{-8pt}
        \includegraphics[width=0.145\hsize]{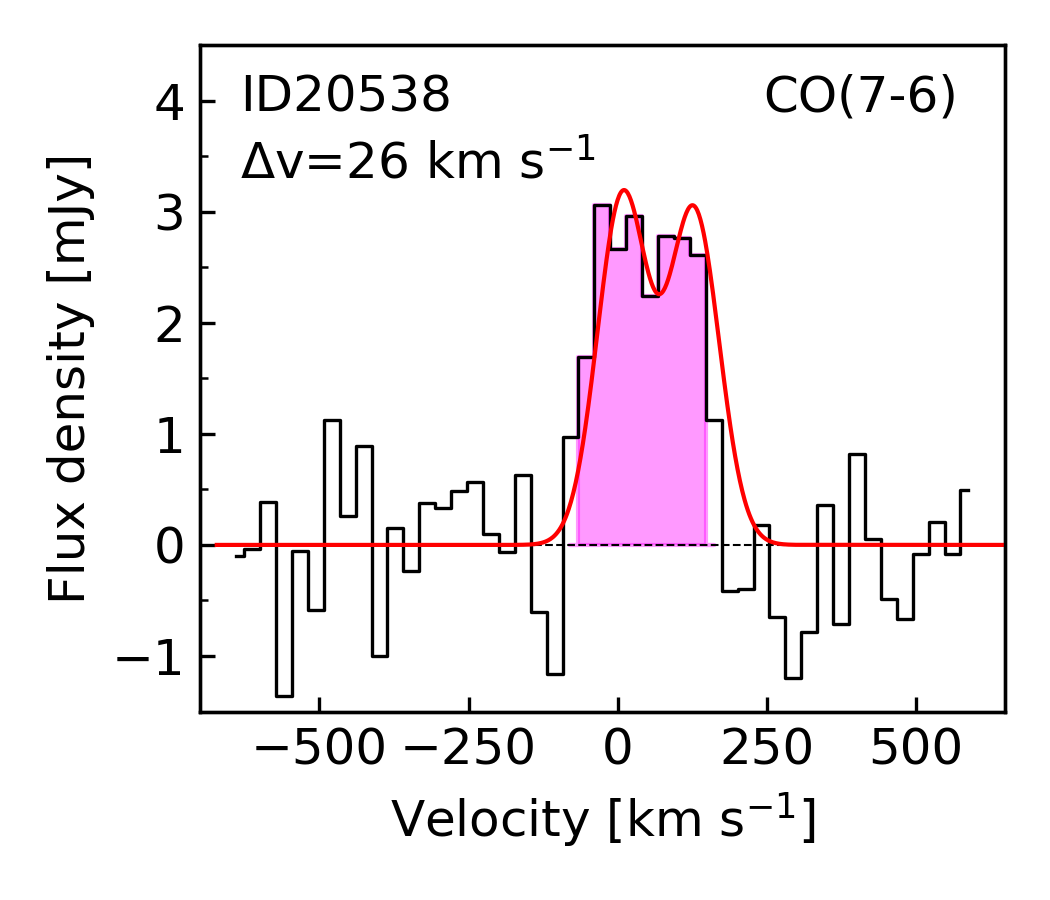}
        \hspace{-8pt}
        \includegraphics[width=0.145\hsize]{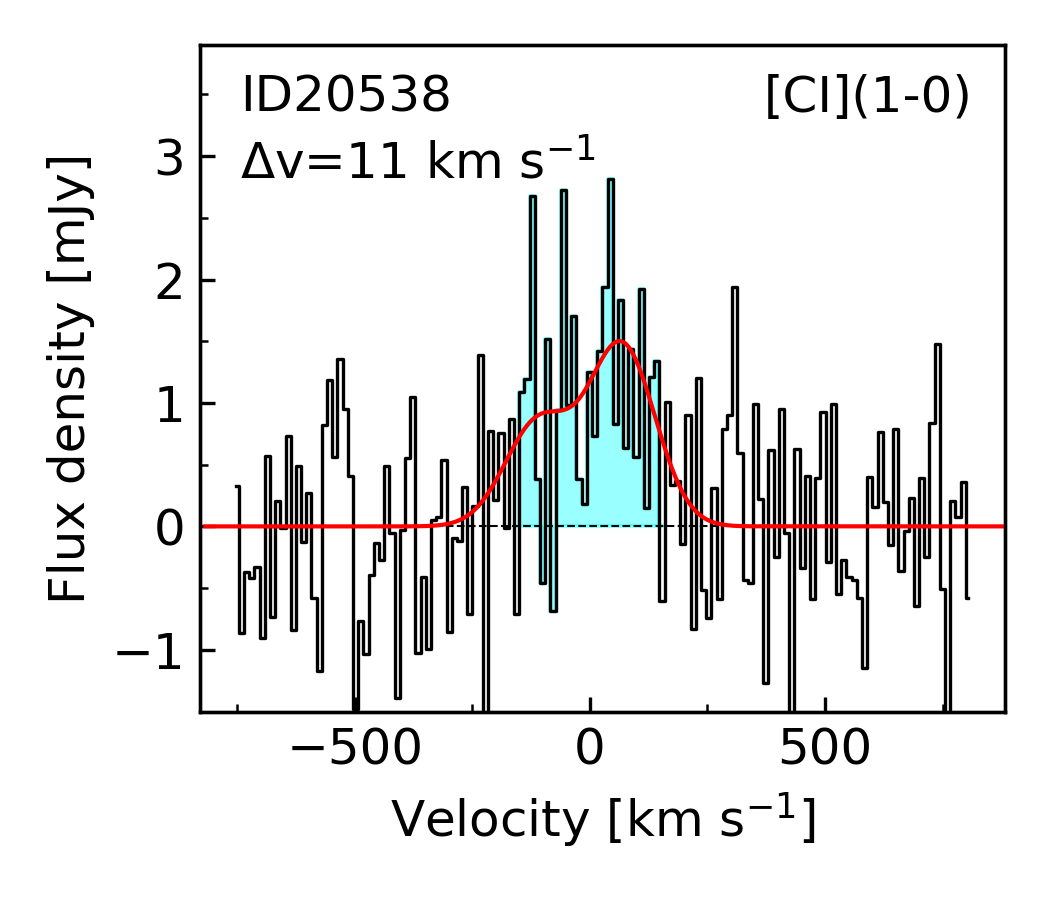}
        \hspace{-8pt}
        \includegraphics[width=0.145\hsize]{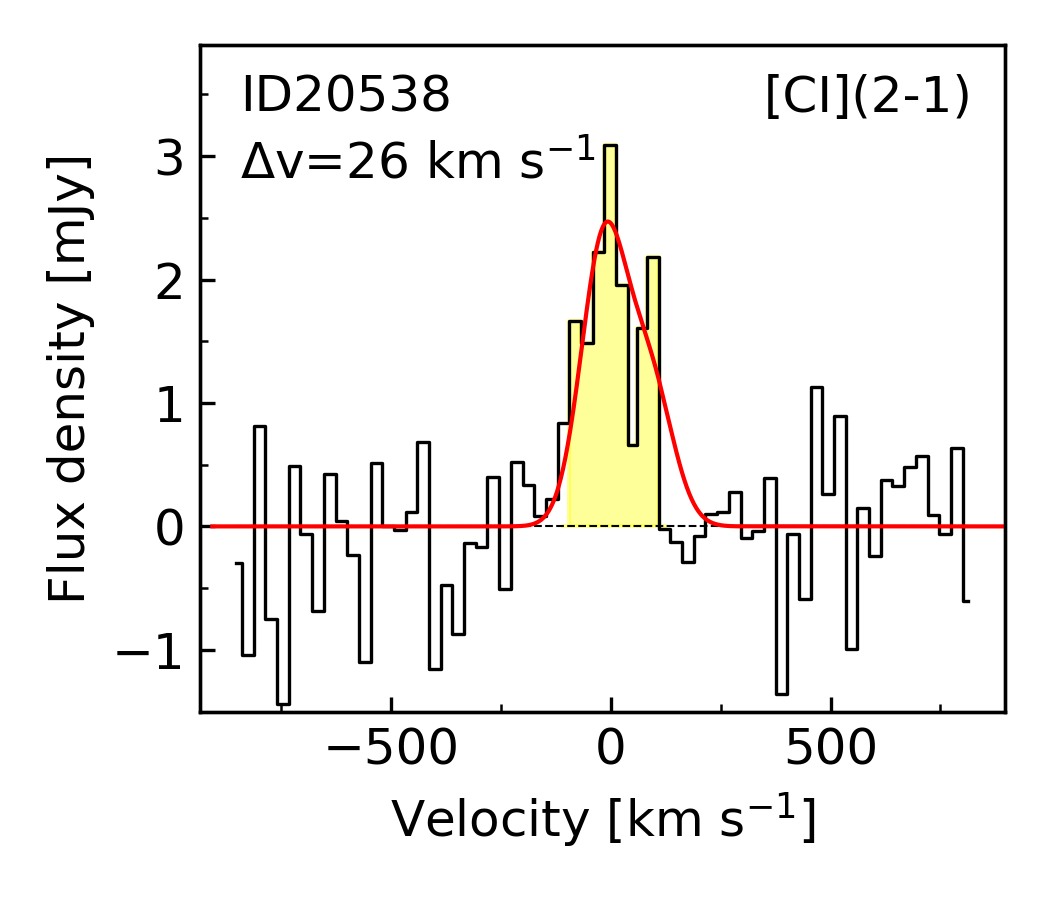} \\
        \vspace{-5pt}
        \includegraphics[width=0.145\hsize]{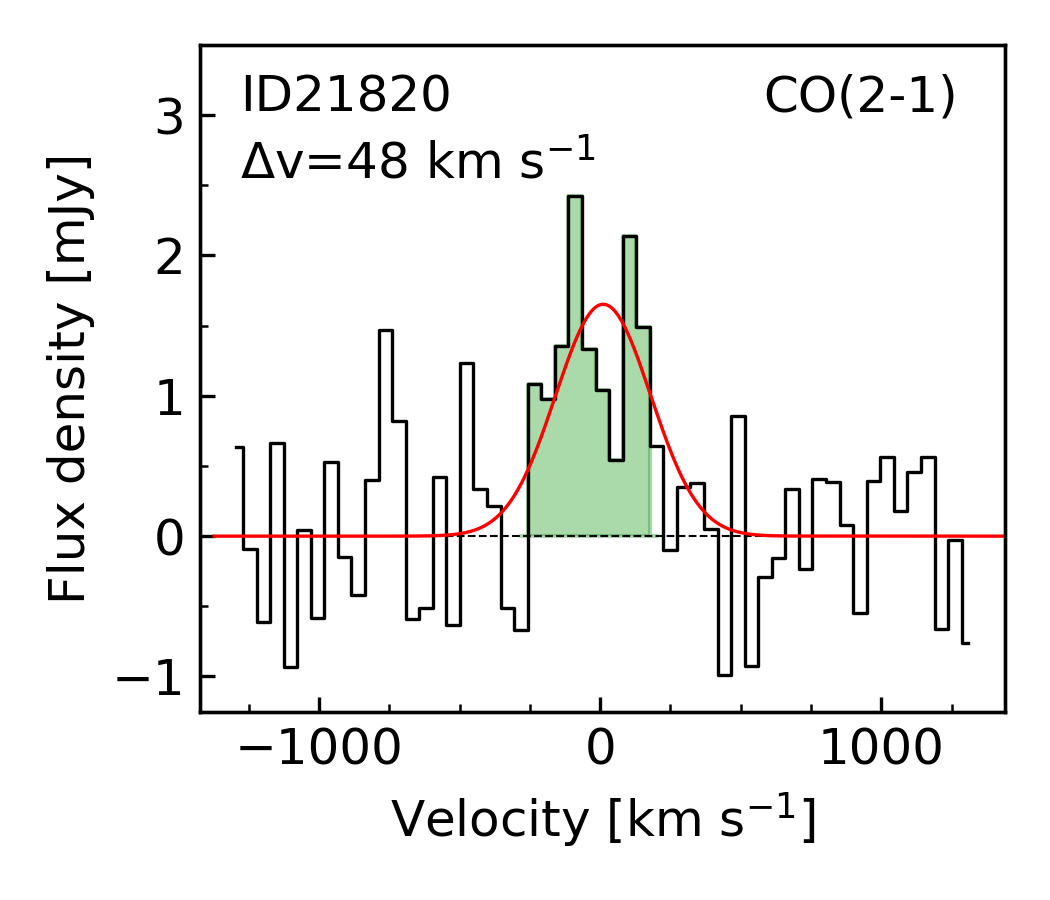}
        \hspace{-8pt}
        \includegraphics[width=0.145\hsize]{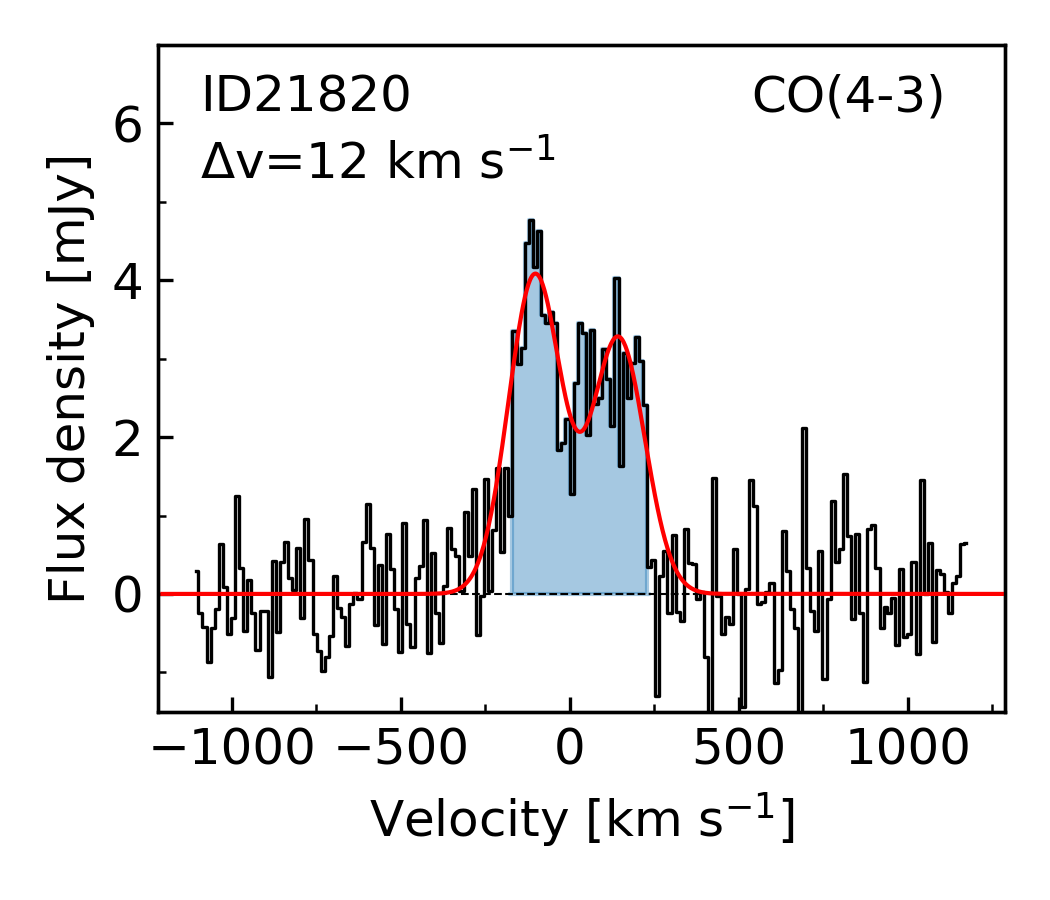} 
        \hspace{-8pt}
        \includegraphics[width=0.145\hsize]{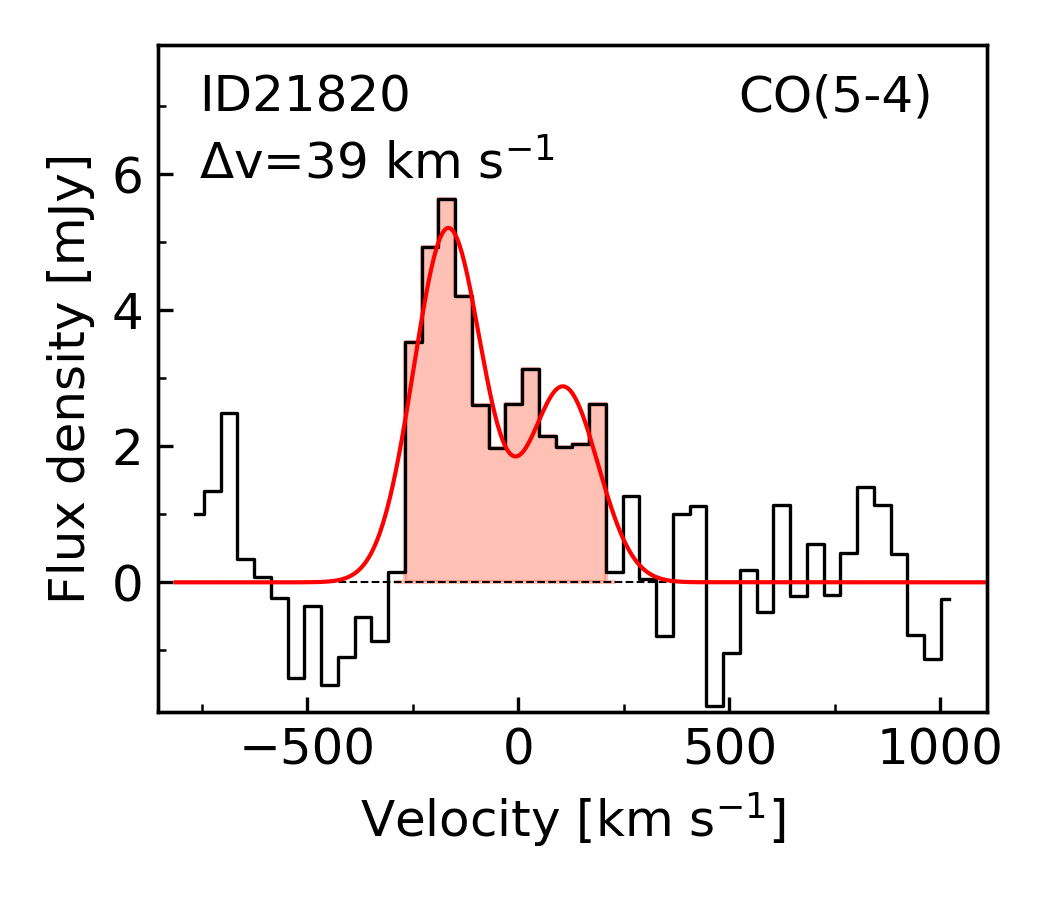}
        \hspace{-8pt}
        \includegraphics[width=0.145\hsize]{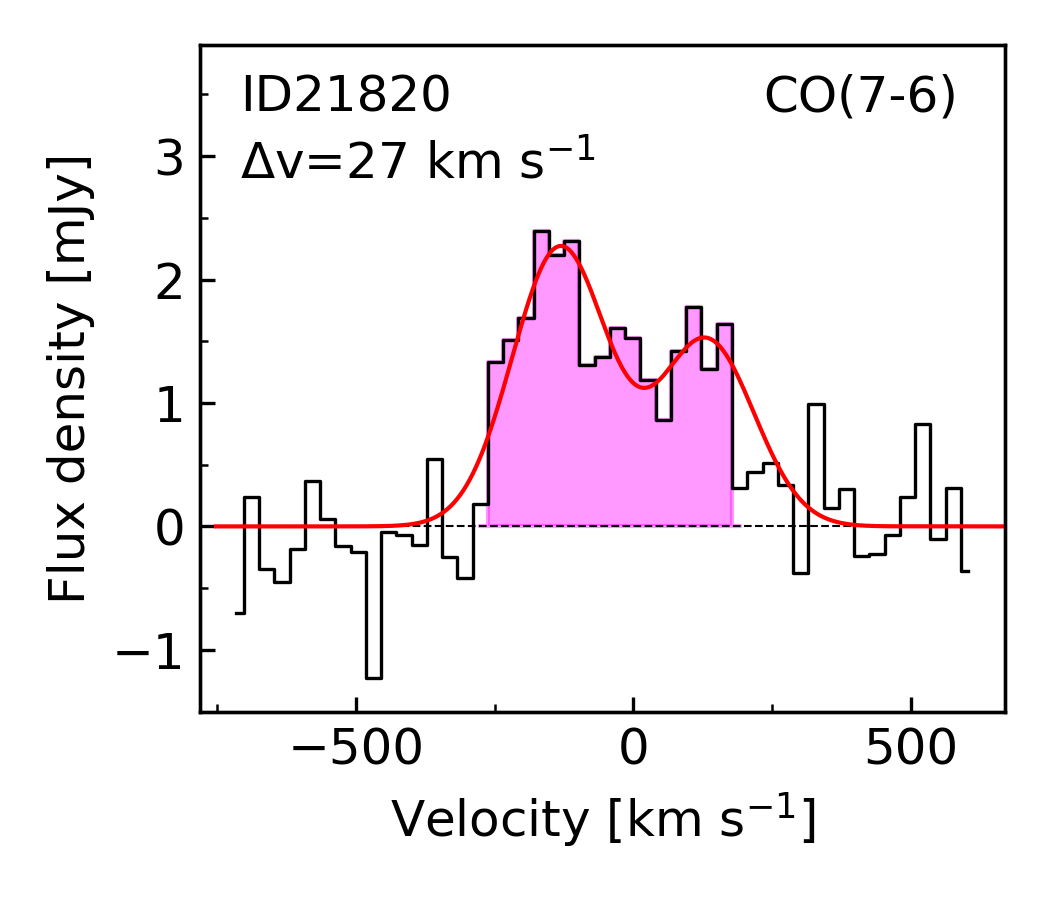}
        \hspace{-8pt}
        \includegraphics[width=0.145\hsize]{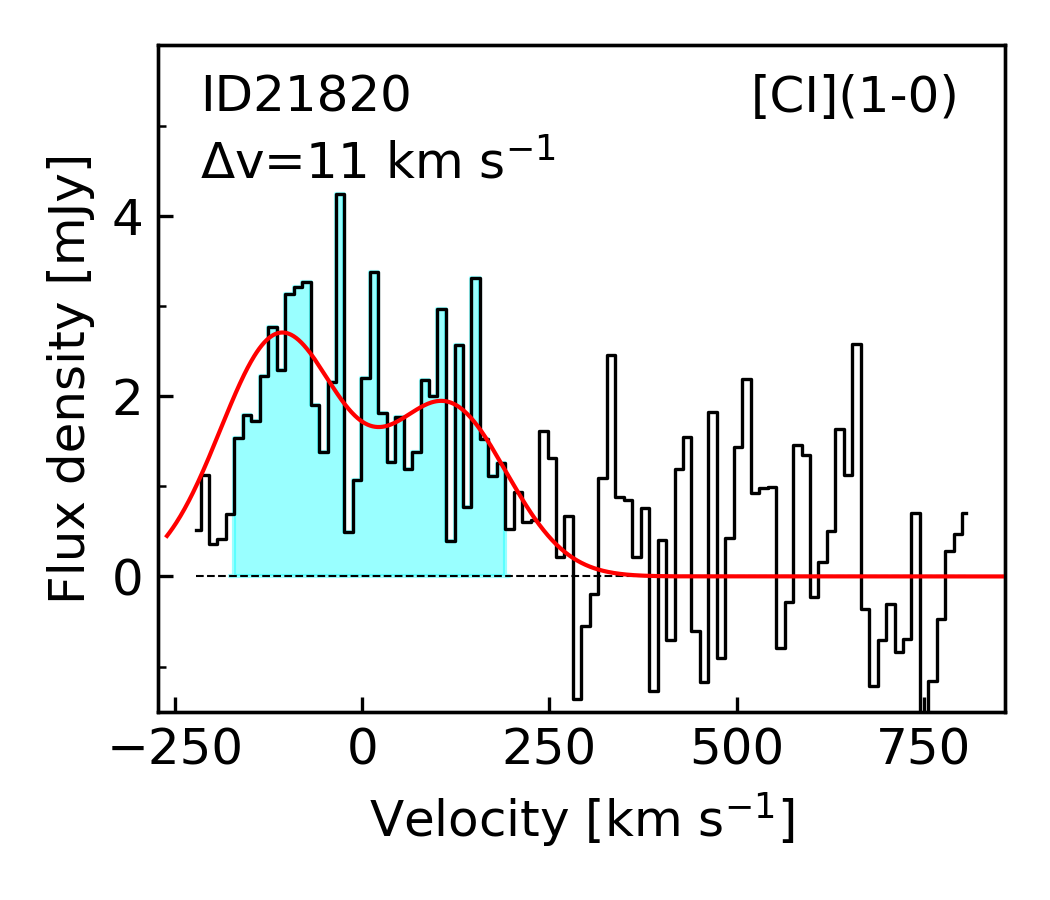} 
        \hspace{-8pt}
        \includegraphics[width=0.145\hsize]{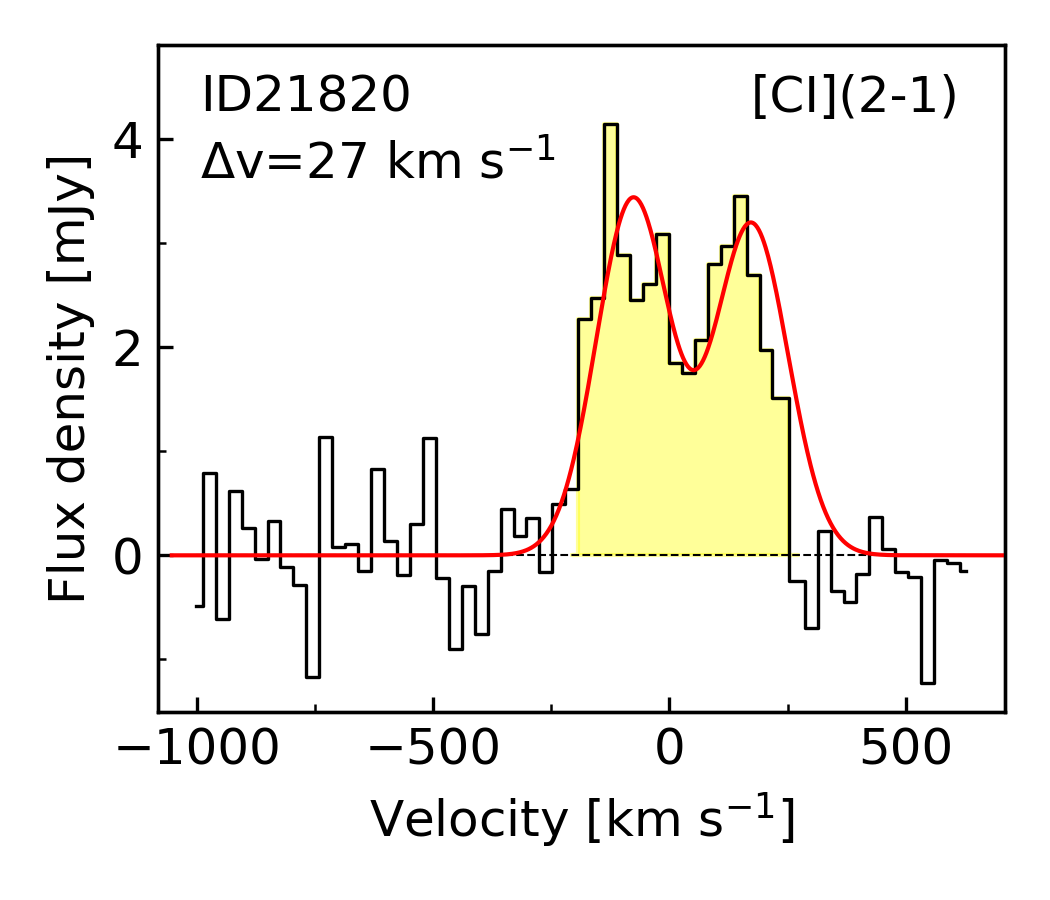} \\ 
        \vspace{-5pt}
        \includegraphics[width=0.145\hsize]{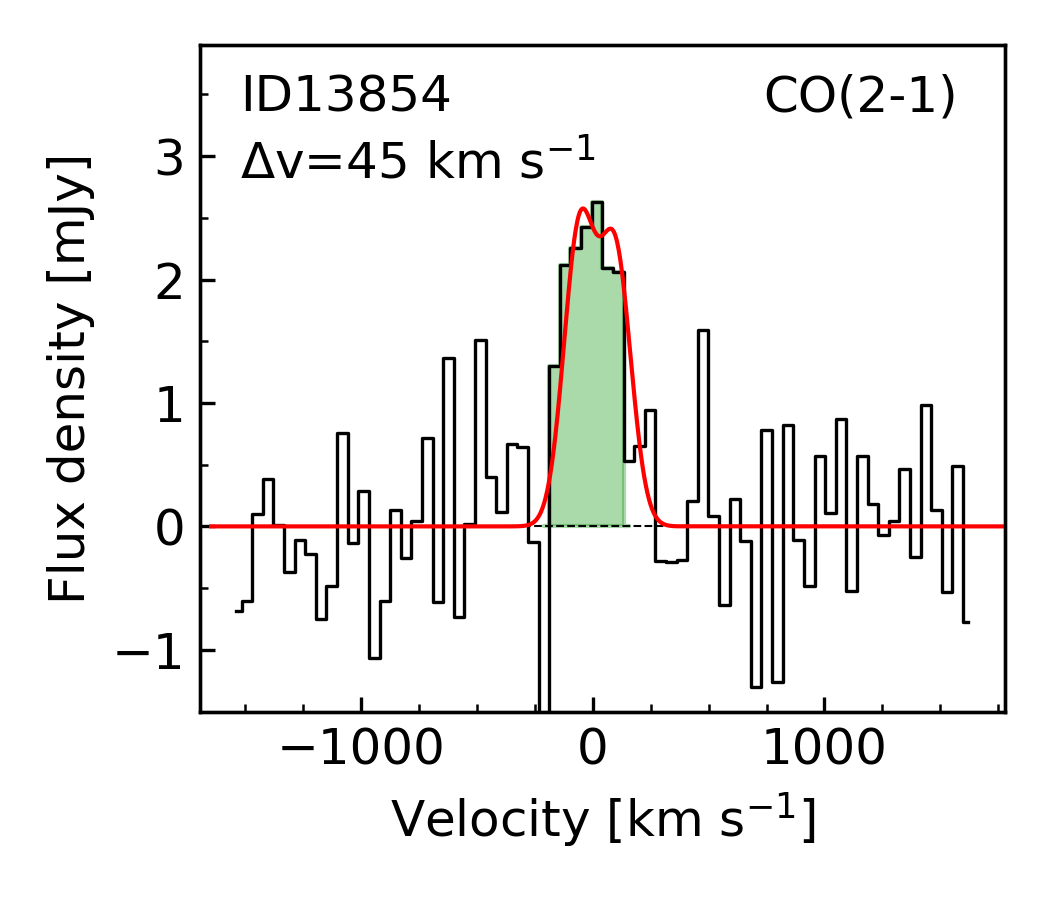}
        \hspace{-8pt}
        \includegraphics[width=0.145\hsize]{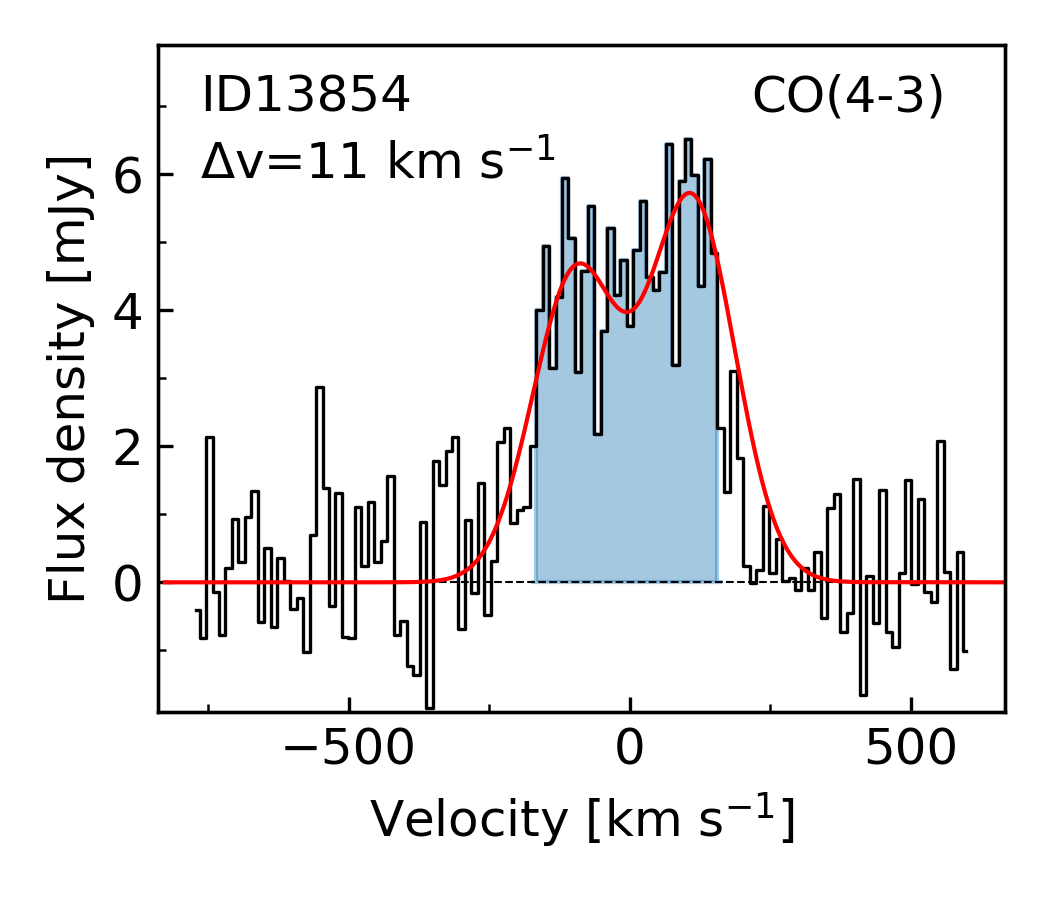}
        \hspace{-8pt}
        \includegraphics[width=0.145\hsize]{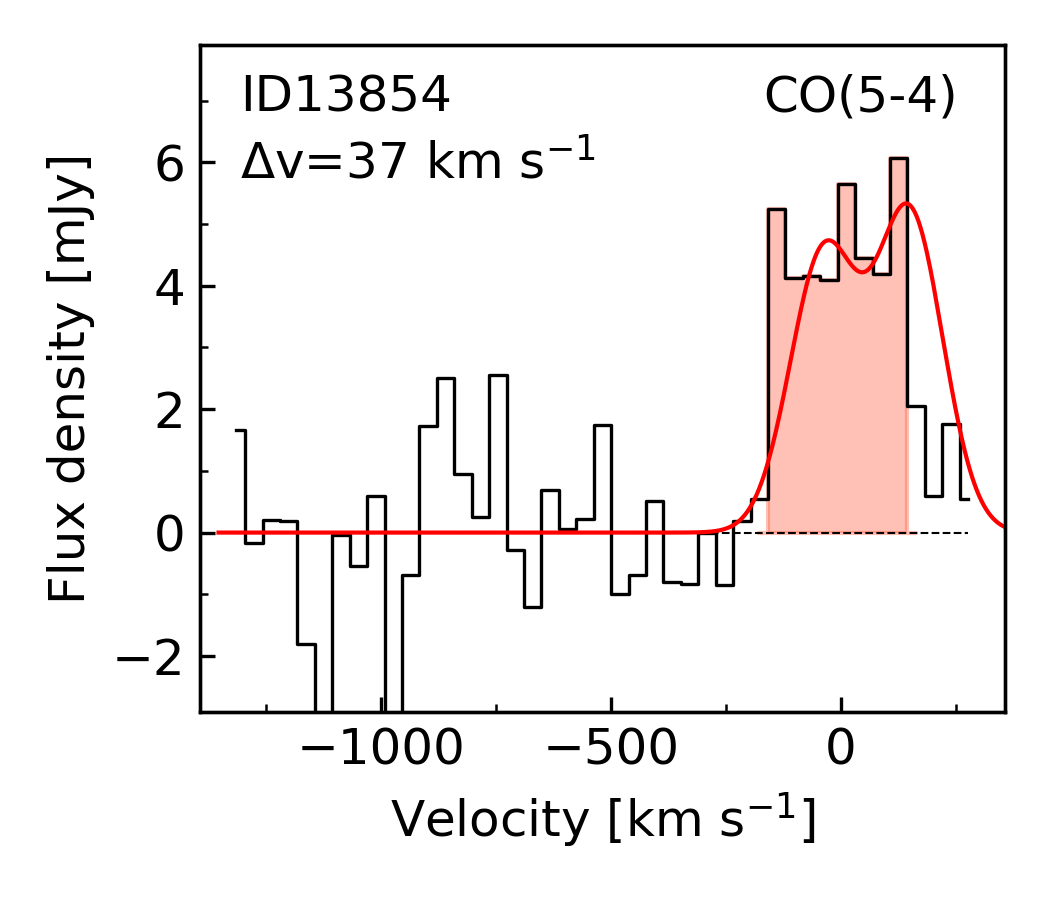} 
        \hspace{-8pt}
        \includegraphics[width=0.145\hsize]{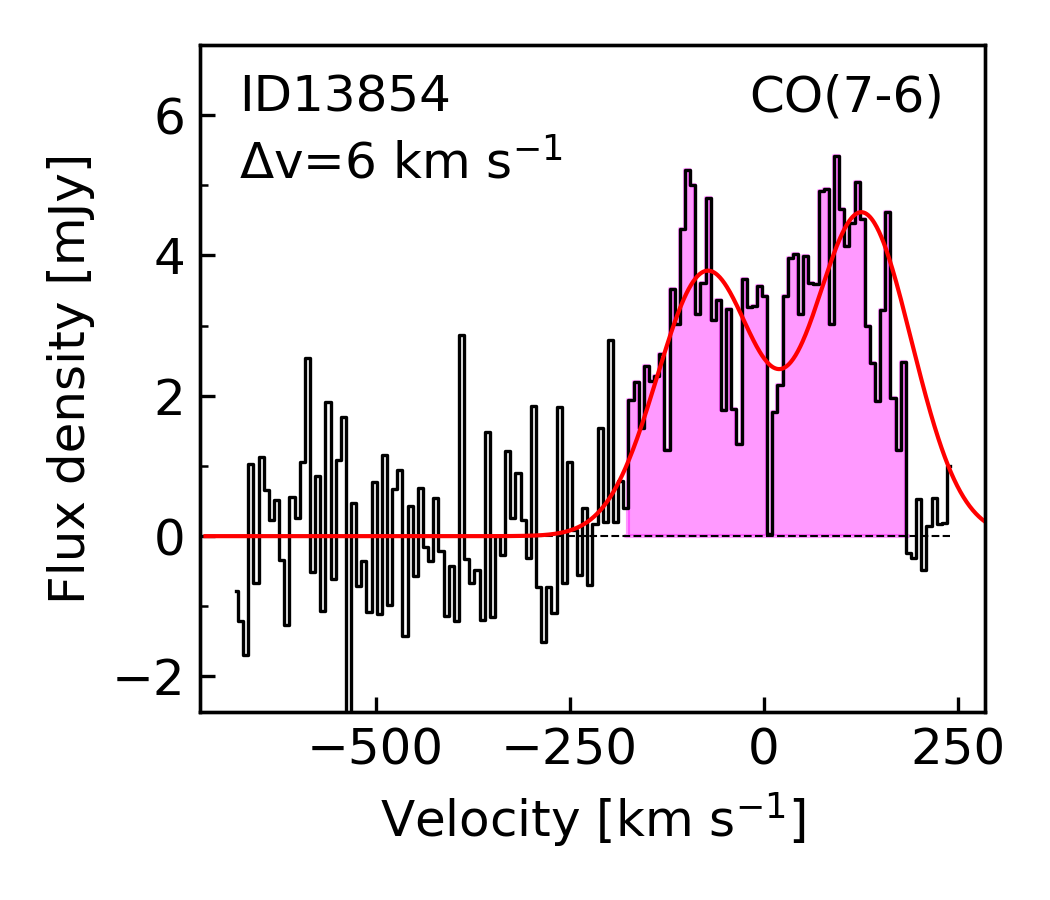}
        \hspace{-8pt}
        \includegraphics[width=0.145\hsize]{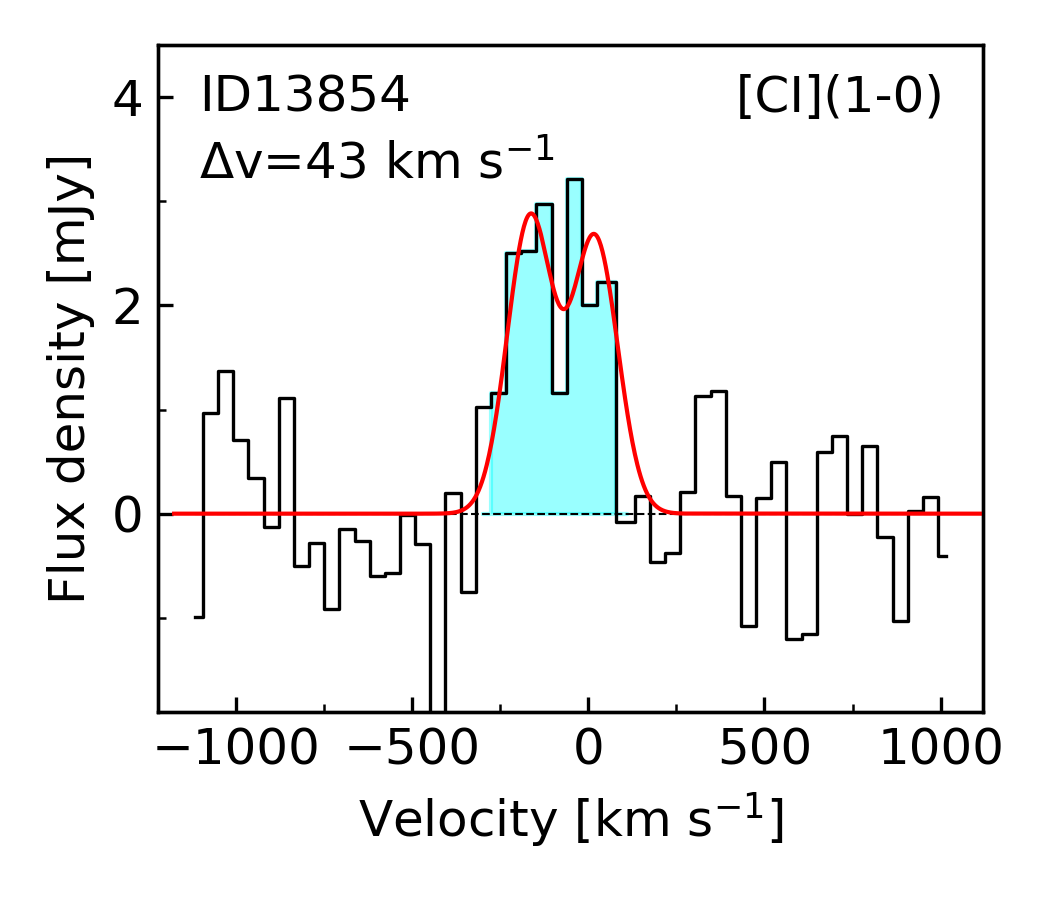}
        \hspace{-8pt}
        \includegraphics[width=0.145\hsize]{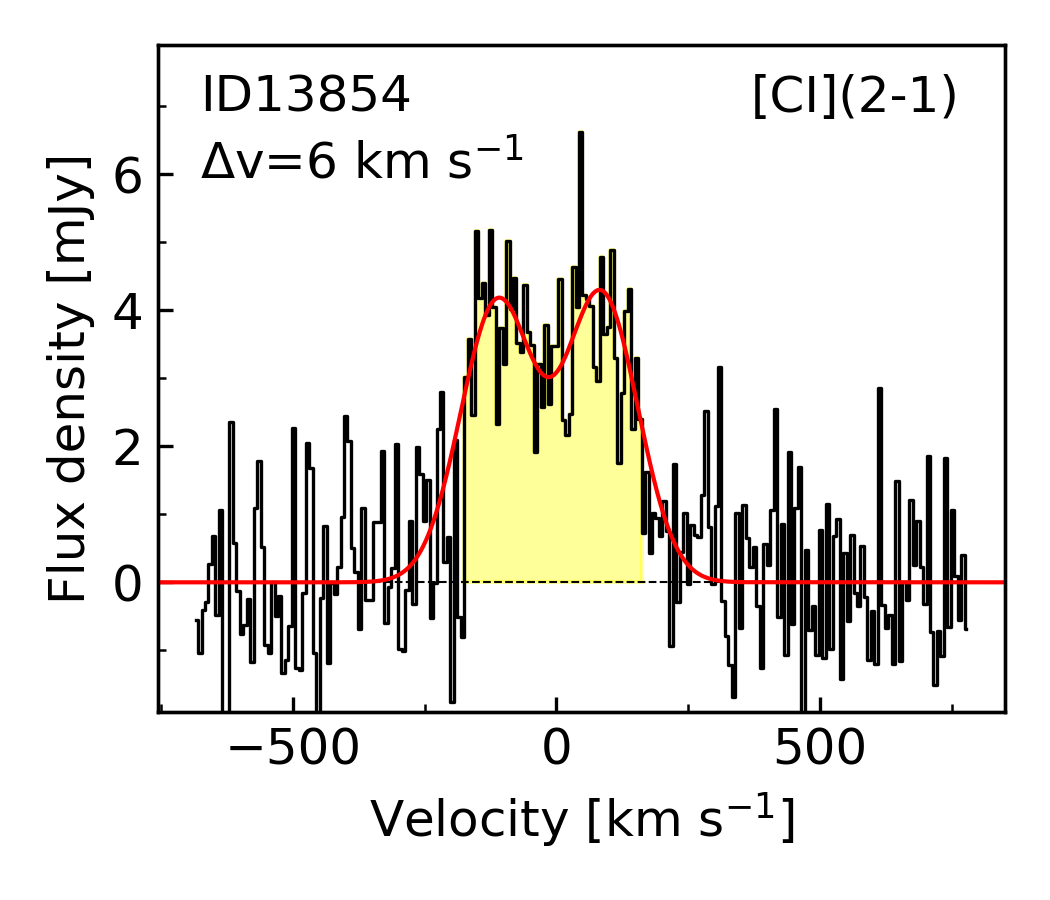} \\  
        \caption{continued. For ID21060 and ID5365, the [\CI](1--0) and CO(2--1) lines are detected with insufficient S/N to permit a Gaussian fit, respectively.}
	\end{figure*}

\twocolumn

\section{CO+[\CI] LVG modeling and model comparison}\label{app-sect:lvg}
\subsection{LVG modeling results}\label{app-sect:lvg-results}

Among the galaxies in our sample, ID50397 and ID6913 lack sufficient CO and/or [\CI] line measurements to provide constraints on the LVG models. We perform the LVG analysis for 18 sources. Figure~\ref{fig:SLED_LVG_fitting_31880} shows the results for ID31880 as an example, while Fig.~\ref{app-fig:SLED} shows the corresponding results for the remaining 17 galaxies.

For each source, the left-hand panel of Fig.~\ref{app-fig:SLED} shows the observed CO and [\CI] SLEDs together with the best-fitting single- and two-component LVG models. The solid green curve shows the single-component solution, while the orange curve shows the best-fitting two-component model. The cooler and warmer gas components contributing to the two-component solution are indicated separately by the dashed blue and red curves, respectively. Downward-pointing arrows mark the $3\sigma$ upper limits for non-detected transitions. The single- and two-component fits visually compare how well the two models reproduce the observed CO and [\CI] excitation. A quantitative assessment of whether the additional gas component is supported by the observations is presented in Sect.~\ref{app-sect:lvg-model-comparison} using Bayesian model comparison. The right-hand panels show the MCMC posterior probability distributions obtained from the two-component LVG modeling. The corner plots present the constraints and covariances among the molecular gas density, $n_{\rm H_2}$, kinetic temperature, $T_{\rm k}$, and the solid angle of the source, $\Omega$, for the two gas components. The adopted best-fit values are marked in red and are also reported above the corresponding one-dimensional posterior distributions. The uncertainties quoted correspond to the 16th and 84th percentiles of the marginalized posterior distributions, while the contours indicate the posterior probability levels of 20\%, 40\%, 60\%, and 80\%. 

The best-fit results derived from the modeling of single-component and two-component are summarized in Table~\ref{tab:single-comp} and Table~\ref{tab:double-comp}, respectively. Figure~\ref{fig:hist-bestfit} shows the distributions of $n_{\mathrm{H_2}}$, $T_\mathrm{k}$, and $P_\mathrm{th}=n_{\mathrm{H_2}}\times T_\mathrm{k}$, derived from the two-component modeling. We show the distributions separately for the low- and high-excitation components. For comparison, we also show the corresponding distributions obtained from the single-component modeling.

   \begin{figure*}[h!]
        \centering
        \includegraphics[width=0.24\hsize]{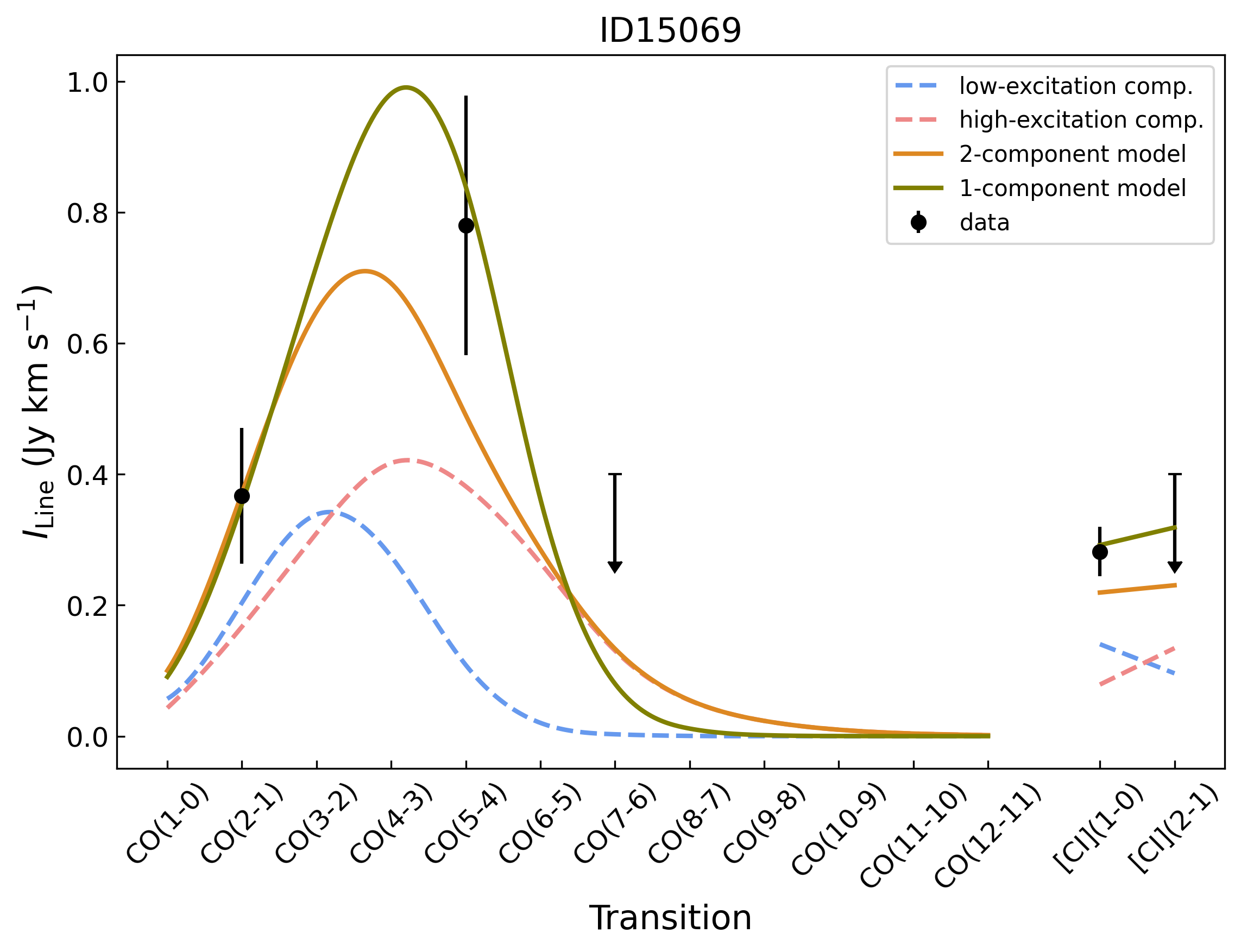}
        \hspace{-5pt}
        \includegraphics[width=0.24\hsize]{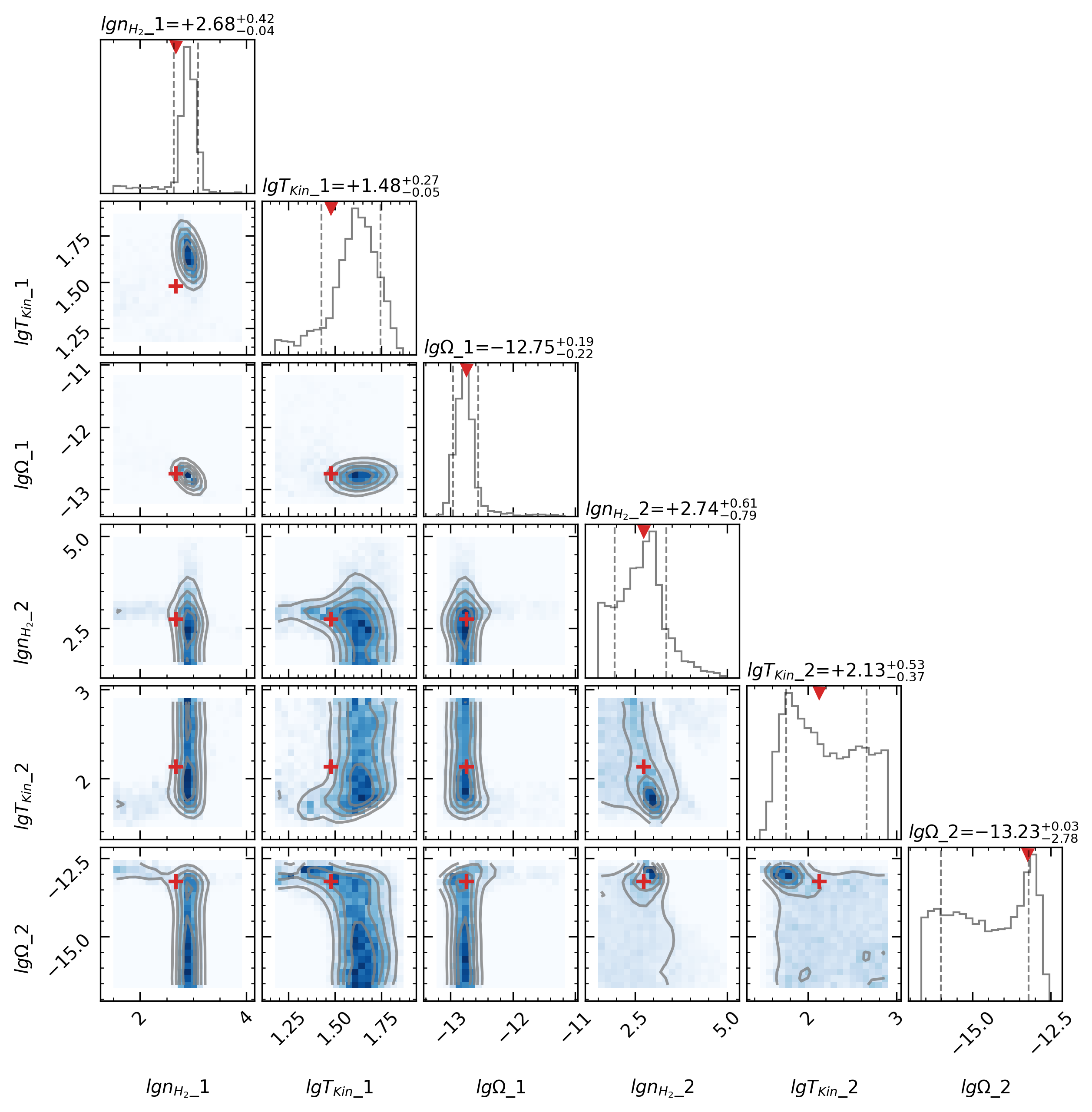}   
        \hspace{-5pt}
        \includegraphics[width=0.24\hsize]{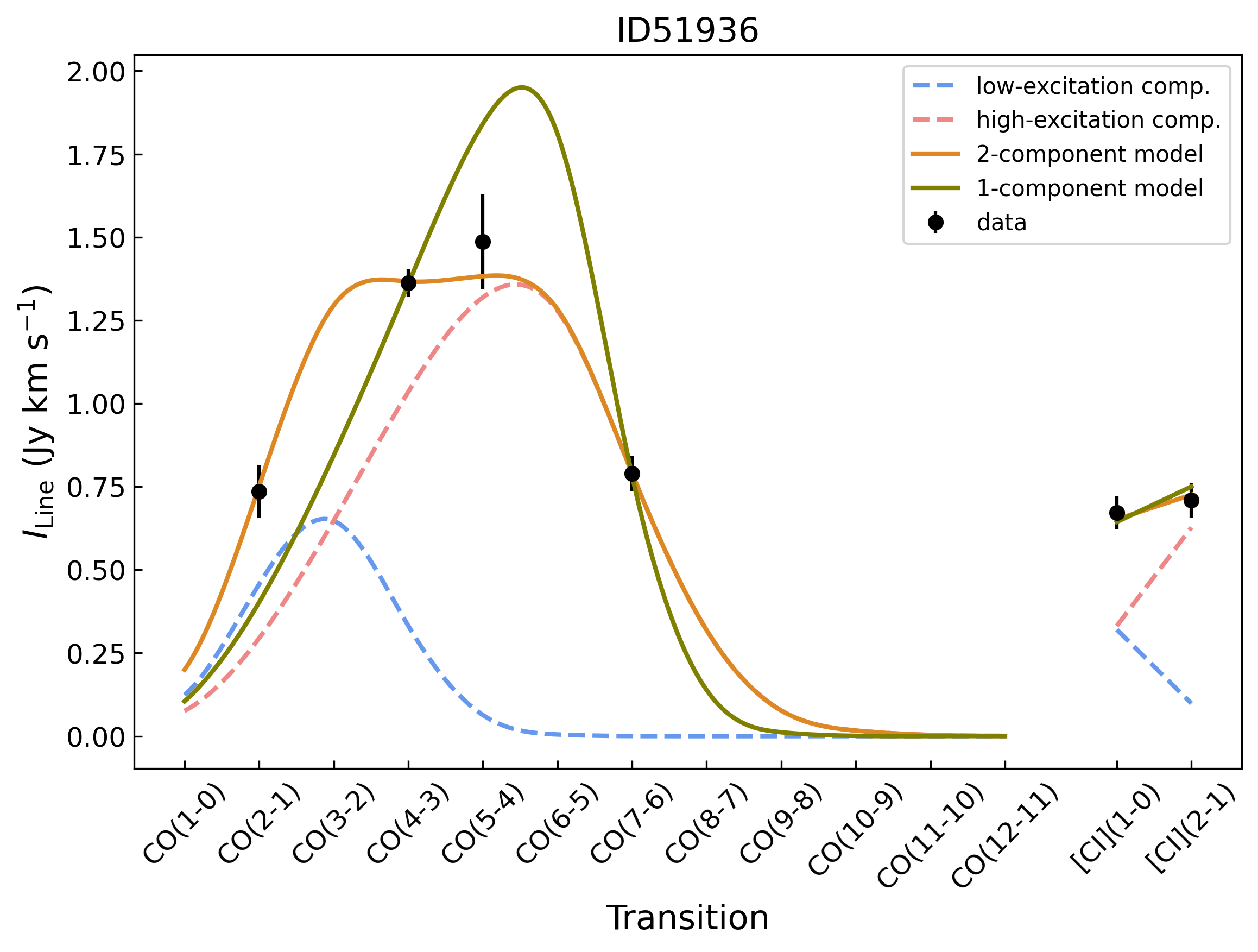}
        \hspace{-5pt}
        \includegraphics[width=0.24\hsize]{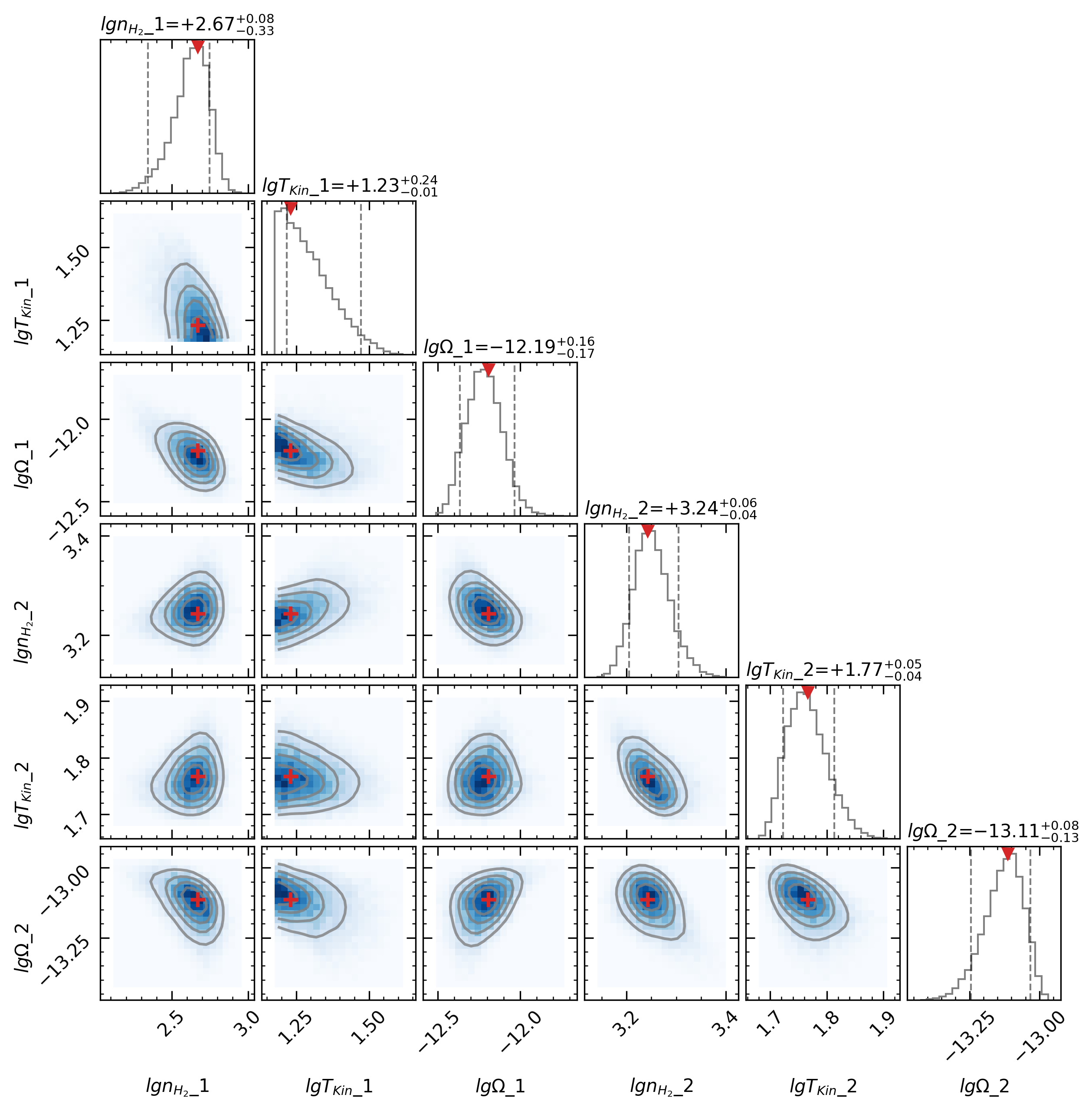}\\ 
        \includegraphics[width=0.24\hsize]{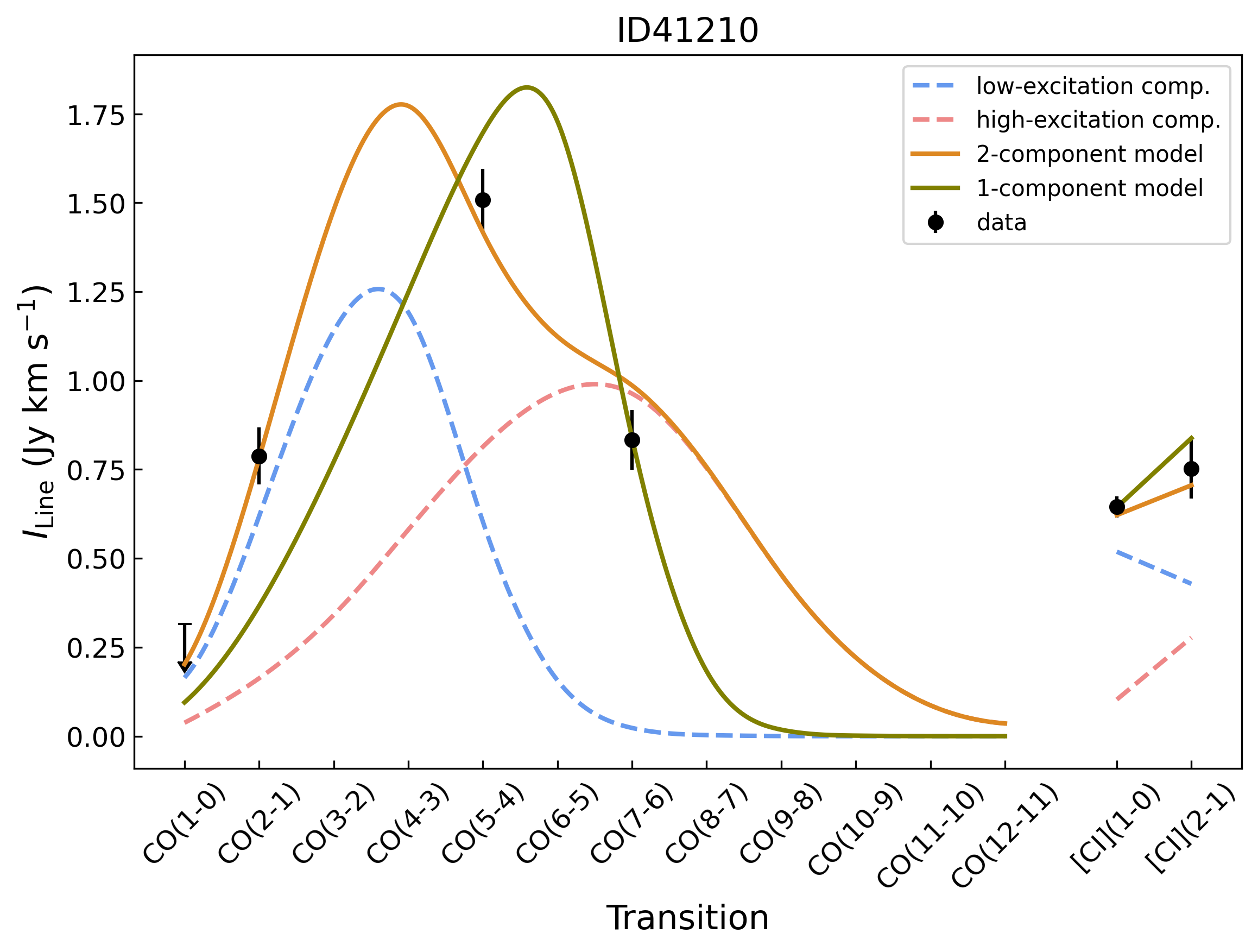}
        \hspace{-5pt}
        \includegraphics[width=0.24\hsize]{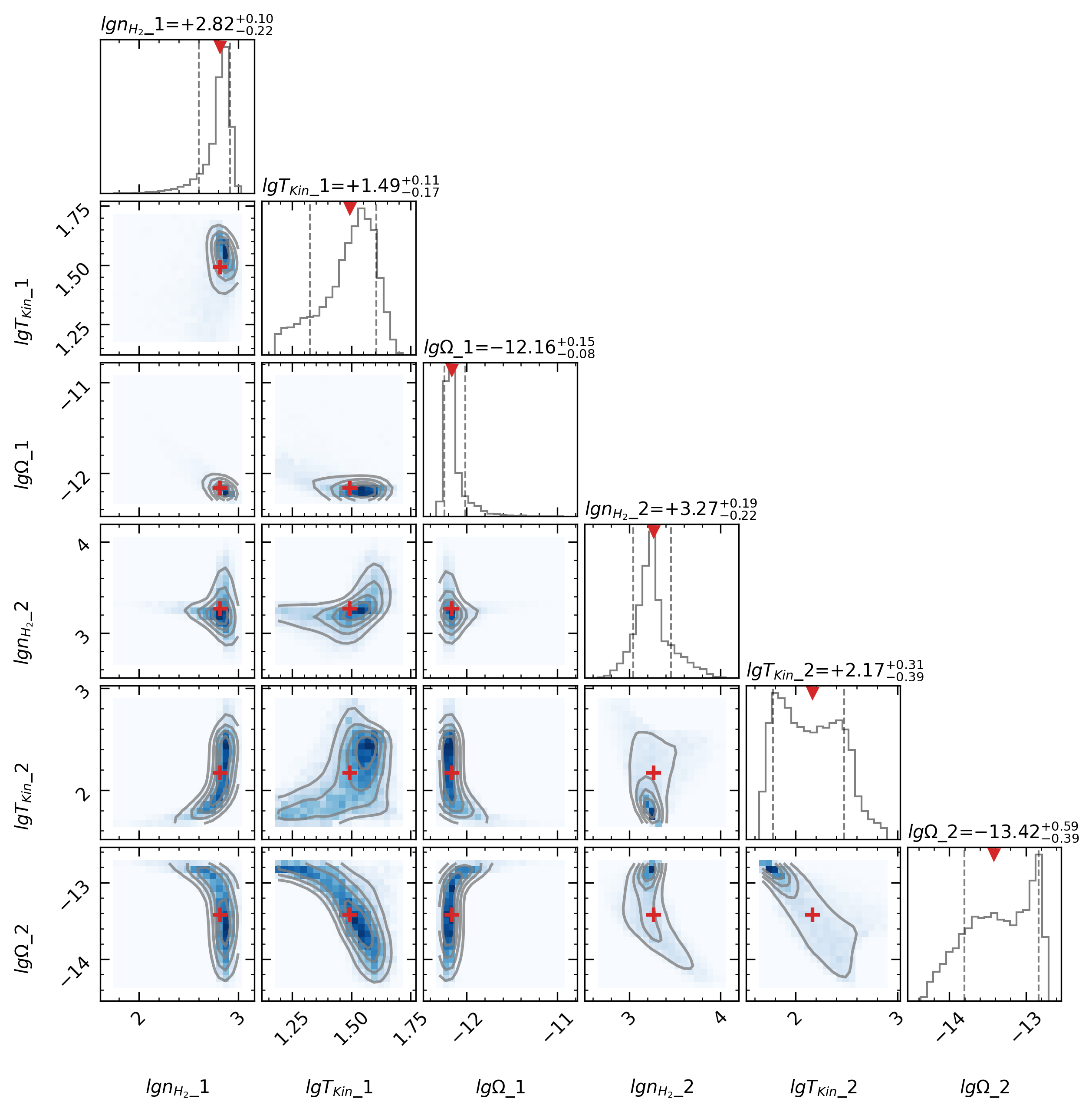}  
        \hspace{-5pt}
        \includegraphics[width=0.24\hsize]{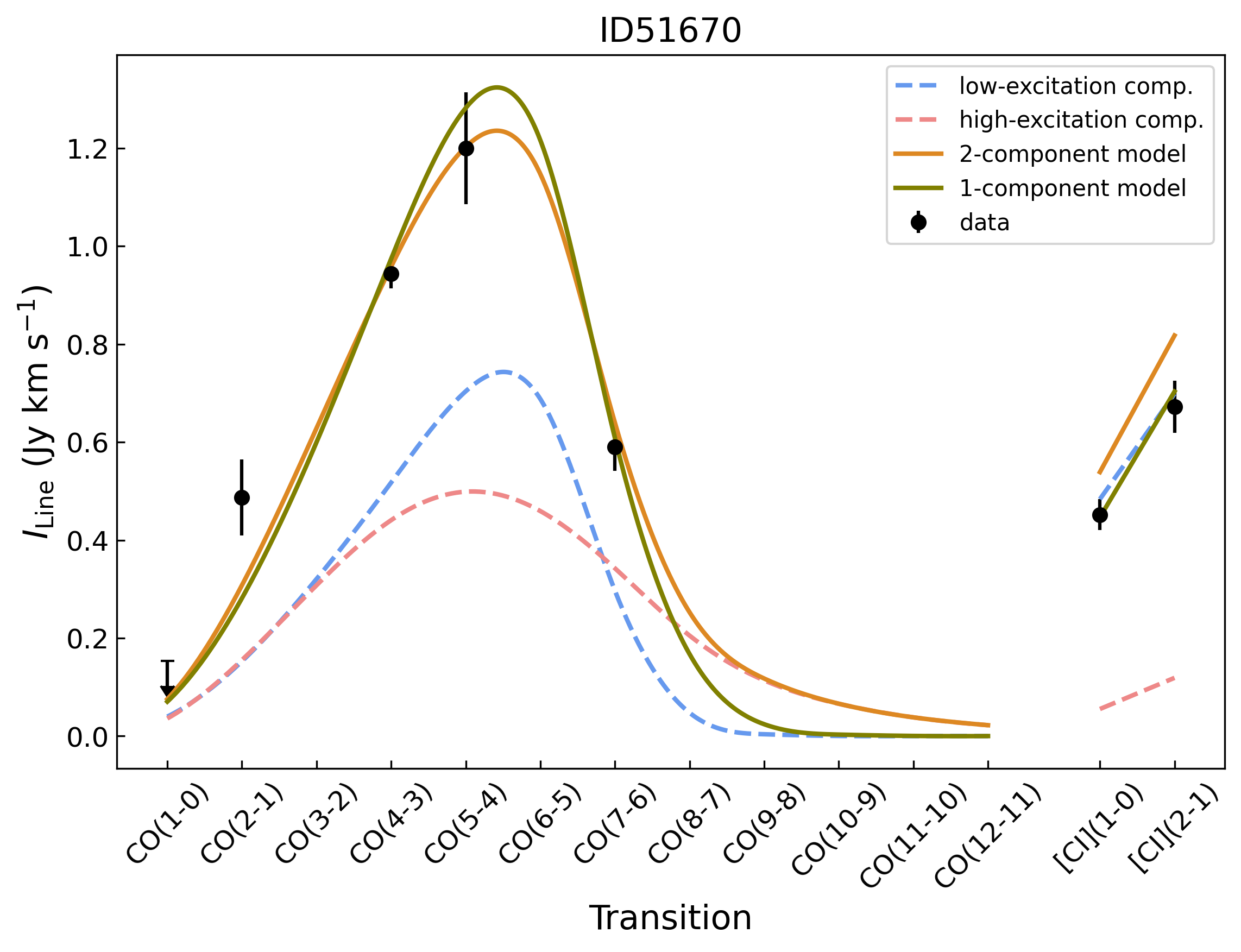}
        \includegraphics[width=0.24\hsize]{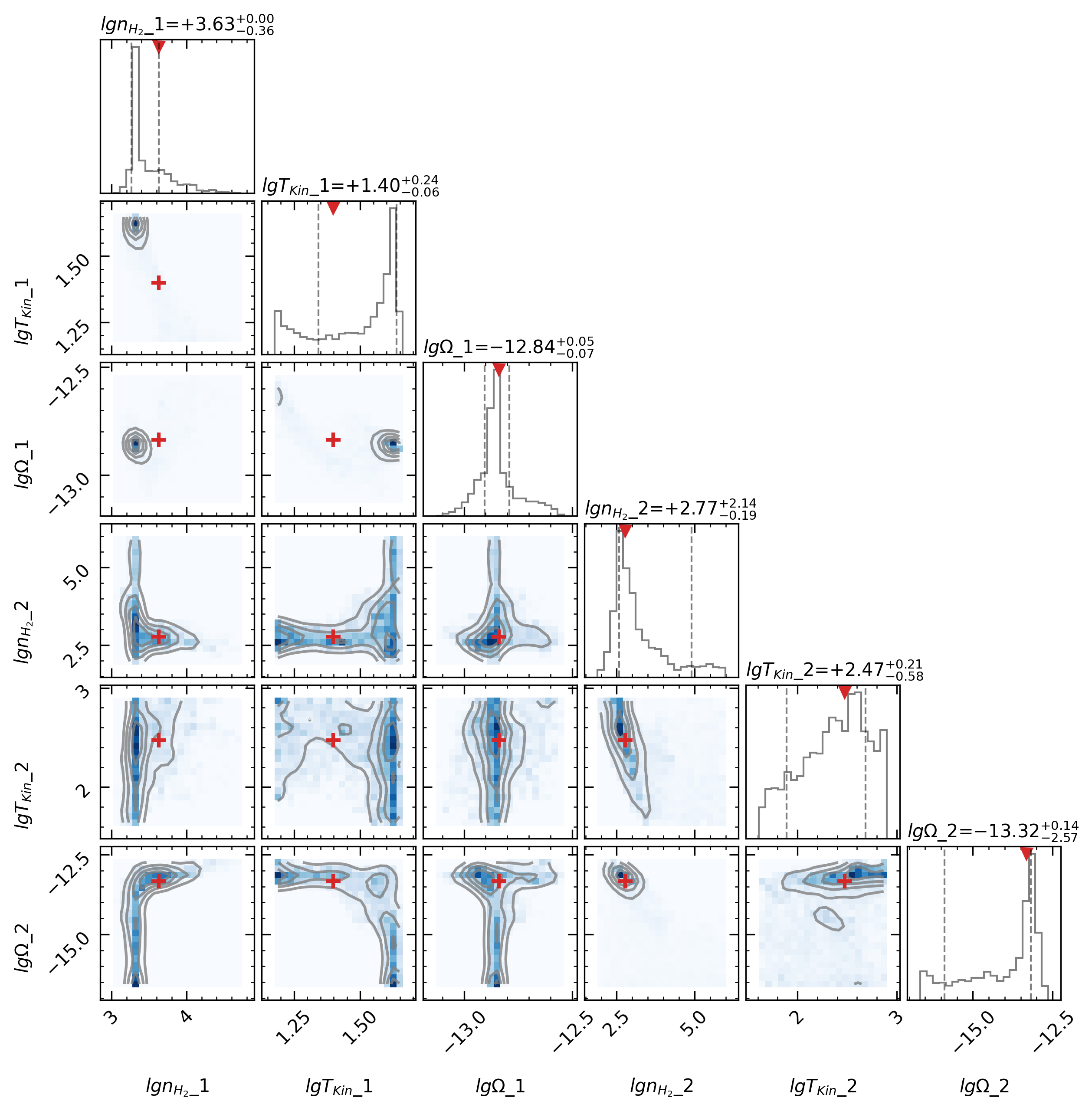}\\   
        \includegraphics[width=0.24\hsize]{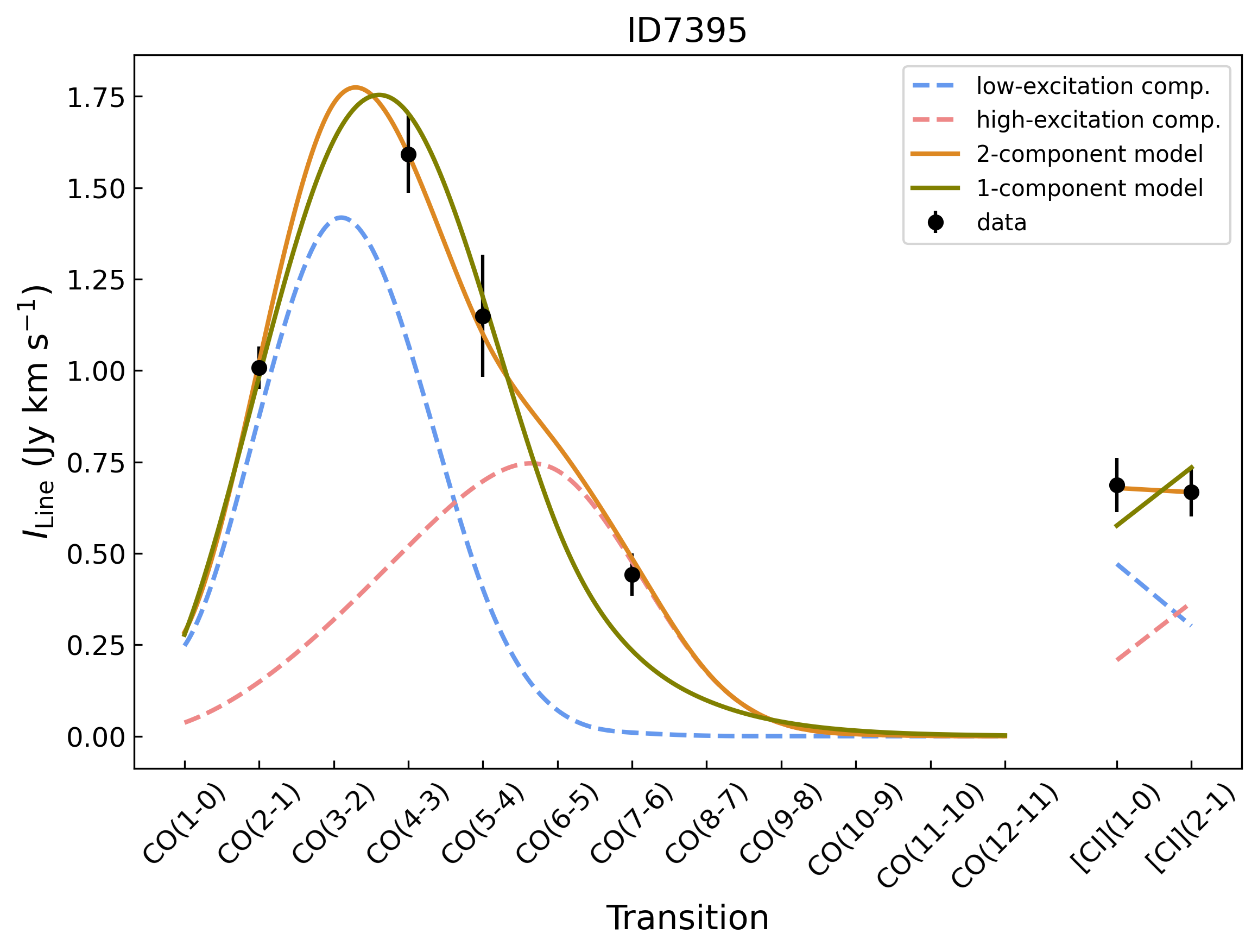}
        \hspace{-5pt}
        \includegraphics[width=0.24\hsize]{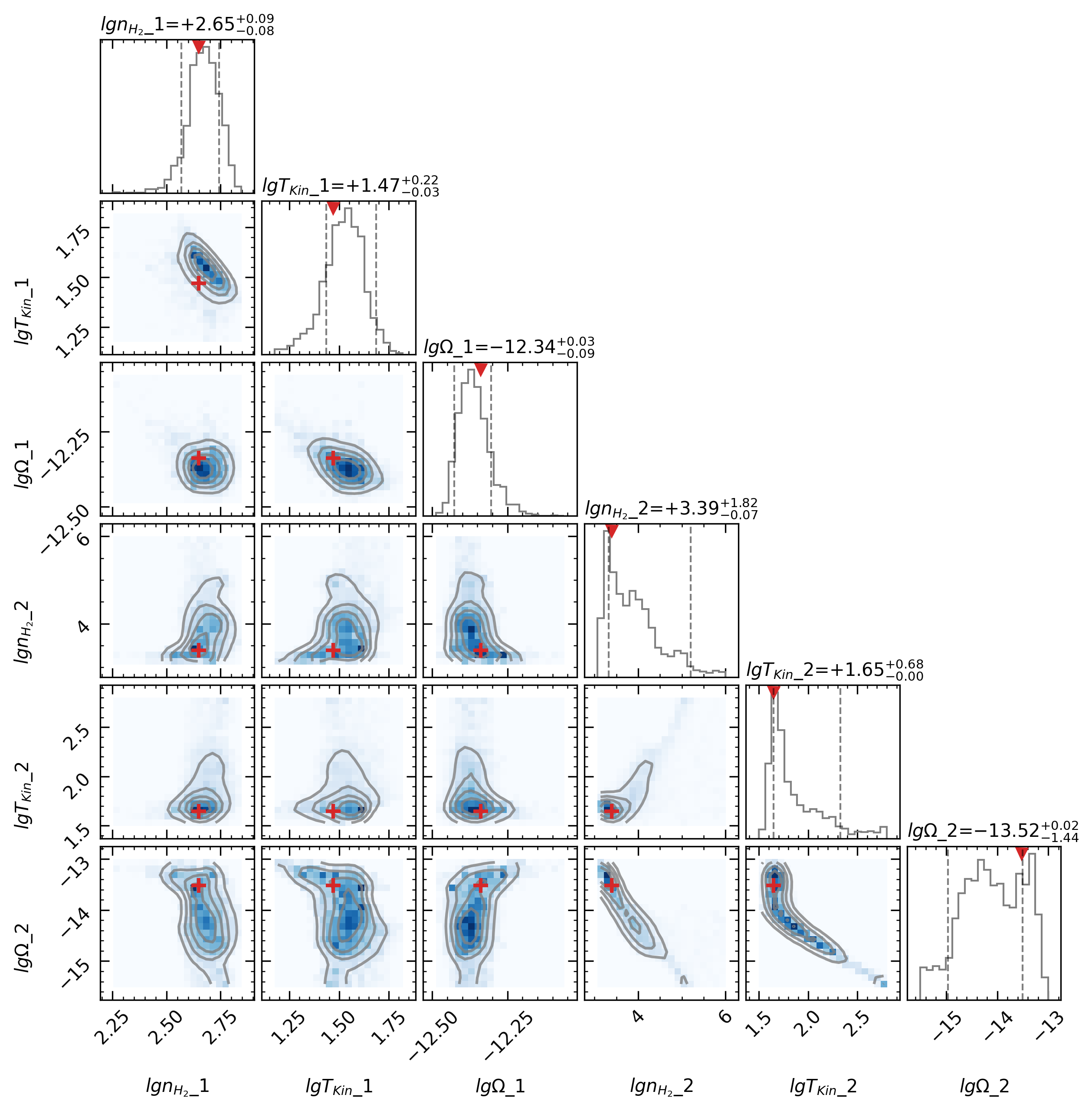}   
        \hspace{-5pt}
        \includegraphics[width=0.24\hsize]{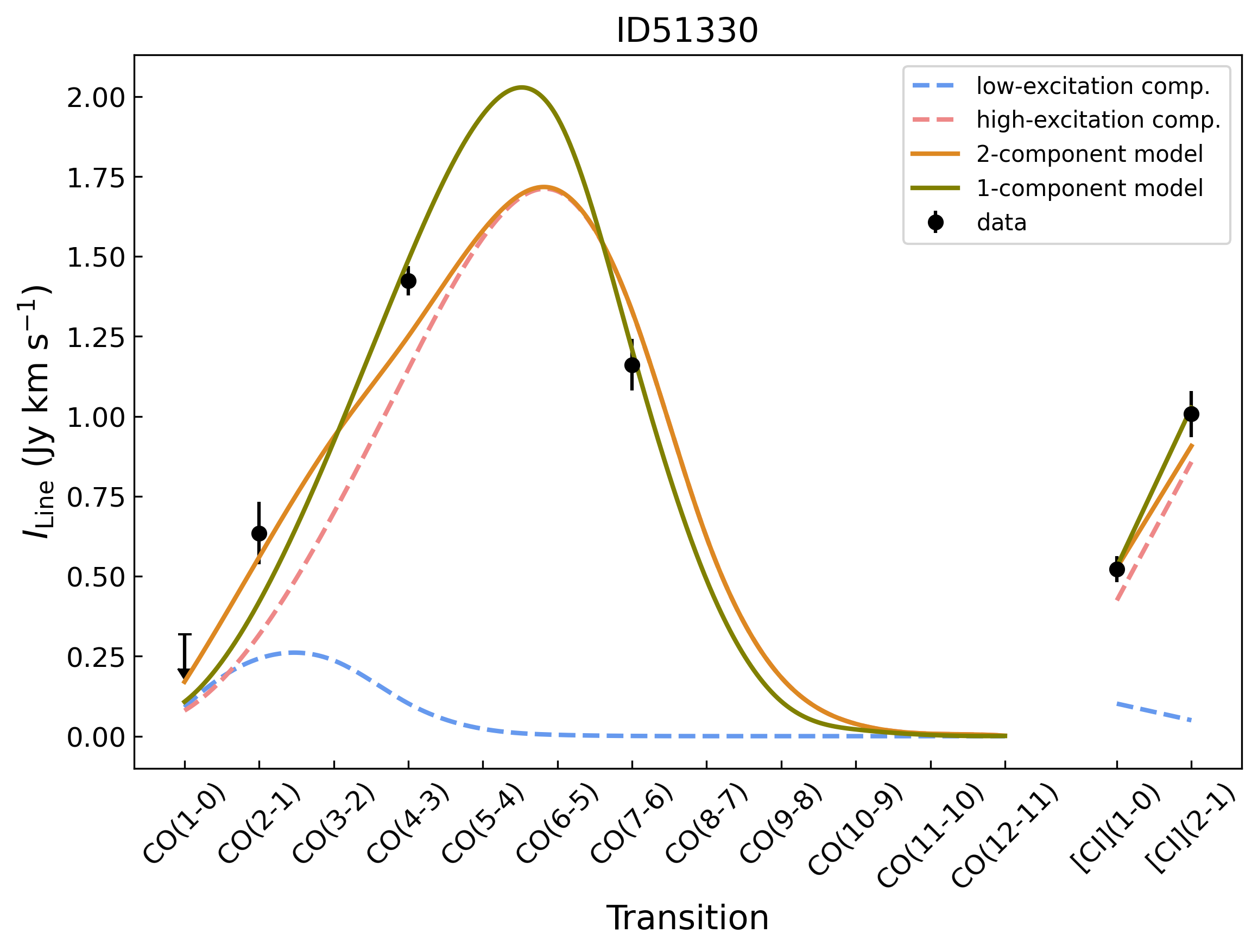}
        \hspace{-5pt}
        \includegraphics[width=0.24\hsize]{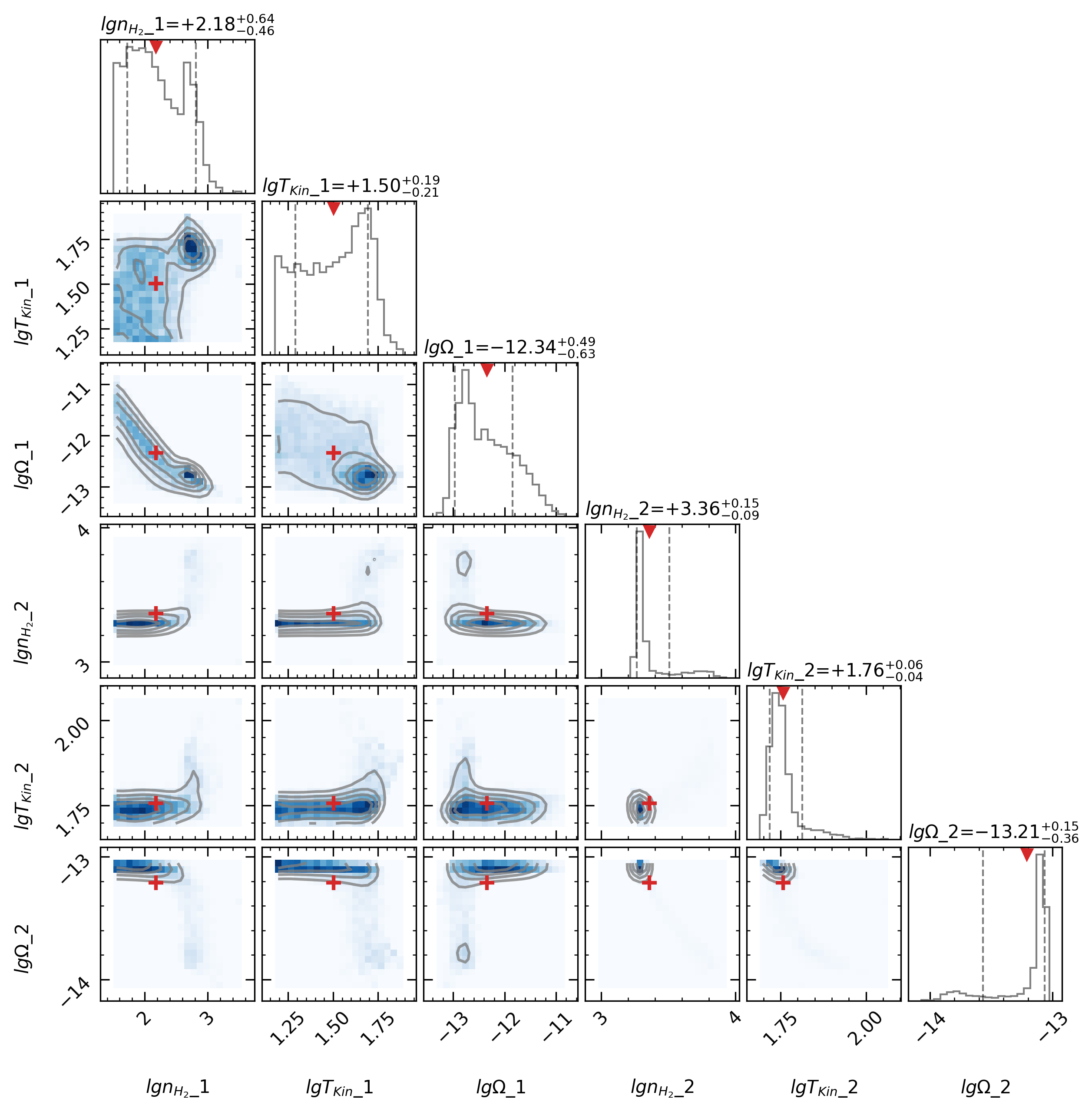}\\   
        \includegraphics[width=0.24\hsize]{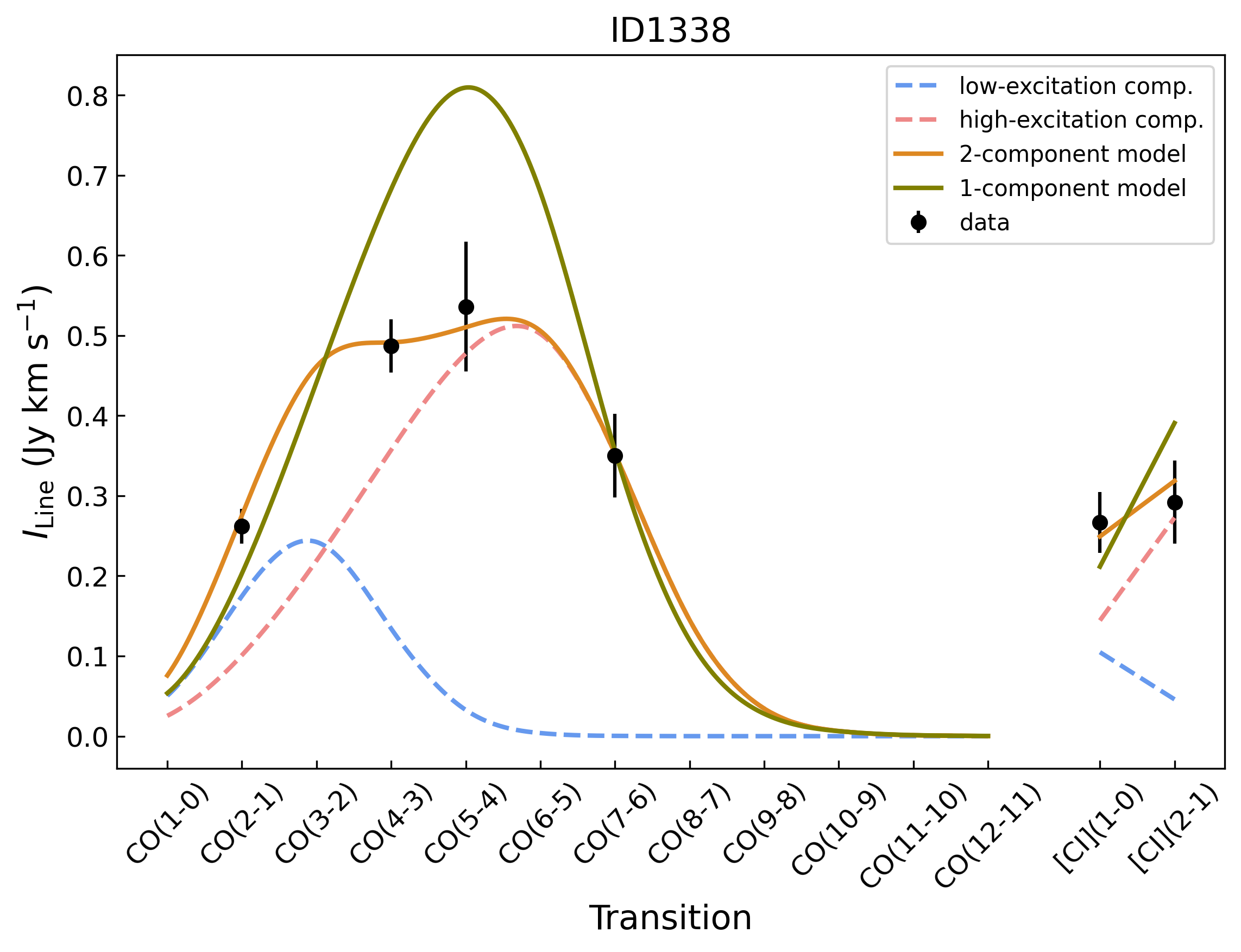}
        \hspace{-5pt}
        \includegraphics[width=0.24\hsize]{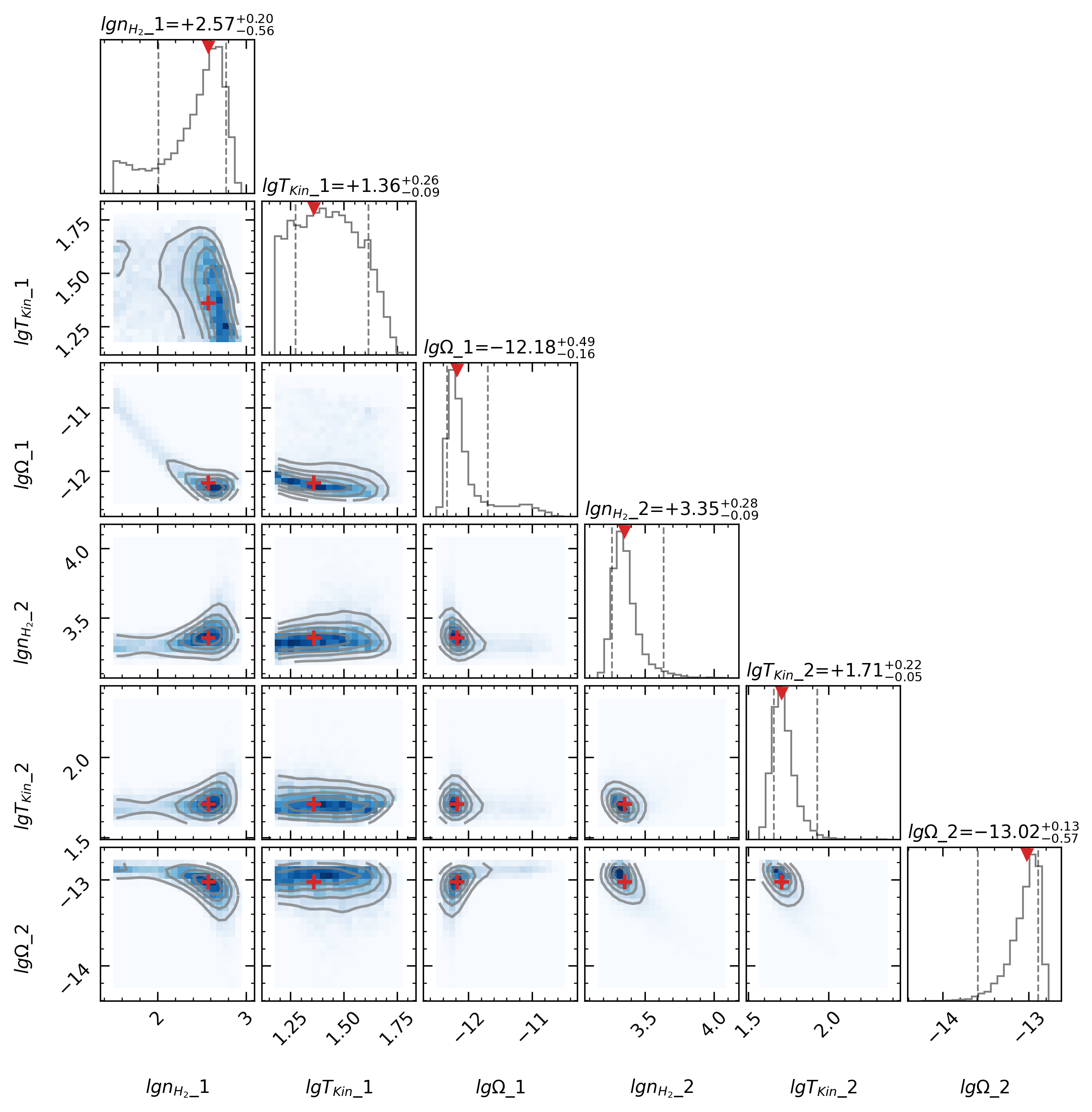}  
        \hspace{-5pt}
        \includegraphics[width=0.24\hsize]{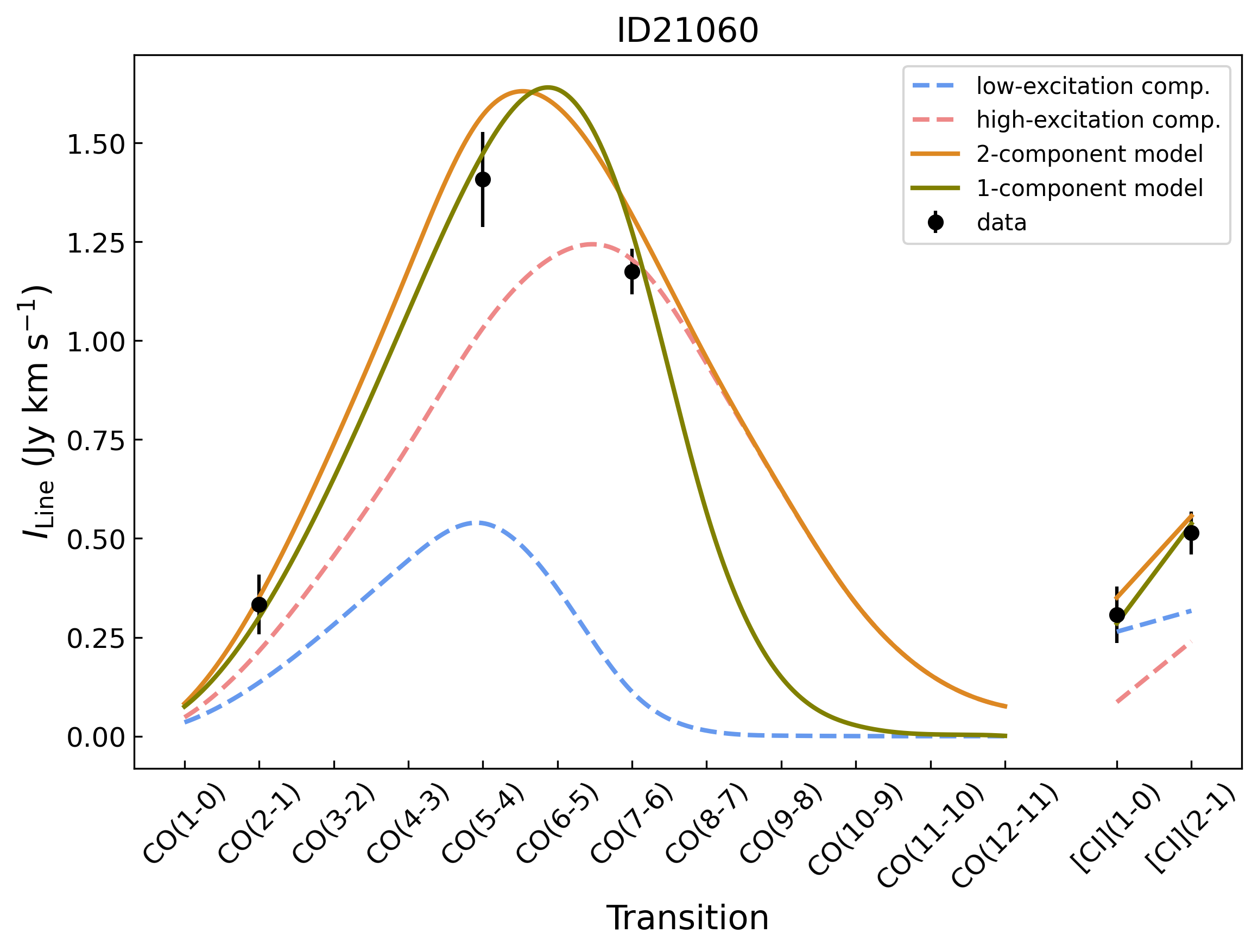}
        \hspace{-5pt}
        \includegraphics[width=0.24\hsize]{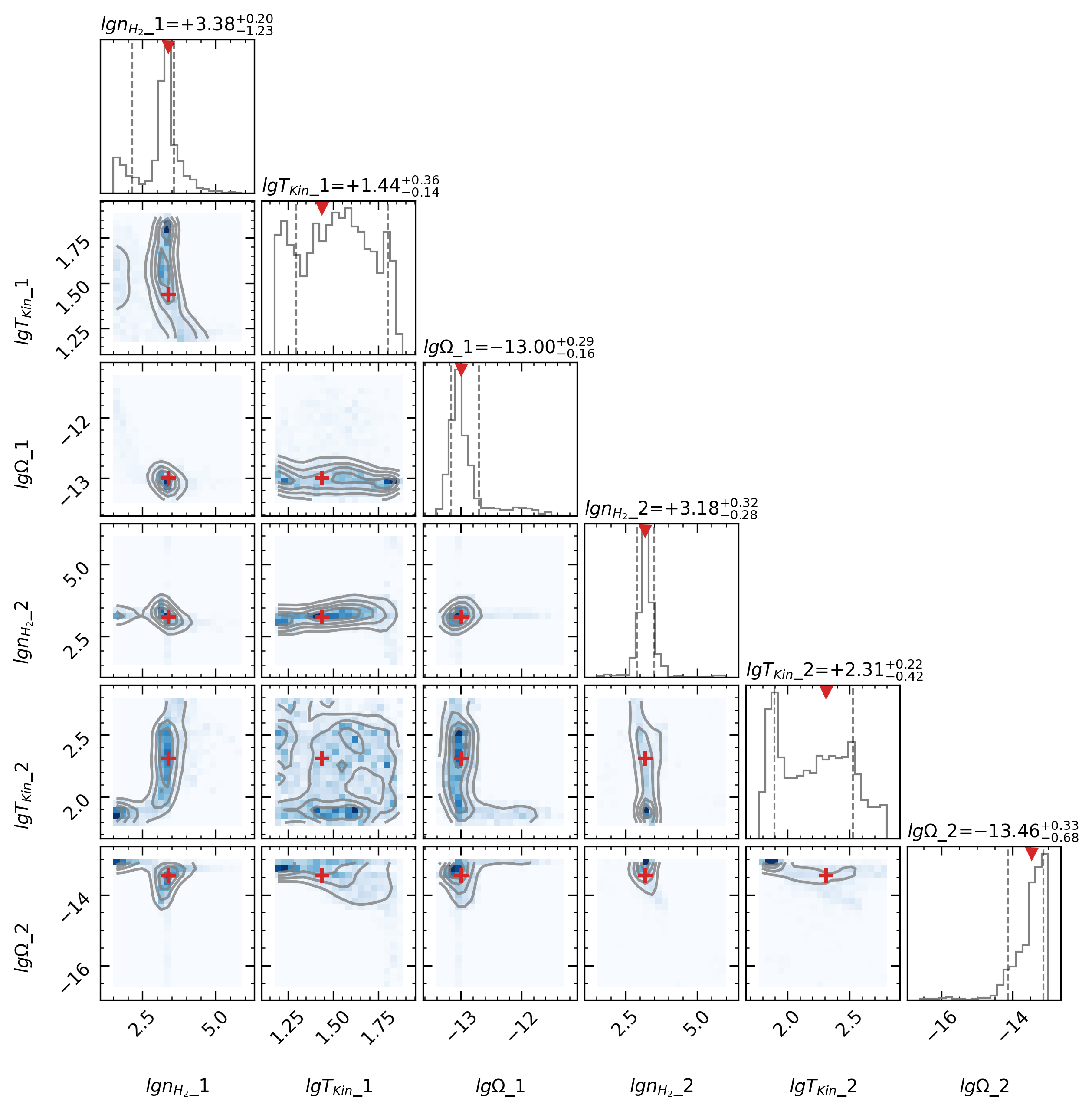} \\  
        \includegraphics[width=0.24\hsize]{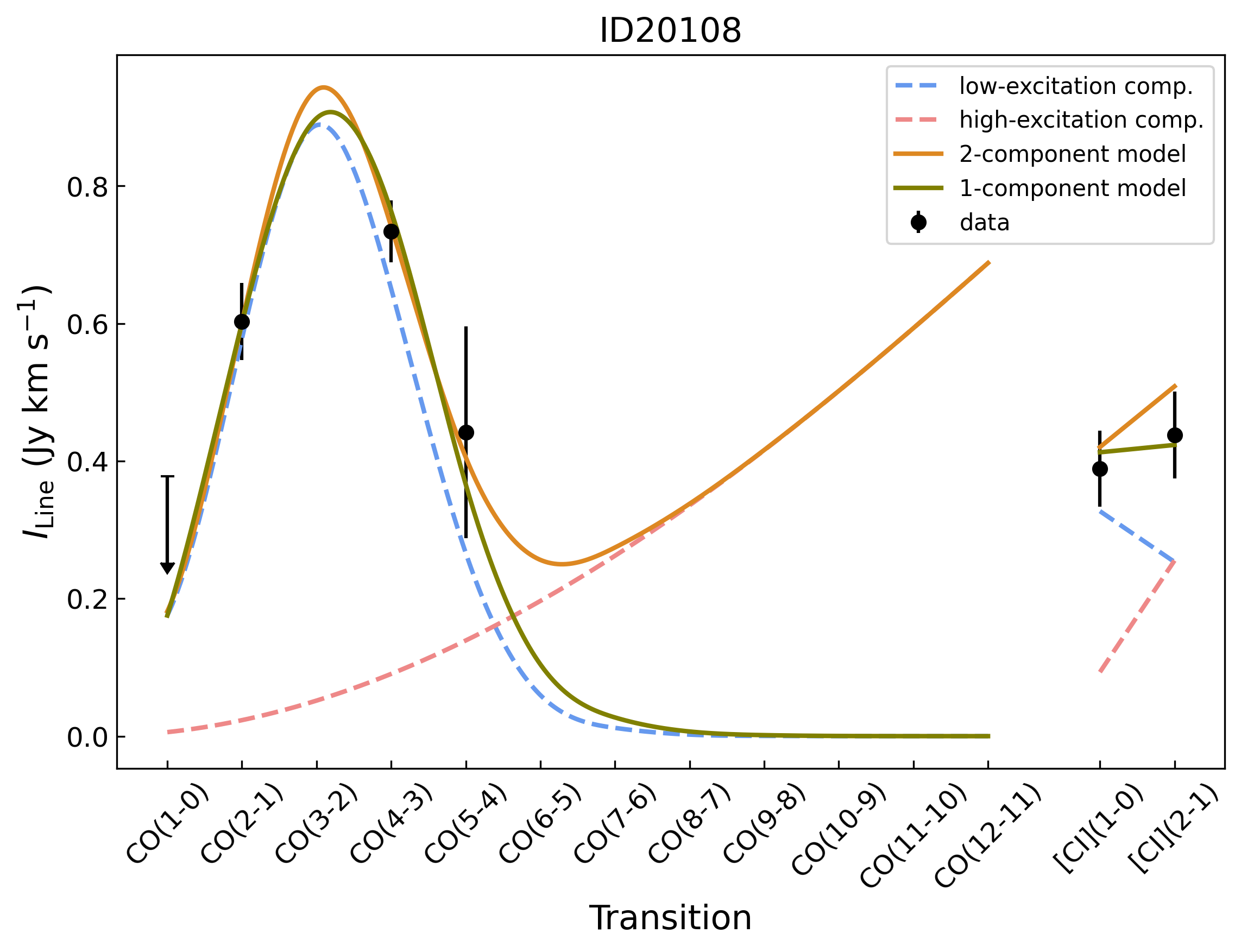}
        \hspace{-5pt}
        \includegraphics[width=0.24\hsize]{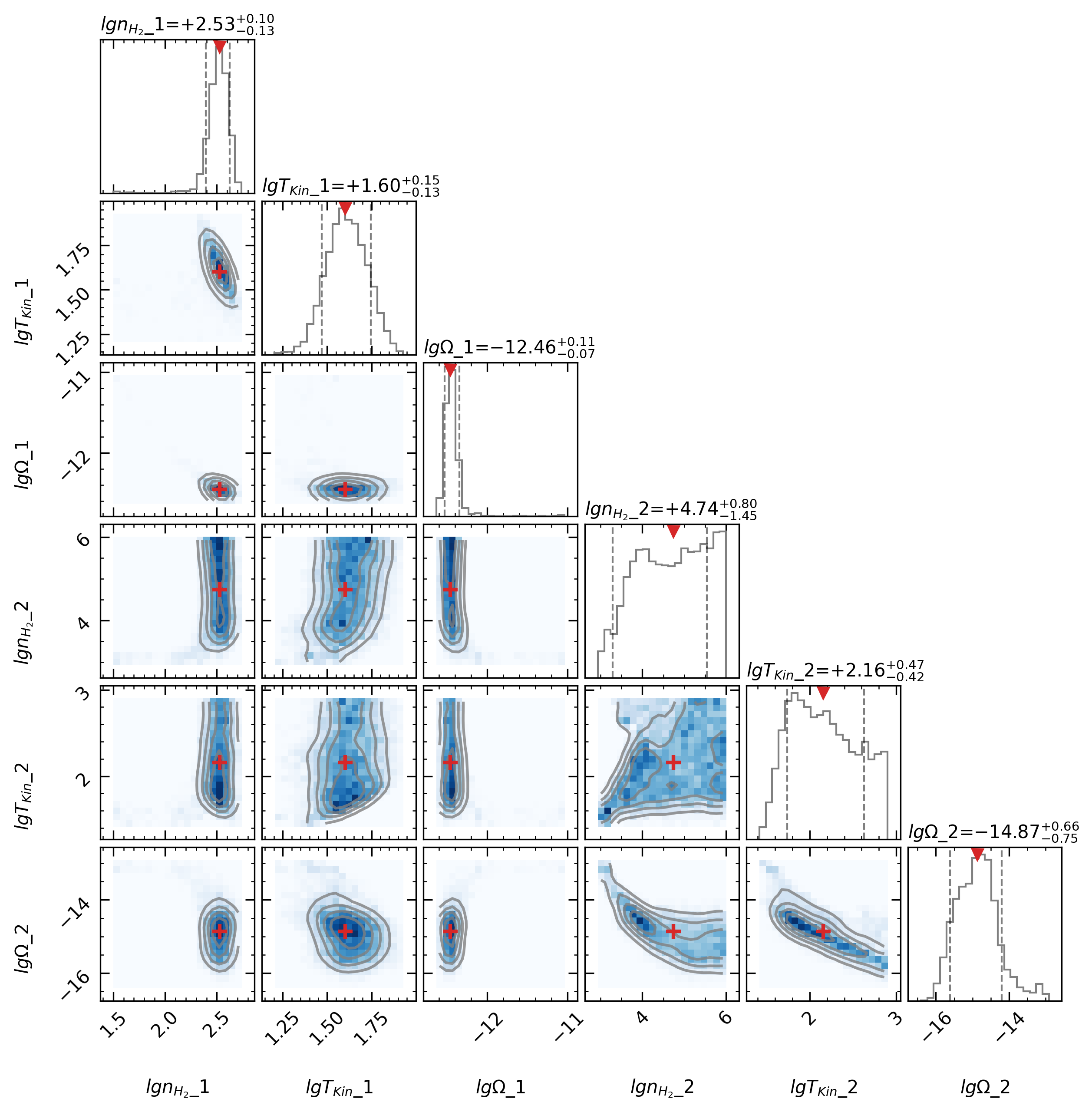}   
        \hspace{-5pt}
        \includegraphics[width=0.24\hsize]{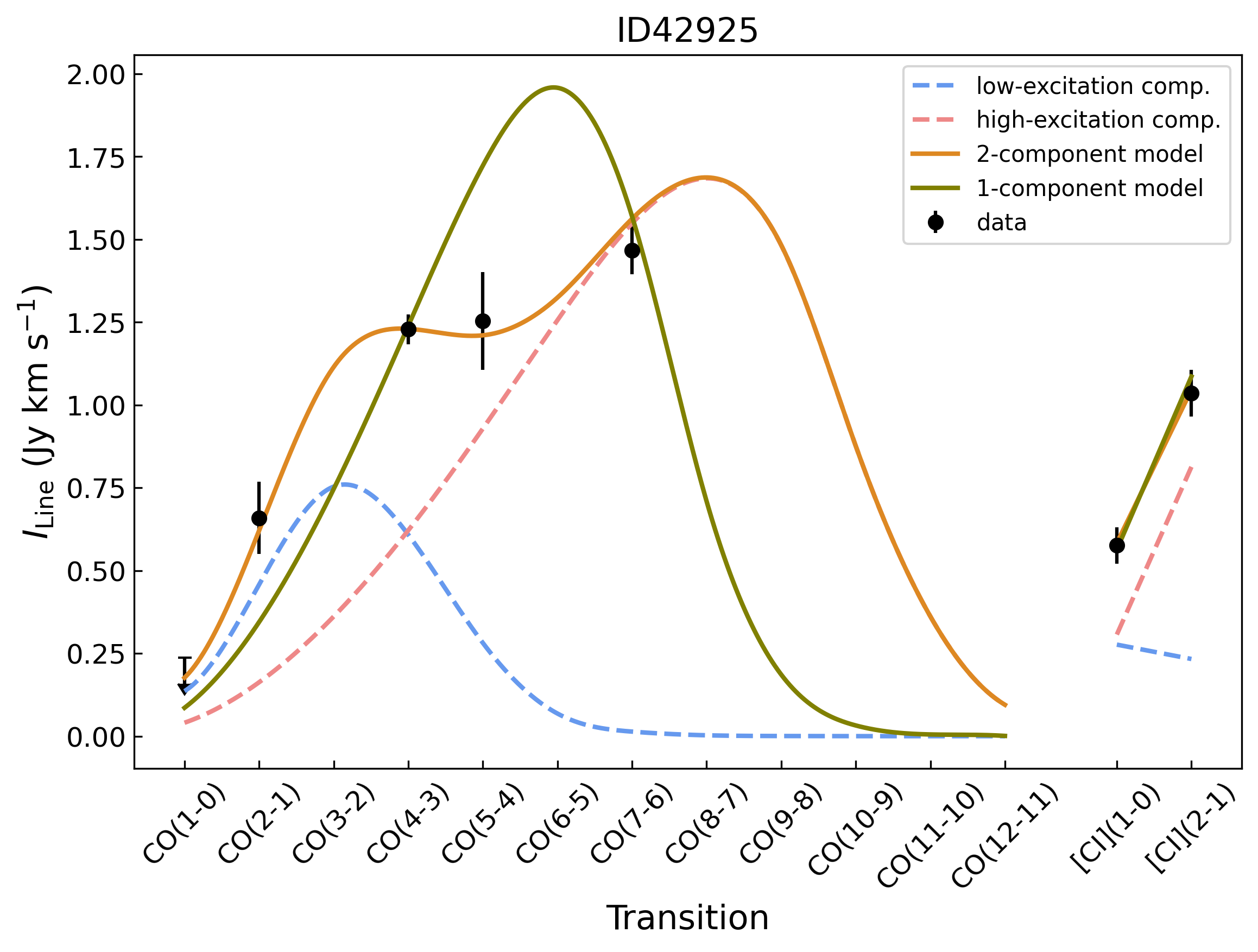}
        \hspace{-5pt}
        \includegraphics[width=0.24\hsize]{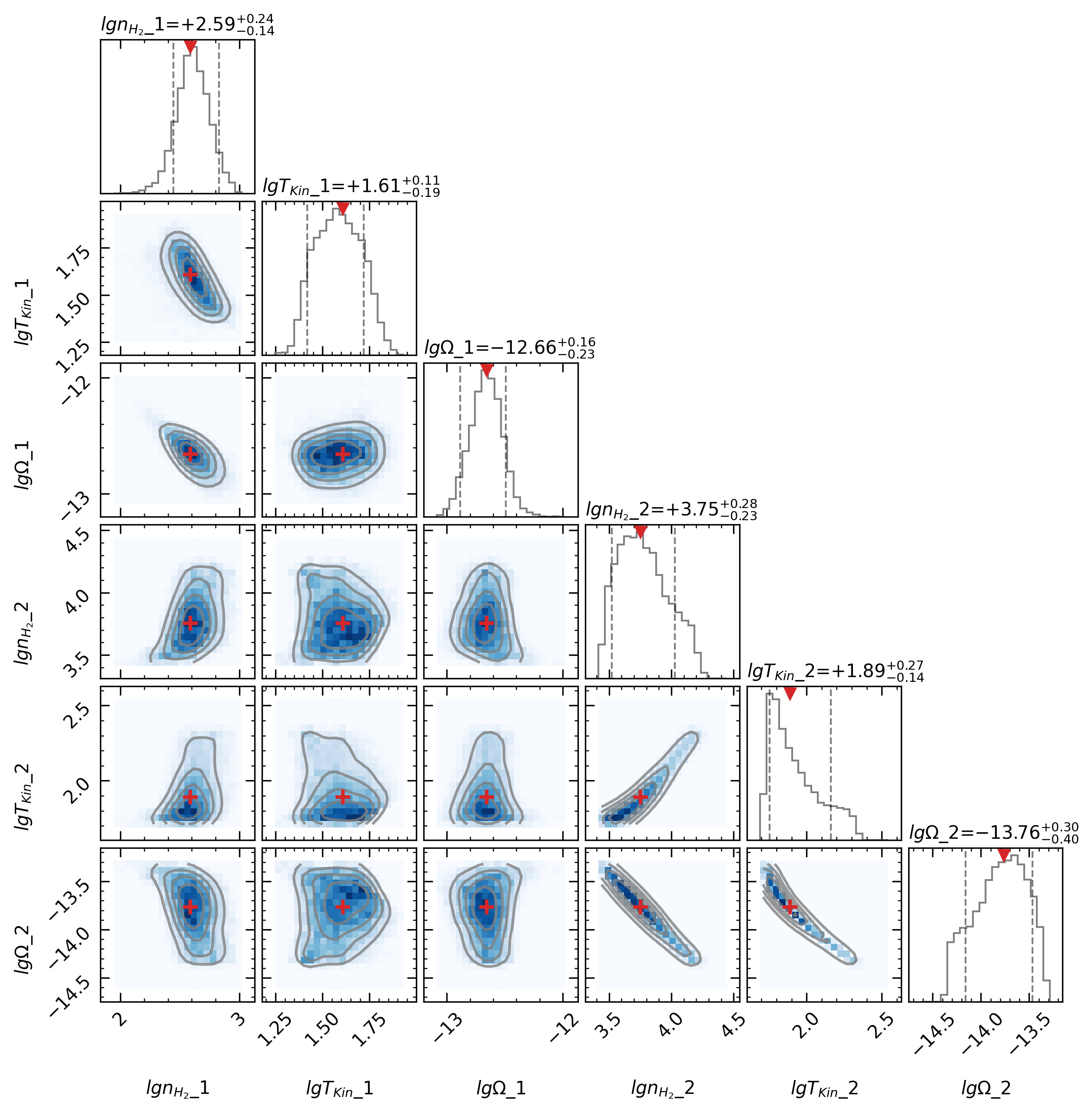}               
        \caption{Same as Fig.~\ref{fig:SLED_LVG_fitting_31880}, but for the remaining $z\sim1.5$ galaxies in our sample. Downward-pointing arrows denote 3$\sigma$ upper limits.} 
        \label{app-fig:SLED}
	\end{figure*}

	\setcounter{figure}{0}	
   \begin{figure*}[h!]
        \centering 
        \includegraphics[width=0.24\hsize]{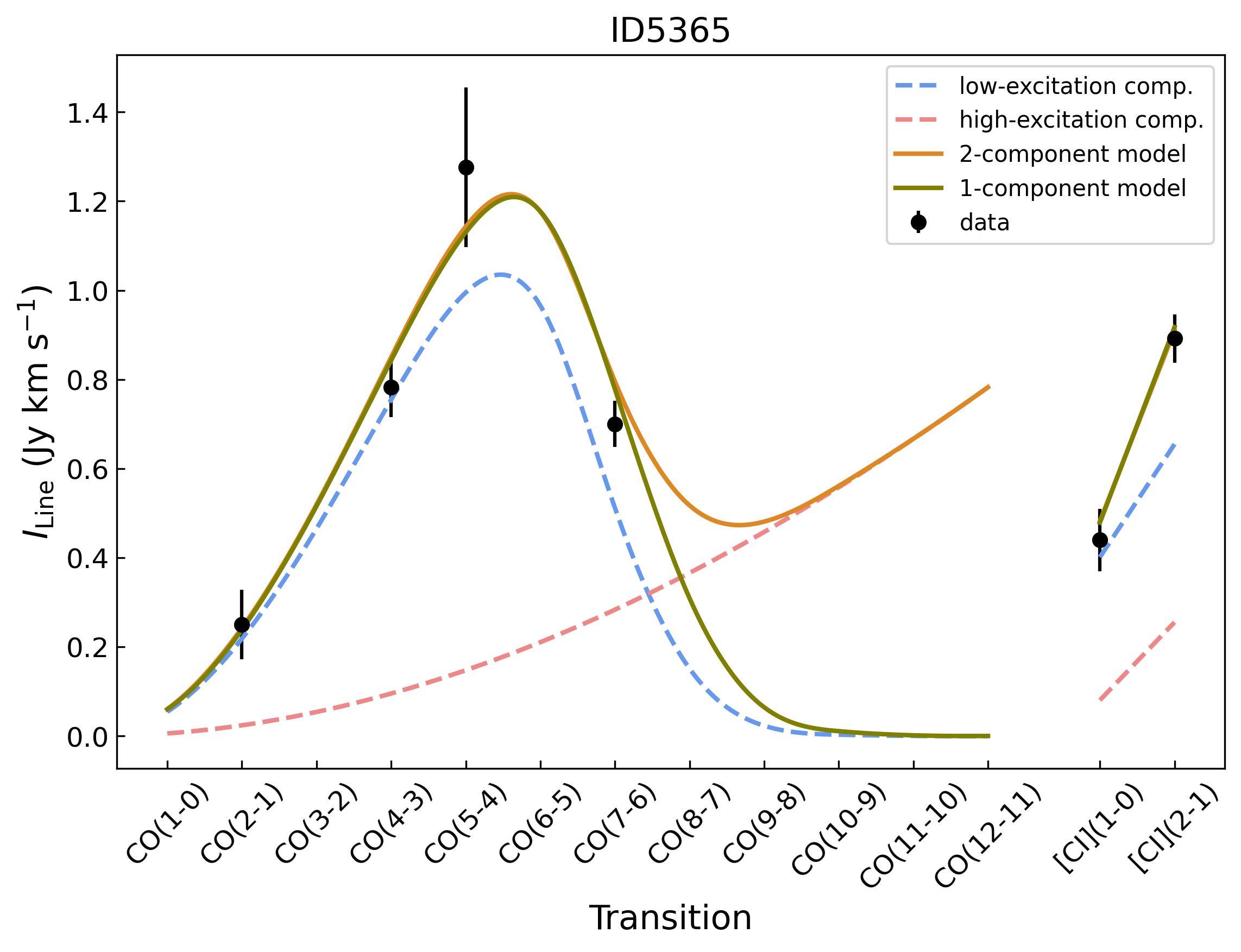}
        \hspace{-5pt}
        \includegraphics[width=0.24\hsize]{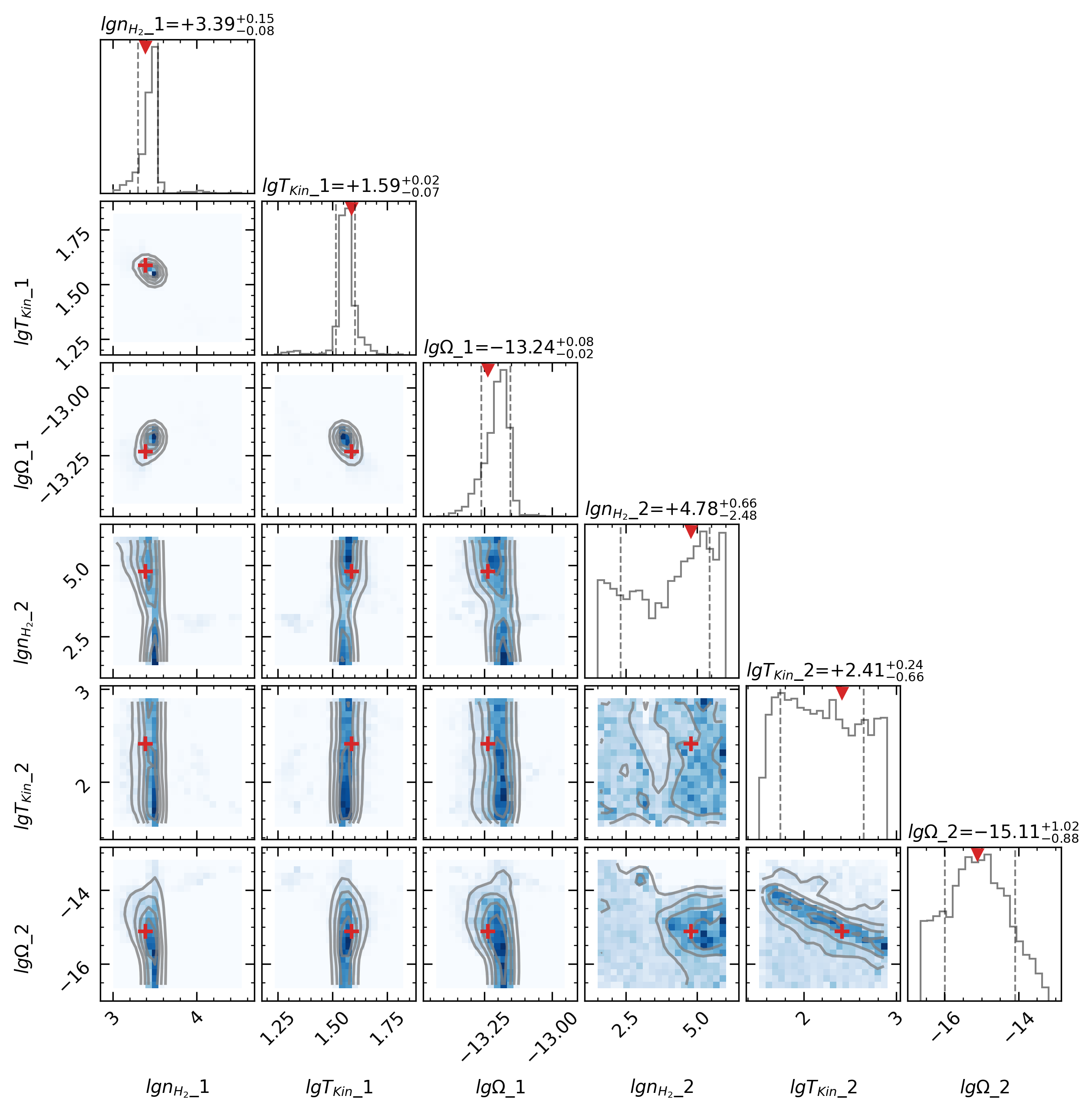}  
        \hspace{-5pt}
        \includegraphics[width=0.24\hsize]{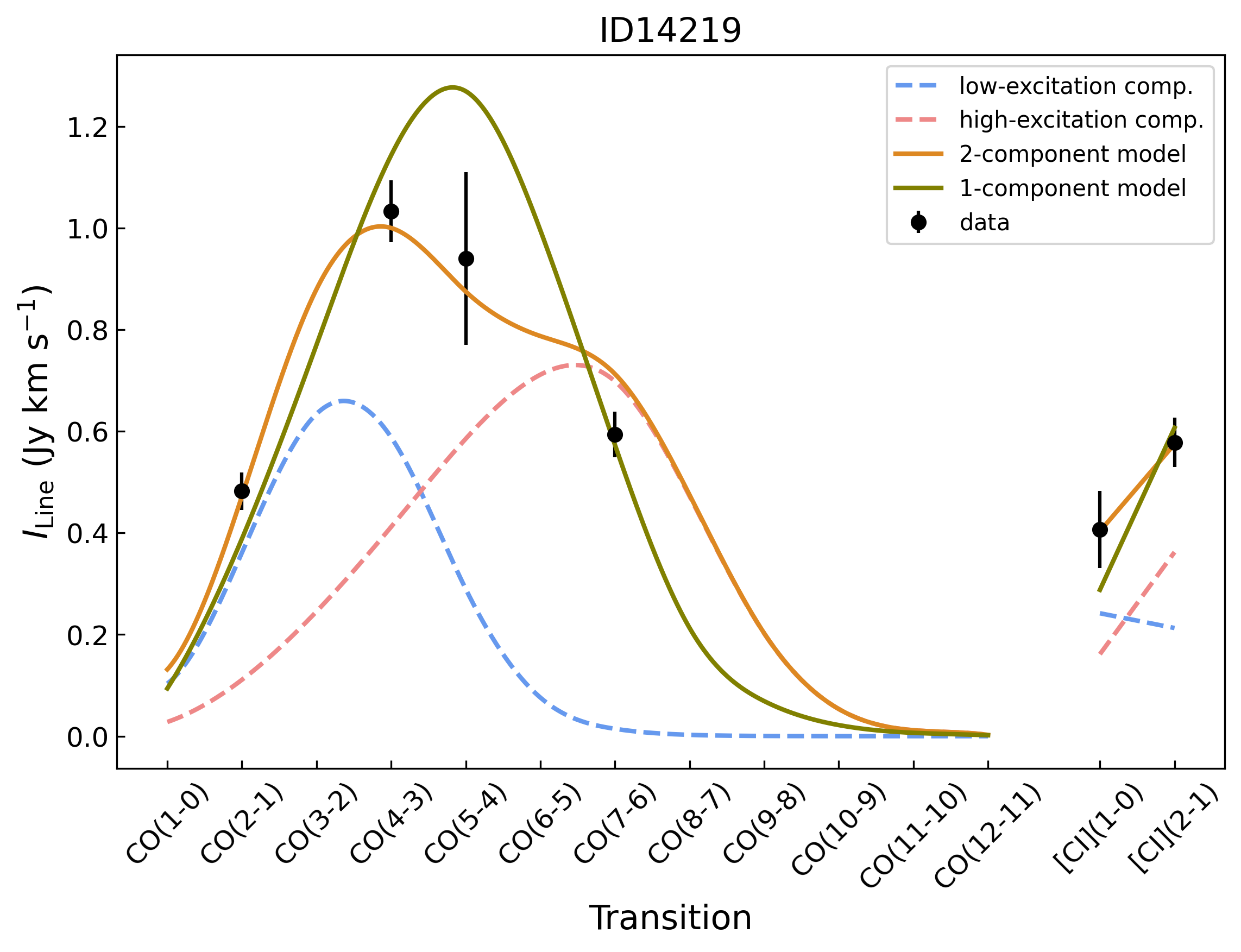}
        \hspace{-5pt}
        \includegraphics[width=0.24\hsize]{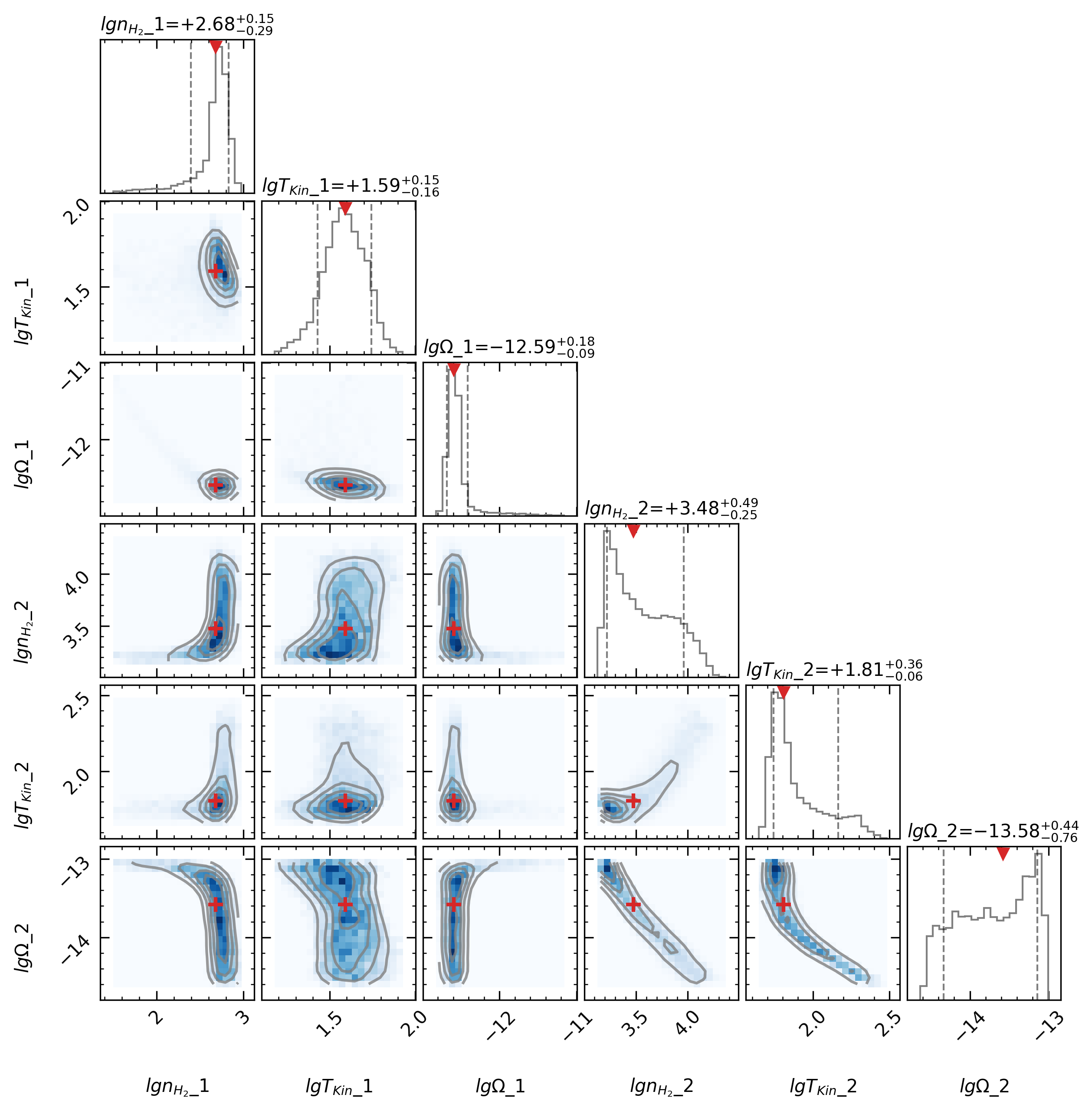}\\  
        \includegraphics[width=0.24\hsize]{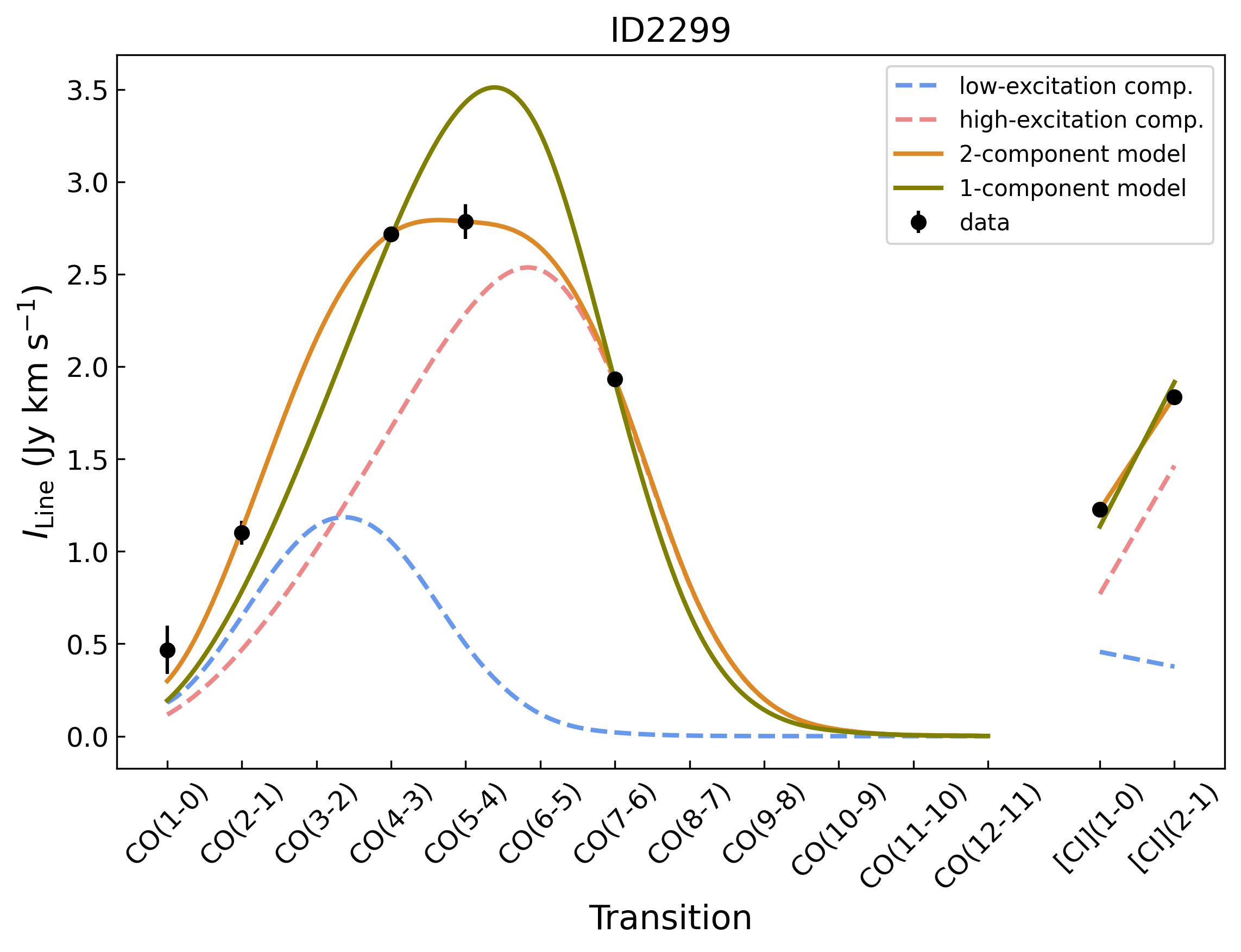}
        \hspace{-5pt}
        \includegraphics[width=0.24\hsize]{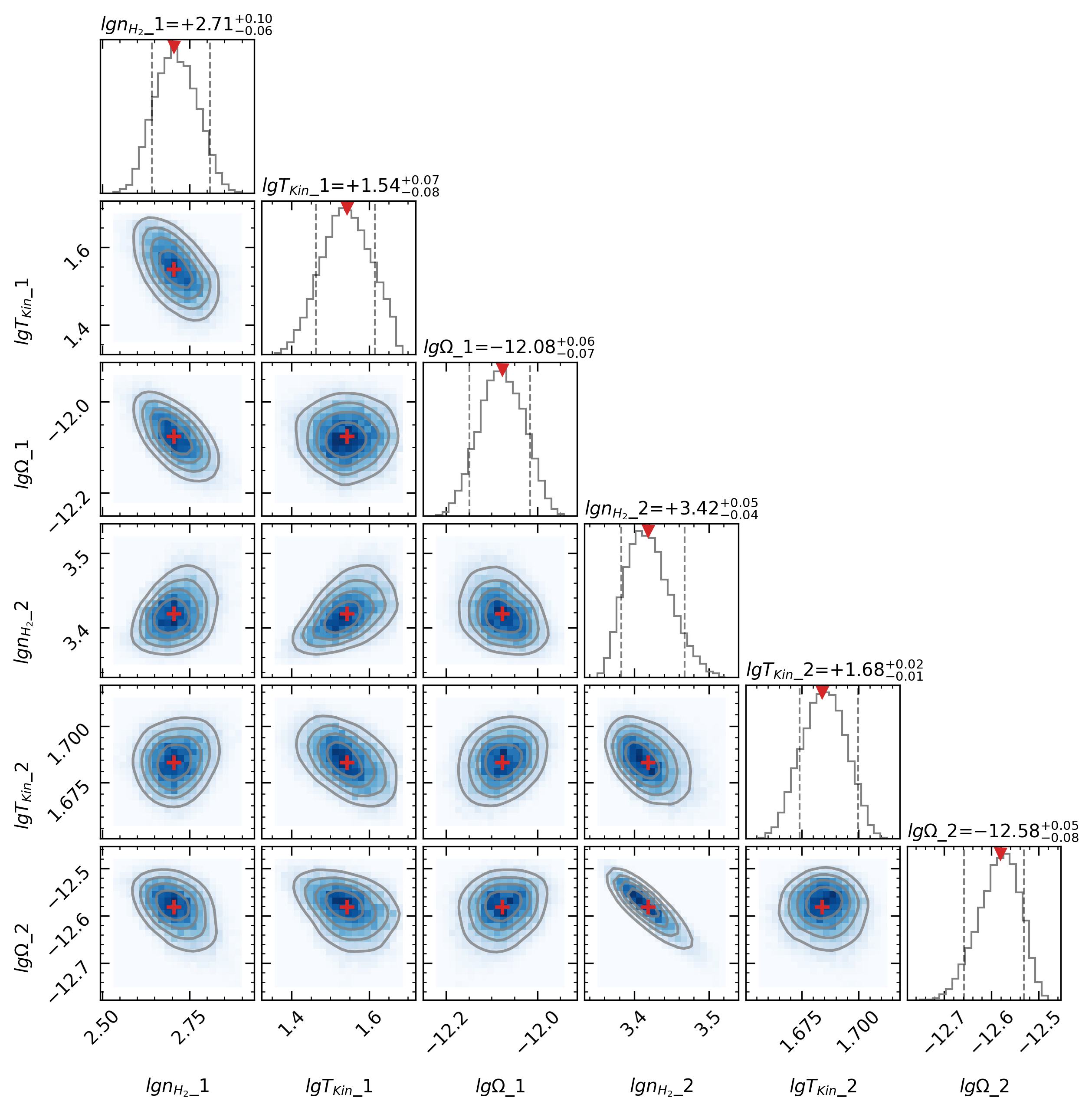}    
        \hspace{-5pt}
        \includegraphics[width=0.24\hsize]{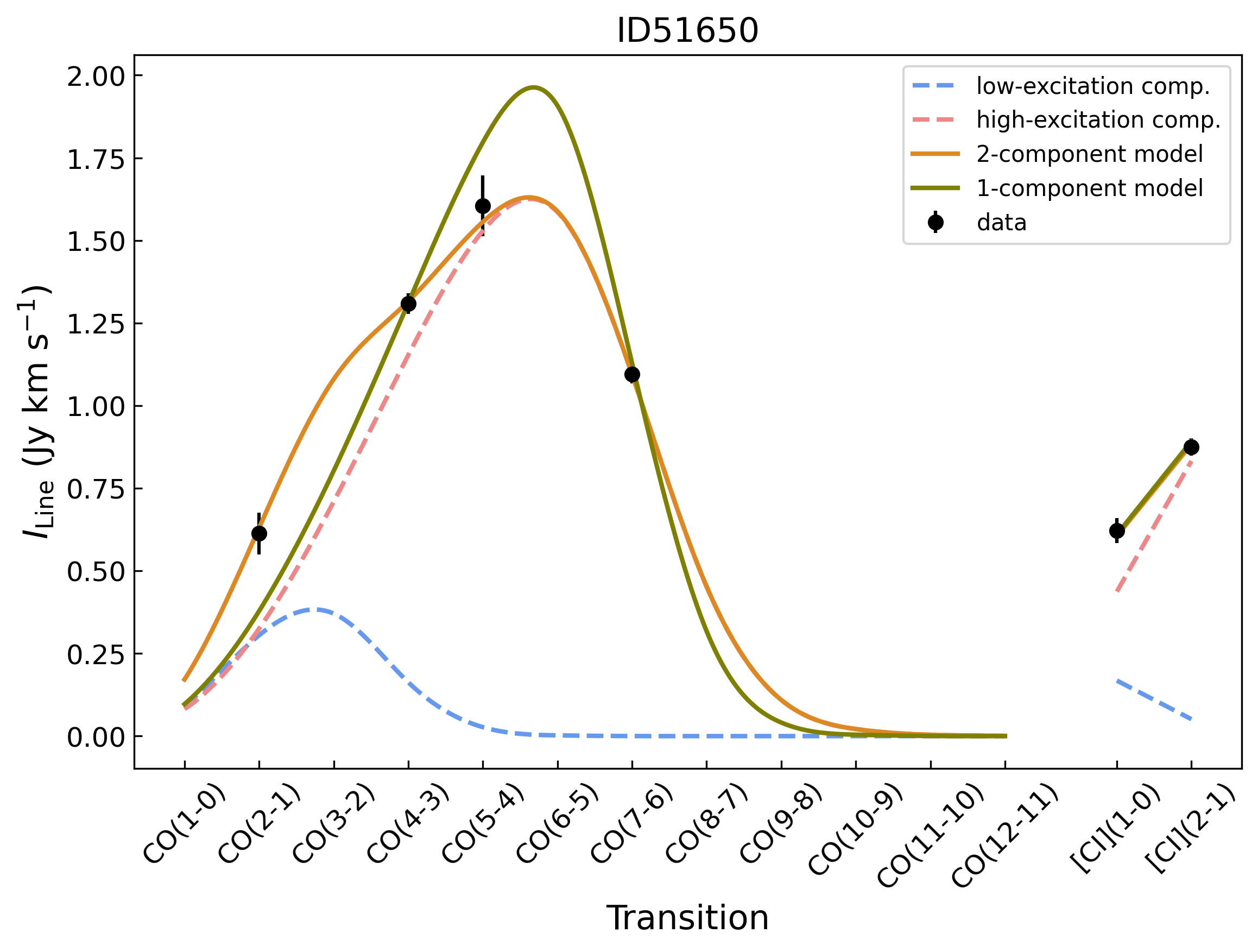}
        \hspace{-5pt}
        \includegraphics[width=0.24\hsize]{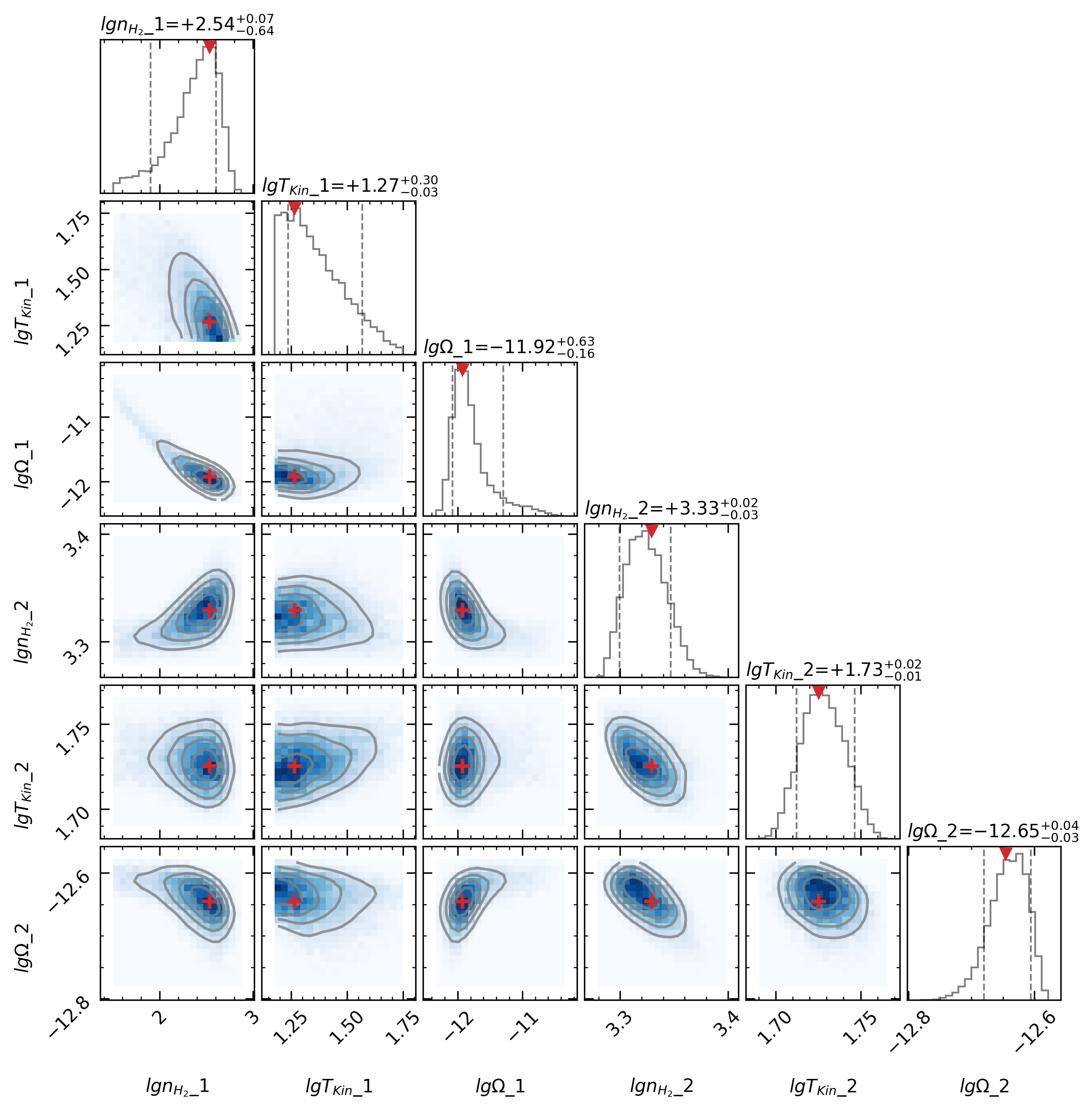}\\   
        \includegraphics[width=0.24\hsize]{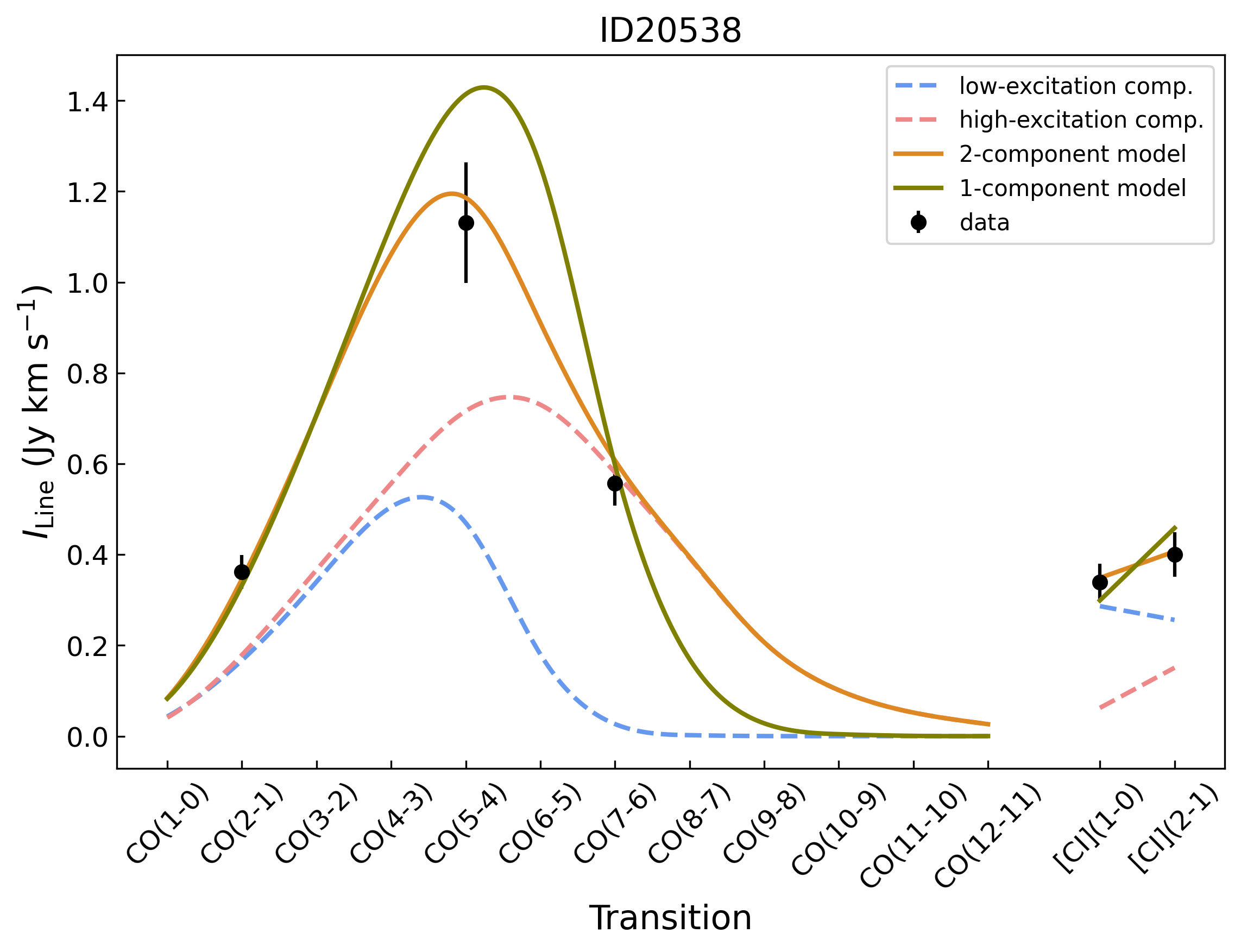}
        \hspace{-5pt}
        \includegraphics[width=0.24\hsize]{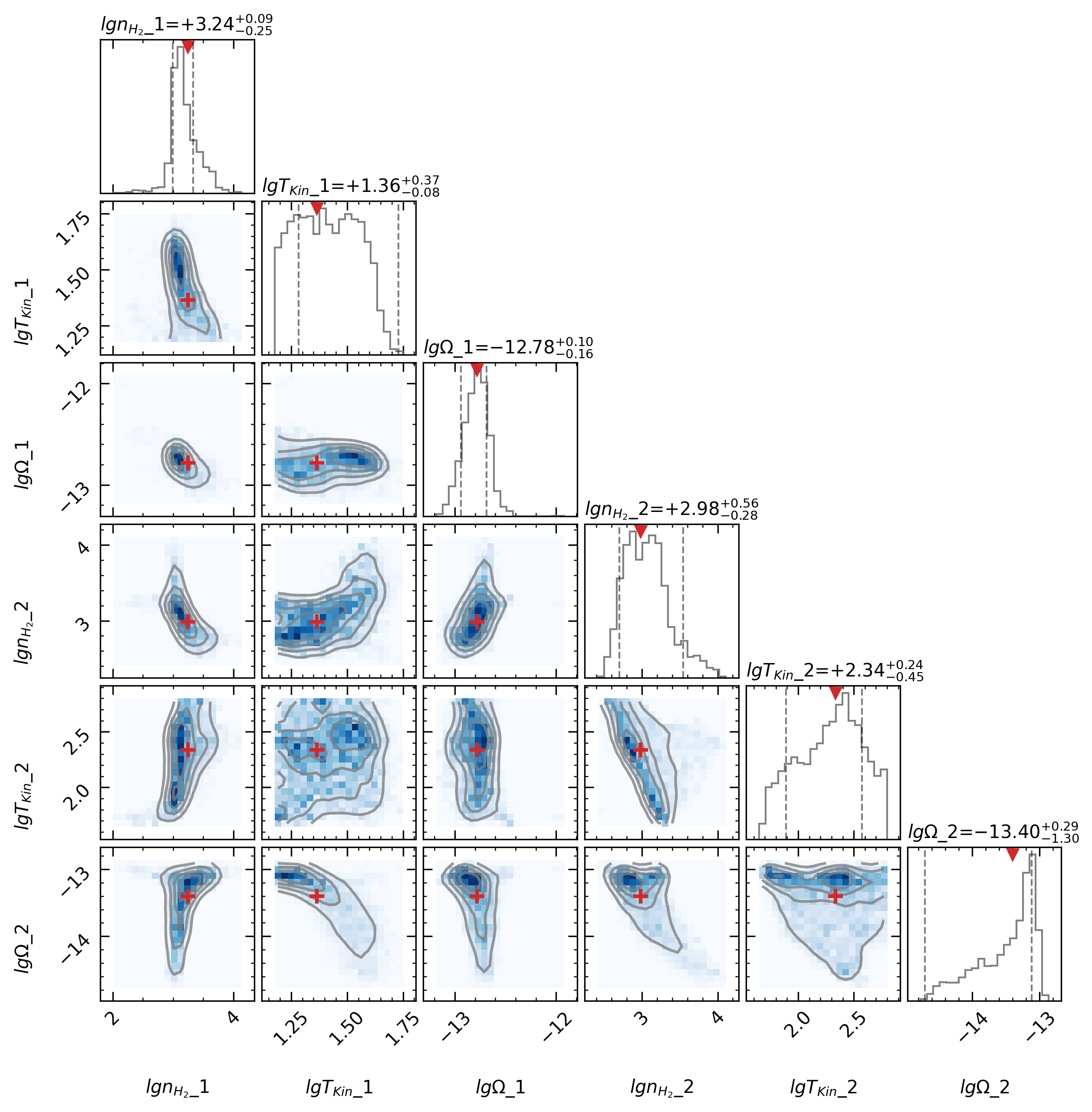}   
        \hspace{-5pt}
        \includegraphics[width=0.24\hsize]{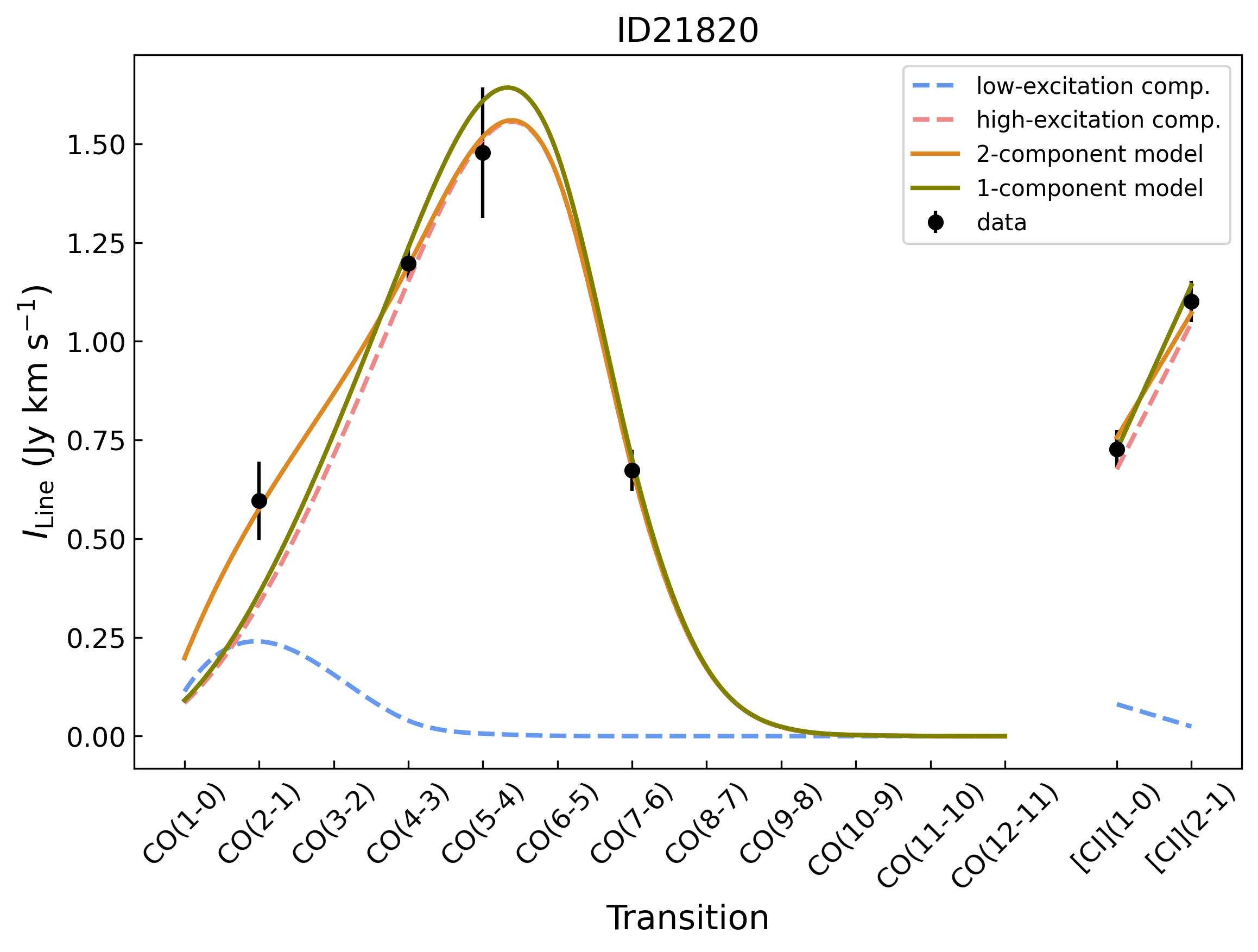}
        \hspace{-5pt}
        \includegraphics[width=0.24\hsize]{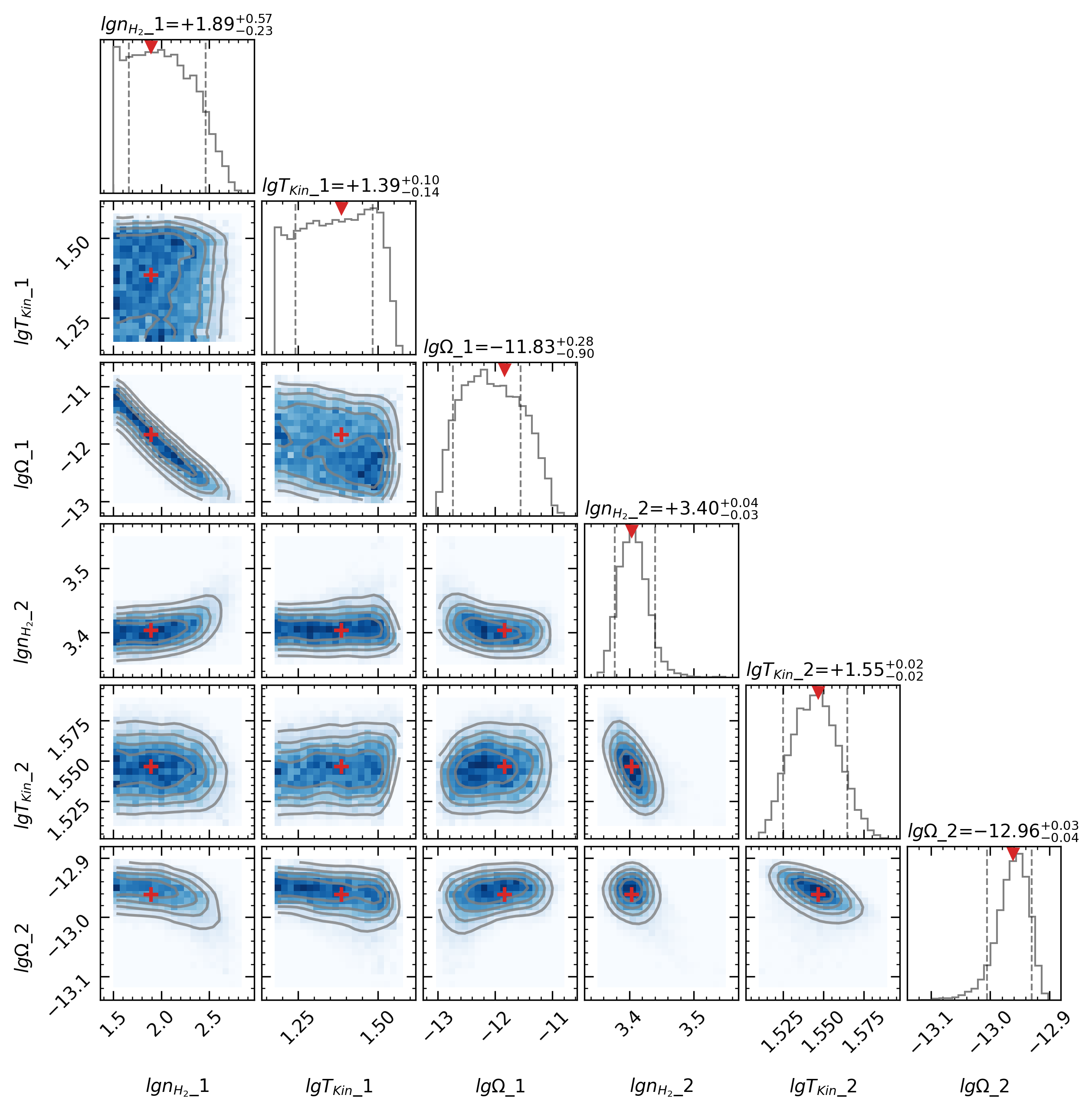}\\   
        \includegraphics[width=0.24\hsize]{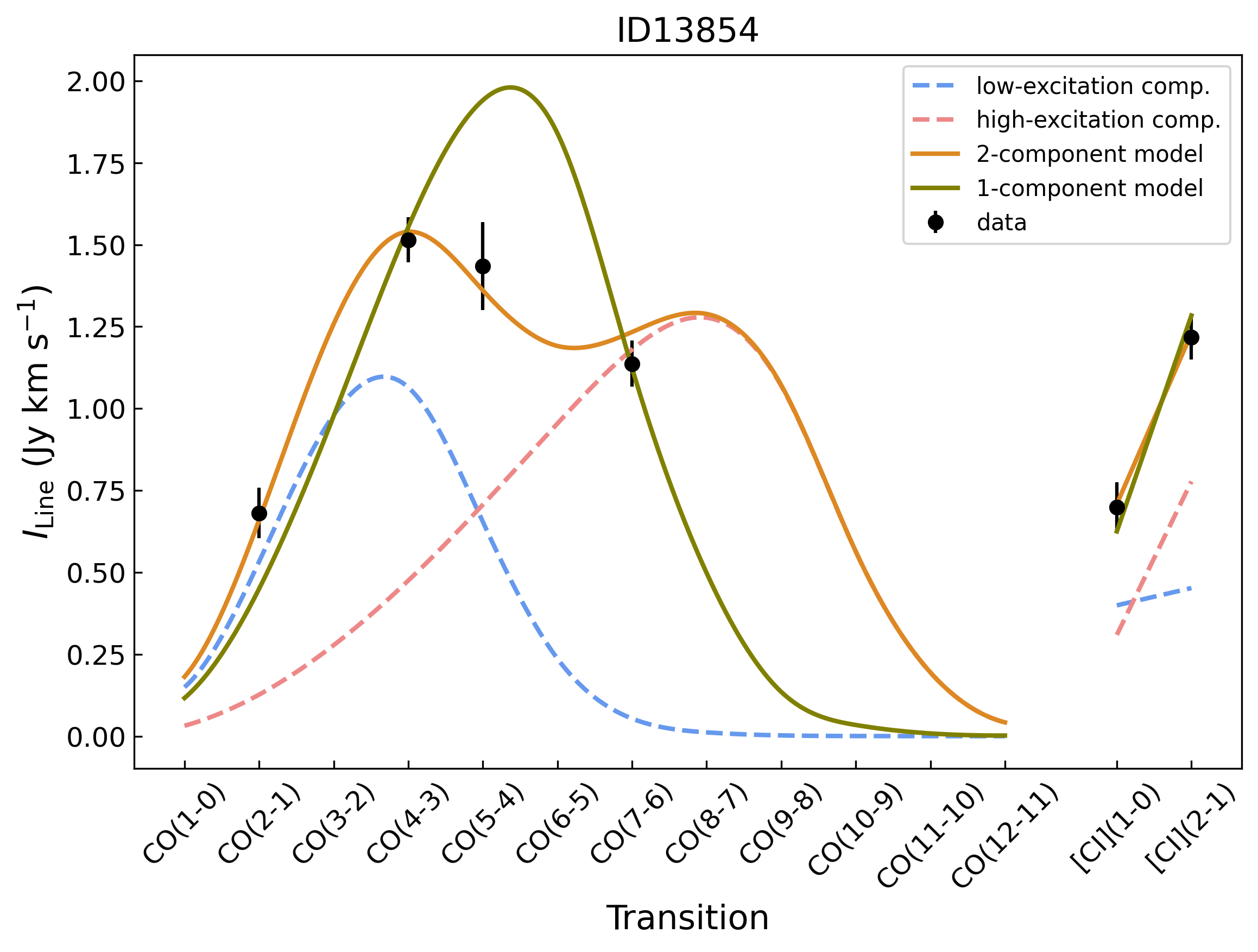}
        \hspace{-5pt}
        \includegraphics[width=0.24\hsize]{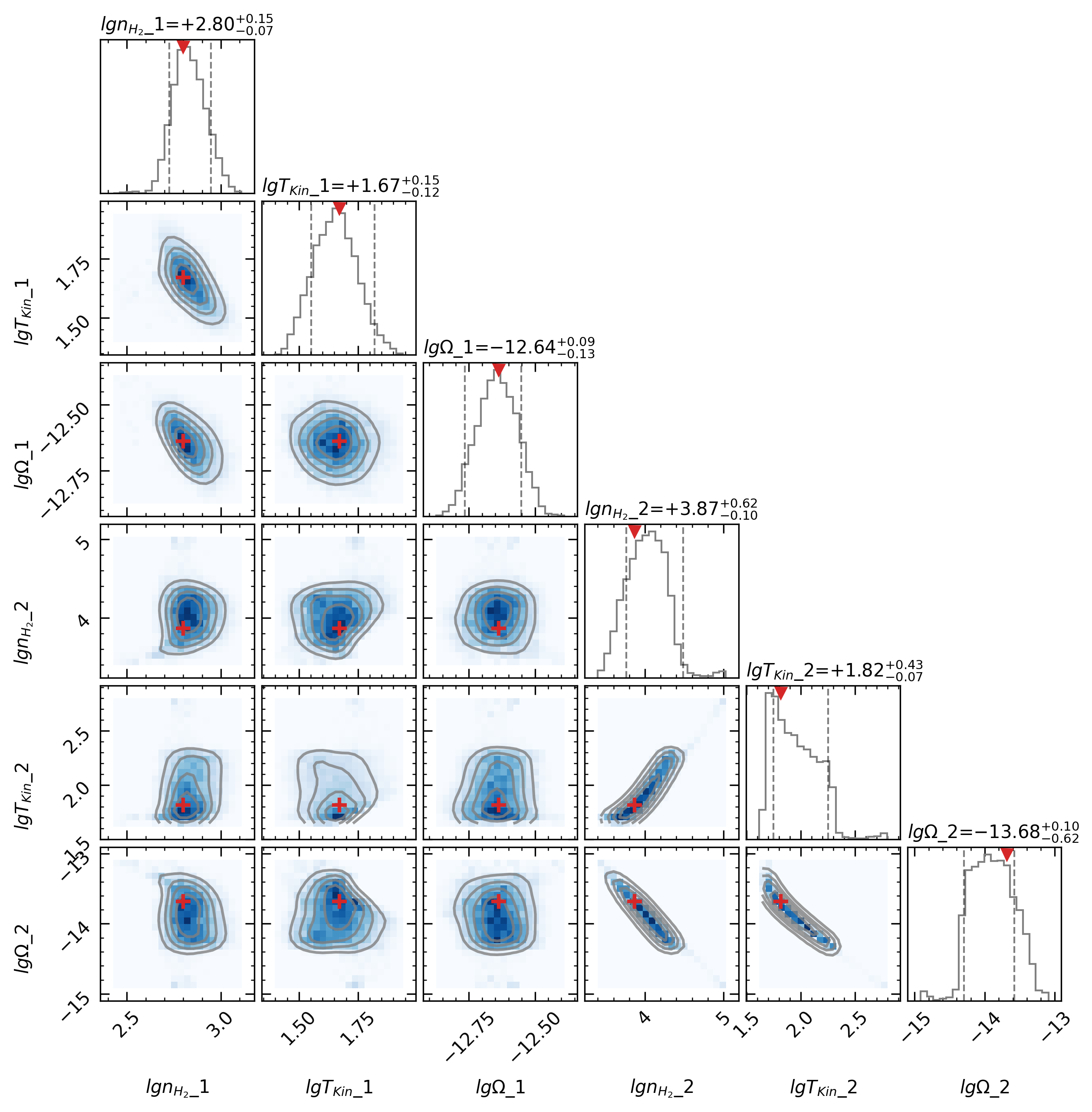}                               
        \caption{continued.}
     \end{figure*}

   \begin{figure}[h!]
        \centering
   		\includegraphics[width=\hsize]{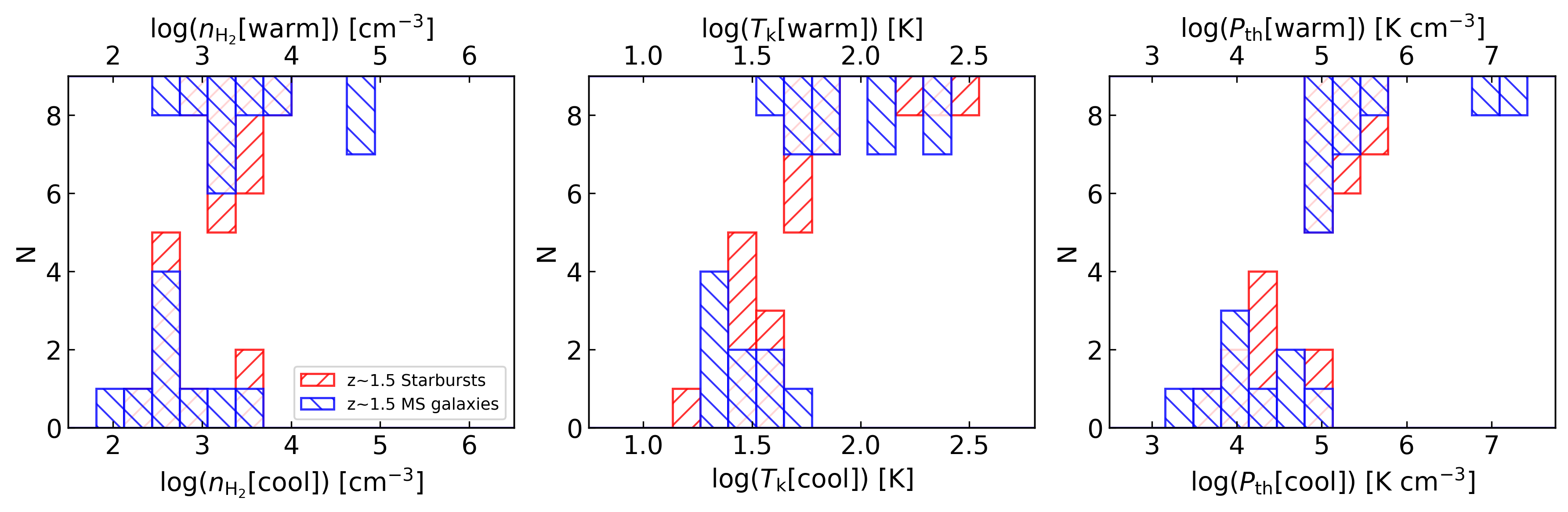} 
   		\includegraphics[width=\hsize]{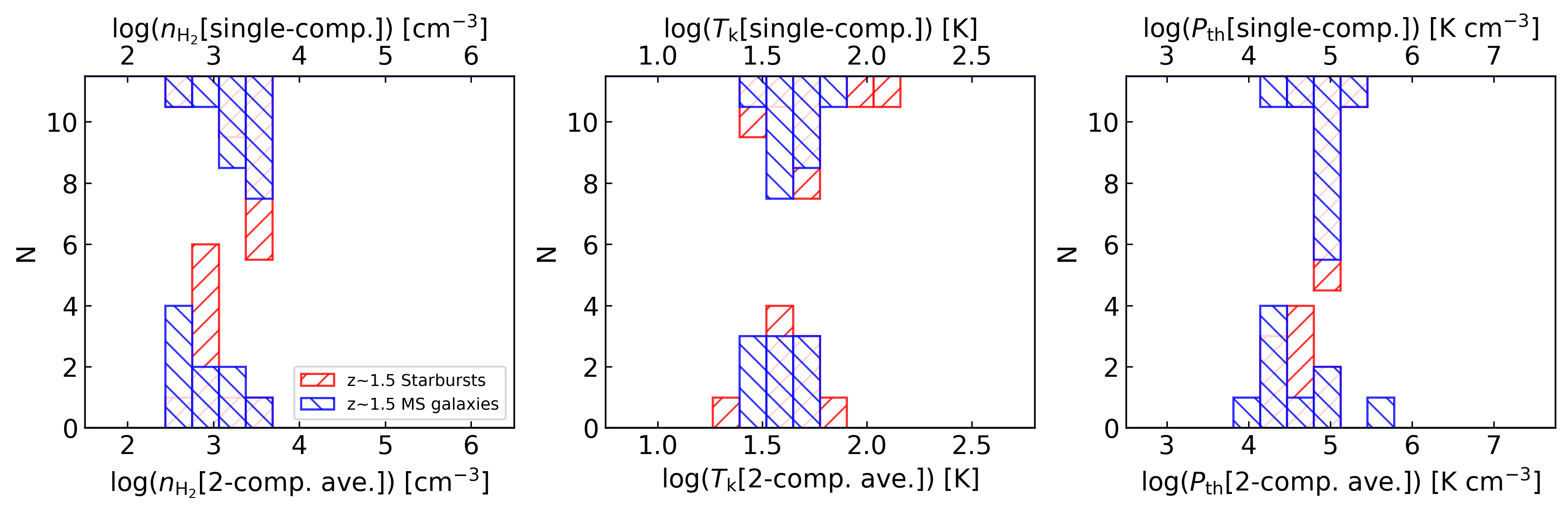}          
        \caption{Distribution of gas density ($n_\mathrm{H_2}$; left), kinetic temperature ($T_\mathrm{k}$; middle), and thermal pressure ($P_\mathrm{th}$; right) from LVG modeling of our $z\sim 1.5$ main-sequence (blue) and starburst (red) samples. Top panels: low-(lower half) and high-excitation (upper half) components from the two-component fits. Bottom panels: solid-angle-weighted averages from the two-component models (lower half) versus single-component results (upper half).}  
        \label{fig:hist-bestfit}
	\end{figure}

\begin{table}[tbp]
\caption{Best-fit results from single-component LVG modeling}
\label{tab:single-comp}
\centering
\setlength{\tabcolsep}{1pt}
\begin{tabular}{lccccc}
\hline\hline
ID & log($n_\mathrm{H_2}$)  & log($T_\mathrm{k}$) & $R_{\rm LVG}$ & log([CO/H$_2$])  & log([CI/H$_2$])   \\
  & log(cm$^{-3}$)  & log(K) & (kpc)  &   &    \\
\hline
15069 & 3.04$^{+0.23}_{-0.23}$ & 1.54$^{+0.18}_{-0.17}$ & 0.44$^{+0.10}_{-0.09}$ & -4.02$^{+0.24}_{-0.27}$ & -4.68$^{+0.26}_{-0.22}$ \\
1338 & 3.21$^{+0.26}_{-0.25}$ & 1.77$^{+0.22}_{-0.26}$ & 0.44$^{+0.07}_{-0.05}$ & -4.12$^{+0.30}_{-0.28}$ & -4.54$^{+0.26}_{-0.27}$ \\
20108 & 2.61$^{+0.16}_{-0.18}$ & 1.72$^{+0.14}_{-0.13}$ & 0.57$^{+0.06}_{-0.05}$ & -4.20$^{+0.26}_{-0.23}$ & -4.51$^{+0.21}_{-0.18}$ \\ 
31880 & 3.45$^{+0.14}_{-0.16}$ & 1.57$^{+0.10}_{-0.08}$ & 0.32$^{+0.04}_{-0.04}$ & -3.89$^{+0.14}_{-0.16}$ & -4.75$^{+0.21}_{-0.19}$ \\
5365 & 3.46$^{+0.19}_{-0.21}$ & 1.67$^{+0.13}_{-0.12}$ & 0.23$^{+0.03}_{-0.03}$ & -4.16$^{+0.28}_{-0.26}$ & -4.45$^{+0.26}_{-0.25}$ \\
51650 & 3.48$^{+0.14}_{-0.14}$ & 1.52$^{+0.06}_{-0.05}$ & 0.66$^{+0.05}_{-0.05}$ & -3.91$^{+0.15}_{-0.17}$ & -4.74$^{+0.18}_{-0.18}$ \\
20538 & 3.25$^{+0.16}_{-0.17}$ & 1.63$^{+0.14}_{-0.12}$ & 0.40$^{+0.04}_{-0.04}$ & -3.94$^{+0.18}_{-0.21}$ & -4.73$^{+0.21}_{-0.19}$ \\
21820 & 3.42$^{+0.20}_{-0.21}$ & 1.55$^{+0.09}_{-0.08}$ & 0.34$^{+0.03}_{-0.03}$ & -4.07$^{+0.26}_{-0.27}$ & -4.52$^{+0.27}_{-0.25}$ \\
13854 & 3.25$^{+0.16}_{-0.17}$ & 1.83$^{+0.13}_{-0.13}$ & 0.30$^{+0.02}_{-0.02}$ & -4.12$^{+0.31}_{-0.29}$ & -4.36$^{+0.22}_{-0.21}$ \\
\hline
51936 & 3.51$^{+0.07}_{-0.09}$ & 1.42$^{+0.05}_{-0.04}$ & 0.49$^{+0.03}_{-0.04}$ & -3.83$^{+0.10}_{-0.12}$ & -4.88$^{+0.11}_{-0.09}$ \\
41210 & 3.52$^{+0.13}_{-0.17}$ & 1.46$^{+0.08}_{-0.06}$ & 0.59$^{+0.05}_{-0.05}$ & -3.90$^{+0.15}_{-0.17}$ & -4.80$^{+0.23}_{-0.16}$ \\
51670 & 3.41$^{+0.18}_{-0.20}$ & 1.57$^{+0.10}_{-0.08}$ & 0.41$^{+0.04}_{-0.04}$ & -4.04$^{+0.24}_{-0.25}$ & -4.63$^{+0.26}_{-0.24}$ \\
7395 & 2.48$^{+0.13}_{-0.10}$ & 2.07$^{+0.07}_{-0.08}$ & 0.57$^{+0.04}_{-0.04}$ & -3.92$^{+0.15}_{-0.18}$ & -4.33$^{+0.13}_{-0.15}$ \\
51330 & 3.39$^{+0.18}_{-0.19}$ & 1.72$^{+0.11}_{-0.10}$ & 0.31$^{+0.03}_{-0.03}$ & -4.16$^{+0.27}_{-0.25}$ & -4.61$^{+0.25}_{-0.23}$ \\
21060 & 3.40$^{+0.14}_{-0.14}$ & 1.70$^{+0.13}_{-0.11}$ & 0.33$^{+0.04}_{-0.04}$ & -3.97$^{+0.20}_{-0.23}$ & -4.76$^{+0.18}_{-0.17}$ \\
42925 & 3.46$^{+0.20}_{-0.20}$ & 1.68$^{+0.12}_{-0.11}$ & 0.26$^{+0.03}_{-0.03}$ & -4.00$^{+0.22}_{-0.24}$ & -4.54$^{+0.27}_{-0.27}$ \\
14219 & 3.15$^{+0.12}_{-0.13}$ & 1.94$^{+0.10}_{-0.11}$ & 0.33$^{+0.02}_{-0.01}$ & -4.29$^{+0.21}_{-0.17}$ & -4.60$^{+0.16}_{-0.14}$ \\
2299 & 3.11$^{+0.05}_{-0.05}$ & 1.72$^{+0.05}_{-0.05}$ & 0.66$^{+0.03}_{-0.02}$ & -3.73$^{+0.02}_{-0.03}$ & -4.24$^{+0.06}_{-0.07}$ \\
\hline
Med. & 3.39$^{+0.07}_{-0.30}$ & 1.67$^{+0.11}_{-0.14}$ & 0.40$^{+0.17}_{-0.10}$ & -4.01$^{+0.12}_{-0.14}$ & -4.60$^{+0.18}_{-0.15}$  \\
\hline
\end{tabular}
\tablefoot{The upper and lower sections of the table, separated by the horizontal line, correspond to the main-sequence and starburst subsamples, respectively. The equivalent source radius is defined as $R_{\rm LVG} = D_\mathrm{A} \sqrt{\Omega/\pi}$ \citep[see Sect.~\ref{sect:lvg};][]{Weiss2007}. The uncertainties quoted for the best-fit values correspond to the 16th-84th percentile range of the posterior distribution. The last row of the table lists the median of the best-fit parameters for the full sample. 
}
\end{table}

\subsection{Bayesian comparison of single- and two-component LVG models}\label{app-sect:lvg-model-comparison}

   \begin{figure}[h!]
        \centering
        \includegraphics[width=\hsize]{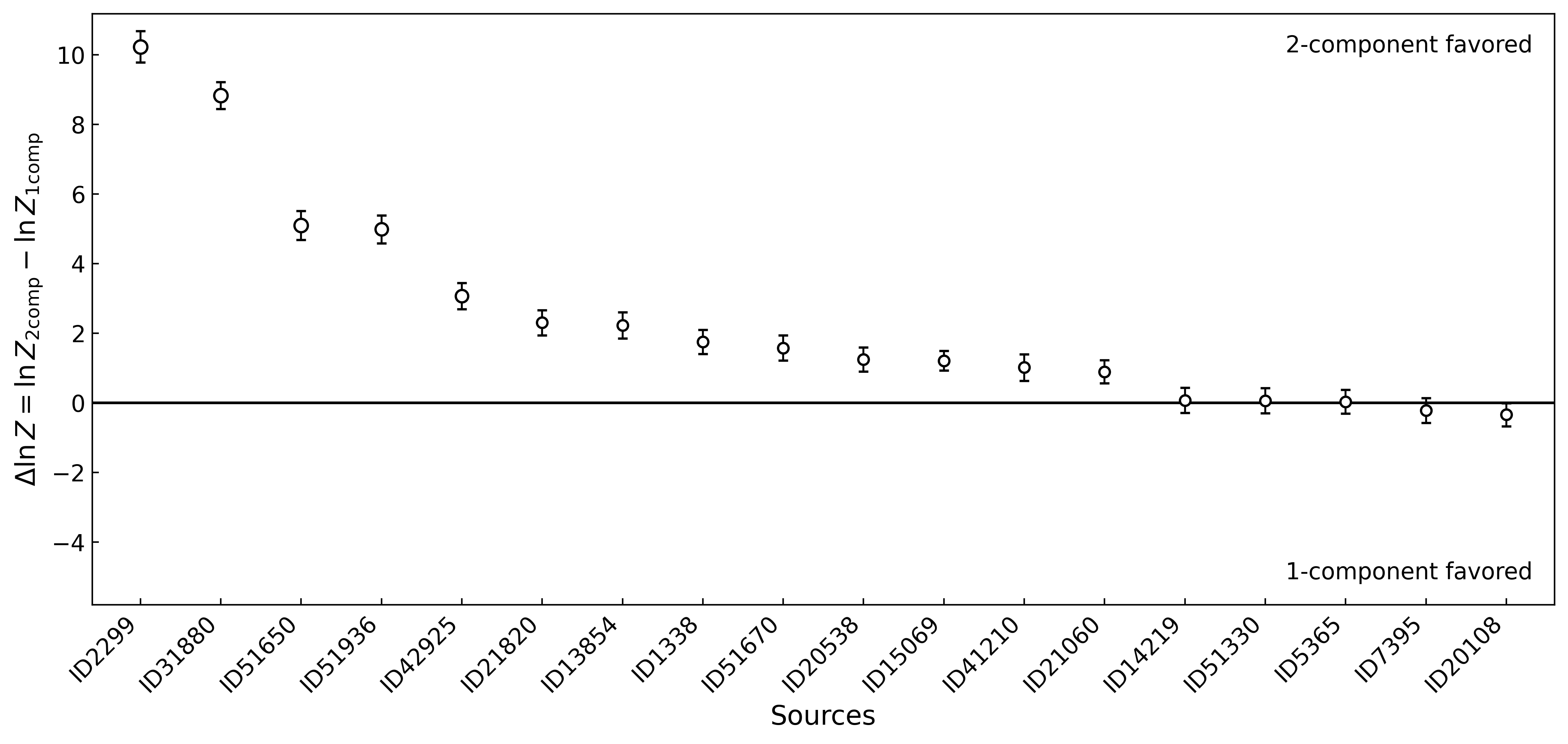}      
        \caption{Bayesian model comparison between the single- and two-component LVG models. The Bayesian evidence difference is defined as $\Delta\ln Z=\ln Z_{\rm 2comp}-\ln Z_{\rm 1comp}$, positive values favor the two-component model, and negative values favor the single-component model. Error bars show the uncertainties propagated from the nested-sampling estimates of the two evidences. }  
        \label{app-fig:comparison_model_bayesian}
	\end{figure}

For several sources in our sample, the number of CO and [\CI] line measurements is comparable to, or even smaller than, the number of free parameters in the LVG models. In such cases, the reduced $\chi^2$ is poorly constrained or formally undefined because the number of degrees of freedom is zero or negative. We therefore use Bayesian evidence to quantitatively compare the single- and two-component LVG models.

For a model $M$, Bayesian evidence is defined as
\begin{equation}
Z_M = P(D|M)
= \int P(D|\boldsymbol{\theta},M)
P(\boldsymbol{\theta}|M)\,
d\boldsymbol{\theta},
\end{equation}
where $D$ denotes the observed CO and [\CI] line fluxes, $\boldsymbol{\theta}$ represents the model parameters, $P(D|\boldsymbol{\theta},M)$ is the likelihood and $P(\boldsymbol{\theta}|M)$ is the prior. The evidence was independently evaluated for the single- and two-component LVG models using nested sampling. In contrast to a comparison based solely on the maximum likelihood, the Bayesian evidence averages the likelihood over the adopted prior parameter space and therefore  accounts for model complexity through an Occam factor, which penalizes models whose additional parameter space is not sufficiently supported by the data. The magnitude of this penalty depends on the adopted prior distributions and parameter ranges, motivating the prior sensitivity tests described below.

For the Bayesian evidence calculation, we adopt normalized uniform priors in base-10 logarithmic parameter space, using the same parameterization as described in Section~\ref{sect:lvg}. The fiducial ranges are $1.5<\log(n_{\rm H_2}/{\rm cm}^{-3})<6.0$, $\max[\log T_{\rm CMB}(z),\log(0.5T_{\rm d})]<\log(T_{\rm k}/{\rm K})<2.9$, and $-5<\log(\Omega/\Omega_0)<5$, where we adopt $T_{\rm d}=30$ K, the mean dust temperature of the sample measured by \citet{Valentino2020b}, and $\Omega_0$ corresponds to the solid angle of the adopted 3~kpc reference size. The abundance treatment follows that adopted in the corresponding LVG models described in Section~\ref{sect:lvg}. In the two-component model, we additionally require $T_{\rm k,cool}<T_{\rm k,warm}$ and $\Omega_{\rm cool}>\Omega_{\rm warm}$. For each source, we quantify the relative evidence using 
\begin{equation}
\Delta\ln Z =
\ln Z_{\rm 2comp}-\ln Z_{\rm 1comp}.
\end{equation}
Thus, $\Delta\ln Z>0$ indicates that the data favor the two-component model, while $\Delta\ln Z<0$ favors the single-component model. The uncertainty in the evidence difference is estimated as $\sqrt{\sigma_{\ln Z_{\rm 1comp}}^2+\sigma_{\ln Z_{\rm 2comp}}^2}$. 

Figure~\ref{app-fig:comparison_model_bayesian} presents $\Delta\ln Z$ for all 18 sources. Under the fiducial priors, most sources have positive $\Delta\ln Z$, but the strength of the preference varies substantially across the sample. The strongest evidence for a two-component model comes from sources ID2299 and ID31880, with $\Delta\ln Z=10.2\pm0.5$ and $8.8\pm0.4$, respectively. Several additional sources show moderate evidence, whereas many systems have $\Delta\ln Z < 2.5$ and therefore remain inconclusive. In particular, sources with $\Delta\ln Z$ close to zero do not provide sufficient evidence to distinguish between the single- and two-component descriptions.

To assess the sensitivity of the evidence to the adopted prior ranges, we repeated the nested sampling calculation after varying one prior at a time. We considered a narrower solid-angle prior, $-4<\log(\Omega/\Omega_0)<4$, a narrower density prior, $2.0<\log(n_{\rm H_2}/{\rm cm}^{-3})<5.5$, and a lower upper bound on the kinetic temperature, $\log(T_{\rm k}/{\rm K})<2.7$. The strongest two-component cases remain robust under all three testes. Nevertheless, the absolute evidence values can vary with the prior choice. For example, $\Delta\ln Z$ for ID2299 ranges from 7.6 to 18.7 across the test priors, while ID31880 remains comparatively stable at $\Delta\ln Z \sim 8.8-10.6$. By contrast, sources with weak evidence under the fiducial priors generally remain inconclusive, although their $\Delta\ln Z$ values can shift around zero or across the boundaries between inconclusive and moderate evidence. 

Overall, the Bayesian model comparison provides robust support for a two-component LVG description in a subset of the best-constrained sources. For some of the remaining galaxies, the evidence is weak and sensitive to the adopted prior ranges, indicating that the available CO and [\CI] measurements do not require an additional excitation component. We therefore use the two-component model as a physically motivated description of the molecular gas excitation, while recognizing that it is not uniquely preferred for every individual galaxy.

\subsection{Comparison between observed and best-fitting model-predicted line fluxes}\label{app-sect:comparision_model_obs}

   \begin{figure}[tbp]
        \centering
        \includegraphics[width=\hsize]{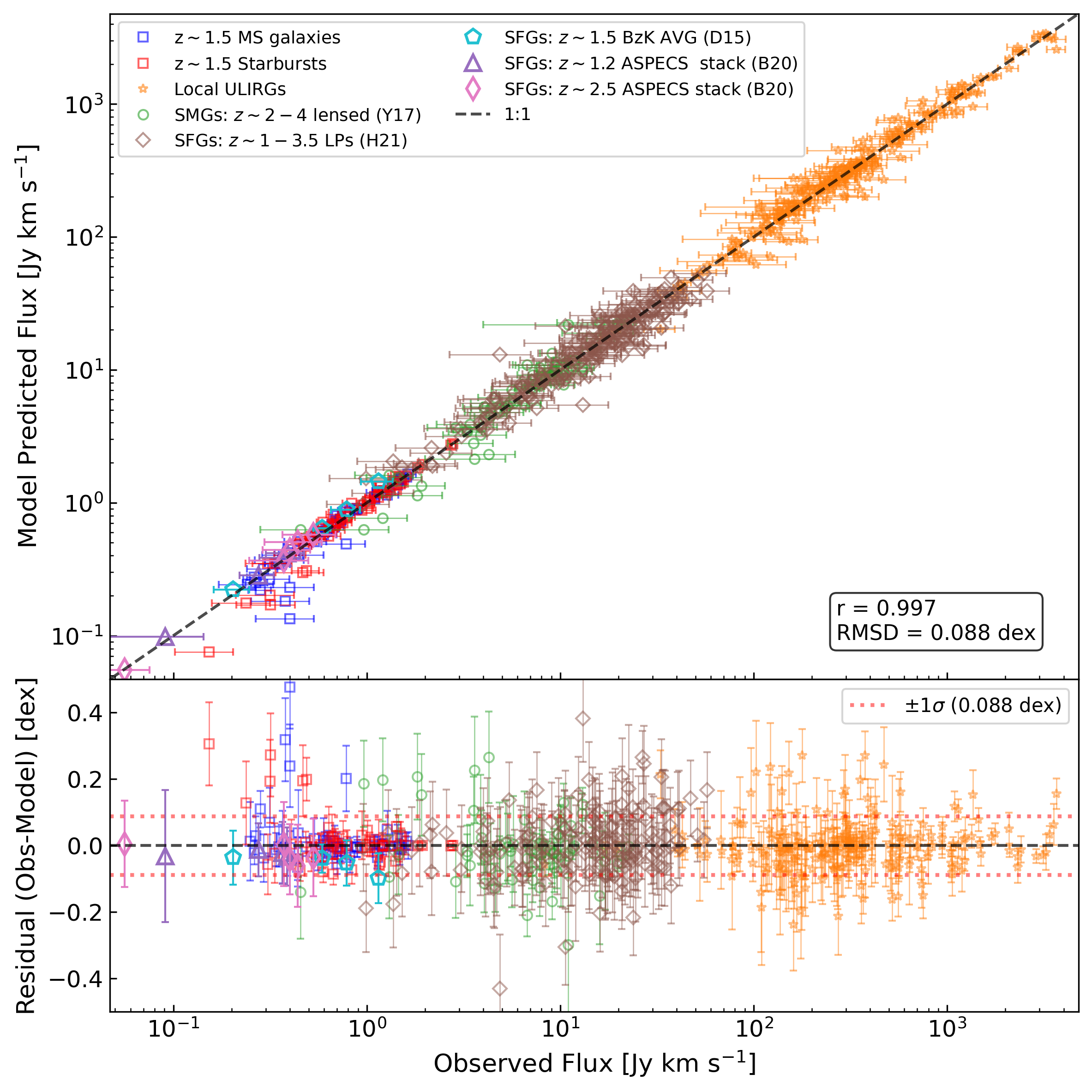}      
        \caption{Observed versus model-predicted fluxes from the two-component LVG modeling for all samples. Top: CO and [\CI] fluxes. The black dashed line is the 1:1 relation, and the inset gives $r=0.997$ and RMSD=0.088 dex. Error bars are 1$\sigma$ uncertainties. Bottom: residuals (observed - model) in dex versus observed flux. The red dotted lines mark the $\pm 1 \sigma$ scatter (0.088 dex), with residuals symmetrical around zero (mean = 0.001 dex) and no apparent flux dependence. }  
        \label{app-fig:comparison_obs_model}
	\end{figure}

Figure~\ref{app-fig:comparison_obs_model} provides a comparison of the observed CO and [\CI] line fluxes with the corresponding model predictions for all galaxy samples considered in this work, including our $z\sim 1.5$ star-forming galaxies and the literature samples of $z\sim 1.5$ $Bzk$ galaxies, $z\sim 1-3$ ASPECS star-forming galaxies, $z\sim 2-4$ lensed SMGs, $z\sim 1-3.5$ lensed star-forming galaxies, and local ULIRGs (see Sect.~\ref{subsec:literature}). The upper panel shows observed fluxes versus model-predicted values, while the lower panel shows residuals in dex as a function of observed flux.

The observed and model-predicted fluxes agree well across the dynamic range, with a Pearson correlation coefficient of $r=0.997$ and an RMS scatter of 0.088 dex. The residuals are centered close to zero, with a mean of 0.001 dex, and show no systematic dependence on flux. The scatter is comparable to observational uncertainty, indicating that the best-fit two-component LVG models reproduce the observed CO and [\CI] emission within the measurement uncertainties. This agreement supports the use of the model-predicted fluxes to construct the homogeneous CO and [\CI] SLEDs adopted in the correlation analysis in Sect.~\ref{subsec:empirical-correlation}.

\section{Additional line ratio measurements}\label{app-sect:correlation}
In Section~\ref{sect:discussion}, we compare the average CO SLEDs with those of local and high-redshift galaxy populations. Here, we provide additional results on the CO and [\CI] line luminosity ratios of the literature comparison samples.

Table~\ref{tab:luminosity-ratio-comparison} summarizes the average luminosity ratios of CO and [\CI] lines, normalized to CO(2--1), for the literature samples considered in Sect.~\ref{subsec:comparison_average_sleds}. The comparison includes $z\sim1.5$ $BzK$ galaxies, ASPECS galaxies at $z\sim1$--3, $z\sim2$--4 lensed SMGs, $z\sim1$--3.5 LPs, local ULIRGs, and the Milky Way inner disk. The low-$J$ CO luminosity ratios vary only modestly among the galaxy populations, whereas the differences become more pronounced toward higher-$J$ transitions. In particular, the SMG and local ULIRG samples exhibit comparatively strong high-$J$ CO emission, while the CO SLED of the Milky Way declines more rapidly beyond CO(3--2). The luminosity ratios [\CI]-to-CO(2--1) also vary among the comparison samples, with local ULIRGs showing relatively high values.

\begin{table*}[tbp]
\caption{Average CO and [\CI] line luminosity ratios normalized to CO(2--1) for literature samples}
\label{tab:luminosity-ratio-comparison}
\centering
\footnotesize
\begin{tabular}{lccccccc}
\hline\hline
 & $z\sim$1.5 (D15) & $z\sim$1.2 (B20) & $z\sim$2.5 (B20) & $z\sim$2-4 (Y17) & $z\sim$1-3.5 (H21) & Local & Milky Way \\
Line ratio  & $BzK$  & ASPECS   & ASPECS & SMGs  & LPs  & ULIRGs & inner disk \\
\hline
$r_{21}$ & 0.76$\pm$0.09 & 0.67$\pm$0.13 & 0.96$\pm$0.14 & 0.52$\pm$0.29 & 0.92$\pm$0.15 & 0.74$\pm$0.32 & 0.58$\pm$0.35 \\
$r_{32}$ & 0.55$\pm$0.11 & 0.57$\pm$0.14 & 0.82$\pm$0.23 & 0.77$\pm$0.36 & 0.85$\pm$0.14 & 1.07$\pm$0.44 & 0.49$\pm$0.06 \\
$r_{42}$ & 0.49$\pm$0.05 & 0.33$\pm$0.12 & 0.68$\tablefootmark{a}$ & 0.73$\pm$0.33 & 0.50$\pm$0.08 & 0.86$\pm$0.31 & 0.19$\pm$0.02 \\
$r_{52}$ & 0.30$\pm$0.06 & 0.23$\pm$0.08 & 0.43$\tablefootmark{a}$ & 0.49$\pm$0.20 & 0.34$\pm$0.07 & 0.58$\pm$0.21 & 0.08$\pm$0.02 \\
$r_{62}$ & -- & -- & 0.29$\tablefootmark{a}$ & 0.26$\pm$0.11 & 0.25$\pm$0.04 & 0.34$\pm$0.12 & -- \\
$r_{72}$ & -- & -- & 0.20$\pm$0.06 & 0.18$\pm$0.07 & 0.13$\pm$0.02 & 0.20$\pm$0.07 & -- \\
$r_{82}$ & -- & -- & 0.13$\pm$0.04 & 0.17$\pm$0.07 & 0.08$\pm$0.02 & 0.14$\pm$0.05 & -- \\
$r_{[\ion{C}{i}]10/{\rm CO21}}$ & -- & 0.07$\pm$0.05 & 0.24$\tablefootmark{a}$ & 0.15$\pm$0.07 & 0.15$\pm$0.02 & 0.32$\pm$0.14 & -- \\
$r_{[\ion{C}{i}]21/{\rm CO21}}$ & -- & 0.03$\pm$0.01 & 0.14$\pm$0.05 & 0.10$\pm$0.04 & 0.08$\pm$0.01 & 0.15$\pm$0.05 & -- \\
\hline
\end{tabular}
\tablefoot{Same as Table~\ref{tab:luminosity-ratio-subsamples}, but for the line luminosity ratios of the literature comparison samples included in this work. The literature samples include $z\sim1.5$ $BzK$ galaxies, $z\sim 1-3$ ASPECS galaxies, $z\sim 2-4$ lensed SMGs, $z\sim 1-3.5$ LPs galaxies, local ULIRGs, and the Milky Way. References for the comparison samples are given in Sect.~\ref{subsec:comparison_average_sleds}. For transitions without direct observational constraints, we adopt the line fluxes predicted by our LVG modeling (see Fig.~\ref{fig:SLED-comparison}). Uncertainties for samples containing multiple galaxies are estimated using bootstrap resampling. For stacked or average SLEDs (e.g., $BzK$ and ASPECS galaxies) and individual galaxies (e.g., the Milky Way), uncertainties are derived by propagating the reported line flux uncertainties using Monte Carlo simulations.}
\tablefoottext{a}{\raggedright No uncertainty is quoted for ratios for which both transitions are model-predicted.}
\end{table*}

\end{appendix}
\end{document}